%% file: main.tex
\documentclass[12pt,a4paper,headings=twolinechapter]{report}
\usepackage[a4paper,twoside,inner=25mm,outer=25mm,top=25mm,bottom=25mm]{geometry}

\usepackage[utf8]{inputenc}
\usepackage[UKenglish]{babel}
\usepackage{comment} % To comment several lines at once.
\usepackage{cite}
\usepackage{fancyhdr}
\usepackage[pdftitle={Homotopy algebras, double copy and generalised dualities in supergravity},
  pdfauthor={Giuseppe Casale},
  pdfsubject={Dissertation},
  pdfkeywords={Supergravity, Gravity, Gauge theories, Quantum Field Theory, Homotopy Algebras, Color-kinematics duality, Double Copy, Gauge-Gravity duality, Geometry, Dualities, Integrability}
  pdfcreator={LaTeX},
  pdfproducer={pdfLaTeX},
  pdflang={en-UK},
  citecolor=false,
  linkcolor=false,
  colorlinks=false,
  linktocpage=true,
  bookmarksopen=true,
  bookmarksopenlevel=1,
  pdfpagemode=UseOutlines,
  pdfstartview=Fit,
  hidelinks]{hyperref}
  
\usepackage{amsmath,amsfonts,amssymb,mathtools,amsthm,dsfont,mathabx,nccmath,xfrac}
\usepackage{extarrows}
\usepackage{cancel, slashed}

\usepackage{palatino}
\usepackage[dvipsnames]{xcolor}

\usepackage{bookmark}
\usepackage{cleveref}
\usepackage{caption}
\usepackage{titlesec} % Allows creating custom \section's\usepackage{url}
\usepackage{titletoc}
\usepackage{tcolorbox}

\makeatletter
\g@addto@macro\bfseries{\boldmath}

\renewcommand{\@seccntformat}[1]{%
  \color{black}% Forza il nero sul numero
  \csname the#1\endcsname\quad% Stampa il numero seguito da uno spazio
}
\renewcommand\subsubsection{\@startsection{subsubsection}{3}{\z@}%
  {-3.25ex\@plus -1ex \@minus -.2ex}%
  {1.5ex \@plus .2ex}%
  {\normalfont\normalsize\bfseries\color{black}}}
\makeatother
\titlecontents*{subsubsection}[7.1em]
{\small}
{\thecontentslabel. }
{}
{---\thecontentspage}
[\quad | \quad][]
\usepackage{tabularx}
\usepackage{booktabs}
\usepackage{caption}
\usepackage{afterpage}
\newcommand{\blankpageafter}{
    \afterpage{
        \null
        \newpage
    }
}

\allowdisplaybreaks

\usepackage{setspace}
\titleformat{\chapter}[hang]{\bfseries \Huge \setstretch{0.1}}
{}
{-10pt}
{
	\vspace*{0cm}
	\textcolor{gray}{ \Large{ Chapter \thechapter}}
	\vspace*{.2cm}
	\newline
	\rule{\textwidth}{.5pt}
	\vspace{.4cm}
	\newline
}
{}

\titleformat{name=\chapter,numberless}[hang]{\bfseries \Huge \setstretch{0.1}}
{}
{-10pt}
{
	\vspace*{0cm}
	\vspace*{.2cm}
	\newline
	\vspace{.2cm}
	\newline
}
{}

\titleformat{name=\subsubsection,numberless}
  {\normalfont\normalsize\bfseries}
  {} % Niente numero
  {0pt} % Nessuno spazio per il numero
  {}

\titlespacing{\chapter}{0em}{0cm}{2cm}

\titleformat{\section}[hang]{\bfseries \setstretch{0.1}}{}{0pt}{\Large \thesection \hspace{5pt}}
\titlespacing{\section}{0em}{1cm}{1cm}

\titleformat{\subsection}[hang]{\large\sffamily\bfseries}{}{0pt}{\large \thesubsection \hspace{5pt}}

\titleformat{\subsubsection}[hang]{\normalsize\sffamily\bfseries\color{black!60!white}}{}{2pt}{\normalsize \thesubsubsection \hspace{10pt}}

\titleformat{\paragraph}[hang]{\normalsize\sffamily\bfseries\itshape}{}{0pt}{}

\makeatother

\title{
\thispagestyle{empty}
\vspace*{-3cm}
\textbf{\Large{Homotopy algebras, double copy
    \linebreak\vspace{-0.8em}
    and generalised dualities in supergravity}} \\
    \hfill \\
    \hfill \\
    \normalsize{Dissertation zur Erlangung des akademischen Grades} \\[8pt]
    \large{D O C T O R \hspace{0.5em} R E R U M \hspace{0.5em}  N A T U R A L I U M} \\[8pt]
    \large{(Dr. rer. nat.)} \\[16pt]
    \normalsize im Fach: Physik \\[8pt]
    \normalsize Spezialisierung: Theoretische Physik \\[16pt]
   
    {\normalsize eingereicht an der \\[8pt]
    Mathematisch-Naturwissenschaftliche Fakult\"at \\[8pt]
    der Humboldt‐Universit\"at zu Berlin}
}
\author{\normalsize{von} \\
    \Large{\textbf{Giuseppe Casale}} \\
    \hfill \\
    \hfill \\
	\small{Pr\"asidentin der Humboldt-Universit\"at zu Berlin} \\ 
    \large{Prof. Dr. Julia von Blumenthal} \\[8pt]
	\small{Dekan der Mathematisch-Naturwissenschaftliche Fakult\"at} \\
    \large{Prof. Dr. Emil J. W. List-Kratochvil} \\[16pt]
	\small{Gutachter*innen} \\
    \large{{Prof. Dr. Olaf Hohm}} \\
    \large{{Prof. Dr. Adolfo Guarino}} \\
    \large{{Prof. Dr. Mario Trigiante}}
}
    \date{\small{Tag der mündlichen Prüfung \\[8pt]
    \large{{16 Oktober 2026}}}}
\input{commands}
\newcommand\blankpage{%
    \null
    \thispagestyle{empty}%
    \addtocounter{page}{-1}%
    \newpage}

\begin{document}
\pagenumbering{gobble}

% --------------------------------------------------
% Cover
% --------------------------------------------------
\maketitle

\newpage 
\blankpage

% --------------------------------------------------
% Dedication
% --------------------------------------------------
\begin{minipage}[t]{.49\textwidth}
\end{minipage}% <-- Don't forget this one
\hfill
\begin{minipage}[t]{.49\textwidth}
\vspace{5cm}
\textit{This thesis is dedicated to those who, in such hard times for humankind, choose to show up and let their voices be heard.} \vspace{8pt}

\textit{Cuando menos piensas sale el sol. ~--- Shakira}
\end{minipage}

\newpage 
\blankpage

% --------------------------------------------------
% Publications, Abstract and Acknowledgements
% --------------------------------------------------
\newpage
\pagenumbering{roman}
\setcounter{page}{1}
\input{Extras/Publications}
\input{Extras/Declaration}\blankpageafter
\input{Extras/Abstract_EN}\blankpageafter
\input{Extras/Abstract_DE}\blankpageafter
\input{Extras/Acknowledgements}\blankpageafter

% --------------------------------------------------
% Main Chapters
% --------------------------------------------------
\newpage

\pagenumbering{arabic}
\setcounter{page}{1}

\tableofcontents

\input{Chapters/01_Intro}

\input{Chapters/02_Review}

\input{Chapters/03_Double_Copy_4D}

\input{Chapters/04_Double_Copy_10D}

\input{Chapters/05_Deformations}

\input{Chapters/06_Conclusions}

% --------------------------------------------------
% Appendices
% --------------------------------------------------
\appendix

\input{Appendices/A1_Appendix}

\input{Appendices/A2_Appendix}

% --------------------------------------------------
% Bibliography
% --------------------------------------------------
% \printbibliography[title={Bibliography}]
% \addcontentsline{toc}{chapter}{Bibliography}

\addcontentsline{toc}{chapter}{Bibliography}
\bibliographystyle{unsrt}
\bibliography{INTRO,SYMSUGRA_4D,SYMSUGRA_10D,LAMBDA_DEF}

% \printbibliography[heading=subbibliography, title={References for Preface}, section=2]
% \printbibliography[heading=subbibliography, title={References for Chapter 1}, section=3]
% \printbibliography[heading=subbibliography, title={References for Chapter 2}, section=4]
% \printbibliography[heading=subbibliography, title={References for Chapter 3}, section=5]
% \printbibliography[heading=subbibliography, title={References for Conclusions}, section=6]

\end{document}

%% file: commands.tex
\newcommand{\beq}{\begin{equation}}
\newcommand{\eeq}{\end{equation}}

\newcommand{\bal}{\begin{align}}
\newcommand{\eal}{\end{align}}

\newcommand{\bsp}{\begin{split}}
\newcommand{\esp}{\end{split}}

\def\bpm{\begin{pmatrix}}
\def\epm{\end{pmatrix}}

\newcommand{\defeq}{{\,\coloneq\,}}         %Definition equal
\newcommand{\eqdef}{{\,\eqcolon\,}}         %Definition equal

\def\Tr{{\rm Tr}}

\def\del{\partial}                          %Partial derivative
\def\delslash{\slashed{\del}}               
   
\newcommand{\Dcov}{\mathcal{D}}

\def\-{{\hspace{0.1em}--\hspace{0.1em}}}
\def\|{{\,|\,}}
\def\cdott{\!\cdot\!}

\def\Ainf{{A_\infty}}
\def\Cinf{{C_\infty}}
\def\Linf{{L_\infty}}
\def\BV{{\rm BV}}
\def\BVinf{{\rm BV_\infty}}

\def\BVib{{\rm BV_{\infty}^{\Box}}}

    \def\cA{{\cal A}}
    \def\cB{{\cal B}}
    
    \def\cD{{\cal D}}
    \def\cE{{\cal E}}
    \def\cF{{\cal F}}
    \def\cG{{\cal G}}

    \def\cJ{{\cal J}}
    \def\cK{{\cal K}}
    \def\cL{{\cal L}}
    \def\cM{{\cal M}}
    \def\cN{{\cal N}}
    \def\cO{{\cal O}}

    \def\cR{{\cal R}}
    
    \def\cT{{\cal T}}
    
    \def\cV{{\cal V}}
    
    \def\cX{{\cal X}}

    \def\rmG{{\rm G}}

    \def\rmO{{\rm O}}

    \def\rmS{{\rm S}}

    \def\G{{\rm G}}
    \def\H{{\rm H}}
    \def\SU{{\rm SU}}
    \def\SO{{\rm SO}}
    \def\SL{{\rm SL}}

    \def\AdS{{\rm AdS}}
    \def\S{{\rm S}}
    \def\H{{\rm H}}
    \def\T{{\rm T}}
    \def\CS{{\rm CS}}
    \def\CSl{{\rm CS}_\lambda}
    \def\CFT{{\rm CFT}}
    \def\YM{{\rm YM}}
    \def\SYM{{\rm SYM}}
    
    \def\SDFT{{\rm SDFT}}
    
    \def\NLSM{{\rm NLSM}}
    \def\PCM{{\rm PCM}}
    \def\WZW{{\rm WZW}}
    \def\NATD{{\rm NATD}}
    \def\Lie{{\rm Lie}}
    \def\dim{{\rm dim}}

    \newcommand{\bbLambda}{\mathbbg{\Lambda}}   %Gauge parameters
    \newcommand{\bblamb}{\mathbbg{\lambda}}  
    \newcommand{\bbSigma}{\mathbbg{\Sigma}}     %Operator Sigma
    \newcommand{\1}{\mathbbg{1}}
    \newcommand{\0}{\mathbbg{0}}

    \def\bbB{\mathbb{B}}
    \def\bbC{\mathbb{C}}
    
    \def\bbE{\mathbb{E}}
    \def\bbF{\mathbb{F}}
    
    \def\bbH{\mathbb{H}}

    \def\bbN{\mathbb{N}}
    
    \def\bbP{\mathbb{P}}
    
    \def\bbR{\mathbb{R}}

    \def\bbZ{\mathbb{Z}}

    \def\CP{\mathbb{CP}}

    \def\Poiss{\rm Poiss}
    \def\Jac{\rm Jac}

    \newcommand{\bfXi}{\mathbf{\Xi}}    

    \newcommand{\talpha}{{\tilde\alpha}}
    \newcommand{\tbeta}{{\tilde\beta}}

    \newcommand{\tmu}{{\tilde\mu}}
    \newcommand{\tnu}{{\tilde\nu}}
    \newcommand{\trho}{{\tilde\rho}}
    
    \newcommand{\tlambda}{{\tilde\lambda}}
    \newcommand{\tepsilon}{{\tilde\epsilon}}
    \newcommand{\tpsi}{{\tilde\psi}}
    \newcommand{\te}{{\tilde e}}
    \newcommand{\tg}{{\tilde g}}
    \newcommand{\tL}{{\widetilde L}}
    \newcommand{\tD}{{\widetilde D}}
    \newcommand{\tdel}{{\tilde\partial}}

    \newcommand{\Atilde}{{\tilde A}}            %SU(4) index tilde
    \newcommand{\Btilde}{{\tilde B}}
    \newcommand{\Ctilde}{{\tilde C}}
    \newcommand{\Dtilde}{{\tilde D}}
    \usepackage{upgreek}                        %\uppsi
    \usepackage[bbgreekl]{mathbbol}             %greek letters in bb
    
    \DeclareSymbolFontAlphabet{\mathbbg}{bbold} %Greek letters in bb
    \DeclareSymbolFontAlphabet{\mathbb}{AMSb}   %Latin letters in bb

\usepackage{xcolor}

\newcommand{\mycomment}[1]{}
\usepackage{amsmath,amsfonts,amssymb,mathtools,nicefrac}
\usepackage{mathpazo,esint}     % Gives better integral symbols
\usepackage{extarrows}
\usepackage{multirow}           %Grouping cells in tabular
\usepackage{longtable}          %For splitting tables into more pages
\usepackage{cancel, slashed}

\usepackage{tikz, tikz-cd}

\numberwithin{equation}{section}
\allowdisplaybreaks

%% file: Extras/Publications.tex
\chapter*{List of publications}

My doctoral research production consists of the following published research articles and preprints:

\begin{enumerate}
    \item[\cite{Andrianopoli:2024ynz}] L.~Andrianopoli, G.~Casale, L.~Ravera and A.~Santambrogio,
        ``The dark side of double-tensor multiplets'',
        JHEP \textbf{01} (2025), 133 \\
        \href{https://doi.org/10.1007/JHEP01(2025)133}{doi:10.1007/JHEP01(2025)133} \\
        \href{https://arxiv.org/abs/2412.01788}{[arXiv:2412.01788 [hep-th]]}.
    \item[\cite{Bonezzi:2025anl}] R.~Bonezzi, G.~Casale and O.~Hohm,
        ``The double copy of maximal supersymmetry in D = 4'',
        JHEP \textbf{05} (2025), 131 \\
        \href{https://doi.org/10.1007/JHEP05(2025)131}{doi:10.1007/JHEP05(2025)131} \\
        \href{https://arxiv.org/abs/2501.02058}{[arXiv:2501.02058 [hep-th]]}.
% % % %
    \item[\cite{Bonezzi:2025bvl}] R.~Bonezzi, G.~Casale and O.~Hohm,
        ``The double copy of maximal supersymmetry in D = 10'',
        JHEP \textbf{01} (2026), 110 \\
        \href{https://doi.org/10.1007/JHEP01(2026)110}{doi:10.1007/JHEP01(2026)110} \\
        \href{https://arxiv.org/abs/2508.11753}{[arXiv:2508.11753 [hep-th]]}.
% % % %
    \item[\cite{Casale:2025jgm}] G.~Casale and G.~Itsios,
        ``Supergravity realisations of $\lambda$-models'', \\
        JHEP \textbf{05} (2026), 171 \\
        \href{https://doi.org/10.1007/JHEP05(2026)171}{doi:10.1007/JHEP05(2026)171} \\
        \href{https://arxiv.org/abs/2512.06091}{[arXiv:2512.06091 [hep-th]]}.
\end{enumerate}

This thesis is based on the published research articles \cite{Bonezzi:2025anl}, \cite{Bonezzi:2025bvl} and \cite{Casale:2025jgm}.

\blankpageafter
\pagebreak

%% file: Extras/Declaration.tex
\begin{center}
\textbf{Declaration of authorship}
\end{center}

\vspace{8pt}

I declare that I have completed the thesis independently using only the aids and tools specified. I have not applied for a doctor’s degree in the doctoral subject elsewhere and do not hold a corresponding doctor’s degree. I have taken due note of the Faculty of Mathematics and Natural Sciences PhD Regulations, published in the Official Gazette of Humboldt-Universität zu Berlin no. 42/2018 on 11/07/2018. \\

% \vspace{2cm}
% \begin{center}
% \begin{tikzpicture}
%     \draw (-2,0)--(4,0);
%     \node at (1,-0.5) {Ort, Datum};
%     \draw (6,0)--(12,0);
%     \node at (9,-0.5) {Giuseppe Casale};
% \end{tikzpicture}
% \end{center}

\hfill Giuseppe Casale

\vspace{3cm}

Ich erkl\"are, dass ich die Dissertation selbst\"andig und nur unter Verwendung der von mir gem\"aß \S ~
Abs. 3 der Promotionsordnung der Mathematisch-Naturwissen-schaftli-chen Fakult\"at, ver\"offentlicht
im Amtlichen Mitteilungsblatt der Humboldt-Universit\"at zu Berlin Nr. 42/2018 am 11.07.2018
angegebenen Hilfsmittel angefertigt habe.\\

\hfill Giuseppe Casale

% \vspace{2cm}
% \begin{center}
% \begin{tikzpicture}
%     \draw (-2,0)--(4,0);
%     \node at (1,-0.5) {Ort, Datum};
%     \draw (6,0)--(12,0);
%     \node at (9,-0.5) {Giuseppe Casale};
% \end{tikzpicture}
% \end{center}

% \vspace{1cm}

% I, the author, am aware of the University’s regulations concerning plagiarism, including those regulations concerning disciplinary actions that may result from plagiarism. Any use of the works of any other author, in any form, is properly acknowledged at their point of use.

%% file: Extras/Abstract_EN.tex
\chapter*{Abstract}

This thesis develops and applies mathematical frameworks, centred on homotopy algebras and integrable deformations of $\sigma$\-models, to construct supergravity theories together with some specific solutions. \vspace{8pt}

In the first part, we realise maximally supersymmetric supergravity theories as the off-shell, gauge-covariant, and local double copy of super Yang--Mills (SYM) theories using the homotopy algebra approach. In four dimensions, we show that $\cN=8$ supergravity, up to cubic order in fields, emerges as the double copy of $\cN=4$ SYM. A redundant formulation of the fermionic fields renders the kinematic algebra of the gauge theory compatible with the global supersymmetry algebra. The double-copy space, defined as a constrained subspace of the tensor product of two kinematic algebras, inherits an $\Linf$ algebra structure on which the two copies of the $\cN=4$ supersymmetry action combine into the full $\cN=8$ supersymmetry algebra, accompanied by the expected enhancement of the $\rm R$\-symmetry group from $\SU(4)\times \SU(4)$ to $\SU(8)$. We extend this programme to ten dimensions, deriving type-IIA and type-IIB supergravities to cubic order in fields as the double copy of ten-dimensional SYM. In this context, we demonstrate how the super-Poincaré algebra acting on the homotopy algebra of the gauge theory double-copies to the maximal supersymmetry algebra of the resulting supergravity, showing that global symmetries can be consistently tracked through the construction. \vspace{8pt}

In the second part, we construct explicit solutions of type-II supergravity by embedding multiple copies and mixtures of $\lambda$\-deformed coset conformal field theories on $\nicefrac{\SO(n+1)_k}{\SO(n)_k}$, for $n=2,3,4$. The resulting ten-dimensional geometries contain undeformed anti-de Sitter (AdS) factors, thereby establishing a bridge between $\lambda$\-deformations and the AdS/CFT correspondence. By proposing suitable ans\"atze for the Ramond--Ramond fluxes, the problem of solving PDEs reduces to solving algebraic systems for constant parameters. The requirement of real solutions imposes constraints on the deformation parameter $\lambda$: in some cases, these bounds exclude either the conformal ($\lambda=0$) or the non-Abelian T-dual ($\lambda\to1$) limits. Our catalogue of AdS backgrounds extends previous results in the literature, providing representative examples of each distinct geometry obtained.

%% file: Extras/Abstract_DE.tex
\chapter*{Zusammenfassung}

Die vorliegende Arbeit entwickelt mathematische Strukturen --- im Zentrum stehen
Homotopiealgebren und integrable Deformationen von $\sigma$\-Modellen --- und wendet
sie an, um Supergravitationstheorien samt einiger konkreter L\"osungen zu
konstruieren. \vspace{6pt}

Im ersten Teil realisieren wir maximal supersymmetrische Supergravitationstheorien
mithilfe des Homotopiealgebra-Zugangs als Off-Shell-, eichkovariante und lokale
Dou-ble Copy von Super-Yang--Mills-Theorien (SYM). In vier Dimensionen zeigen wir,
dass die $\mathcal{N}=8$\-Supergravitation bis zur kubischen Ordnung in den Feldern
als Double Copy der $\mathcal{N}=4$\-SYM-Theorie hervorgeht. Eine redundante
Formulierung der fermionischen Felder macht die kinematische Algebra der Eichtheorie
mit der globalen Supersymmetriealgebra vertr\"aglich. Der Double-Copy-Raum ---
definiert als eingeschr\"ankter Unterraum des Tensorprodukts zweier kinematischer
Algebren --- erbt eine $L_\infty$\-Algebrenstruktur, auf der sich die beiden Kopien der
$\mathcal{N}=4$\-Supersymmetriewir-kung zur vollst\"andigen
$\mathcal{N}=8$\-Supersymmetriealgebra zusammenf\"ugen; dies geht mit der erwarteten
Vergr\"o\ss{}erung der $\rm R$-Symmetriegruppe von $\SU(4)\times\SU(4)$ zu $\SU(8)$ einher.
Wir weiten diese Konstruktion auf zehn Dimensionen aus und erhalten die
Typ-IIA- und Typ-IIB-Supergravitation bis zur kubischen Ordnung in den Feldern als
Double Copy der zehndimensionalen SYM-Theorie. In diesem Zusammenhang demonstrieren
wir, wie die auf der Homotopiealgebra der Eichtheorie wirkende
Super-Poincar\'e-Algebra \"uber die Double Copy in die maximale
Supersymmetriealgebra der resultierenden Supergravitation \"ubergeht, und zeigen so,
dass sich globale Symmetrien \"uber die gesamte Konstruktion hinweg konsistent
verfolgen lassen. \vspace{6pt}

Im zweiten Teil konstruieren wir explizite L\"osungen der Typ-II-Supergravitation,
indem wir mehrere Kopien und Mischungen $\lambda$\-deformierter konformer
Coset-Feldtheo-rien auf $\nicefrac{\SO(n+1)_k}{\SO(n)_k}$ f\"ur $n=2,3,4$ einbetten. Die daraus
hervorgehenden zehndimensionalen Geometrien enthalten undeformierte
Anti-de-Sitter-Faktoren (AdS) und schlagen damit eine Br\"ucke zwischen
$\lambda$\-Deformationen und der AdS/CFT-Korrespon-denz. Durch geeignete Ans\"atze f\"ur
die Ramond--Ramond-Fl\"usse reduziert sich das L\"osen partieller
Differentialgleichungen auf das L\"osen algebraischer Gleichungssyst-eme f\"ur
konstante Parameter. Die Forderung nach reellen L\"osungen schr\"ankt den
Deformationsparameter $\lambda$ ein: In einigen F\"allen wird dadurch entweder der
konforme ($\lambda=0$) oder der nicht-abelsche T-duale ($\lambda\to 1$) Grenzfall
ausgeschlossen. Die von uns gefundenen AdS-Hintergr\"unde erweitern fr\"uhere
Ergebnisse der Literatur und liefern repr\"asentative Beispiele f\"ur jede der
erhaltenen, voneinander verschiedenen Geometrien.

%% file: Extras/Acknowledgements.tex
\chapter*{Acknowledgements}

%% THANKING SUPERVISORS AND COMMITTEE

I would like to thank my supervisor, Prof. Olaf Hohm, for accepting and guiding me throughout the hard path of my Ph.D. I am grateful to my second supervisor, Prof. Agostino Patella, whose rigour and kindness always accompanied his answers to my questions and doubts. My thanks also go to Prof. Adolfo Guarino and Prof. Mario Trigiante for accepting to read and review this thesis. \vspace{8pt}

%% THANKING LAURA

Achieving this life goal would not have been possible without the help and support that Prof. Laura Andrianopoli has gifted me since the beginning of my studies, introducing me to the beauty of formal physics with patience and meticulousness. \vspace{8pt}

%% THANKING MY GROUP

It was a pleasure to share this path with all the members and former members of my research group: Agustina, Allison, Ana, Camilla, Christoph, Felipe, Georgios, Maria, Michal, Pelayo, Roberto and Tom\'as. \vspace{8pt}

%% THANKING COLLABORATORS AND COLLEAGUES

I have also enjoyed these years alongside my collaborators Alberto Santambrogio and Lucrezia Ravera, as well as my colleagues and friends Benjamin, Daniele, Davide, Federico, Ilaria, Jitze, Kays, Mathias, Rob, Roman, Tim, and the many other members of the RTG2575. Along the way, I met so many people at conferences, schools, and research visits whose presence made this work all the more delightful. \vspace{8pt}

%% SPECIAL THANKS PT. 1

A special mention goes to Georgios and Roberto. In their triple role of colleagues, tutors, and trusted friends, they made it easy to navigate the streets of Berlin and the streets of physics. \vspace{8pt}

%% FAMILY

I want to thank my parents and my sisters for supporting me through a path unknown to them, yet one whose importance to me they never doubted. Thank you for always believing in me, checking on me and, most of all, never giving up on me. A particularly warm hug goes to my mum, who relentlessly guides us even through very complicated times. When I grow older, I want to be as strong as she is. And yet another hug goes to my \emph{little} nephews and nieces, for continuing to love an uncle who decided to live so far away. And to Arlo, for the tenderness only he can provide. \vspace{8pt}

%% FRIENDS

Finally, I want to thank my long-distance Italian friends, who welcome me back with such warmth whenever I manage to visit. I am glad our friendship keeps shining despite the different paths our lives have taken. I am also grateful for all my new Berliner friends, who made these years so fun, stimulating, and enriching. \newpage

%% SPECIAL THANKS PT. 2

My ability to complete this journey and write this thesis throughout the difficulties of life relied on a few dear friends, who turned each and every one of my crises into their own, and then into laughter. For this I am grateful to Camilla, with her spontaneity, and Maria, with her emotional sensibility. With them I spent the best time in Berlin and beyond. To Ilaria, for her wise words and parties. To Kays, for sharing ideals and comforting words. To Adele, with her tender smile and supportive-no-matter-what attitude. To Andrea, serving happiness from above his heels. To Margherita, with her \emph{instinctive kindness} and emotional strength. And to Rossana, sharpening her words like knives and then making them smooth like a song. Thank you from the very bottom of my heart. \vspace{8pt}

%% CONCLUSION

Carrying out original research and obtaining a doctoral degree has been one of my main goals in life for years. This achievement is not to be taken for granted, especially for a queer guy coming from one of the poorest regions of Europe, whose only merit is to have been born on the lucky side of the street. Today, not only can I say that I am living this dream, but I am also living the best life, with the best people around me, doing all the activities and having all the life experiences that I promised myself one day I would. I hope eventually --- and hopefully very soon --- many more people will be given the opportunity to live their lives with love, joy, and contentment, as I do. And if ever some of my nephews and nieces end up writing a research thesis or paper, may they do it in a time when research is more appreciated than weapons. \vspace{8pt}

%with a beautiful view of the Mediterranean Sea on one side, and of the volcano Etna on the other, under the warm rays of the Sicilian sun. \vspace{8pt}

To everybody I mentioned, and to those I omitted, thank you for cheering, partying, working and twerking with me. \vspace{40pt}

%% FORMAL ACKNOWLEDGEMENTS

My doctoral work was funded by the Deutsche Forschungsgemeinschaft (DFG, German Research Foundation) -- Projektnummer 417533893/GRK2575 “Rethinking Quan-tum Field Theory”.

%% file: Chapters/01_Intro.tex
\chapter{Introduction}
\label{Ch:Intro}

% --------------------------------------------------
% --------------------------------------------------
% --------------------------------------------------
% SECTION 1: Motivations
% --------------------------------------------------
% --------------------------------------------------
% --------------------------------------------------
\section{Motivations and background}
\label{Sec:Motivations}

\subsubsection*{Need for a unified theory of quantum gravity}
Over the past decades, a major undertaking in theoretical physics has been the search for a unified framework to harmonise its two cornerstone theories: \emph{general relativity} (\emph{GR}), which describes the universe on a large scale, and \emph{quantum field theory} (\emph{QFT}), which governs phenomena at the microscopic level. %\vspace{8pt}
The fundamental challenge in achieving this unification arises from the profound difficulty of incorporating the gravitational interaction into a broader quantum framework. This difficulty is intrinsic to the nature of gravity itself. The prevailing scientific consensus is that our current theory of gravity --- general relativity --- functions as an effective theory, describing gravity accurately at large scales and low energies but becoming inconsistent at the quantum scale. Crucially, it is a non-renormalisable theory, meaning that its mathematical formulations yield infinite, unphysical results when applied to the smallest scales of spacetime, preventing its consistent unification with quantum mechanics. \vspace{8pt}

% STRING THEORY

\subsubsection*{String theory and the inclusion of higher dimensions}
In the late `60s, G. Veneziano proposed a theory of vibrating strings as an attempt to describe the strong nuclear interaction \cite{Veneziano:1968yb}. This framework was later superseded by the more empirically successful description offered by \emph{quantum chromodynamics} (\emph{QCD}).
Nonetheless, the string-theoretic approach revealed a promising mathematical foundation for a potential theory of quantum gravity. Indeed, it naturally accommodated various particles with unusually high spins. In particular, the closed-string sector always contains a massless spin\-2 particle whose coupling properties resemble those of the graviton predicted by general relativity, irrespective of the specific model under consideration \cite{Green:1987sp}. However, the very high mass scale of quantum gravity --- attested to be of order the Planck scale $\sqrt{\hbar c/G_N}$ --- renders any prospect of direct experimental verification in the near future extremely challenging. Consequently, at present the only certainty is that both quantum field theory and general relativity play indispensable roles in the description of nature. \vspace{8pt}

A primary criticism of the early string theory was its requirement of a 26\-dimensional spacetime. The introduction of supersymmetry --- a fermionic symmetry relating particles to partner particles of opposite spin statistics --- reduced this to $D=10$ dimensions, still far from the four dimensions of observed spacetime. This issue was addressed by proposing that the extra (or \emph{internal}) $d = D - n$ dimensions are compactified on a manifold with a radius $R_c$ of the order of the fundamental string length $\ell_s \sim g_s^\nu\ell_P $. Here, $\ell_P \sim 10^{-35}\,\text{m}$ is the Planck length and $g_s$ the string coupling constant, which determines the strength of string interactions. The parameter $\nu$ is a number that depends on the specific theory, such as type I,  type IIA, type IIB, heterotic $\SO(32)$ or heterotic $E_8\times E_8$ superstring theories. This whole process goes under the name of \emph{compactification} or \emph{dimensional reduction}.

% SUPERGRAVITY

\subsubsection*{Supergravity and M-theory}
Operating from a very different premise, in 1976 D. Freedman, S. Ferrara and P. van Nieuwenhuizen proposed a theory with local supersymmetry --- an attempt to couple Einstein's gravity to supersymmetry, now known as \emph{supergravity} \cite{Freedman:1976xh}. This framework necessarily introduces (at least) one spin\-$3/2$ gravitino, the superpartner of the spin\-$2$ graviton --- this last being a particle required by any covariant approach to quantum gravity. Moreover, supergravity has thereafter been understood as the low-energy, large-scale effective theory of superstring theory. \vspace{8pt}

The highest-dimensional supergravity theory exists in $D=11$. Its spectrum consists of a graviton, a gravitino, and a three-form gauge field, with their interactions uniquely fixed by supersymmetry. Discovered in 1978 by E. Cremmer, B. Julia and J. Scherk \cite{Cremmer:1978km}, this theory is now known as (the low-energy limit of) \emph{M-theory}. It is a leading candidate for a \emph{theory of everything}, as all lower-dimensional supergravity theories can be derived from it via dimensional reduction --- though to fully map the complete web of theories, the application of various \emph{dualities} is often required. \vspace{8pt}

% DUALITIES

\subsubsection*{Dualities: a first overview and T-duality}

% T-DUALITY
Dualities arise in string theory and supergravity as a central feature, describing an exact equivalence between seemingly distinct theories that offer complementary descriptions of the same physical system. To understand how they emerge, consider the compactification of a $D$\-dimensional effective string theory to an $n$\-dimensional effective theory. The resulting theory depends critically on how the $d$ extra dimensions are compactified. In particular, if the effective fields are required to be independent of the internal coordinates, the theory retains $d$ Abelian isometries and exhibits a new global symmetry.
This symmetry is a manifestation of a string-theoretic phenomenon known as \emph{T-duality} \cite{Buscher:1987uw}.
Such a duality, notably, establishes an exact correspondence between type-IIA and type-IIB supergravities. The former arises directly from the compactification of eleven-dimensional supergravity on a circle, while the latter emerges from the same procedure on a dual circle of inverse radius. Moreover, by compactifying further one arrives at $\cN=8$ supergravity \cite{Cremmer:1979up,deWit:1982bul}, a maximally supersymmetric theory in four dimensions.
In simpler words, T-duality is the statement that \emph{a string winding around a large circle behaves exactly like a string moving on a small circle}. Consequently, for a circle of radius $R$, the theory is invariant under the transformation
\begin{equation}
    R \; \longleftrightarrow \; \frac{\alpha'}{R} \,, \qquad\text{with}\qquad \alpha' = \ell_s^2 \,.
\end{equation}
Physically, the two configurations are indistinguishable: the dynamics alone cannot reveal whether the string is wrapped around a hula hoop or sliding along a thin wire. A theory that manifestly incorporates T-duality as a global $\rmO(d,d\|\bbR)$ symmetry is \emph{double field theory} (\emph{DFT}) \cite{Siegel:1993th,Hull:2009mi,Hohm:2010jy}, which will be shortly reviewed in Chapter \ref{Ch:Review}. \vspace{8pt}

% NON-ABELIAN T-DUALITY

The above duality admits a generalisation to spaces with non-Abelian isometries, kno-wn as \emph{non-Abelian T-duality} (\emph{NATD}) \cite{delaOssa:1992vci, Giveon:1993ai}. To understand how it operates, consider the simplest example of the three-sphere, whose isometry group is $\SO(4)\overset{\rm loc.}{\simeq}\SU(2)\times\SU(2)$. A NATD transformation breaks this isometry group down to a single $\SU(2)$, as reflected by the presence of a two-sphere in the final topology, which decomposes as
\begin{equation}
    \S^3 \; \longrightarrow \; \mathrm{I}\times_{\!\rm w}\S^2 \,,
\end{equation}
where $\rm I$ is an interval and $\times_{\!\rm w}$ denotes the warped product. As a consequence of this change in the isometry group and topology, NATD cannot be applied iteratively --- in contrast to its Abelian counterpart. The procedure typically breaks supersymmetry, and the range of the coordinates parametrising the non-compact direction is not determined a priori. \vspace{8pt}

There have been several attempts to understand the global properties of geometries generated via non-Abelian T-duality. One approach, which will be discussed below, draws on insights from the gauge theory within the framework of holography \cite{Lozano:2016kum, Lozano:2016wrs, Itsios:2017cew}. A second approach regards NATD geometries as a patch of some larger manifold. This motivated the construction of $\lambda$\-models \cite{Sfetsos:2013wia}, a family of deformed two-dimensional CFTs that interpolate between the (gauged) \emph{Wess--Zumino--Witten} (\emph{WZW}) model \cite{Witten:1983ar} and the NATD of a \emph{principal chiral model} (\emph{PCM}).

% AdS/CFT

\subsubsection*{AdS/CFT correspondence and solution-generating techniques}
Another prominent duality in string theory is the \emph{AdS/CFT correspondence}, also known as \emph{holographic duality} or \emph{gauge/gravity correspondence} \cite{Maldacena:1997re}. This is a weak/strong coupling duality that relates a weakly interacting supergravity on an \emph{anti-de Sitter} (\emph{AdS}) space, with a strongly interacting quantum field theory --- more precisely, a \emph{conformal field theory} (\emph{CFT}) --- built on the boundary of AdS, thereby rendering computations significantly more tractable. The most celebrated instance of this correspondence is the duality between $\cN=4$ \emph{supersymmetric Yang--Mills} (\emph{SYM}) \emph{theory} in four dimensions \cite{Brink:1976bc} --- a conformal field theory with maximal supersymmetry --- and type-IIB superstring theory on $\AdS_5\times \rmS^5$ \cite{Brink:2015ust}. In the limit of large coupling $\lambda_{\rm c} = g_\YM^2 N$ and large $N$ --- the number of colours in the gauge group $\SU(N)$ ---, the string theory reduces to classical supergravity on $\AdS_5\times \rmS^5$, providing a tractable gravitational description of strongly coupled gauge dynamics. \vspace{8pt}

% AdS/CFT, NON-ABELIAN T-DUALITY AND DEFORMATIONS

Solution-generating techniques in supergravity provide a powerful means of constructing new examples of the AdS/CFT correspondence beyond the canonical dualities between $\cN=4$ SYM and $\AdS_5\times\S^5$, or the ABJM theory and its gravitational dual \cite{Aharony:2008ug}. In this context, NATD can be regarded as such a solution-generating technique. This perspective became possible following the derivation of the transformation rules for the Ramond--Ramond fields under NATD in \cite{Sfetsos:2010uq}, which opened the door to extensive investigations of NATD within the holographic framework \cite{Itsios:2013wd, Lozano:2016kum, Lozano:2016wrs, Lozano:2017ole, Itsios:2017cew, Itsios:2017nou, Itsios:2016ooc}. In parallel, substantial progress \cite{Itsios:2023uae, Itsios:2019izt, Itsios:2024gqr, Demulder:2015lva, Borsato:2016zcf, Chervonyi:2016ajp, Borsato:2016ose} has been made in constructing type-II supergravity solutions based on $\lambda$\-deformed geometries, even though $\lambda$\-deformations do not themselves constitute a solution-generating technique.

% In this context, NATD can be employed as a solution-generating technique in supergravity. More precisely, this tool can be used to construct AdS-like solutions of type II supergravity that are, in principle, interpretable on the CFT side via the holographic dictionary. Significant progress in this direction has recently been made with the so-called $\lambda$\-models. These constitute a family of integrability-preserving deformations of two-dimensional CFTs, interpolating between the (gauged) \emph{Wess-Zumino-Witten} (\emph{WZW}) \emph{model} when $\lambda = 0$, and the NATD of a \emph{principal chiral model} (\emph{PCM}) when $\lambda\to1$. % One can envisage constructing the internal dimensions of a ten-dimensional theory from several copies of such models, while the non-compact directions take the form of an AdS space. The internal dimensions of a ten-dimensional theory could be constructed from multiple copies of such models, while the non-compact directions take the form of an AdS space. \vspace{8pt}

% DOUBLE COPY --- intro

\subsubsection*{Colour--kinematics duality and the double copy}
Another instance of gauge/gravity duality arising from string theory is the \emph{double copy} (\emph{DC}) \cite{Bern:2008qj,Bern:2010yg,Bjerrum-Bohr:2010pnr,Mafra:2011kj,Bern:2019prr}. This refers to the observation that, under certain conditions --- specifically, when \emph{colour--kinematics} (\emph{CK}) \emph{duality} is satisfied --- the scattering amplitudes of gauge theories can be related to those of gravity theories through a precise prescription. This correspondence is particularly convenient, as scattering amplitudes in gravity are notoriously difficult to compute directly, whereas their gauge theory counterparts are significantly more tractable from a computational standpoint.
The origin of this idea lies in the \emph{KLT relations} of string theory \cite{Kawai:1985xq}, which stem from the observation that the Veneziano amplitude for open strings, after suitable manipulations, resembles the square root of the Virasoro--Shapiro amplitude for closed strings. Since open strings are generally associated with gauge theories and closed strings with gravity, this connection led Bern, Carrasco, and Johansson (BCJ) in 2008 to formulate a corresponding duality between the scattering amplitudes of gauge and gravity theories \cite{Bern:2008qj}. Let us examine step by step how this construction proceeds. \vspace{8pt}

% DOUBLE COPY --- scattering amplitudes

Let us consider a $D$\-dimensional non-Abelian perturbative gauge theory with gauge group $\rmG$, a coupling constant $g$ governing the interactions, and structure constants $f^{abc}$. Any tree-level $m$\-point scattering amplitude in this theory can be reorganised as
\beq\label{Eq:Scatt_Amp_gauge_th}
    \cA_m^{\rm tree} \sim g^{m-2} \sum_i \frac{c_in_i}{D_i} \,,
\eeq
where the sum runs over all possible $m$\-point cubic diagrams contributing at tree level. Here, $c_i$ are the \emph{colour numerators}, constructed from the structure constants $f^{abc}$ and therefore subject to the colour algebra --- for instance, they satisfy Jacobi identities of the form $c_i + c_j + c_k = 0$. Importantly, each colour factor is associated with a distinct diagram. The quantities $n_i$ are the so-called \emph{kinematic numerators}, which depend on all kinematic data (external momenta, polarisations, spinors, flavour, etc.) but are independent of colour degrees of freedom. Finally, $D_i$ denotes the product of Feynman propagator denominators for the corresponding diagram.
At this stage, if the kinematic factors satisfy a Jacobi-like relation of the same form as that governing the colour factors, namely,
\beq
    c_i + c_j + c_k = 0 \quad \longleftrightarrow \quad n_i + n_j + n_k = 0 \,,
\eeq
then the gauge theory is said to obey the colour--kinematics duality and is eligible for the double copy prescription. This last prescription proceeds as follows: one takes the gauge theory amplitude and replaces each colour factor $c_i$ with a second copy of kinematic factors $\tilde n_i$, while also replacing the gauge coupling constant $g$ with the coupling constant of the resulting gravitational theory. Schematically,
\beq
    \cM_m^{\rm tree} = \cA_m \Big|_{c_i\to\tilde n_i}^{g\to\frac\kappa2} \sim \left(\frac{\kappa}{2}\right)^{m-2}\sum_i \frac{n_i\tilde n_i}{D_i} \,,
\eeq
where $\kappa$ is the gravitational coupling constant. Here, $\tilde n_i$ may be either another copy of the original kinematic factors $n_i$ or a set of kinematic factors obtained from a different gauge theory that itself satisfies the CK duality. The resulting double-copied amplitude can be shown to correspond to a gravitational amplitude --- that is, the amplitude of a theory invariant under diffeomorphisms. In the specific case where both copies are taken to be Yang--Mills theory, the resulting amplitude is that of the so-called $\cN=0$ \emph{supergravity} --- an extension of Einstein gravity that includes a rank-two antisymmetric field (the $B$\-\emph{field}) and a scalar field (the \emph{dilaton}). \vspace{8pt}

% HOMOTOPY ALGEBRAS

\subsubsection*{Our mathematical framework: Homotopy algebras}
Since their inception, various mathematical languages have been employed to construct string and supergravity theories and to find their solutions. These range from more geometric frameworks --- such as the Cartan formalism for gravity and the superspace \emph{rheonomic} approach for supergravity \cite{DAuria:2020guc, Andrianopoli:2024qwm, Andrianopoli:2016osu, Andrianopoli:2017itj} --- to purely algebraic ones, which will be discussed in what follows. The aim of such mathematical structures is to describe the \emph{symmetries} (both global and local) that characterise a given theory, rendering it intelligible. Symmetries are essential for decoding nature: they encode and often simplify the dynamics, enabling computations and, ideally, making the theory predictive. \vspace{8pt}

Among the algebraic approaches, an example of particular relevance to this thesis is the framework of \emph{homotopy algebras}, first introduced in 1963 by J. D. Stasheff \cite{c507c782-a486-3e42-a801-97778df5e634, 58e41a3e-2db4-3e2f-8edb-8effbf4ad0ce} and later appearing in physics for the first time in the context of \emph{string field theory} (\emph{SFT}) \cite{Zwiebach:1992ie, Lada:1992wc, Hohm:2017pnh, Jurco:2018sby}. To begin, let us define what is meant by a (non-homotopic, strict) algebra. An algebra consists of a vector space equipped with at least one bilinear map. This map, referred to as \emph{product} or \emph{bracket}, satisfies a \emph{defining property} that characterises the algebra in question. For instance, an \emph{associative algebra} is one whose product obeys associativity. A \emph{commutative algebra}, by contrast, is characterised by a product that satisfies both associativity and commutativity. Finally, a \emph{Lie algebra} is equipped with a bracket that satisfies the Jacobi identity. Homotopy algebras generalise the defining relations of the aforementioned strict algebras: these relations now hold only up to homotopy --- that is, up to total differentials acting on \emph{higher maps}. The latter are maps of higher multiplicity that measure the failure of the defining relations to hold strictly. Moreover, for a homotopy algebra to be consistent, all higher maps introduced must satisfy certain compatibility conditions. Such \emph{softened} algebras prove useful for reorganising perturbative field theories order by order, thereby affording a deeper mathematical understanding of the theory.

% --------------------------------------------------
% --------------------------------------------------
% --------------------------------------------------
% SECTION 2: Main objectives and results
% --------------------------------------------------
% --------------------------------------------------
% --------------------------------------------------

\section{Main objectives and results}
\label{Sec:Objectives}

This thesis contributes to the construction of supergravity theories and their solutions through the development and application of distinct mathematical frameworks. To this end, we employ various such frameworks to study, as a central example, maximally supersymmetric theories in four and ten dimensions. As discussed previously, these play a special role in the realm of supergravities due to their close connection with M-theory. \vspace{8pt}

The work presented in this thesis can be divided into two main parts. The first aims to reproduce the construction of such maximal supergravity theories as the off-shell double copy of supersymmetric Yang--Mills theories. The second makes extensive use of the aforementioned $\lambda$\-models to find solutions of type-II supergravity that include undeformed AdS factors. \vspace{8pt}

\subsubsection*{Off-shell double copy of maximally supersymmetric Yang--Mills theory}
The original scattering-amplitude (on-shell) approach to the double copy provides a powerful tool for obtaining concrete --- including numerical --- results in gravity, some of which may even be amenable to experimental comparison. It appears to hold to all perturbative orders in the coupling constant and, moreover, seems to extend to at least some loop orders. Nevertheless, a complete field-theoretic understanding of the double copy phenomenon remains elusive, as does a rigorous mathematical proof of the colour--kinematics duality itself --- although the latter has been proved at tree level in the context of amplitudes \cite{Bern:2008qj, Bern:2010ue}. \vspace{8pt}

In this thesis, we address the first of these two issues. Our aim is to \emph{formulate an off-shell, gauge-covariant, and local prescription for the double copy}. Ideally, such a procedure should enable the construction of (super)gravity theories --- including their field equations, transformation rules and sometimes even Lagrangians --- starting from a simpler (super) Yang--Mills theory. Moreover, it should be generalisable to a broader class of gravity theories by employing different gauge theories as building blocks (see \cite{Bern:2008qj, Bern:2010ue, Carrasco:2011mn, Bern:2011rj, Bern:2019prr, Bern:2022wqg, Adamo:2022dcm} for results within the amplitude framework). \vspace{8pt}

With this objective in mind, we build upon the works \cite{Diaz-Jaramillo:2021wtl, Bonezzi:2022yuh, Bonezzi:2022bse, Bonezzi:2023ciu, Bonezzi:2023lkx, Bonezzi:2023pox, Bonezzi:2024dlv} by extending their prescription to maximally supersymmetric cases (see also \cite{Borsten:2021hua, Borsten:2022ouu, Borsten:2022vtg, Borsten:2023ned, Borsten:2023paw, Zeitlin:2024cjb} and \cite{Anastasiou:2018rdx, Borsten:2020xbt, Borsten:2020zgj, Ferrero:2020vww, Godazgar:2022gfw} for other off-shell approaches). In particular, we conduct a comprehensive study of both local and global supersymmetry, as well as other global symmetries present in the theory --- such as Poincaré invariance --- using the language of homotopy algebras. Specifically, $\Linf$ , $\Cinf$, and $\BVib$ algebras \cite{Hohm:2017pnh, Zeitlin:2007vv, Reiterer:2019dys} --- this last being a homotopic version of a \emph{Batalin--Vilkovisky} (\emph{BV}) algebra \cite{Lian:1992mn, Zeitlin:2009tj, Zeitlin:2014xma} --- will play a central role, as discussed in Chapter \ref{Ch:Review}. \vspace{8pt}

The achievements of this first part --- concerning the construction of maximally supersymmetric theories via the double copy --- include a complete algebraic analysis of the closure of the global super-Poincaré algebra (see also \cite{Anastasiou:2015vba} for a further discussion about global symmetries in the double copy). Furthermore, we provide the tools necessary to derive the gauge transformations, the supersymmetry transformations and the field equations on the gravity side up to third order in the interactions. As will become clear in the main body of the thesis, the inclusion of fermions forces us to relinquish a Lagrangian formulation if locality is to be maintained as a central feature of our construction. Nevertheless, we present compelling evidence that the resulting theories indeed correspond to the expected supergravities, namely $\cN=8$ in four dimensions and type-II in ten dimensions. \vspace{8pt}

\subsubsection*{Embedding of $\lambda$\-models in type-II supergravity}
While this formalism requires further development before it can systematically predict (super)gravity solutions starting from their (super) Yang–Mills counterparts, alternative methods exist for directly examining solutions arising from the maximally supersymmetric theories discussed above. To this end, in the final part of this thesis we focus on type-II supergravities and seek to construct solutions whose geometries include undeformed $\AdS_n$ factors, with $2\leq n \leq 6$. Such geometries are of particular interest from the perspective of gauge/gravity duality, as they describe the geometry and dynamics of the AdS (gravity) side of the correspondence. In principle, the resulting solutions could be interpreted on the CFT (gauge) side via the holographic dictionary, although such an analysis lies beyond the scope of this thesis. \vspace{8pt}

As for the $d = 10 - n$ internal directions, they are constructed from combinations of $\lambda$\-deformed conformal spheres $\CS^m_\lambda\defeq\nicefrac{\mathrm{SO}(m+1)_k}{\mathrm{SO}(m)_k}$, with $m = 2, 3, 4$ and where $k$ denotes the Wess--Zumino--Witten level. Imposing reality conditions on the solutions sometimes further constrains the deformation parameter $\lambda\in[0,1)$, in certain cases excluding either the undeformed CFT limit ($\lambda = 0$) or the NATD limit ($\lambda \to 1$). Our aim here is not to provide an exhaustive classification of solutions, but rather to report representative examples that illustrate each distinct geometry. The full set of geometries obtained is summarised in Table \ref{Tab:Geometry&Sugra} and extends the results previously found in \cite{Itsios:2019izt, Itsios:2024gqr}.

\section{Outline}
\label{Sec:Outline}

The rest of the thesis is structured as follows:
\begin{itemize}
    \item In Chapter \ref{Ch:Review}, we review the basic concepts of algebras and their homotopy generalisations. Special attention is given to the $\Linf$ algebra, whose defining relations we present alongside a field-theoretic interpretation. We then discuss the $\Cinf$ and $\BVib$ algebras, with the latter constructed step by step from its strict $\BV$ counterpart. This $\BVib$ algebra will serve as the foundation for the kinematic algebras of the gauge theories involved in our double-copy procedure. The chapter also includes a brief review of strongly constrained double field theory, which provides the framework for our double-copy prescription, illustrated at the end for the bosonic case. Together, these preliminaries set the stage for the original results presented in the following two chapters.
    % % Double-copy in 4D
    \item In Chapter \ref{Ch:DC_4D}, we extend our double-copy prescription to theories that include fermionic field content. Specifically, we construct maximal $\cN=8$ supergravity as the double copy of $\cN=4$ super Yang--Mills theory in four dimensions. To this end, we perform a detailed study of the kinematic algebra of the gauge theory and propose an algebraic method for extracting its global supersymmetry action. We then provide evidence that the resulting double-copied theory corresponds to a double field theory formulation of $\cN=8$ supergravity, exhibiting the correct equations of motion, $R$\-symmetry, and supersymmetry.
    % % Double-copy in 10D
    \item In Chapter \ref{Ch:DC_10D}, we continue this programme by constructing the ten-dimensional analogue of maximal supergravity. We reproduce the four-dimensional results by showing that type-IIA or type-IIB supergravity arises as the double copy of the corresponding maximal super Yang--Mills theory in ten dimensions. This analysis includes a detailed study of the global super-Poincaré symmetry of the gauge theory and its inheritance by the double-copy counterpart. The resulting theory is shown to be a double field theory formulation of the relevant ten-dimensional supergravity.
    % % Lambda-deformations
    \item In Chapter \ref{Ch:Deformations}, we adopt a complementary approach and construct explicit solutions of type-II supergravity based on multiple copies or mixings of $\lambda$\-deformed coset CFTs of the type $\nicefrac{\SO(n+1)_k}{\SO(n)_k}$, with $n=2,3,4$. For this purpose, we begin by introducing the non-linear $\sigma$\-model, focussing on the principal chiral model, its non-Abelian T-dual, and the Wess--Zumino--Witten model as key examples. Building on these, we derive the family of $\lambda$\-deformations and illustrate them with examples for both the group-manifold and coset cases. The resulting target spaces serve as the internal building blocks for our supergravity backgrounds, whose external manifolds contain undeformed $\AdS$ factors. We provide a systematic recipe for generating such solutions, which allows us to produce a wide catalogue of novel backgrounds, thereby extending the known landscape of type-II supergravity.
    % % Conclusions
    \item In Chapter \ref{Ch:Conclusions}, we summarise the main results obtained in this thesis and outline several promising directions for future research on these topics.
    % % Appendices
    \item This thesis includes two appendices. Appendix \ref{App:Double_Copy} collects the conventions and useful identities employed in Chapters \ref{Ch:DC_4D} and \ref{Ch:DC_10D} for the double-copy programme. Appendix \ref{App:Lambda_def}, on the other hand, provides the equations of motion of type-II supergravity in the democratic formalism, together with additional results that complement the work presented in Chapter \ref{Ch:Deformations}.
\end{itemize}

%% file: Chapters/02_Review.tex
\chapter{Review of double copy and homotopy algebras}
\label{Ch:Review}

In this chapter we lay the groundwork for constructing an off-shell, gauge-covariant, and local double copy using the algebraic formalism introduced briefly in Chapter \ref{Ch:Intro}. We begin in Section \ref{Sec:HomInFT} by developing the concept of a homotopy algebra, leading to a detailed definition of an $\Linf$ algebra via its defining relations. Thereafter, we highlight the relevance of $\Linf$ algebras in the context of perturbative field theories. Next, in Section \ref{Sec:KinAlg} we strip off the colour degrees of freedom from the field theory, outlining the notion of a $\Cinf$ algebra. However, colour--kinematics duality compels us to generalise the $\Cinf$ algebra to a much richer and more complex structure --- the $\BVib$ algebra --- which we also discuss. Finally, in Section \ref{Sec:PrescrDC} we present a prescription for an off-shell, gauge-invariant and local double copy, formulated within the framework of double field theory. \cite{Hohm:2017pnh, Diaz-Jaramillo:2024iln}

% --------------------------------------------------
% --------------------------------------------------
% --------------------------------------------------
% SECTION 1: Homotopy algebras in field theory
% --------------------------------------------------
% --------------------------------------------------
% --------------------------------------------------
\section{Homotopy algebras in field theory}
\label{Sec:HomInFT}

In this first section, we give a detailed definition of a homotopy algebra by contrasting it with a strict algebra. In short, a homotopy algebra is a generalisation of a classical algebraic structure --- such as an associative algebra or a Lie algebra --- where the defining axioms (like associativity or the Jacobi identity) hold only up to a coherent system of \emph{higher homotopies}. These homotopies can be understood, for instance, as closures up to equations of motion or gauge transformations, as higher-order interactions, or as more general entities that we will refer to as \emph{higher products}. For consistency, these homotopies themselves must satisfy their own relations up to homotopy, which are in turn governed by even higher homotopies, and so on \emph{ad infinitum}.

\vspace{8pt} We begin by reviewing the definition of a strict algebra, and then generalise it to the homotopy structures that will occupy us in this work.

\subsubsection*{Strict algebra}
An algebra $\frak a$ over a field $\bbF$, where $\bbF = \{\bbR,\bbC,\dots\}$, is a vector space equipped with a bilinear product $\mu$.
Given two elements $x,y \in \frak a$, their product
\beq
    \mu(x,y) = z \in \frak a
\eeq
is again an element of the algebra. The product $\mu$ must obey a set of properties, called \emph{defining relations}. As an example, let $\frak a$ be an associative algebra. Its defining relation is
\beq\label{DefRelAssAlg}
    \mu(\mu(x,y),z) - \mu(x,\mu(y,z)) = 0 \,, \quad \forall\, x,y,z \in \frak a \,.
\eeq
Let us now generalise this concept.

\subsubsection*{Homotopy algebra}
A homotopy algebra $(\cV,\mu_n)$ is defined on a \emph{graded vector space}
\beq
    \cV \defeq \bigoplus_{i\in\bbZ} V_i \,,
\eeq
which is equipped with a (possibly) infinite set of $n$\-linear maps (also referred to as \emph{$n$\-products})
\beq
    \mu_n  \;:\; \cV^{\otimes n} \longrightarrow \cV\,, \quad n\geq1\,,
\eeq
that take as input $n$ elements of $\cV$ and return one element of $\cV$.
The integer $i$ labelling each vector subspace $V_i$ is the \emph{degree} of the vector subspace. Consequently, an element $v \in V_i$ inherits the degree $|v| = i$. \vspace{8pt}

Given $n$ elements $x_1, \dots, x_n \in \cV$, their product
\beq
    \mu_n(x_1,\dots,x_n) = y \in \cV
\eeq
is again an element of the algebra.
Moreover, the first product $\mu_1$, of degree $|\mu_1|=+1$, acts as a differential and is required to be nilpotent, i.e.
\beq
    \mu_1^2 = 0 \,.
\eeq
This property endows the algebra with a cohomological structure, turning the graded vector space into a chain complex
\beq
    \begin{tikzcd}[row sep=0pt, column sep={2cm,between origins}]
        \cdots \arrow[r,"\mu_1"] & V_{-1} \arrow[r,"\mu_1"] & V_{0} \arrow[r,"\mu_1"]  &V_{1}\arrow[r,"\mu_1"] & V_{2}\arrow[r,"\mu_1"] & \cdots
   \end{tikzcd} \,.
\eeq
The higher maps $\mu_n$ for $n \geq 2$ are not free, but must satisfy a set of \emph{softened} defining relations. These relations generalise the axioms of a strict algebra by allowing them to hold only up to terms controlled by $\mu_1$ and other higher maps. As an example, consider a homotopy associative algebra, or $\Ainf$ algebra. The defining relation for associativity \eqref{DefRelAssAlg} is relaxed to
\beq\begin{split}
    \mu_2(\mu_2(x,y),z) - \mu_2(x,\mu_2(y,z)) = \mu_1 \mu_3(x,y,z) + \mu_3(\mu_1 x, y, z)& \\
    + (-1)^{|x|}\mu_3(x, \mu_1 y, z) + (-1)^{|x|+|y|}\,\mu_3(x, y, \mu_1 z)& \,,
\end{split}\eeq
for any $x,y,z \in \cV$. The right-hand side collects all possible terms that maintain the correct grading, ensuring that the failure of associativity is not arbitrary, but is itself exact with respect to the differential $\mu_1$. This pattern extends to an infinite tower of coherent relations involving all higher maps $\mu_n$. \vspace{16pt}

% --------------------------------------------------
% SUBSEC: L_inf relations
% --------------------------------------------------
\subsection{Homotopy Lie algebra}
With the example of associative algebras in mind, we now move on to the definition of a Lie algebra and its generalisation to a homotopy Lie algebra, or $\Linf$ algebra.
% Having illustrated the pattern with associative algebras, we now apply the same logic to Lie algebras. We first recall the strict case, and then generalise it to its homotopy counterpart, the $\Linf$ algebra.

\subsubsection*{Lie algebra}
A Lie algebra $\frak g$ over a field $\bbF$, with $\bbF = \{\bbR,\bbC,\dots\}$, is a vector space equipped with a bilinear antisymmetric product $[\cdot\,,\cdot] : \frak{g \times g \to g\,}$, known as \emph{Lie bracket}. Explicitly, this product satisfies the following axioms:
\begin{enumerate}
    \item \emph{Bi-linearity}: For any $x,y,z \in \frak g$ and $a,b \in \bbF$,
        \beq
            [ax + by, z] = a[x,z] + b[y,z] \,, \quad [z, ax + by] = a[z,x] + b[z,y] \,;
        \eeq
    \item \emph{Alternating property}: For any $x\in\frak g$,
        \beq
            [x,x] = 0 \,;
        \eeq
    \item \emph{Jacobi identity}: For any $x,y,z\in\frak g$,
        \beq
            [[x,y],z] + [[z,x],y] + [[y,z],x] = 0 \,.
        \eeq
\end{enumerate}
Following the same pattern that took us from associative algebras to $\Ainf$ algebras, we now relax the third of these strict axioms. This leads us to the notion of a homotopy Lie algebra, where the Jacobi identity is required to hold only up to coherent higher homotopies.

\subsubsection*{$\Linf$ algebra and its relations}
A homotopy Lie algebra $(\cX,B_n)$, or $\Linf$ algebra, is defined on a graded vector space
\beq
    \cX = \bigoplus_{i\in\bbZ}X_i \,,
\eeq
endowed with a set of \emph{$n$\-linear graded symmetric} maps (or \emph{$n$\-brackets})\footnote{Another equivalent convention uses graded antisymmetric maps $\ell_n$ of degree $|\ell_n| = 2-n$. Such convention goes under the name of $\ell$\,--\,\emph{picture}, while the one that we adopt is known as $b$\,--\,\emph{picture} \cite{Hohm:2017pnh}.}
\beq
    B_n \;:\; \cX^{\otimes n} \longrightarrow \cX \,, \quad |B_n| = 1 \,, \quad n\geq1 \,.
\eeq
The graded symmetry of these maps generalises the antisymmetry of the bracket $[\cdot\,,\cdot]$ in a (strict) Lie algebra. Concretely, swapping two adjacent inputs $x \in X_i$ and $y \in X_j$ inside $B_n$ introduces a sign depending on their degrees:
\beq
    B_n(\dots,x,y,\dots) = (-1)^{|x||y|}B_n(\dots,y,x,\dots) \,.
\eeq
Furthermore, each multilinear map is assigned degree $|B_n|=1$, so that the degree of its output is given by
\beq
    |B_n(x_1,x_2,\dots,x_n)| = \sum_{i=1}^n |x_i| + |B_n| = \sum_{i=1}^n |x_i| + 1 \,.
\eeq
Henceforth, to simplify notation, we shall omit the absolute value symbol when indicating the degree of an input appearing as an exponent, unless clarity demands otherwise. \vspace{8pt}

To fully determine an $\Linf$ algebra, one must generalise the Jacobi identity to the so-called \emph{$\Linf$ relations}. These constitute an infinite hierarchy of constraints, which can be stated separately according to the number $n$ of inputs as follows
\begin{fleqn}\begin{subequations}\label{Linf_Rels}\begin{align}
    n = 1 \,:\quad &B_1(B_1(x)) = 0 \,, \label{Linf_nilpotency} \\
    n = 2 \,:\quad &B_1B_2(x_1,x_2) + B_2(B_1x_1,x_2) + (-1)^{x_1}B_2(x_1,B_1x_2) = 0 \,, \label{Linf_Leibniz} \\
    n = 3 \,:\quad &B_1B_3(x_1,x_2,x_3) + B_3(B_1x_1,x_2,x_3) \nonumber\\
    &+ (-1)^{x_1x_2}B_3(B_1x_2,x_1,x_3) + (-1)^{x_3(x_1+x_2)}B_3(B_1x_3,x_1,x_2) \label{Linf_Jacobi} \\
    &+ B_2(B_2(x_1,x_2),x_3) + (-1)^{x_2x_3}B_2(B_2(x_1,x_3),x_2) \nonumber\\
    &+ (-1)^{x_1(x_2+x_3)}B_2(B_2(x_2,x_3),x_1) = 0 \,. \nonumber
\end{align}\end{subequations}\end{fleqn}
By graded-symmetrising over the inputs, the above relations can be schematically summarised in an input-free notation as
\begin{fleqn}\begin{subequations}\label{Linf_Rels_red}\begin{align}
    n = 1 \,:\quad &B_1^2 = 0 \,, \\
    n = 2 \,:\quad &B_1B_2 + 2\,B_2B_1 = 0 \,, \\
    n = 3 \,:\quad &B_1B_3 + 3\,B_3B_1 + 3\, B_2B_2 = 0 \,.
\end{align}\end{subequations}\end{fleqn}
The first relation asserts that the unary map $B_1$ is nilpotent and can therefore be interpreted as a differential. The second is precisely the Leibniz rule for the differential $B_1$ with respect to the binary bracket $B_2$. The third relation is known as the \emph{generalised Jacobi identity}. It measures the failure of $B_2$ to satisfy the ordinary Jacobi identity --- or, equivalently, to be a graded Lie bracket. This failure is quantified by the three-bracket $B_3$, which in the language of homological algebra is referred to as a \emph{homotopy}. Hence the statement that \emph{the Jacobi identity holds only up to homotopy}. \vspace{8pt}

The $\Linf$ relations generalise to arbitrary $n\geq1$ and take the compact form
\beq\label{Linf_Rels_complete}
    \sum_{\substack{i+j = n+1 \\ i,j \geq 1}}\sum_\sigma \epsilon(\sigma;x) B_j(B_i(x_{\sigma(1)},\dots,x_{\sigma(i)}),x_{\sigma(i+1)},\dots,x_{\sigma(n)}) = 0 \,,
\eeq
where $x_i\in\cX$ and the inner sum runs over all \emph{$(i,n-i)$\-unshuffles}, that are permutations satisfying the partial ordering
\beq
    \sigma(1) < \dots < \sigma(i) \,,\quad \sigma(i+1) < \dots < \sigma(n) \,.
\eeq
The factor $\epsilon(\sigma;x)$ is the \emph{Koszul sign}, which encodes the signs arising from permuting graded inputs. It is defined by the relation
\beq
    (x_1,x_2,\dots,x_n) = \epsilon(\sigma;x) (x_{\sigma(1)},x_{\sigma(2)},\dots,x_{\sigma(n)}) \,,
\eeq
when the left-hand side is taken with the original ordering.
Under total (graded) symmetrisation, the $\Linf$ relations \eqref{Linf_Rels_complete} can also be schematically summarised as
\beq\label{Linf_Rels_complete_reduced}
    \sum_{\substack{i+j = n+1 \\ i,j \geq 1}} \binom{n}{i} B_j\,B_i = 0 \,, \quad \forall \,n\geq1
\eeq
in an input-free notation, thereby recovering \eqref{Linf_Rels_red}, whose coefficients are precisely the binomial factors appearing here.

% --------------------------------------------------
% SUBSEC: L_inf algebra in field theories
% --------------------------------------------------
\subsection{$\Linf$ algebra in field theories}
\label{Subsec:Linf_alg}
In this subsection we assign a physical meaning to each of the constituents of the $\Linf$ algebra. The graded vector space --- together with the chain complex that can be defined from it --- will provide a convenient framework to reorganise the gauge parameters, fields, equations of motion and so on of a (perturbative) field theory. The $n$\-brackets, meanwhile, encode all the interactions, while the $\Linf$ relations ensure consistency by capturing, \emph{inter alia}, the gauge covariance and the closure of the gauge algebra. The key insight to be drawn from this discussion is that the language of $\Linf$ algebras offers a systematic means of reorganising and analysing any perturbative field theory \cite{Hohm:2017pnh}. \vspace{8pt}

With this goal in mind, we first recall some basic elements of field theory, and subsequently reformulate them in the language of $\Linf$ algebras.

\subsubsection*{Elements of field theory}
Let us consider a $D$\-dimensional perturbative field theory whose fields are collectively denoted by $\cA=\{A^i\}$ and whose dynamics is encoded in a Lagrangian $\cL[\cA]$. The corresponding field equations $E_i = 0$ are obtained from the action $S[\cA] = \int d^Dx\,\cL[\cA]$ via the functional derivative
\beq
    E_i \defeq \frac{\delta S[\cA]}{\delta A^i} \,.
\eeq
We say that the theory possesses a \emph{gauge invariance} if the action $S[\cA]$ is invariant under infinitesimal transformations generated by a gauge parameter $\Lambda$, i.e.
\beq
    \delta_\Lambda S[\cA] = \int d^Dx \, E_i \, \delta_\Lambda A^i = 0 \,.
\eeq
This invariance has three main consequences. First, it implies that the equations of motion are not independent, but rather related by the so-called \emph{Noether identities} $\cN$. Second, the field equations turn out to be gauge covariant. Third, the gauge transformations close into an algebra known as the \emph{gauge algebra}. To see this, consider two successive gauge transformations generated by the parameters $\Lambda_1$ and $\Lambda_2$. Antisymmetrising, we obtain
\beq
    (\delta_{\Lambda_2}\delta_{\Lambda_1} - \delta_{\Lambda_1}\delta_{\Lambda_2}) S[\cA] = \int d^Dx \, E_i \, [\delta_{\Lambda_2},\delta_{\Lambda_1}] A^i = 0 \,.
\eeq
The commutator on the right-hand side defines a new transformation, which we may interpret as being generated by a composite parameter $\Lambda_{12} \defeq [\Lambda_2,\Lambda_1]$. The gauge algebra is then said to close if this commutator can be expressed as a gauge transformation of the same form, possibly up to terms that vanish when the equations of motion hold (i.e. \emph{on shell}). More precisely, closure requires
\beq\label{FT_Closure_GA}
    [\delta_{\Lambda_2},\delta_{\Lambda_1}] A^i = \delta_{[\Lambda_2,\Lambda_1]} A^i + \mu^{ij} E_j\,,
\eeq
where $[\Lambda_2,\Lambda_1]$ denotes some bilinear bracket in the space of gauge parameters, and $\mu^{ij}=-\mu^{ji}$ is a (possibly) field-dependent differential operator. When the terms proportional to the equations of motion are non-zero, the algebra closes only on-shell. This distinction will become important in the homotopy perspective. \vspace{8pt}

A further subtlety arises when certain combinations of gauge parameters produce no change in the fields. Such parameters are called \emph{reducible} gauge parameters, and they signal the presence of \emph{gauge-for-gauge symmetries}. These are generated by a new set of parameters $\uptau$ (the \emph{gauge-for-gauge parameters}), and reflect the fact that the Noether identities themselves are not independent: they satisfy further relations, the \emph{Noether-for-Noether identities} $\cR = 0$, which encode the interdependence of the field equations $\cE = \{E_i\}$ at a higher level.
In principle, this tower of redundancies could continue \emph{ad infinitum}, with even higher-order Noether identities and gauge-for-gauge symmetries.

\subsubsection*{$\Linf$ interpretation: The chain complex}
We now turn to associate each of the above features of a field theory with the aforementioned constituents of an $\Linf$ algebra. \vspace{8pt}

First, we assign a physical meaning to the graded vector subspaces $X_i \subset \cX$ of the chain complex. Specifically, we place the fields $\cA$ in degree zero and the field equations $\cE$ in degree one. As a consequence, gauge parameters $\Uplambda$ and Noether identities $\cN$ are assigned degrees $-1$ and $2$, respectively. Gauge-for-gauge parameters $\uptau$ and Noether-for-Noether identities $\cR$ then reside in degrees $-2$ and $3$, and so on. This pattern in principle continues indefinitely for higher-order redundancies. \vspace{8pt}

The rationale behind this grading convention is twofold. First, each $n$\-bracket $B_n$ carries intrinsic degree one, meaning it increases the total degree of its arguments by one. Second, we wish to keep the fields in degree zero so that their (anti)commutation relations are determined solely by their spin-statistics, without additional grading artifacts. The resulting chain complex thus takes the form
\beq
    \begin{tikzcd}[row sep=0pt, column sep={2cm,between origins}]
        \cdots \arrow[r,"B_1"] & X_{-2}\arrow[r,"B_1"] & X_{-1} \arrow[r,"B_1"] & X_{0}\arrow[r,"B_1"] & X_{1}\arrow[r,"B_1"] & X_{2}\arrow[r,"B_1"] & X_{3}\arrow[r,"B_1"] & \cdots \\
        & \uptau & \Uplambda & \cA & \cE & \cN & \cR &
   \end{tikzcd} \,.
\eeq
In this thesis we will focus on two specific classes of theories. First, we consider super Yang–Mills theories, whose underlying graded vector space is $\cX_{\SYM} \defeq \bigoplus_{i=-1}^2 X_i$. This truncation includes only the first-order gauge parameters and Noether identities, since its gauge symmetries are irreducible. Second, we turn to supergravity theories, which arise from the double copy and are described by the larger space $\cX_{\SDFT} \defeq \bigoplus_{i=-2}^3 X_i$, thereby also encompassing gauge-for-gauge parameters and Noether-for-Noether identities. These two graded vector spaces could in principle be extended to include more objects without altering the dynamics of the theory, as it will be shown in chapters \ref{Ch:DC_4D} and \ref{Ch:DC_10D}.

\subsubsection*{$\Linf$ interpretation: The brackets}
Let us now assign a physical meaning to the $n$\-brackets $B_n$, which lie at the heart of the $\Linf$ formulation. To this end, we introduce a pairing $\langle\cdot\,,\cdot\rangle : X_i \times X_{1-i} \to \bbR$ with the following symmetry properties:
\begin{subequations}\label{Cyclicity}\begin{align}
    \langle x_1\,,x_2 \rangle &= (-1)^{(x_1+1)(x_2+1)}\langle x_2\,,x_1 \rangle \,, &x_1,x_2 \in \cX \,, \\
    \langle x_1\,,B_n(x_2,\dots,x_n) \rangle &= (-1)^{x_1 x_2}\langle x_2\,,B_n(x_1,\dots,x_n) \rangle \,, &x_1,\dots,x_n \in \cX \,.
\end{align}\end{subequations}
An $\Linf$ algebra equipped with such a pairing is said to satisfy \emph{cyclicity}. This structure allows us to write down an action of the form
\beq\begin{split}
    S[\cA] &= \sum_{n=1}^{\infty}\frac1{(n+1)!}\langle\cA\,,B_n(\underbrace{\cA,\dots,\cA}_{\text{$n$ times}})\rangle \\
    &= \frac1{2!} \langle \cA\,,B_1(\cA) \rangle + \frac1{3!} \langle \cA\,,B_2(\cA,\cA) \rangle + \frac1{4!} \langle \cA\,,B_3(\cA,\cA,\cA) \rangle + \dots \,.
    \label{Action:L_infty}
\end{split}\eeq
From this action, the field equations follow as a generalised Maurer--Cartan equation $\cF(\cA)=0$, where the generalised curvature is given by
\beq\label{Linf_MC_eq}\begin{split}
    \cF(\cA) \defeq \frac{\delta S[\cA]}{\delta\cA} &= \sum_{n=1}^{\infty}\frac1{n!} B_n(\underbrace{\cA,\dots,\cA}_{\text{$n$ times}}) \\
    &= B_1(\cA) + \frac1{2!} B_2(\cA,\cA) + \frac1{3!} B_3(\cA,\cA,\cA) + \dots \,.
\end{split}\eeq
We can also define the variation of the fields under a gauge transformation generated by a parameter $\Uplambda \in X_{-1}$:
\beq\begin{split}
    \delta_\Uplambda \cA &\defeq \sum_{n=1}^{\infty}\frac1{(n-1)!} B_n(\Uplambda,\underbrace{\cA,\dots,\cA}_{\text{$(n-1)$ times}}) \\
    &= B_1(\Uplambda) + B_2(\Uplambda,\cA) + \frac1{2!}B_3(\Uplambda,\cA,\cA) + \dots \,.
\end{split}\eeq
Inserting this into the gauge variation of the action yields
\beq\label{Linf_Action_Inv_1}\begin{split}
    0 = \delta_\Uplambda S[\cA] &= \langle \delta_\Uplambda\cA\,,\cF(\cA) \rangle \\
    &= \langle B_1(\Uplambda) + B_2(\Uplambda,\cA) + \tfrac1{2!}B_3(\Uplambda,\cA,\cA) + \dots \,, \cF(\cA) \rangle \\
    &= - \langle \Uplambda\,, B_1(\cF(\cA)) + B_2(\cF(\cA),\cA) + \tfrac1{2!}B_3(\cF(\cA),\cA,\cA) + \dots \rangle \\
    &= - \langle \Uplambda\,, \cN(\cA) \rangle \,,
\end{split}\eeq
where in the third step we have used the second of the cyclicity properties \eqref{Cyclicity}. This allows us to determine the perturbative Noether identities $\cN(\cA)\equiv0$,
\beq\label{Eq:N=0_expansion}\begin{split}
    \cN(\cA) &\defeq \sum_{n=1}^{\infty}\frac1{(n-1)!} B_n(\cF(\cA),\underbrace{\cA,\dots,\cA}_{\text{$(n-1)$ times}}) \\
    &= B_1(\cF(\cA)) + B_2(\cF(\cA),\cA) + \frac1{2!}B_3(\cF(\cA),\cA,\cA) + \dots \equiv 0 \,,
\end{split}\eeq
which vanish identically as a consequence of \eqref{Linf_Rels_complete}. To see this more explicitly, we may substitute the expression for $\cF(\cA)$ into the above sum and expand up to trilinear order
\beq\label{Linf_Action_Inv_2}\begin{split}
    0 &\equiv B_1(B_1(\cA)) \\
    &+ \tfrac12\left\{ B_1B_2(\cA,\cA) + 2\,B_2(B_1(\cA),\cA) \right\} \\
    &+ \tfrac16 \left\{ B_1B_3(\cA,\cA,\cA) + 3\, B_3(B_1(\cA),\cA,\cA) + 3\,B_2(B_2(\cA,\cA),\cA) \right\} + \cdots \,.
\end{split}\eeq
The first line vanishes due to the nilpotency of $B_1$, the second due to the Leibniz rule, and the third due to the homotopy Jacobi identity. \vspace{8pt}

To summarise, we have organised the perturbative expansion of the gauge transformations $\delta_\Uplambda\cA$ and of the equations of motion $\cF(\cA)=0$ as
\begin{subequations}\begin{align}
    \delta_\Uplambda \cA &= B_1(\Uplambda) + B_2(\Uplambda,\cA) + \frac1{2!}B_3(\Uplambda,\cA,\cA) + \dots \in X_0 \,, \label{Linf_Field_var} \\
    \cF(\cA) &= B_1(\cA) + \frac1{2!} B_2(\cA,\cA) + \frac1{3!} B_3(\cA,\cA,\cA) + \dots \in X_1 \,. \label{Linf_Eoms}
\end{align}\end{subequations}
The Noether identities \eqref{Eq:N=0_expansion} lead us to define the Noether operator
\beq
    \cN_\cA(\cE) = B_1(\cE) + B_2(\cA,\cE) + \frac1{2!}B_3(\cA,\cA,\cE) + \dots \in X_2 \label{Linf_Noether_Ids} \,,
\eeq
acting on a generic element $\cE\in X_1$. Similarly, we will denote by $\cN$ a generic element of the space $X_2$. In this regard, it is worth noting that throughout the rest of the thesis we will always refer to $\cE$, $\cN$, and so forth, as the equations of motion, the Noether identities, and so on, even though it would be more appropriate to call them \emph{elements of the space of the equations of motion}, \emph{elements of the space of the Noether identities}, and so forth.
Finally, in the presence of higher-order redundancies, analogous relations involving gauge-for-gauge parameters and Noether-for-Noether identities would appear, but we omit them here as they do not add new physical insight to our present discussion. \vspace{8pt}

Nonetheless, the relations above suffice to extract the physical interpretation of the $\Linf$ brackets. The first bracket $B_1$ encodes the free theory and the linear order of the gauge transformations. The higher brackets $B_n$ with $n \geq 2$ capture the remaining perturbative data: each $B_n$ contains information about the $(n+1)$\-order interactions as well as the closure of the gauge algebra at order $n$, etc..

\subsubsection*{$\Linf$ interpretation: The $\Linf$ relations}
We now demonstrate that the $\Linf$ relations encode the consistency of the perturbative field theory. We have already seen in equations \eqref{Linf_Action_Inv_1} and \eqref{Linf_Action_Inv_2} that the gauge invariance of the action follows from the relations \eqref{Linf_Rels}. The next natural step is to verify --- at least up to trilinear order --- that the field equations are gauge covariant. To do so, we vary $\cF(\cA)$ with respect to a gauge parameter $\Uplambda \in X_{-1}$ and insert the expression \eqref{Linf_Field_var} for $\delta_\Uplambda\cA$:
\beq\begin{split}
    \delta_\Uplambda\cF &= B_1(\delta_\Uplambda\cA) + B_2(\delta_\Uplambda\cA,\cA) + \tfrac12 B_3(\delta_\Uplambda\cA,\cA,\cA) + \cdots \\
    &= B_1(B_1(\Uplambda)) + B_1B_2(\Uplambda,\cA) + \tfrac12 B_1B_3(\Uplambda,\cA,\cA) \\
    &\,+ B_2(B_1(\Uplambda),\cA) + B_2(B_2(\Uplambda,\cA),\cA) + \tfrac12 B_3(B_1(\Uplambda),\cA,\cA) + \cdots \,.
\end{split}\eeq
The first term vanishes due to the nilpotency of $B_1$. The remaining terms can be reorganised using the Leibniz rule \eqref{Linf_Leibniz} and the homotopy Jacobi identity \eqref{Linf_Jacobi}. After simplification, we obtain
\beq\begin{split}
    \delta_\Uplambda\cF &= B_2(\Uplambda,B_1(\cA)) + \tfrac12 B_2(\Uplambda, B_2(\cA,\cA)) + B_3(\Uplambda, \cA, B_1(\cA)) + \cdots \\
    &= B_2(\Uplambda,\cF(\cA)) + B_3(\Uplambda,\cA, \cF(\cA)) + \cdots \,.
\end{split}\eeq
This relation establishes the gauge covariance of the field equations and determines the brackets involving the gauge parameters together with the equations of motion or, altogether, the gauge parameters, the fields, and the field equations. This suggests defining 
\beq
    \delta_\Uplambda(\cE) \defeq B_2(\Uplambda,\cE) + B_3(\Uplambda,\cE,\cA) + \cdots \,,
\eeq
as the operator expressing the covariance of the equations of motion for a generic element $\cE\in X_1$. \vspace{8pt}

Another consistency condition that any field theory must satisfy is the gauge invariance of the Noether identities. Using the covariance of the field equations just derived, we compute the variation of $\cN_\cA(\cE)$ in \eqref{Linf_Noether_Ids} up to trilinear order:
\beq\begin{split}
    \delta_\Uplambda\cN_\cA(\cE) &= B_1B_2(\Uplambda,\cE) + B_2(\cE,B_1(\Uplambda)) + B_2(B_2(\Lambda,\cE),\cA) \\
    &+ B_2(B_2(\Uplambda,\cA),\cE) + B_1B_3(\Uplambda,\cE,\cA) + B_3(\cE,\cA,B_1(\Uplambda)) + \cdots \,.
\end{split}\eeq
Applying the Leibniz rule \eqref{Linf_Leibniz} and the homotopy Jacobi identity \eqref{Linf_Jacobi} once more simplifies this expression to
\beq
    \delta_\Uplambda\cN_\cA(\cE) = B_2(\Uplambda,\cN_\cA(\cE)) + B_3(\Uplambda,\cA,\cN_\cA(\cE)) + \cdots \,,
\eeq
which confirms that the Noether identities are preserved under gauge transformations. Moreover, it specifies the brackets between gauge parameters and Noether identities, as well as those involving gauge parameters, fields, and Noether identities. \vspace{8pt}

Finally, consistency of the field theory requires the closure of the gauge algebra as in \eqref{FT_Closure_GA}. We now verify this property up to trilinear order. The proof proceeds as follows (for $\Lambda_1,\Lambda_2\in X_{-1}$):
\beq\begin{split}
    [\delta_{\Lambda_2},\delta_{\Lambda_1}] \cA &\overset{[12]}{=} 2\,\delta_{\Lambda_2} \{ B_1\Lambda_1 + B_2(\Lambda_1,\cA) + \tfrac12 B_3(\Lambda_1,\cA,\cA)  + \cdots \} \\
    &\overset{[12]}{=} 2\, \{ B_2(\Lambda_1,B_1\Lambda_2) + B_2(\Lambda_1,B_2(\Lambda_2,\cA)) + B_3(\Lambda_1, B_1\Lambda_2,\cA) + \cdots \} \,,
\end{split}\eeq
where the notation $[12]$ indicates antisymmetrisation in the labels 1 and 2, defined by $x_{[1}x_{2]} \equiv \frac12(x_1x_2 - x_2x_1)$. Applying the Leibniz rule and the homotopy Jacobi identity from \eqref{Linf_Rels}, the above expression simplifies to
\beq\begin{split}
    [\delta_{\Lambda_2},\delta_{\Lambda_1}] \cA &\overset{[12]}{=} B_1B_2(\Lambda_1,\Lambda_2) + B_1B_3(\Lambda_1,\Lambda_2,\cA) + B_2(B_2(\Lambda_1,\Lambda_2),\cA) \\
    &\;+ B_3(\Lambda_1,\Lambda_2,B_1\cA) + \cdots \\
    &\overset{[12]}{=} B_1\Lambda_{12} + B_2(\Lambda_{12},\cA) + B_3(\Lambda_1,\Lambda_2,\cF(\cA)) + \cdots \,,
\end{split}\eeq
where we have extended the definition of $\Lambda_{12}$ to trilinear order as
\beq
    \Lambda_{12} \defeq B_2(\Lambda_1,\Lambda_2) + B_3(\Lambda_1,\Lambda_2,\cA) + \cdots \,.
\eeq
The last term, $B_3(\Lambda_1,\Lambda_2,\cF(\cA)) \sim \mu^{ij}E_j$, is proportional to the equations of motion and therefore vanishes on shell. This establishes that the gauge algebra closes --- possibly only up to terms that vanish when the equations of motion hold --- and that this closure is encoded in the $\Linf$ relations. Moreover, this analysis allows for the definition of new brackets involving multiple gauge parameters, fields, field equations and so on. \vspace{8pt}

Interestingly, in theories such as Yang--Mills or Einstein gravity, all higher brackets beyond $B_2$ involving gauge parameters vanish. In those cases, the gauge algebra reduces to a strict Lie algebra, with closure governed solely by the two-bracket.

\subsubsection*{$\Linf$ interpretation: The gauge fixing}
We close this section with a brief remark on gauge fixing, which will prove useful when one wishes to solve the field equations. In general, we can write the field equations of our theory as
\beq\label{Linf_currents}
    B_1\cA = \cJ \,,
\eeq
where $\cJ$ collectively denotes all interaction terms and external currents. This equation cannot always be solved perturbatively: in the presence of a gauge symmetry, the operator $B_1$ fails to be invertible. To circumvent this problem, we must impose a \emph{gauge-fixing condition}. This is achieved by introducing a new operator
\beq\label{Linf_b_def}
    b \;:\; X_i \longrightarrow X_{i-1} \,,\quad \|b\| = -1 \,,
\eeq
which we further require to satisfy
\beq\label{Linf_b_comm}
    [B_1,b] \defeq B_1b + bB_1 = \Box \,, \quad b^2 = 0 \,,
\eeq
so that the propagator $G$ of the theory behaves as $G \sim \frac1\Box$. Here, the bracket denotes the graded commutator of the two linear maps. Noticeably, this definition provides, in some sense, an invariant definition of the wave operator $\Box=\del^\mu\del_\mu$. With $b$ at hand, we can impose, for instance, the \emph{Siegel gauge}
\beq\label{Siegel_gauge}
    b(\cA) = 0 \,.
\eeq
Applying $b$ to the field equation \eqref{Linf_currents} gives
\beq
    bB_1\cA = b\cJ \,.
\eeq
Using the defining relation \eqref{Linf_b_comm} together with the gauge condition \eqref{Siegel_gauge}, we obtain
\beq
    \Box\cA = b\cJ \,.
\eeq
Assuming that $\cJ$ does not lie in the kernel of $\Box$\,, this equation can be solved to yield
\beq
    \cA = \frac b\Box \cJ \,,
\eeq
which indeed identifies the propagator as $G = \frac b\Box$ and casts $b$ in the role of the numerator of the propagator. \vspace{8pt}

Thus far, the operator $b$ has played two important roles: it provides the gauge-fixing condition and serves as the numerator of the propagator. In the following sections, $b$ will take on yet another crucial function within the chain complexes that define our gauge theories and their double-copy counterparts.

% Recall that this is gonna be discussed further in detail later

% --------------------------------------------------
% --------------------------------------------------
% --------------------------------------------------
% SECTION 2: Kinematic algebra
% --------------------------------------------------
% --------------------------------------------------
% --------------------------------------------------
\section{Kinematic algebra}
\label{Sec:KinAlg}
% A wide class of physical theories, 
Any gauge theory with only adjoint fields, including pure (super) Yang–Mills and Chern-Simons theory, is characterised by an $\Linf$ algebra that admits a manifest factorisation into an algebra $\frak g$ encoding the colour degrees of freedom --- hence appropriately termed the \emph{colour (Lie) algebra} --- and a second algebra $\cK$ capturing the remaining degrees of freedom of the theory, which we shall refer to as the \emph{kinematic algebra}. This factorisation mirrors precisely that of the gauge-theory scattering amplitude presented in equation \eqref{Eq:Scatt_Amp_gauge_th}. \vspace{8pt}

For the sake of clarity, let us focus on super Yang--Mills (SYM) theory, as it will play a central role in the subsequent two chapters --- although the discussion proceeds along analogous lines for Chern--Simons-like theories \cite{Bonezzi:2024dlv}. In the SYM case, the aforementioned factorisation takes the explicit form
\beq
    \cX_\SYM = \cK_\SYM \otimes \frak g \,,
\eeq
where $\cK_\SYM$ denotes the graded vector space associated with a $\Cinf$ algebra, whose detailed properties will be expounded below. \vspace{8pt}

Nevertheless, as will be discussed in Section \ref{Subsec:VBib_alg}, the requirement that SYM theory (as a gauge theory) respects colour--kinematics duality necessitates a substantial enrichment of the kinematic $\Cinf$ algebra, leading to a far more elaborate structure known as a $\BVib$ algebra, whose definition is provided at the end of the present section.

% --------------------------------------------------
% SUBSEC: C_inf algebra
% --------------------------------------------------
\subsection{$\Cinf$ algebra}
\label{Subsec:Cinf_alg}
A homotopy commutative algebra $(\cK,m_n)$, or $\Cinf$ algebra, is an associative commutative algebra whose associativity property is relaxed so as to hold only \emph{up to homotopy}. It is defined on a (possibly) infinite-dimensional graded vector space
\beq
    \cK = \bigoplus_{i\in\bbZ}K_i \,,
\eeq
endowed with a (possibly) infinite set of \emph{$n$\-linear graded symmetric} maps \cite{Borsten:2021hua,Bonezzi:2022yuh}
\beq\label{Def:Cinf_maps}
    m_n \;:\; \cK^{\otimes n} \longrightarrow \cK \,, \quad |m_n| = 2 - n \,, \quad n\geq1 \,.
\eeq
The (graded) symmetry properties of the maps $m_n$ are determined by the requirement that they vanish on \emph{signed shuffle permutations} of their entries, that is to say,
\begin{subequations}\begin{align}
    m_2(u_1,u_2) - (-1)^{u_1u_2}m_2(u_2,u_1) &= 0 \,, \\
    m_3(u_1,u_2,u_3) - (-1)^{u_1u_2}m_3(u_2,u_1,u_3) + (-1)^{u_1(u_2+u_3)}m_3(u_2,u_3,u_1) &= 0 \,. \label{Eq:m3_shuffles}
\end{align}\end{subequations}
In principle, there exist higher products governed by more intricate symmetry constraints. However, since in (super) Yang--Mills theory the only non-trivial products are $m_1$, $m_2$, and $m_3$, we shall omit the general formulation for the sake of simplicity and conciseness.
\vspace{8pt}

To fully determine a $\Cinf$ algebra, one must generalise the defining properties of a commutative associative algebra to the so-called \emph{$\Cinf$ relations}. These constitute an infinite hierarchy of constraints, which may be stated according to the number $n$ of inputs as follows:
\begin{fleqn}\begin{subequations}\label{Cinf_Rels}\begin{align}
    n = 1 \,:\quad &m_1(m_1(u)) = 0 \,, \label{Cinf_nilpotency} \\
    n = 2 \,:\quad &m_1m_2(u_1,u_2) = m_2(m_1u_1,u_2) + (-1)^{u_1}m_2(u_1,m_1u_2) \,, \label{Cinf_Leibniz} \\
    n = 3 \,:\quad &m_2(m_2(u_1,u_2),u_3) - m_2(u_1,m_2(u_2,u_3) = m_1m_3(u_1,u_2,u_3) \label{Cinf_Associativity} \\
    &+ m_3(m_1u_1,u_2,u_3) + (-1)^{u_1}m_3(u_1,m_1u_2,u_3) + (-1)^{(u_1+u_2)}m_3(u_1,u_2,m_1u_3) \nonumber
\end{align}\end{subequations}\end{fleqn}
The first relation asserts that the unary map $m_1$ is nilpotent and may therefore be interpreted as a differential. The second is precisely the Leibniz rule for the differential $m_1$ with respect to the binary bracket $m_2$. The third relation encodes the statement that \emph{associativity holds only up to homotopy}, the failure of $m_2$ to satisfy ordinary associativity being measured by the three-product $m_3$ and the action of $m_1$. \vspace{8pt}

Given an element $x\in\cX_\SYM$ of the full $\Linf$ algebra, we may define a corresponding object $u\in\cK_\SYM$ in its $\Cinf$ counterpart via the relation
\beq
    x = u^a\otimes t_a\,, \quad |x| = |u| - 1 \,,
\eeq
where $t_a$ are the generators of the colour Lie algebra $\frak g$. With this identification, we can now provide an operative definition of the $n$\-maps of the $\Cinf$ algebra in terms of the already established $n$\-brackets of the $\Linf$ algebra \cite{Bonezzi:2023ciu}. Namely,
\begin{fleqn}
\begin{subequations}\label{Eq:Linf_VS_Cinf}\begin{align}
    B_1(x) &= m_1(u^a)\otimes t_a \,, \\[2mm]
    B_2(x_1,x_2) &= (-1)^{x_1}f^a{}_{bc}\,m_2(u_1^b,u_2^c)\otimes t_a \,, \\[1mm]
    B_3(x_1,x_2,x_3) &= f^a{}_{be}f^e{}_{cd}\,\Big[(-1)^{x_2}m_3(u_{1}^b,u_2^c,u_{3}^d)\! +\! (-1)^{x_1(x_2+1)}m_3(u_{2}^b,u_1^c,u_{3}^d)\Big]\! \otimes t_a \,, \hspace{-1cm}
\end{align}\label{Eq:Linf_Cinf_relations}\end{subequations}
\end{fleqn}
where $f^a{}_{bc}$ denote the structure constants of $\frak g$. Observe that the differential is \emph{colour-blind}, its action remaining unaffected by the removal of the colour degrees of freedom. This whole procedure, which leads to a $\Cinf$ formulation of the kinematic algebra, is referred to as \emph{colour stripping}. \vspace{8pt}

The colour-stripped chain complex $(\cK_{\rm SYM}, m_1)$ takes the form
\beq
    \begin{tikzcd}[row sep=0pt, column sep={2cm,between origins}]
        \cdots \arrow[r,"m_1"] & K_{-1}\arrow[r,"m_1"] & K_{0} \arrow[r,"m_1"] & K_{1}\arrow[r,"m_1"] & K_{2}\arrow[r,"m_1"] & K_{2}\arrow[r,"m_1"] & K_{3}\arrow[r,"m_1"] & \cdots \\
        & \uptau & \Uplambda & \cA & \cE & \cN & \cR &
   \end{tikzcd} \,.
\eeq
The reason for adopting a different grading convention with respect to the $\Linf$ chain complex will become apparent after performing the double-copy prescription. In brief, this choice ensures that the double-copy fields acquire an even $\Linf$ degree, as in the original single-copy (gauge) theory.

% --------------------------------------------------
% SUBSEC: BV_inf algebra
% --------------------------------------------------
\subsection{$\BVib$ algebra}
\label{Subsec:VBib_alg}
As we have already anticipated, the realisation of colour--kinematics duality requires the kinematic $\Cinf$ algebra to be extended to a more elaborate structure. The central aim is to construct, via the tensor product of two copies of the kinematic algebra, a new, broader algebra that reproduces the $\Linf$ structure of a field theory. Indeed, upon applying the double-copy prescription, the resulting construct corresponds to a novel field theory, which will prove to be a (super-)gravitational theory. %\vspace{8pt}

\subsubsection*{Introduction of the $b$ operator}
To this end, let us introduce a new operator $b$, defined in the original $\Linf$ algebra of the gauge field theory by \eqref{Linf_b_def} and \eqref{Linf_b_comm}. In general, $b$ is a differential operator and may even be non-local. However, such a $b$ operator could render the resulting double-copy theory non-local. To avoid this, in what follows we will restrict our attention to chain complexes with a two-tier structure, in which the two rows are isomorphic to each other and $b$ makes this isomorphism manifest by acting as a simple \emph{degree shift}. This structure can be visualised as follows:
\beq
    \begin{tikzcd}[row sep=0pt, column sep={2cm,between origins}]
        \cdots \arrow[r,"B_1"] & X_{-2}\arrow[r,"B_1"] & X_{-1} \arrow[r,"B_1"] & X_{0}\arrow[r,"B_1"] & X_{1}\arrow[r,"B_1"] & X_{2}\arrow[r,"B_1"] & X_{3}\arrow[r,"B_1"] & \cdots \\
        & \uptau_1 & \Uplambda_1 & \cA_1 & \cE_1 & \cN_1 & \cR_1 & \\
        & \uptau_2 & \arrow[ul,"b"]\Uplambda_2 & \arrow[ul,"b"]\cA_2 & \arrow[ul,"b"]\cE_2 & \arrow[ul,"b"]\cN_2 & \arrow[ul,"b"]\cR_2 &
   \end{tikzcd} \,.
\eeq
Thus, for example, the action of $b$ on the space of field equations or on the space of fields yields objects belonging to the space of fields or to the space of gauge parameters, respectively:
\beq
    b \bpm \cE_1 \\[1mm] \cE_2 \epm = \bpm \cE_2 \\[1mm] \varnothing \epm \,\in\,X_0 \,, \qquad
    b \bpm \cA_1 \\[1mm] \cA_2 \epm = \bpm \cA_2 \\[1mm] \varnothing \epm \,\in\,X_{-1} \,.
\eeq
This operation admits a clear physical interpretation. Indeed, splitting the space of fields $\cA$ into the doublet $(\cA_1,\cA_2)$ is equivalent to introducing a set of auxiliary fields, contained in $\cA_2$, which become mixed with the physical fields of $\cA_1$ within the field equations $(\cE_1,\cE_2)$. In particular, $\cE_1$ will contain field equations that are linear in the auxiliary fields belonging to $\cA_2$, ensuring that the latter disappear on shell. \vspace{8pt}

As an illustrative example, we may consider the chain complex of (bosonic) Yang--Mills theory. This reads
\begin{equation}
   \begin{tikzcd}[row sep=0pt, column sep={2.5cm,between origins}]
        X_{-1} \arrow[r,"B_1"] & X_{0} \arrow[r,"B_1"]  &X_{1}\arrow[r,"B_1"] &X_{2} \\
        \Lambda & A_\mu & E & \\
        & \arrow[ul,"b"]\varphi & \arrow[ul,"b"]E_\mu & \arrow[ul,"b"]N
   \end{tikzcd} \,,
\end{equation}
where $\varphi$ is an auxiliary field subject to the equation $E = \del\cdot\!A - \varphi$, which ensures that it disappears on shell. The second equation, $E_\mu = \Box A_\mu - \del_\mu\varphi$, yields the standard Maxwell equation for $A_\mu$ once the on-shell condition for $\varphi$ is imposed, that is to say, $\Box A_\mu - \del_\mu\del\cdot\!A = 0$. Furthermore, this simple example renders manifest the isomorphism between the two rows of the chain complex under the action of $b$. \vspace{8pt}

An analogous discussion applies to the case of the $\Cinf$ kinematic algebra. Here, the degree-shift operator $b$ is defined as
\beq\label{BVib_b_def}
    b \;:\; K_i \longrightarrow K_{i-1} \,,\quad \|b\| = -1 \,,
\eeq
and is further required to satisfy
\beq\label{BVib_b_comm}
    [m_1,b] \defeq m_1b + bm_1 = \Box \,, \quad b^2 = 0 \,.
\eeq
% Notice that the nilpotency of $b$ might suggest interpreting it as a differential. In principle, this would be entirely feasible. However, as will be shown later on, doing so may render the resulting double-copy theory non-local. Consequently, we shall regard $b$ immediately as a simple degree shift.

\subsubsection*{Towards a strict BV algebra}
The new operator $b$ does not obey the Leibniz rule with respect to the product $m_2$. The failure to obey such a property can be parametrised by a new bracket
\beq\begin{gathered}
    b_2 \;:\; \cK_\SYM \otimes \cK_\SYM \longrightarrow \cK_\SYM \,, \\
    b_2(u_1, u_2) \defeq [b,m_2](u_1,u_2) \equiv  bm_2(u_1, u_2) - m_2(bu_1, u_2) - (-1)^{u_1}m_2(u_1, bu_2) \,,
\end{gathered}\eeq
or, schematically, $b_2 \defeq [b,m_2]$. In the strict case, $b$ is a \emph{second order} operator. This means that the associated bracket $b_2$ is a Lie bracket that is compatible with the product $m_2$ in the following sense:
\beq\label{Eq:b2_der_m2}
    b_2(u_1,m_2(u_2,u_3)) = m_2(b_2(u_1,u_2),u_3) + (-1)^{u_2u_3}m_2(b_2(u_1,u_3),u_2) \,,
\eeq
this last being the graded version of the \emph{Poisson compatibility condition}.
In contrast, $b$ acts as a derivation with respect to $b_2$. This may be established schematically using only the nilpotency of $b$:
\beq
    [b,b_2] \equiv [b,[b,m_2]] = \tfrac12 [[b,b],m_2] = 0 \,.
\eeq
Finally, this last relation can be employed together with \eqref{Eq:b2_der_m2} to prove that $b_2$ satisfies the Jacobi identity
\beq\begin{split}
    b_2(b_2(u_1,u_2),u_3) &+ (-1)^{u_2u_3}b_2(b_2(u_1,u_3),u_2) \\
    &+ (-1)^{u_1(u_2+u_3)}b_2(b_2(u_2,u_3),u_1) = 0 \,,
\end{split}\eeq
and hence defines a graded Lie algebra. \vspace{8pt}

A strict associative algebra endowed with a graded commutative product $m_2$ and a Lie bracket $b_2$ satisfying the (graded) Poisson relation \eqref{Eq:b2_der_m2} defines a \emph{Gerstenhaber algebra}. This structure may be further generalised to a \emph{Batalin--Vilkovisky} (\emph{BV}) \emph{algebra} under the assumption that the Lie bracket $b_2$ is generated by a second-order operator, which in the present case is $b$.

\subsubsection*{Homotopy $\BV$ algebra}
In order to obtain a homotopy version of the BV algebra defined above, we must relax the associativity property together with the second-order condition on $b$, in such a way that both hold only up to homotopy terms. \vspace{8pt}

The first step then consists in introducing a new higher product $m_3$ such that associativity up to homotopy reads
\beq
    m_2(m_2(u_1,u_2),u_3) - m_2(u_1,m_2(u_2,u_3)) = [m_1,m_3](u_1,u_2,u_3) \,,
\eeq
with the $3$\-map vanishing on shuffles, as specified in \eqref{Eq:m3_shuffles}. \vspace{8pt}

In the second place, we need to relax the Poisson condition \eqref{Eq:b2_der_m2}. To this end, we define the \emph{Poissonator}
\beq\label{Eq:Poissonator}\begin{split}
    \Poiss(u_1,u_2,u_3) \defeq b_2(u_1,m_2(u_2,u_3)) - m_2(b_2(u_1,u_2),u_3) \\
    - (-1)^{u_2u_3}m_2(b_2(u_1,u_3),u_2)
\end{split}\eeq
so that the updated relation may simply read
\begin{equation}\label{Eq:Poiss_BVinf}\begin{split}
    \Poiss(u_1,u_2,u_3) + [m_1,\mit\theta_3](u_1,u_2,u_3) = 0 \,.
\end{split}\end{equation}
Here, $\theta_3$ is a trilinear map of degree $-2$, and the commutator $[m_1,\theta_3]$ is defined in the usual way,
\beq\begin{split}
    [m_1,\theta_3](u_1,u_2,u_3) &\defeq m_1\theta_3(u_1,u_2,u_3) - \theta_3(m_1u_1,u_2,u_3) \\
    &\,- (-1)^{u_1}\theta_3(u_1,m_1u_2,u_3)
    - (-1)^{u_1+u_2}\theta_3(u_1,u_2,m_1u_3)\,
\end{split}\eeq
taking the relevant gradings into account. \vspace{8pt}

Furthermore, $\theta_3 = \theta_{3\,s} + \theta_{3\,h}$ can be decomposed into a (graded) symmetric component $\theta_{3\,s}$, which is graded symmetrised over all inputs, and a hook component $\theta_{3\,h}$, which is graded symmetric only over the first two inputs and vanishes upon total graded symmetrisation:
\beq\begin{split}
    \theta_{3\,h}(u_1,u_2\|u_3) &+ (-1)^{u_1(u_2+u_3)}\theta_{3\,h}(u_2,u_3\|u_1) \\
    &+ (-1)^{u_3(u_1+u_2)}\theta_{3\,h}(u_3,u_1\|u_2) = 0 \,,
\end{split}\eeq
where the bar indicates the inputs over which graded symmetrisation has been performed. This last component can be related to $m_3$ via
\beq
    \theta_{3\,h}(u_1,u_2\|u_3) \equiv - [b,m_3](u_1,u_2\|u_3) \,.
\eeq\vspace{8pt}

Finally, one must also generalise the Jacobi identity, which is required to hold up to a homotopy term proportional to the trilinear map $b_3$. To this end, we define the \emph{Jacobiator}
\beq\begin{split}
    \Jac(u_1,u_2,u_3) \defeq b_2(b_2(u_1,u_2),u_3) + (-1)^{u_2u_3}b_2(b_2(u_1,u_3),u_2) \\
    + (-1)^{u_1(u_2+u_3)}b_2(b_2(u_2,u_3),u_1)
\end{split}\eeq
so that the homotopy Jacobi identity, obtained again by commuting the Poisson relation \eqref{Eq:Poiss_BVinf} with $b$, simply reads
\beq\begin{split}
    \Jac(u_1,u_2,u_3) + [m_1,b_3](u_1,u_2,u_3) = 0 \,,
\end{split}\eeq
the trilinear map $b_3$ being related to $\theta_3$ via
\beq
    b_3(u_1,u_2,u_3) \equiv [b,\theta_3](u_1,u_2,u_3) \,.
\eeq
Notice that in this case it is not necessary to graded symmetrise over the first two inputs, since the non-symmetric part of $\theta_3$ can be shown to be a $b$\-commutator and therefore vanishes inside the last relation, as proven in eqn. (B.13) of \cite{Bonezzi:2022bse}.

\subsubsection*{Extra structure of $\BVib$}
Finally, we now wish to enforce the commutation relation \eqref{BVib_b_comm}. This amounts to introducing a \emph{central obstruction} term $\Box$ --- precisely the \emph{d'Alembert operator} --- into the commutator $[m_1,b] = 0$, so that it becomes
\beq\label{Eq:BVib_obstruction}
    [m_1,b] = \Box \,.
\eeq
As a consequence of this choice, almost all the defining relations found previously will receive extra contributions proportional to $\Box$ itself. Let us see these one by one. \vspace{8pt}

Associativity up to homotopy is fully preserved in the form already encountered in the $\BVinf$ case, which we repeat here for convenience:
\beq
    m_2(m_2(u_1,u_2),u_3) - m_2(u_1,m_2(u_2,u_3)) = [m_1,m_3](u_1,u_2,u_3) \,.
\eeq
In the same way, the differential $m_1$ still obeys the Leibniz rule strictly,
\beq
    [m_1,m_2](u_1,u_2) = 0
\eeq
when acting on the product $m_2$. This means that the basic $\Cinf$ structure is preserved. \vspace{8pt}

However, the assumption \eqref{Eq:BVib_obstruction} causes $m_1$ to fail to act as a differential on the Lie bracket $b_2$. Let us demonstrate this in an input-free notation:
\beq\begin{split}
    [m_1,b_2] &= [m_1,[b,m_2]] \\
    &= [m_1,b],m_2] - [b,[m_1,m_2]] \\
    &= [\Box\,, m_2] \,,
\end{split}\eeq
the failure to obey the Leibniz rule being proportional to a term in $\Box$\,, as anticipated. \vspace{8pt}

The Poisson compatibility condition receives extra contributions,
\begin{equation}\label{Eq:Poiss_BVib}\begin{split}
    \Big(\Poiss + [m_1,\mit\theta_3] + 2\,m_3\circ(\del^{\mit\mu}\otimes\del_{\mit\mu}\otimes\1)\circ(\1 + \bbP_{23}) \Big)(u_1,u_2,u_3) = 0 \,,
\end{split}\end{equation}
all of them, once again, proportional to the central obstruction. Here, $\circ$ represents the composition of maps and $\bbP_{23}$ is the permutation operator whose action is given by
\beq
    \bbP_{23}(u_1 \otimes u_2 \otimes u_3) = (-1)^{u_2u_3} u_1 \otimes u_3 \otimes u_2 \,,
\eeq
which simply performs a (graded) permutation of $u_2$ and $u_3$. \vspace{8pt} 

Likewise, the homotopy Jacobi identity no longer holds in the form presented in the $\BVinf$ case. We must therefore amend it by adding extra terms obtained by applying the operator $b$ to the Poisson condition \eqref{Eq:Poiss_BVib}. This yields
\beq\begin{split}
    \Big( \Jac + [m_1,b_3] + 6\,\mit\theta_3 \circ (\del^{\mit\mu}\otimes\del_{\mit\mu}\otimes\1) \circ \pi \Big) (u_1,u_2,u_3) = 0 \,,
\end{split}\eeq
where $\pi$ is a new permutation operator acting on three elements as
\beq\begin{split}
    \pi(u_1,u_2,u_3) \defeq \frac13 \Big((u_1,u_2,u_3) + (-1)^{u_1(u_2+u_3)} (u_2,u_3,u_1)& \\
    + (-1)^{u_3(u_1+u_2)} (u_3,u_1,u_2)& \Big)\,.
\end{split}\eeq
The structure just described is named $\BVib$ algebra and constitutes a homotopy generalisation of the Batalin--Vilkovisky (BV) algebra, thereby including a complete --- and possibly infinite --- hierarchy of higher brackets. The $\Box$ symbol appearing in the superscript indicates the obstruction to the fulfilment of the $\BVinf$ relations --- more specifically, as we have seen, to the Poisson compatibility condition and the homotopy Jacobi identity, as well as to the Leibniz rule for the differential $m_1$ when acting on the Lie product $b_2$. Moreover, it is important to emphasise that the brackets of the $\BVib$ algebra satisfy certain Jacobi-like relations, even though the algebra itself does not contain $\Linf$ as a consistent subsector. Nevertheless, $\BVib$ may still be regarded as a generalisation of $\Linf$ whose maps fail to obey the homotopy Jacobi identity in a controlled fashion. This points to a deep connection between the two algebras and allows us to conjecture that a new field theory may be constructed by tensoring two kinematic algebras
\beq
    \BVib \otimes \widetilde{\BV}{}^\Box_\infty \; \Big|_{\rm section} \;\longrightarrow\; \Linf
\eeq
and imposing the \emph{section} (or \emph{strong}) constraint, a condition inherited from string field theory which will be explained in the following section.

% \subsubsection*{Summary \mc{(Maybe in an appendix?)}}
% To conclude this section, we believe it may be useful to briefly summarise all the properties of a $\BVib$ algebra. We do this schematically:
% \begin{subequations}\begin{align*}
%     &m_1^2 = 0 \,, \quad b^2 = 0  &\text{differentials} \\
%     &[m_1,b] = \Box  &\text{central obstruction} \\
%     &[m_1,m_2] = 0 \,, \quad m_2m_2(1-\pi) = [m_1,m_{3\,h}]  &\text{basic $\Cinf$ structure} \\
% \end{align*}\end{subequations}

% % % Maybe an appendix with all the C, L and BV inf relations?

% --------------------------------------------------
% --------------------------------------------------
% --------------------------------------------------
% SECTION 3: Prescription for an off-shell DC
% --------------------------------------------------
% --------------------------------------------------
% --------------------------------------------------
\section{Prescription for an off-shell double copy}
\label{Sec:PrescrDC}
In this section, we present a prescription for constructing an \emph{off-shell, gauge-invariant and local double copy}. The approach builds upon the equations of motion or, ideally, the Lagrangian of the gauge theory. Using these ingredients, in chapters \ref{Ch:DC_4D} and \ref{Ch:DC_10D} we propose an extension of the prescription employed in \cite{Diaz-Jaramillo:2021wtl, Bonezzi:2022bse, Bonezzi:2022yuh, Bonezzi:2023lkx, Bonezzi:2023ciu, Bonezzi:2023pox, Bonezzi:2024dlv} that also covers theories in which global symmetries and supersymmetry play a crucial role. In this context, it is helpful to clarify that by `off shell' we mean that the equations of motion are not strictly imposed, in contrast to the case of on-shell scattering amplitudes. We do not necessarily require the supersymmetry algebra and transformations to close off shell. \vspace{8pt}

To this end, it is instructive first to introduce the so-called \emph{double field theory} (\emph{DFT}) in its \emph{strongly constrained} formulation. This will establish the notation and methods employed in the subsequent subsection and chapters concerning the double copy of (super) Yang--Mills theory. We then present our prescription for the off-shell double copy and elaborate upon it in detail.

% --------------------------------------------------
% SUBSEC: Strongly constrained DFT
% --------------------------------------------------
\subsection{Strongly constrained double field theory}
\label{Subsec:SCDFT}
Double field theory is a reformulation of $D$\-dimensional supergravity on a spacetime of doubled dimension, parametrised by the coordinates $(x^\mu, \tilde x^\tmu)$. As stated in the Introduction, this theory exhibits invariance under a global $\rmO(D,D\|\bbR)$ symmetry, as well as under gauge transformations that encode diffeomorphisms together with transformations of the $B$\-field and the dilaton $\phi$. The presence of a doubled set of coordinates makes this formulation a promising arena for constructing a double-copied theory, in which each set of coordinates originates from a distinct copy of a gauge theory. \vspace{8pt}

Given the perturbative nature of the BCJ double copy, we will focus exclusively on the perturbative formulation of DFT. To begin, let us consider the DFT formulation of $\cN=0$ supergravity, which extends Einstein gravity by an additional scalar and a two-form --- namely, the aforementioned dilaton and $B$\-field. Here, the field content is carried by a rank\-$2$ \emph{tensor fluctuation} $e_{\mu\tnu}(x, \tilde x)$ and a \emph{duality-invariant} dilaton $d(x, \tilde x)$, which we also refer to as the \emph{DFT dilaton}. The doubled coordinates $(x, \tilde x)$, originally introduced to account for Kaluza--Klein and winding modes, will be treated here as purely formal objects that permit a manifest factorisation of the indices. Finally, for the purposes of the double copy, we will only consider fluctuations around Minkowski spacetime with metric $(\eta_{\mu\nu}, \tilde\eta_{\tmu\tnu})$. \vspace{8pt}

The dependence on half of the $2D$ coordinates is removed by the so-called \emph{strong constraint}, which corresponds to the \emph{level-matching} or \emph{section constraint} of string theory \cite{Hull:2009mi} and ensures consistency of the theory. On a set of fields $\cA(x^\mu, \tilde x^\tmu)$, this constraint reads
\beq\label{Eq:Section_Constr}\begin{gathered}
    \Box\,\cA(x, \tilde x) = \widetilde\Box\, \cA(x, \tilde x) \,, \\
    \del_\mu\cA_1(x, \tilde x) \del^\mu\cA_2(x, \tilde x) = \tdel_\tmu\cA_1(x, \tilde x) \tdel^\tmu\cA_2(x, \tilde x) \,.
\end{gathered}\eeq
An analogous constraint holds for gauge parameters and for products of fields and gauge parameters. Here, the derivatives $\del_\mu \defeq \nicefrac{\del}{\del x^\mu}$ and $\tdel_\tmu \defeq \nicefrac{\tdel}{\tdel \tilde x^\tmu}$ define the d'Alembert operators $\Box \defeq \del_\mu\del^\mu$ and $\widetilde\Box \defeq \tdel_\tmu\tdel^\tmu$. A solution to this constraint goes under the name of \emph{supergravity solution} of DFT and amounts to identifying the two sets of coordinates,
\beq
    x^\mu \equiv \tilde x^\tmu \,, \qquad \del_\mu \equiv \tdel_\tmu \,,
\eeq
thereby restricting our $2D$\-dimensional DFT to a $D$\-dimensional supergravity. \vspace{8pt}

Once the section constraint is imposed, we can re-interpret the field content. The tensor fluctuation can be decomposed into its symmetric and antisymmetric parts,
\beq
    e_{\mu\nu} = h_{\mu\nu} + B_{\mu\nu}\,,
\eeq
where $h_{\mu\nu} \defeq e_{(\mu\nu)}$ and $B_{\mu\nu} \defeq e_{[\mu\nu]}$ are the \emph{DFT graviton} and the $B$\-field, respectively. At linearised level, the DFT graviton is related to the Einstein-frame one $h^{\rm E}_{\mu\nu}$ via
\beq
    h^{\rm E}_{\mu\nu} \defeq h_{\mu\nu} + \frac2{D-2}\eta_{\mu\nu}\phi \,,
\eeq
with $D$ the spacetime dimension and
\beq
    \phi \defeq \frac12(d - h^\mu{}_\mu)
\eeq
the gauge-invariant dilaton of supergravity. Notice that at the full non-perturbative level, the $\rmO(D,D\|\bbR)$\-invariant dilaton $d$ is related to $\phi$ through
\beq
    \sqrt{-g}\,e^{-2\phi} = e^{-d} \,.
\eeq

Altogether, $h^{\rm E}_{\mu\nu}$, $B_{\mu\nu}$ and $\phi$ represent the spectrum of $\cN=0$ supergravity which, as we have already stated, extends Einstein gravity by adding an extra scalar and a two-form field.

% --------------------------------------------------
% SUBSEC: Off-shell double copy
% --------------------------------------------------
\subsection{Off-shell double copy}
\label{Subsec:Off-shell_DC}
In the following, we provide a prescription for an off-shell, gauge-invariant and local double copy \cite{Bonezzi:2022yuh,Bonezzi:2022bse}. This prescription has proven to work up to trilinear maps, corresponding to quartic interactions, for the double copy of bosonic Yang--Mills theory in generic $D$ spacetime dimensions. The procedure yields a DFT formulation of $\cN=0$ supergravity, and can in principle be extended to the bosonic sectors of $\cN\geq1$ supergravities in certain specific $D$ dimensions. We will now explain how to proceed in the simpler bosonic cases, and defer to later the extension of this prescription to theories with supersymmetry or other global symmetries, so as to include fermionic field content as well. In particular, the following chapters will focus on maximally supersymmetric theories in $D=4$ and $D=10$. The subsequent discussion is mainly based on \cite{Bonezzi:2025anl,Bonezzi:2025bvl}. \vspace{8pt}

% The double copy procedure is a mathematical prescription that allows one to construct the scattering amplitudes of a gravity theory from the ones of a gauge theory \cite{Bern:2008qj}. From an off-shell point of view, such prescription is still not thoroughly established, leaving a gap in our understanding of the double copy as a relation between perturbative field theories. This is the reason why it is advantageous to treat both the gauge and gravity theories in the language of homotopy algebras, which has shown to be a fruitful framework to uncover deep algebraic structures, such as the kinematic BV$^\Box_\infty$ algebra. \vspace{8pt}
Let us consider from the very beginning the example of Yang--Mills theory, bearing in mind that the procedure we are about to describe is more general and applies to any other gauge theory, provided that all fields are valued in the adjoint representation of the gauge group. As discussed in sections \ref{Subsec:Linf_alg} and \ref{Subsec:VBib_alg}, Yang--Mills theory can be described by the $L_\infty$ algebra $(\cX_\mathrm{YM},B_n)$. This algebra can be factorised as the tensor product of the kinematic algebra $\cK$ with the colour Lie algebra $\mathfrak{g}$,
\begin{equation}
    \cX_{\mathrm{YM}} = \cK\otimes\mathfrak{g}\,.
\end{equation}
The first step towards the construction of a double-copy supergravity theory is to strip the colour Lie algebra off the gauge theory. This operation corresponds to what we carried out in Section \ref{Subsec:Cinf_alg} and leaves us with the kinematic algebra. To the order we are interested in, this consists of the graded vector space $\cK$, equipped with the $C_\infty$ products $\{m_n\}$ and the $b$ operator discussed in the previous section. We then consider a second copy $(\widetilde\cK,\,\{\tilde m_n\},\,\tilde b)$ of this kinematic algebra and take the tensor product $\cK\otimes\widetilde{\cK}$. Since the elements of $\cK$ are local fields, the fields in $\cK\otimes\widetilde\cK$ are defined on a doubled spacetime with coordinates $(x^\mu,\tilde x^{\tilde\mu})$. As shown in \cite{Bonezzi:2022bse,Bonezzi:2023lkx}, upon restricting the functional dependence by means of the section constraint $\Box=\widetilde\Box$\,, the space $\cK\otimes\widetilde\cK$ carries an $L_\infty$ algebra structure. This is the homotopy algebra underlying a double field theory formulation of $\cN=0$ supergravity, as will be shown in the following. In a similar fashion to closed string field theory, the space $\cK\otimes\widetilde\cK$ contains twice as many elements compared to the DFT complex of supergravity \cite{Zwiebach:1992ie,Hull:2009mi}. The latter is given, in addition to the section constraint, by the linear subspace of elements $\Omega\in\cK\otimes\widetilde\cK$ obeying
\beq\label{Eq:b-_constr}
    b^-\Omega=0 \,,
\eeq 
where
\begin{equation}
b^-\defeq \tfrac12\,\big(b\otimes\tilde\1-\1\otimes\tilde b\big)\,,\quad (b^-)^2=0\,.
    \label{Eq:b-constraint}
\end{equation}
Since the $b$ operator acts as a degree shift, the $b^-$ constraint projects out half of the elements of $\cK\otimes\widetilde\cK$, but does not impose any constraint on the remaining fields and parameters \cite{Bonezzi:2022yuh}.
Schematically, this process reads:
\begin{equation*}
    \left.\begin{array}{cc}
        \cX_{\mathrm{YM}} = \cK\otimes\mathfrak{g} \quad\xrightarrow{\text{colour-strip}}\quad \cK \; \\
        \\
        \widetilde\cX_{\mathrm{YM}} = \widetilde\cK\otimes\widetilde{\mathfrak{g}} \quad\xrightarrow{\text{colour-strip}}\quad \widetilde\cK \;
    \end{array}\right\}
    \quad\xrightarrow[\text{product}]{\text{tensor}}\quad
    \cX_{\mathrm{DFT}}
    \defeq \big(\cK\otimes\widetilde{\cK}\big)\big\rvert_{\rm section}\,,
\end{equation*}
where by $\big(\cK\otimes\widetilde{\cK}\big)\big\rvert_{\rm section}$ we denote the restriction to elements $\Omega$ of the tensor product obeying both $b^-\Omega=0$ and the section constraint $\Box=\widetilde\Box$. \vspace{8pt}

At this point, one can sketch the structure of the graded vector space $\cX_{\mathrm{DFT}}$ resulting from the double copy. This can be achieved by taking the tensor product of the elements of the chain complexes $\cK$ and $\widetilde\cK$ in different degrees. Accounting for the $b^-$ constraint, this yields the following sets of elements
\begin{align*}
    \,\mathbbg{t} \,&\defeq (\Uplambda\otimes\widetilde\Uplambda) & \text{gauge for gauge parameters} \\
    \bbLambda \,&\defeq (\Uplambda\otimes\widetilde\cA) \oplus (\cA\otimes\widetilde\Uplambda) & \text{gauge parameters} \\
    \bbH &\defeq (\cA\otimes\widetilde\cA) \oplus (\Uplambda\otimes\widetilde\cE\,) \oplus (\,\cE\otimes\widetilde\Uplambda) & \text{fields} \\
    \bbE &\defeq (\cA\otimes\widetilde\cE\,) \oplus (\,\cE\otimes\widetilde\cA) \oplus (\Uplambda\otimes\!\widetilde\cN) \oplus (\cN\otimes\widetilde\Uplambda) & \text{equations of motion} \\
    \bbN &\defeq (\,\cE\otimes\widetilde\cE\,) \oplus (\cA\otimes\!\widetilde\cN) \oplus (\cN\!\otimes\widetilde\cA) & \text{Noether identities} \\
    \bbR &\defeq (\,\cE\otimes\!\widetilde\cN) \oplus (\cN\!\otimes\widetilde\cE\,) & \text{Noether for Noether identities} \\
    &\quad\,\dots & \dots
\end{align*}
which can be arranged in a new and bigger $L_\infty$ chain complex
\begin{equation}
\label{CC:SuGra}
   \begin{tikzcd}[row sep=0pt, column sep={2.1cm,between origins}]
        X_{-2} \arrow[r,"\bbB_1"] &X_{-1} \arrow[r,"\bbB_1"] & X_{0} \arrow[r,"\bbB_1"]  &X_{1}\arrow[r,"\bbB_1"] &X_{2}\arrow[r,"\bbB_1"] &X_{3} \\
        %%%
        \mathbbg{t} & \bbLambda & \mathbb{H} & \bbE & \bbN  & \mathbb{R}
   \end{tikzcd}\quad,
\end{equation}
that also includes the space of gauge-for-gauge parameters $\mathbbg{t}$ and the space of Noether-for-Noether identities $\mathbb{R}$. \vspace{8pt}

Given the $C_\infty$ products $m_1$ and $m_2$, together with the $b$ operator, the first $L_\infty$ brackets $\bbB_n$ of the double copy are given by \cite{Bonezzi:2022yuh,Bonezzi:2022bse}
\begin{subequations}\label{Def:DC_B}\begin{align}
    \bbB_1 &\defeq m_1\otimes\tilde\1 + \1\otimes\tilde m_1 \label{Def:DC_B1}\,, \\[1mm]
    \bbB_2 &\defeq -\tfrac12 \,b^-(m_2\otimes\tilde m_2) \label{Def:DC_B2}\,,
\end{align}\end{subequations}
which will suffice for the purpose of this thesis. 
Notice that, thanks to the section constraint and $(b^-)^2=0$, $b^-$ commutes with the differential $\bbB_1$ and annihilates $\bbB_2$
\begin{equation}\label{bminusconsistency}
[b^-,\bbB_1]=0\,,\quad b^-\bbB_2=0  \,,  
\end{equation}
implying that the restriction to ker$(b^-)$ is preserved and thus consistent.
By construction, the brackets above obey $\bbB_1^2=0$ and $[\bbB_1,\bbB_2]=0$, which ensure
that the double copy field equations
\begin{equation}
\bbB_1(\bbH)+\frac12\,\bbB_2(\bbH,\bbH)+\cdots=0
\end{equation}
are gauge covariant under 
\beq
    \delta_{\bbLambda}\bbH=\bbB_1(\bbLambda)+\bbB_2(\bbLambda,\bbH)+\cdots
\eeq
to first nonlinear order, where dots denote higher orders in the field $\bbH$. \vspace{8pt}

At this stage, the DFT described by $(\cX_{\rm DFT},\bbB_n)$ has fields that still depend, at least formally, on doubled coordinates. In order to recover standard supergravity in $D$ dimensions, one can solve the section constraint by identifying the coordinates $x^\mu \equiv \tilde x^{\tmu}$, picking the already-mentioned supergravity solution. After this identification, we will denote the resulting graded vector space by $\cX_{\rm SUGRA}$. \vspace{8pt}

The extension of this procedure to the supersymmetric cases, and more in general to the cases incorporating global symmetries, will be the topic of the next two chapters. A detailed discussion on the double copy of bosonic Yang--Mills theory up to the quartic order of interaction --- hence including a definition of $\bbB_3$ --- can be found in \cite{Bonezzi:2022bse}.

%% file: Chapters/03_Double_Copy_4D.tex
\chapter{Double copy of maximal supersymmetry in $D=4$}
\label{Ch:DC_4D}
This chapter presents a first extension of the double copy prescription established in \cite{Diaz-Jaramillo:2021wtl, Bonezzi:2022bse, Bonezzi:2022yuh, Bonezzi:2023lkx, Bonezzi:2023ciu, Bonezzi:2023pox, Bonezzi:2024dlv} to include fermionic field content. We will consider a four-dimensional gauge theory characterised by a global $\rm PSU(2,2\|4)$ supersymmetry, namely $\cN=4$ super Yang--Mills theory \cite{Brink:1976bc, Brink:2015ust}. This theory realises the maximal number of supersymmetries allowed in four dimensions in the absence of helicity\-2 fields, i.e. with no gravitons. Moreover, as anticipated in the Introduction, maximal super Yang--Mills plays a crucial role in the $\AdS/\CFT$ correspondence, which has made it one of the central objects of study over the past two decades. \vspace{8pt}

Its double copy yields a new theory that exhibits both local and global maximal supersymmetry in four spacetime dimensions. We will prove that this theory is a double-field-theory formulation of $\cN=8$ supergravity and, by the end of the chapter, transform it into its standard Einstein-frame version by means of suitable field redefinitions, at least at the linear level. The significance of this supergravity theory stems from the fact that it can be obtained directly by dimensional reduction of the unique eleven-dimensional supergravity, also known as M-theory \cite{Cremmer:1978km}. \vspace{8pt}

By employing the homotopy algebra framework to describe the action of the global supersymmetry of the super Yang–Mills theory, we will show that the double copy naturally furnishes the correct number of supersymmetries on the gravitational side. However, as will become clear immediately, the inclusion of fermions spoils the \emph{Lagrangian} nature of our prescription: the resulting double-copied theory remains local, gauge invariant and off-shell, but we must give up the possibility of writing an action principle for it. Nevertheless, we can still rely on a complete description in terms of the correct field equations. \vspace{8pt}

This chapter is largely based on the previous work \cite{Bonezzi:2025anl}.

%%%%%%%%%%%%%%%%%%%%%%%%%%%%%%%%%%
%%%%%%%%%%%%%%%%%%%%%%%%%%%%%%%%
%% BEGIN SECTION 2 %%%%%%%%%%%%%%%
%%%%%%%%%%%%%%%%%%%%%%%%%%%%%%%%
%%%%%%%%%%%%%%%%%%%%%%%%%%%%%%%%%%
\section{Homotopy algebra of $\cN=4$ super Yang--Mills}
\label{Sec:4D_Hom_Alg_Of_SYM}

We begin this section by presenting the action for $\cN=4$ super Yang–Mills theory, along with its gauge and supersymmetry transformations. The theory will then be reformulated and examined within the $\Linf$\-algebra framework, and subsequently colour-stripped. This will supply all the ingredients required to apply the off-shell double copy prescription outlined at the end of the preceding chapter. The final part of this section will be dedicated to recasting global supersymmetry as an action on the homotopy algebra of the theory.

% We begin this section by providing the action for $\cN=4$ super Yang--Mills theory, together with its gauge and supersymmetry transformations. Thereafter, the theory will be reformulated and analysed within the framework of $\Linf$ algebras, and finally colour-stripped. This will provide all the ingredients necessary to apply the off-shell double copy prescription described at the end of the previous chapter. The last part of this section will be devoted to the reformulation of global supersymmetry as an action on the homotopy algebra of the theory.

%%%%%%%%%%%%%%%%%%%%%%%%%%%%%%%%%
%%%%%%%%%%%%%%%%%%%%%%%%%%%%%%%%
%%%%%%%%%%%%%%%%%%%%%%%%%%%%%%%%%%
\subsection{$\cN=4$ super Yang--Mills: Action and symmetries}
\label{Subsec:N=4SYM_Action_Sym}

The full action for $\cN=4$ super Yang--Mills theory reads \cite{Brink:1976bc}:
\begin{equation}\begin{split}
    S_{\mathrm{SYM}} = \int d^4x\, \Tr\,\Big\{ &-\frac14 F_{\mu\nu}F^{\mu\nu} + \frac12\Dcov_\mu\phi_{AB}\Dcov^\mu\phi^{AB}  + i\,\widebar\chi^A\widebar\sigma^\mu\Dcov_\mu\chi_A+ \\
    &+ \widebar\chi^A[\phi_{AB},\widebar\chi^B] + \chi_A[\phi^{AB},\chi_B] - \frac14[\phi_{AB},\phi_{CD}][\phi^{AB},\phi^{CD}] \Big\}\,,
    \label{Action:SYM_full}
\end{split}\end{equation}
where $\mu=0,\dots,3$ is a spacetime Lorentz index and $A=1,\dots,4$ is a fundamental index of $ \mathrm{SU}(4)$. All fields are valued in the colour Lie algebra,  with the covariant derivative defined as $\Dcov_\mu = \partial_\mu + [A_\mu,-]$. The scalars $\phi_{AB}$, $\phi^{AB}$ are subject to the reality conditions
\begin{equation}
    \phi^{AB} = \frac12\,\epsilon^{ABCD}\phi_{CD} = (\phi_{AB})^*\,, 
    \label{Eq:Reality_Cond_Scalars}
\end{equation}
and transform in the representation $\mathbf{6}$ (or $\mathbf{\bar6}$, respectively) of $\mathrm{SU}(4)$. 
The left- and right-handed Weyl spinors\footnote{Later on we will omit the spinor indices $\alpha=1,2$ and $\dot\alpha=\dot1,\dot2$.} (gaugini) $\chi_{A\alpha}$ and $\widebar\chi^A_{\dot\alpha}$ satisfy the reality condition
\begin{equation}
    \widebar\chi^A_{\dot\alpha} = (\chi_{A\alpha})^\dagger\,, 
    \label{Eq:Reality_Cond_Spinors}
\end{equation}
and transform in the $\mathbf{4}$ and in the $\mathbf{\bar4}$ representations of $\mathrm{SU}(4)$. \vspace{8pt}

The action \eqref{Action:SYM_full} is invariant under both the gauge transformations
\begin{subequations}\begin{align}
    \delta_\Lambda A_\mu &= \Dcov_\mu\Lambda\,,  \\[1mm]
    \delta_\Lambda \phi_{AB} &= [\phi_{AB},\Lambda]\,,  \\[1mm]
    \delta_\Lambda \phi^{AB} &= [\phi^{AB},\Lambda] \,, \\[1mm]
    \delta_\Lambda \chi_A &= [\chi_A,\Lambda]\,,  \\[1mm]
    \delta_\Lambda \widebar\chi^A &= [\widebar\chi^A,\Lambda]\,, 
\end{align}\end{subequations}
and global supersymmetry transformations
\begin{subequations}\begin{align}
    \delta_\epsilon A_\mu &= \epsilon_A\sigma_\mu\widebar\chi^A \,, \\[1mm]
    \delta_\epsilon \phi_{AB} &= 2i\,\epsilon_{[A}\chi_{B]}\,,  \\[1mm]
    \delta_\epsilon \phi^{AB} &= i\,\epsilon^{ABCD}\epsilon_{C}\chi_{D}\,,  \\[1mm]
    \delta_\epsilon \chi_A &= \epsilon_A\sigma^{\mu\nu} F_{\mu\nu} - 2i\,[\phi_{AC},\phi^{CB}]\epsilon_B\,,  \\[1mm]
    \delta_\epsilon \widebar\chi^A &= 2\,\epsilon_B\sigma^\mu\Dcov_\mu\phi^{AB} \,,
\end{align}\end{subequations}
where we omitted the hermitian conjugate terms transforming with $\widebar\epsilon^A$.
Moreover, the action \eqref{Action:SYM_full} yields  the following equations of motion:
\begin{subequations}\begin{align}
    \Dcov^\nu F_{\nu\mu} + [\phi^{AB},\Dcov_\mu\phi_{AB}] - i\, [\widebar\chi^A,\widebar\sigma_\mu\chi_A] &= 0\,,  \\[1mm]
    -\Dcov^\mu\Dcov_\mu\phi^{AB} - [\widebar\chi^A,\widebar\chi^B] - \frac12\epsilon^{ABCD}[\chi_C,\chi_D] + [[\phi^{AB},\phi^{CD}],\phi_{CD}] &= 0\,,  \\[1mm]
    i\,\widebar\sigma^\mu\Dcov_\mu\chi_A +2\,[\phi_{AB},\widebar\chi^B] &= 0\,,  \\[1mm]
    i\,\sigma^\mu\Dcov_\mu\widebar\chi^A + 2\,[\phi^{AB},\chi_B]&= 0 \,.
    \label{Eq:SYM_eoms}
\end{align}\end{subequations}
Our task now is to assemble all these pieces of information and recast them in a form that will facilitate the double copy of super Yang--Mills theory. This will be the subject of the following subsection.

%%%%%%%%%%%%%%%%%%%%%%%%%%%%%%%%%
%%%%%%%%%%%%%%%%%%%%%%%%%%%%%%%%
%%%%%%%%%%%%%%%%%%%%%%%%%%%%%%%%%%
\subsection{Homotopy formulations of local symmetry}
\label{Subsec:4D_Local_Hom_Form}

As we have seen in Section \ref{Sec:HomInFT}, each map $B_n$ of the $\Linf$ algebra is associated with the interaction of order $n+1$ in the fields. To make this interpretation manifest, it is convenient to expand the action explicitly in powers of the fields:
\begin{equation}\begin{split}
    S_{\mathrm{SYM}} = \int d^4x\, \Tr\,&\Big\{ \frac12 A_\mu\Box A^\mu + \frac12(\del\!\cdot\!A)^2 - \frac12\phi^{AB}\Box\,\phi_{AB} + i\,\widebar\chi^A\widebar\sigma^\mu\del_\mu\chi_A + \\
    &- \del_\mu A_\nu[A^\mu,A^\nu] + \del_\mu\phi_{AB}[A^\mu,\phi^{AB}] + i\,\widebar\chi^A\widebar\sigma^\mu[A_\mu,\chi_A] + \\
    &+ \widebar\chi^A[\phi_{AB},\widebar\chi^B] + \chi_A[\phi^{AB},\chi_B] + \\
    &- \frac14[A_\mu,A_\nu][A^\mu,A^\nu] + \frac12[A_\mu,\phi_{AB}][A^\mu,\phi^{AB}] + \\
    &- \frac14[\phi_{AB},\phi_{CD}][\phi^{AB},\phi^{CD}] \Big\}\,,
    \label{Action:SYM_full_explicit}
\end{split}\end{equation}
where the first line contains the free theory, followed by the cubic and quartic interaction vertices. This explicit perturbative expansion hides gauge covariance, but will considerably simplify the task of extracting the algebraic structure of the theory, to which we now turn. \vspace{8pt}

In preparation for performing a local double copy, we shall work with a modified chain complex to describe the free theory. To begin, we follow the procedure set out in Section \ref{Subsec:VBib_alg} and introduce an auxiliary scalar field $\varphi$. The modified quadratic action then takes the form
\begin{equation}
    S_{\mathrm{SYM}}^{\textit{free}} = \int d^4x\,\Tr \left\{ \frac12A_\mu\Box A^\mu - \frac12\varphi^2 + \del\!\cdot\!A\,\varphi - \frac12\phi^{AB}\Box\,\phi_{AB} + i\,\widebar\chi^A\widebar\sigma^\mu\del_\mu\chi_A \right\}.
    \label{Action:SYM_free+aux}
\end{equation}
The extra field $\varphi$ can be integrated out algebraically by setting $\varphi = \del\cdot A$, which recovers the standard free action. To preserve gauge invariance, we decree that $\varphi$ transforms according to its on-shell value, namely $\delta_\Lambda\varphi\equiv\del_\mu(\delta_\Lambda A^\mu) = \Box\Lambda + \del_\mu[A^\mu,\Lambda]$.

\subsubsection*{$\Linf$ algebra}

The chain complex associated with the free theory is given by the direct sum of the bosonic and fermionic subspaces, $\cX_{\rm SYM}=\cX^{\rm B}\oplus\cX^{\rm F}$, as the differential $B_1$ acts separately on $\cX^{\rm B}$ and $\cX^{\rm F}$. The bosonic complex comprises the spaces of gauge parameters, bosonic fields, their equations of motion and Noether identities, arranged as follows
\begin{equation}
\label{BoseChain}
   \begin{tikzcd}[row sep=0pt, column sep={2.5cm,between origins}]
        X^{\rm B}_{-1} \arrow[r,"B_1"] & X^{\rm B}_{0} \arrow[r,"B_1"]  &X^{\rm B}_{1}\arrow[r,"B_1"] &X^{\rm B}_{2} \\
        \Lambda & A_\mu, \phi_{AB}& E &  \\
        & \varphi & E_\mu, E_{AB} & N
   \end{tikzcd}\,,
\end{equation}
where $E$, $E_\mu$ and $E_{AB}$ denote the equations of motion of $\varphi$, $A_\mu$ and $\phi_{AB}$, respectively. The fermionic chain complex, by contrast, consists solely of the space of fermionic fields and their equations:
\begin{equation}
\label{FermiChain}
   \begin{tikzcd}[row sep=0pt, column sep={2.5cm,between origins}]
        0 \arrow[r] & X^{\rm F}_{0} \arrow[r,"B_1"]  &X^{\rm F}_{1}\arrow[r] &0 \\
        &\chi_A& \cE_A &  
   \end{tikzcd}\,.
\end{equation}
The equation for the left-handed Weyl spinor $\chi_{A\alpha}$ is the right-handed Weyl spinor $\cE_A^{\dot\alpha}$, and above we have omitted the complex conjugate $\bar\chi^A$ together with its equation $\bar\cE^A$. \vspace{8pt}

The linearised gauge transformations are given by $\delta_\Lambda\cA=B_1(\Lambda)$, with
\begin{equation}
    B_1(\Lambda) = \bpm \del_\mu\Lambda \,,\; 0 \\[1mm] \Box\Lambda \epm \,\in X_0^{\rm B} \,.    
\end{equation}
One can see that $B_1(\Lambda)$ only takes values in the space $X_0^{\rm B}$ of bosonic fields, as only $A_\mu$ and $\varphi$ transform to lowest order. Acting with the differential on fields produces the linearised equations of motion $B_1(\cA)=0$, where
\begin{equation}
    B_1 \bpm A_\mu\,,\;\phi_{AB} \\[1mm] \varphi \epm =
    \bpm\del\cdot A - \varphi \\[1mm] \Box A_\mu - \del_\mu\varphi \,,\; -\Box\phi_{AB}\epm\,\in\,X_1^{\rm B}\,, \quad
    B_1(\chi_A) = i\bar\sigma^\mu\del_\mu\chi_A\,\in\,X_1^{\rm F}\,.     
\end{equation}
Finally, the Noether identity is captured in $B_1(\cE)$, which acts non-trivially only on the bosonic equations of $A_\mu$ and $\varphi$:
\begin{equation}
    B_1 \bpm E \\[1mm] E_\mu \,,\; E_{AB}\epm = \Box E-\del^\mu E_\mu\,\in\,X_2^{\rm B}\,, \quad B_1(\cE_A) = 0\,.    
\end{equation}
The nilpotence of the differential encodes gauge invariance of the free field equations as $B_1^2(\Lambda)\equiv0$, as well as the linearised Noether identity $B_1^2(\cA)\equiv0$. \vspace{8pt}

At this stage, the fermionic complex $\cX^{\rm F}$ is not suitable to apply our double copy procedure. The reason is that the method developed in \cite{Bonezzi:2022yuh,Bonezzi:2022bse} requires a second differential of degree $-1$, named $b$, defined by the properties \eqref{Linf_b_comm}
\begin{equation}\label{bdefining}
    b^2=0\,, \qquad b\,B_1+B_1\,b=\Box \,. 
\end{equation}
In the bosonic complex \eqref{BoseChain} such $b$ operator is given by a simple degree shift, acting as follows
\begin{subequations}\begin{align}
    b\,(N) &= \bpm N \\[1mm] 0 \,,\; 0 \epm \,\in\, X_1^{\rm B} \,, \\[3mm]
    b\bpm E \\ E_\mu \,,\; E_{AB} \epm &= \bpm E_\mu \,,\; -E_{AB} \\[1mm] 0 \epm \,\in\, X_0^{\rm B}\,, \\[3mm]
    b\bpm A_\mu \,,\; \phi_{AB} \\[1mm] \varphi \epm &= \varphi \,\in\, X_{-1}^{\rm B}\,,    
\end{align}\end{subequations}
which can be visualised by the diagram
\begin{equation}
\label{Bosebdiagram}
   \begin{tikzcd}[row sep=0pt, column sep={2.5cm,between origins}]
        X^{\rm B}_{-1} \arrow[r,"B_1"] & X^{\rm B}_{0} \arrow[r,"B_1"]  &X^{\rm B}_{1}\arrow[r,"B_1"] &X^{\rm B}_{2} \\
        \Lambda & A_\mu, \phi_{AB}& E &  \\
        & \arrow[ul,"b"]\varphi &\arrow[ul,"b"] E_\mu, E_{AB} &\arrow[ul,"b"] N
   \end{tikzcd}\,.
\end{equation}
In particular, the introduction of the auxiliary scalar $\varphi$ is instrumental for the $b$ operator to be local and, furthermore, not to contain spacetime derivatives. \vspace{8pt}

In the fermionic complex \eqref{FermiChain}, an operator satisfying \eqref{bdefining} can be defined by 
\begin{equation}\label{Naiveb}
b(\cE_A)=-i\sigma^\mu\del_\mu\cE_A\,\in\,X_0^{\rm F}\,,\quad b(\chi_A)=0\,.    
\end{equation}
However, the fields of the double copy theory are subject to the constraint \eqref{Eq:b-_constr} involving the $b$ operator. Choosing \eqref{Naiveb} would thus lead to fields in the double copy subject to differential constraints, which we prefer to avoid.
A possible way to circumvent such problem is to redefine the differential $B_1$ on the fermionic sector, by adding a second component to the fermion equation: 
\begin{equation}
    B_1(\chi_A) = \bpm i\widebar\sigma^\mu\del_\mu\chi_A \\[1mm] \Box\chi_A \epm \,\in\,X_1^{\rm F}\,,
\end{equation}
so that the space $X_1^{\rm F}$ consists of the doublet of spinors $(\cE_A^{\dot\alpha}, E_{A\alpha})$. One can now define the $b$ operator as the degree shift
\begin{equation}\label{Fermib}
    b \bpm \cE_A \\[1mm] E_A \epm = E_A\,\in\,X_0^{\rm F}\,, \quad b(\chi_A)=0\,.    
\end{equation}
The second equation $E_A$ is completely redundant, in that $\Box\chi_A=-i\sigma^\nu\del_\nu(i\bar\sigma^\mu\del_\mu\chi_A)$. Adding it to the complex does not change the dynamics in any way, but it introduces an infinite series of artificial Noether identities, due to the fact that the two equations are not independent. The resulting fermionic complex becomes semi-infinite,
\beq
    \cX^{\rm F}=\bigoplus_{i=0}^{\infty}X_i^{\rm F} \,,
\eeq
with the differential $B_1$ extended as in the following diagram
\begin{equation}
\label{CC:SYM_Linf_ferm}
   \begin{tikzcd}[row sep=10pt, column sep={2.5cm,between origins}]
        0 \arrow[r] & X_{0}^{\rm F} \arrow[r,"B_1"]  &X_{1}^{\rm F}\arrow[r,"B_1"] &X_{2}^{\rm F}\arrow[r,"B_1"] & \cdots \\
        & \chi_A \arrow[r,"i\widebar\sigma^\mu\del_\mu"]\arrow[dr,"\Box"] & \cE_A \arrow[r,"i\sigma^\nu\del_\nu"] & \cN_A \arrow[r,"i\widebar\sigma^\rho\del_\rho"]\arrow[dr,"\Box"] & \cdots \\
        & & E_A \arrow[ru,"1"]\arrow[r,"-i\widebar\sigma^\mu\del_\mu"] & N_A \arrow[r,"-i\sigma^\nu\del_\nu"] & \cdots
   \end{tikzcd}\,.
\end{equation}
Despite introducing infinitely many trivial Noether identities, this formulation allows us to define the $b$ operator as a degree shift on the whole complex. On $\cX^{\rm F}$ this is given by
\begin{equation}
\label{Fermibdiagram}
   \begin{tikzcd}[row sep=10pt, column sep={2.5cm,between origins}]
        0 \arrow[r] & X_{0}^{\rm F} \arrow[r,"B_1"]  &X_{1}^{\rm F}\arrow[r,"B_1"] &X_{2}^{\rm F}\arrow[r,"B_1"] & \cdots \\
        & \chi_A & \cE_A  & \cN_A & \cdots \\
        & &\arrow[ul,"b"]E_A & \arrow[ul,"b"]N_A  & \arrow[ul,"b"]\cdots
   \end{tikzcd}\,,
\end{equation}
and will result in a local double copy in terms of unconstrained fields. However, as we will see, formulating an action principle for the double-copy theory is no longer possible. Its dynamics will therefore be solely described by the field equations. This reformulation of the fermionic $L_\infty$ complex arises from the BRST quantisation of a spinning worldline theory, which is discussed in appendix B of \cite{Bonezzi:2025anl}. \vspace{8pt}

As regards the non-linear structure of the theory, it can be read explicitly from the action principle \eqref{Action:SYM_full_explicit}. However, since it will not be relevant for the discussion that follows, we omit it here and refer the reader to the following chapter for a more detailed analysis of the action of the brackets $B_2$ and $B_3$ on the fields and gauge parameters of super Yang--Mills theory in ten dimensions.

%%%%%%%%%%%%%%%%%%%%%%%%%%%%%%%%%
%%%%%%%%%%%%%%%%%%%%%%%%%%%%%%%%
%%%%%%%%%%%%%%%%%%%%%%%%%%%%%%%%%%
% \subsection{Kinematic Algebra}
% \label{Subsec:Kin_Alg}
\subsubsection*{Kinematic algebra}

Bearing in mind that the aim is to perform the double copy of $\cN=4$ super Yang--Mills theory, we need to colour-strip the $L_\infty$ algebra $(\cX_\SYM, \{B_n\})$ and then take  the tensor product of the resulting structure with a second copy of itself. As we have seen, in a theory where all fields and gauge parameters take value in a colour Lie algebra $\mathfrak{g}$, the $L_\infty$ vector space $\cX$ can be written as the tensor product $\cX=\cK\otimes\mathfrak{g}$. The graded vector space $\cK$, whose elements have no colour degrees of freedom, then carries a kinematic $\BVib$ algebra, with $\Cinf$ products $\{m_n\}_{n\geq1}$ defined as in \eqref{Def:Cinf_maps}. \vspace{8pt}

The kinematic algebra $(\cK_{\rm SYM},\{m_n\},b)$ of $\cN=4$ SYM theory has non-vanishing products $m_1$, $m_2$ and $m_3$. As reported in Section \ref{Subsec:Cinf_alg}, $m_1$ is a nilpotent differential that obeys the Leibniz rule with respect to the product $m_2$. The two-product, in turn, is associative up to homotopy terms, given by $m_3$. The $C_\infty$ products can be read off from the $L_\infty$ brackets $B_n$ by means of the relations \eqref{Eq:Linf_VS_Cinf}. \vspace{8pt}

The $C_\infty$ chain complex is also given by the direct sum of the bosonic and fermionic sectors: $\cK_{\rm SYM}=\cK^{\rm B}\oplus\cK^{\rm F}$. Together, they form the semi-infinite complex
\begin{equation}
\label{CC:SYM_Cinf_full}
   \begin{tikzcd}[row sep=0pt, column sep={2.5cm,between origins}]
        K_{0} \arrow[r,"m_1"] & K_{1} \arrow[r,"m_1"]  &K_{2}\arrow[r,"m_1"] &K_{3}\arrow[r,"m_1"] & \cdots \\
        \Lambda & A_\mu, \phi_{AB}, \chi_A & E, \cE_A & \cN_A & \cdots \\
        & \varphi & E_\mu, E_{AB}, E_A & N, N_A & \cdots
   \end{tikzcd}\,,
\end{equation}
where we use the same nomenclature as for the non-colour-stripped counterpart.
We remind once again that, since $B_1$ acts trivially on the colour Lie algebra, its explicit expression coincides with $m_1$. \vspace{8pt}

We want to further note that in the $\Cinf$ case we choose to place the space of fields at degree $1$ rather than at degree $0$, as is done in the $\Linf$ case. The rationale behind this choice is that, when taking the tensor product of the elements of the two copies of the chain complex to obtain the double-copy spectrum, the new SDFT fields again lie in an even-degree subspace of the new graded vector space $(\cX_\SDFT, \{\bbB_n\})$. To be more specific, with this choice of $\Cinf$ grading the double-copy fields will be placed at $\Linf$\-degree $2$. This means that with a simple degree-shift of even degree $-2$ we obtain a double-copy chain complex with fields in degree $0$, as in the original gauge theory. Such choice seems to be the most `natural' in order to maintain the standard commutation relations between fields.

%%%%%%%%%%%%%%%%%%%%%%%%%%%%%%%%%
%%%%%%%%%%%%%%%%%%%%%%%%%%%%%%%%
%%%%%%%%%%%%%%%%%%%%%%%%%%%%%%%%%%
\subsection{Global $\cN=4$ supersymmetry}
\label{Subsec:4D_SYM_Global_Susy}

Apart from some technical details, such as the modified fermionic chain complex, the homotopy algebra formulation of $\cN=4$ super Yang--Mills theory follows closely that of its purely bosonic counterpart. The genuinely new ingredient is global supersymmetry and, crucially, the question of how it behaves under the double copy procedure.
In this subsection we therefore recast global $\cN=4$ supersymmetry in an algebraic language, in compliance with the approach adopted in the previous subsection. We shall once again address both the standard and the colour-stripped formulations of the theory, the latter being indispensable for constructing the double copy. To this end, the introduction of new $\Linf$ maps --- together with their $\Cinf$ counterparts --- will be crucial. This analysis will clarify how supersymmetry acts on the kinematic algebra of the gauge theory. \vspace{8pt}

To start, let us recall that the free action \eqref{Action:SYM_free+aux} is invariant under the following linearised supersymmetry transformations:
\begin{subequations}\label{Eq:SYM_SUSY_transf_linear}\begin{align}
    \delta_\epsilon A_\mu &= \epsilon_A\sigma_\mu\widebar\chi^A\,, \\[1mm]
    \delta_\epsilon\varphi &= \epsilon_A\sigma_\mu\del^\mu\widebar\chi^A \,, \\[1mm]
    \delta_\epsilon \phi_{AB} &= 2i\,\epsilon_{[A}\chi_{B]}\,, \\[1mm]
    %\delta_\epsilon \phi^{AB} &= i\,\epsilon^{ABCD}\epsilon_{C}\chi_{D}\,, \\[1mm]
    \delta_\epsilon \chi_A &= 2\,\epsilon_A\sigma^{\mu\nu}\del_\mu A_\nu \,, \\[1mm]
    \delta_\epsilon \widebar\chi^A &= 2\,\epsilon_B\sigma^\mu\del_\mu\phi^{AB} \,.
\end{align}\end{subequations}
Exactly as for the gauge redundancies case, the transformation rule for the auxiliary field $\varphi$ has been chosen to coincide with the one of its on-shell value, $\delta_\epsilon\varphi=\del^\mu\delta_\epsilon A_\mu$. This choice ensures that the action remains invariant.
As a consequence, the free bosonic equations of motion
\beq\begin{gathered}
   E = \del\!\cdot\!A - \varphi \,, \\
   E_\mu = \Box A_\mu - \del_\mu\varphi \,, \quad
   E_{AB} = -\Box\phi_{AB} \,,
\end{gathered}\eeq
are rotated into the fermionic ones
\beq\begin{gathered}
   \cE_A = i\widebar\sigma^\mu\del_\mu\chi_A \,,\quad
   \bar\cE^A = i\sigma^\mu\del_\mu\bar\chi^A \,, \\
   E_A = \Box\chi_A \,, \quad
   \bar E^A = \Box\bar\chi^A \,,
\end{gathered}\eeq
under linearised supersymmetry, and vice versa. Explicitly, we have
\begin{subequations}\label{deltaequations}\begin{align}
    \delta_\epsilon E &= 0\,, \\[1mm]
    \delta_\epsilon E_\mu &= \epsilon_A(\sigma_\mu\widebar E^A +i \del_\mu\widebar{\cE}^A)\,, \\[1mm]
    \delta_\epsilon E_{AB} &= -2i\,\epsilon_{[A}E_{B]} \,, \\[1mm]
    %\delta_\epsilon E^{AB} &= -i\,\epsilon^{ABCD}\epsilon_C E_D \\[1mm]
    \delta_\epsilon \cE_A &= (E_\mu - \del_\mu E)\widebar\sigma^\mu\epsilon_A\,, \\[1mm]
    \delta_\epsilon E_A &= - 2\,\del_\mu E_\nu\,\sigma^{\mu\nu}\epsilon_A+i\,(\Box E-\del^\mu E_\mu)\,\epsilon_A \,, \\[1mm]
    \delta_\epsilon \widebar{\cE}^A &= 2i\, \epsilon_BE^{AB} \,, \\[1mm]
    \delta_\epsilon \widebar{E}^A &= 2\,\widebar\sigma^\mu\epsilon_B \del_\mu E^{AB}\,,
\end{align}\end{subequations}
as expected.
% where we recall that $E_\mu$ and $E$ are the equations for $A_\mu$ and $\varphi$ and $E_{AB}$ is the equation for the matter scalars $\phi_{AB}$. For fermions, $\cE_A$ and $\bar\cE^A$ are the equations of $\chi_A$ and $\bar\chi^A$, while $E_A$ and $\bar E^A$ are their dependent second order equations introduced previously. 
% As it is expected, all the equations of motion of the bosonic fields are rotated into equations of motion for the fermionic fields and vice versa.
At this stage it is important to notice that covariance of the field equations under supersymmetry is a weaker requirement than invariance of the action. We will exploit this observation later on, when discussing the action of supersymmetry on the kinematic algebra.

\subsubsection*{$\Linf$ algebra}

At the level of the $L_\infty$ algebra we can define some new supersymmetry $n$\-linear maps
\begin{equation}\label{Def:4D_Susy_Maps}
    \Sigma_{n}(\epsilon):\;\cX_{\rm SYM}^{\otimes\,n} \to \cX_{\rm SYM}\,, \quad |\Sigma_n(\epsilon)|=0\,,
\end{equation}
$\epsilon_A$ being the global supersymmetry parameter. Their action on fields is defined by the perturbative expansion of the supersymmetry variations
\begin{equation}
    \delta_\epsilon\,\cA=: \Sigma_1(\epsilon\,|\,\cA) + \frac12\Sigma_2(\epsilon\,|\,\cA,\cA)+\cdots \,, \quad \cA\,\in X_0\,.
\end{equation}
Similarly, covariance of the field equations is expressed via
\begin{equation}
\delta_\epsilon\cE=: \Sigma_1(\epsilon\,|\,\cE) + \Sigma_2(\epsilon\,|\,\cE,\cA)+\cdots \,, \quad \cA\,\in X_0\,,\;\cE\,\in X_1\,.    
\end{equation}
%On the chain complex, this can be visualised as follows:
%\begin{equation}
%    \begin{tikzcd}[row sep=1cm, column sep={2cm,between origins}]
%        &\Uplambda \arrow[r,"B_1"]\arrow[d,"\Sigma_1"] &\cA \arrow[r,"B_1"]\arrow[d,"\Sigma_1"] &\cE \arrow[r,"B_1"]\arrow[d,"\Sigma_1"] &\cN \arrow[r,"B_1"]\arrow[d,"\Sigma_1"] & \cdots\arrow[d,"\Sigma_1"] \\
        %%%
%        &\delta_\epsilon\Uplambda \arrow[r,"B_1"] &\delta_\epsilon\cA \arrow[r,"B_1"] &\delta_\epsilon\cE \arrow[r,"B_1"] 
 %       &\delta_\epsilon\cN \arrow[r,"B_1"] & \cdots
 %  \end{tikzcd}\hspace{1.4cm}
%\end{equation}
More generally, supersymmetry of the theory at linear order is expressed by demanding that $\Sigma_1(\epsilon)$ commutes with the $L_\infty$ differential:  
\begin{equation}
    B_1 \circ \Sigma_1(\epsilon) = \Sigma_1(\epsilon) \circ B_1 \,,
    \label{Prop:SYM_GlobalSUSY1}
\end{equation}
or, in short, ${[B_1,\Sigma_1(\epsilon)]=0}$.
Using \eqref{Eq:SYM_SUSY_transf_linear} for $\Sigma_1(\epsilon\,|\,\cA)$ and \eqref{deltaequations} for $\Sigma_1(\epsilon\,|\,\cE)$, such requirement defines the action of the map $\Sigma_1(\epsilon)$ recursively on the whole complex. \vspace{8pt}

At quadratic order in fields, imposing covariance under supersymmetry of the equations of motion, written in the Maurer--Cartan form \eqref{Linf_MC_eq}, amounts to requiring
\begin{equation}\begin{split}
    \delta_\epsilon\big(B_1(\cA) + \tfrac12 B_2(\cA,\cA)\big) &= B_1\big(\Sigma_1(\epsilon\,|\,\cA) + \tfrac12 \Sigma_2(\epsilon\,|\,\cA,\cA)\big) + B_2(\Sigma_1(\epsilon\,|\,\cA),\cA) \\
    &\stackrel{!}{=}\Sigma_1\big(\epsilon\,|\,B_1(\cA)+\tfrac12\,B_2(\cA,\cA)\big)+\Sigma_2\big(\epsilon\,|\,B_1(\cA),\cA\big)\,.
\end{split}\end{equation}
Given the linear relation $[B_1,\Sigma_1(\epsilon)]=0$, this holds as long as
\begin{equation}
     B_1\Sigma_2(\epsilon\,|\,\cA,\cA) - 2\,\Sigma_2(\epsilon\,|\,B_1\cA,\cA) = \Sigma_1\big(\epsilon\,|\,B_2(\cA,\cA)\big) - 2\,B_2\big(\Sigma_1(\epsilon\,|\,\cA),\cA\big)\,.
\end{equation}
In general, this suggests that a consistent action of supersymmetry on the $L_\infty$ algebra requires $[B_1,\Sigma_2(\epsilon)]=[\Sigma_1(\epsilon),B_2]$ or, explicitly,
\begin{equation}\label{Prop:SYM_GlobalSUSY2}\begin{split}
    &B_1\Sigma_2(\epsilon\,|\,x,y)-\Sigma_2(\epsilon\,|\,B_1x,y)-(-1)^x\Sigma_2(\epsilon\,|\,x,B_1y) \\
    &=\Sigma_1\big(\epsilon\,|\,B_2(x,y)\big)-B_2\big(\Sigma_1(\epsilon\,|\,x),y\big)-B_2\big(x,\Sigma_1(\epsilon\,|\,y)\big)\,,
\end{split}\end{equation}
for $x$ and $y$ arbitrary elements of $\cX_{\rm SYM}$. One can continue to the next order, thereby obtaining a compatibility relation between $\Sigma_1(\epsilon)$, $B_3$, $\Sigma_2(\epsilon)$ and $B_2$. However, we shall set aside these finer details in the present discussion and return to the matter in the next chapter, where the smaller number of fields involved will enable us to work to higher orders.

% However, we shall set aside these finer details in the present discussion and return to the matter in the next chapter, where the smaller field content of the ten-dimensional theory will enable us to work to higher orders.

\subsubsection*{Kinematic algebra}

Given the consistent action of supersymmetry on the $L_\infty$ algebra of the theory, one naturally expects an analogous  action on the $C_\infty$ algebra upon colour-stripping. This is described by a set of $n-$linear maps $\rho_n(\epsilon)$
\begin{equation}
    \rho_n(\epsilon):\;\cK_{\rm SYM}^{\otimes\,n} \longrightarrow \cK_{\rm SYM}\,,\quad |\rho_n(\epsilon)|=1-n\,.
\end{equation}
Similarly to the products $m_n$, they are obtained from the $\Sigma_n(\epsilon)$ maps acting on the $L_\infty$ algebra via
\begin{subequations}\begin{align}
    \Sigma_1(\epsilon\,|\,x) &= \rho_1(\epsilon\,|\,u^a)\otimes t_a\,, \\[1mm]
    \Sigma_2(\epsilon\,|\,x_1,x_2) &= (-1)^{x_1}f^a{}_{bc}\,\rho_2(\epsilon\,|\,u_1^b,u_2^c)\otimes t_a \,.
\end{align}\label{Eq:SUSY_Linf_Cinf_relations}\end{subequations}
From this definition it follows that the $\rho_n(\epsilon)$ obey similar compatibility conditions with the $m_n$. To the order we are interested in, these are given by
\begin{subequations}\label{Prop:SYM_GlobalSUSY_stripped}\begin{align}
    &m_1\rho_1(\epsilon\,|\,u) = \rho_1(\epsilon\,|\,m_1u)\,, \\[1mm]
    &m_1\rho_2(\epsilon\,|\,u,v)+\rho_2(\epsilon\,|\,m_1u,v)+(-1)^u\rho_2(\epsilon\,|\,u,m_1v)  \nonumber \\
    &\hspace{2cm} = \rho_1\big(\epsilon\,|\,m_2(u,v)\big)-m_2\big(\rho_1(\epsilon\,|\,u),v\big)-m_2\big(u,\rho_1(\epsilon\,|\,v)\big)\,.
\end{align}\end{subequations}
In the following, we will frequently use the abstract commutator notation
\begin{subequations}\begin{align}
    [m_1,\rho_1(\epsilon)]&=0 \,, \\
    [m_1,\rho_2(\epsilon)]&=[\rho_1(\epsilon),m_2] \,,
\end{align}\end{subequations}
for the above and similar algebraic relations. \vspace{8pt}

As we discussed in the previous chapter, the $C_\infty$ algebra on $\cK_{\rm SYM}$ constitutes merely the surface structure of the kinematic algebra BV$_\infty^\Box$. While a consistent action of supersymmetry on the $C_\infty$ sector is essentially guaranteed by the supersymmetry of the field theory itself, demanding that it extend to the full $\BVib$ algebra is highly non-trivial. We encounter the first instance of this upon introducing the operator $b$, since already at the linear level one must establish a relation between $b$ and the linear map $\rho_1(\epsilon)$. Indeed, exploiting the properties \eqref{BVib_b_def}, \eqref{BVib_b_comm} and \eqref{Prop:SYM_GlobalSUSY_stripped}, we can compute
\begin{equation}\begin{split}
    [m_1,[b,\rho_1(\epsilon)]] &= [[m_1,b],\rho_1(\epsilon)] - [b,\cancel{[m_1,\rho_1(\epsilon)]}] = [\Box\,,\rho_1(\epsilon)] = 0\,,
\end{split}\end{equation}
where in the final step we used the fact that $\Box$ commutes with any linear operator.
We thus find that $[b,\rho_1(\epsilon)]$ is $m_1$\-closed. Modulo cohomological obstructions one expects it to be exact, and this indeed turns out to be the case:
\begin{equation}\label{Def:Theta_1_map}
    [b,\rho_1(\epsilon)]= [m_1,\Theta_{1}(\epsilon)]\,,  \quad |\Theta_{1}(\epsilon)| = -2.
\end{equation}
Using the map $\rho_1(\epsilon)$ inferred from the linearised transformations \eqref{Eq:SYM_SUSY_transf_linear} and \eqref{deltaequations}, the operator $\Theta_1(\epsilon)$ is found to be
\begin{equation}
    \Theta_1(\epsilon\,|\,\cE_{\rm F}) = -i\epsilon_A\widebar\cE^A\,\in\,K_0\,, \quad
    \Theta_1(\epsilon\,|\,\cN) = \bpm 0 \,,\; 0 \,,\; i\epsilon_AN \\[1mm] -i\epsilon_B\bar N^B\epm\,\in\,K_1\,,
\end{equation}
all the other components vanishing. \vspace{8pt}

Although the relation \eqref{Def:Theta_1_map} itself defines a consistent action of supersymmetry on the kinematic algebra, it is troublesome from the double copy perspective, as it would fail to preserve the 
$b^-$ constraint \eqref{Eq:b-_constr}. To remedy this, we observe that supersymmetry of the linearised field equations only demands that $[m_1,\rho_1(\epsilon)]=0$. This condition does not uniquely determine the operator 
$\rho_1(\epsilon)$, allowing one to arbitrarily shift it by an exact term
\begin{equation}\label{rhoshift}
    \rho_1(\epsilon)\;\longrightarrow\;\rho_1(\epsilon)+[m_1, H_1(\epsilon)]\,,   
\end{equation}
for any degree $-1$ operator $H_1(\epsilon)$. Intuitively, this freedom arises because the chain complex contains both auxiliary fields and dependent equations of motion, rendering the action of $\rho_1(\epsilon)$ subject to arbitrary choices. In particular, if $\Theta_1(\epsilon)$ in \eqref{Def:Theta_1_map} can be written as $\Theta_1(\epsilon)=[b,H_1(\epsilon)]$ for some $H_1(\epsilon)$, one may pick a representative $\rho_1(\epsilon)$ within the equivalence class \eqref{rhoshift} that commutes with $b$.
Such a choice is indeed possible, and we present below the explicit form of a $\rho_1(\epsilon)$ satisfying both
\begin{equation}
[m_1,\rho_1(\epsilon)]=0 \quad\text{and}\quad [b,\rho_1(\epsilon)]=0 \,,
\end{equation}
and thus preserving the $b^-$ constraint. \vspace{8pt}

For the sake of simplicity, we split the colour-stripped fields into their bosonic and fermionic sectors:
\begin{equation}
    \cA_{\rm B}\defeq \bpm A_\mu \,,\,\phi_{AB} \\[1mm] \varphi \epm \,,\quad
    \cA_{\rm F}\defeq \bpm \chi_A \,,\, \bar\chi^A \\[1mm]\varnothing\epm \,,   
\end{equation}
where we included both chiralities for the fermions. Here and in the following we use the empty set symbol $\varnothing$ to remind the reader that the fermionic fields belong to the upper row of the diagram \eqref{Fermibdiagram}, with respect to the $\mathbb{Z}_2$ grading implemented by the $b$ operator. The action of $\rho_1(\epsilon)$ on the field space reads
\begin{subequations}\begin{align}
    % On bosons
    \rho_1(\epsilon\,|\,\cA_{\rm B}) &= \bpm 2\,\epsilon_A\sigma^{\mu\nu}\del_\mu A_\nu \,,\; 2\,\epsilon_B\sigma^\mu\del_\mu\phi^{AB}\\[1mm]\varnothing\epm\,, \\[3mm]
    % On fermions
    \rho_1(\epsilon\,|\,\cA_{\rm F}) &= \bpm \epsilon_A\sigma_\mu\widebar\chi^A \,,\; 2i\,\epsilon_{[A}\chi_{B]} \\[1mm]
    0 \epm\,.
\end{align}\end{subequations}
In particular, let us mention that the only difference with \eqref{Eq:SYM_SUSY_transf_linear} is that the auxiliary field $\varphi$ now does not transform because of the homotopy shift \eqref{rhoshift}.
In the same way, grouping the equations as
\begin{equation}
    \cE_{\rm B}\defeq \bpm E \\[1mm] E_\mu \,,\, E_{AB} \epm \,,\quad
    \cE_{\rm F}\defeq \bpm \cE_A \,,\, \bar\cE^A \\[1mm] E_A \,,\, \bar E^A \epm \,,   
\end{equation}
the action of $\rho_1(\epsilon\,|\,\cE)$ is given by
\begin{subequations}\begin{align}
    % On bosons
    \rho_1(\epsilon\,|\,\cE_{\rm B}) &= \bpm (E_\mu-\del_\mu E)\bar\sigma^\mu\epsilon_A \,,\; 2i\,E^{AB}\epsilon_B \\[2mm]
    -2\,\del_\mu E_\nu\sigma^{\mu\nu}\epsilon_A \,,\; 2\,\widebar\sigma^\mu\del_\mu E^{AB}\epsilon_B
    \epm\,, \\[3mm]
    % On fermions
    \rho_1(\epsilon\,|\,\cE_{\rm F}) &= \bpm -i\, \epsilon_A\widebar\cE^A \\[2mm]
    \epsilon_A\sigma_\mu\widebar E^A \,,\; -2i\,\epsilon_{[A}E_{B]}\epm\,,
\end{align}\end{subequations}
which differs from \eqref{deltaequations}, again because of the shift \eqref{rhoshift} in $\rho_1(\epsilon)$. Similarly, the action on the Noether identities is
\begin{equation}
    \rho_1(\epsilon\,|\,\cN)
    = \bpm -i\, \epsilon_A N \,,\; 0 \\[2mm]
    -i\, \epsilon_A\widebar N^A \,,\; -\bar\sigma^\mu\epsilon_A\del_\mu N \,,\; 0\epm \,,
\end{equation}
and $\rho_1(\epsilon\,|\,\Lambda)=0$, since there are no gauge parameters into which $\Lambda$ can be rotated by supersymmetry. \vspace{8pt}

As we have discussed, the linear map $\rho_1(\epsilon)$ displayed above is related by an exact shift \eqref{rhoshift} to the one generating the standard linear transformations \eqref{Eq:SYM_SUSY_transf_linear} and \eqref{deltaequations}. Accordingly, the bilinear map $\rho_2(\epsilon)$ has to be shifted together with $\rho_1(\epsilon)$, namely
\begin{subequations}\begin{align}
    \rho_1(\epsilon) \;&\longrightarrow\; \rho_1(\epsilon)+[m_1, H_1(\epsilon)]\,,\\[1mm]
    \rho_2(\epsilon) \;&\longrightarrow\; \rho_2(\epsilon)+[H_1(\epsilon),m_2]\,,
\end{align}\end{subequations}
in order to preserve the second-order relation $[m_1,\rho_2(\epsilon)]=[\rho_1(\epsilon),m_2]$.

%%%%%%%%%%%%%%%%%%%%%%%%%%%%%%%%%%
%%%%%%%%%%%%%%%%%%%%%%%%%%%%%%%%
%% BEGIN SECTION 2 %%%%%%%%%%%%%%%
%%%%%%%%%%%%%%%%%%%%%%%%%%%%%%%%
%%%%%%%%%%%%%%%%%%%%%%%%%%%%%%%%%%
\section{Double copy of $\cN=4$ super Yang--Mills}
\label{Sec:4D_Double_Copy}

In this section we apply the general prescription for the double copy outlined in Section \ref{Sec:PrescrDC} to the special case of $\cN=4$ super Yang--Mills theory to derive a double-field-theory version of $\cN=8$ supergravity. To this end, it will prove necessary to propose an additional prescription for the double copy of the global supersymmetry, to be carried out in parallel to the double copy of the dynamical chain complex. We argue  that the resulting theory has to be the expected $\cN=8$ supergravity and we construct the free theory as an illustrative example. Supporting evidences for this argument will be provided later in section~\ref{Sec:N=8_SUGRA_as_DC}.

%%%%%%%%%%%%%%%%%%%%%%%%%%%%%%%%%
%%%%%%%%%%%%%%%%%%%%%%%%%%%%%%%%
%%%%%%%%%%%%%%%%%%%%%%%%%%%%%%%%%%
\subsection{Double copy and local symmetries: The spectrum}
\label{Subsec:4D_DC_Chain_Cmplx}

\subsubsection*{General construction: Adding fermions}

The double copy of the chain complex has to be carried along the lines described in Section \ref{Sec:PrescrDC}, with no particular differences. The whole process can hence be schematically summarised as follows:
\begin{equation*}
    \left.\begin{array}{cc}
        \cX_{\mathrm{SYM}} = \cK\otimes\mathfrak{g} \quad\xrightarrow{\text{colour-strip}}\quad \cK \; \\
        \\
        \widetilde\cX_{\mathrm{SYM}} = \widetilde\cK\otimes\widetilde{\mathfrak{g}} \quad\xrightarrow{\text{colour-strip}}\quad \widetilde\cK \;
    \end{array}\right\}
    \quad\xrightarrow[\text{product}]{\text{tensor}}\quad
    \cX_{\mathrm{SDFT}}
    \defeq \big(\cK\otimes\widetilde{\cK}\big)\big\rvert_{\rm section}\,,
\end{equation*}
where, once again, by $\big(\cK\otimes\widetilde{\cK}\big)\big\rvert_{\rm section}$ we denote the restriction to elements $\Omega$ of the tensor product obeying both the section constraint \eqref{Eq:Section_Constr} and the $b^-$ constraint \eqref{Eq:b-_constr}. \hspace{-1cm} \vspace{8pt}

At this stage, the `super DFT' described by the $\Linf$ algebra $(\cX_\SDFT, \{\bbB_n\})$ has fields that still depend, at least in a formal sense, on doubled coordinate variables and assemble into representations of the doubled Lorentz group $\mathrm{Spin}(1,3)\times\widetilde{\mathrm{Spin}}(1,3)$. In addition, since the R\-symmetry also appears doubled, the spectrum organises into $\SU(4)\times\SU(4)$ multiplets. \vspace{8pt}

In order to recover standard supergravity in four dimensions, we resolve the section constraint by setting $x^\mu \equiv \tilde x^{\tmu}$ and similarly identifying spinor indices via $\alpha\equiv\tilde\alpha$, $\dot\alpha\equiv\dot{\tilde\alpha}$. After this identification, we denote the resulting graded vector space $\cX_{\rm SUGRA}$. The identification of coordinates and tangent spaces clearly breaks the doubled Lorentz group to the diagonal subgroup
\begin{equation}
    \mathrm{Spin}(1,3)\times\widetilde{\mathrm{Spin}}(1,3) \to \mathrm{Spin}(1,3)\,,
\end{equation}
i.e., the standard Lorentz group in four dimensions. A crucial point is that in doing so the two sets of $\SU(4)$ indices are not identified, but rather gathered into a new larger index $I \defeq (A, \tilde A)$. As we will see, this very fact plays a key role in enabling the R\-symmetry group to be enhanced to $\SU(8)$.

\subsubsection*{Explicit example: The free theory}

As a concrete illustration of the framework developed above, we now turn to the explicit construction of the free theory that emerges from the double copy. We begin by analysing the gauge parameters and the field content, to then state the free field equations $\bbB_1(\bbH)=0$ and the gauge transformations $\delta_{\bbLambda}\bbH$. The global supersymmetry transformations of the super DFT are deferred to the next subsection, where they complete the present discussion. \vspace{8pt}

We start by examining the space of gauge parameters $\bbLambda\in X_{-1}$ associated with the chain complex $(\cX_\SDFT,\bbB_1)$ appearing in \eqref{CC:SuGra}. In line with the general prescription, this space takes the form
\begin{equation}
X_{-1}=\big[(K_0\otimes\widetilde K_1)\oplus(K_1\otimes\widetilde K_0)\big]\big\rvert_{\rm section}\,,    
\end{equation}
with the understanding that one retains only those elements annihilated by $b^-$ and obeying the section constraint. We remind the reader that the degree of the double-copy subspaces $X_i$ is given by the sum of the degrees of the subspaces $K_i$ entering the tensor product on the right-hand side, minus 2. In this way, the objects of the double-copy $L_\infty$ chain complex carry the same grading as those of the original gauge-theory $L_\infty$ chain complex. The gauge parameter of the super DFT can be organised according to the decomposition
\begin{equation}\label{DCLambda}
    \bbLambda = \bpm \Lambda_{\mu},\tilde\Lambda_{\tilde\mu} \\[1mm]
    \eta\epm\oplus\bpm\Lambda_{AB},\tilde\Lambda_{\Atilde\Btilde} \\[1mm]
    \varnothing \epm \oplus
    \bpm \varepsilon_{\Atilde}, \tilde\varepsilon_A \\[1mm]
    \varnothing \epm\,,    
\end{equation}
in which the quantities $\Lambda_{AB}$ and $\tilde\Lambda_{\Atilde\Btilde}$ are antisymmetric in the $\SU(4)$ indices. The structure of $\bbLambda$ consists of three distinct families of parameters. First, two vector parameters $\Lambda_\mu$ and $\tilde\Lambda_{\tilde\mu}$ encode linearised diffeomorphisms and $B$\-field gauge transformations, while an additional St\"uckelberg parameter $\eta$ pertains to the auxiliary fields --- a feature already encountered in the string field theory derivation of double field theory \cite{Hull:2009mi}. Second, $6+6$ scalar parameters $\Lambda_{AB}$ and $\tilde\Lambda_{\Atilde\Btilde}$ serve as $\rm U(1)$ gauge parameters for the vector fields. Finally, there appear $4+4$ fermionic gauge parameters $(\varepsilon_{\Atilde},\tilde\varepsilon_A)$, supplemented by their complex conjugates of opposite chirality. The reality conditions imposed on $\cX_{\rm SDFT}$ are directly inherited from the single-copy building blocks, as specified in \eqref{Eq:Reality_Cond_Scalars} and \eqref{Eq:Reality_Cond_Spinors}. \vspace{8pt}

We now turn to the space of fields $X_0$, which similarly arises as
\begin{equation}
    X_{0}=\big[(K_1\otimes\widetilde K_1)\oplus(K_0\otimes\widetilde K_2)\oplus(K_2\otimes\widetilde K_0)\big]\big\rvert_{\rm section}\,.    
\end{equation}
For the sake of convenience, it is natural to organise the field content into three sectors that mirror the structure of closed string theory, namely $\bbH=\bbH_{\rm NS-NS}\oplus\bbH_{\rm NS-R}\oplus\bbH_{\rm R-R}$.
\begin{itemize}
    \item {\bf NS-NS sector:} The field content in this sector comprises, first, the degrees of freedom of the original double field theory \cite{Hull:2009mi} --- which also emerge from the double copy of bosonic Yang--Mills theory \cite{Bonezzi:2022yuh} --- supplemented by a set of vector fields and scalars. Explicitly,
    \begin{equation}\label{DCField NSNS}
        \bbH_{\rm NS-NS} = \bpm e_{\mu\tnu}, e, \tilde e \\[1mm]
        f_\mu, \tilde f_{\tilde\mu} \epm \oplus
        \bpm A_{\mu\Atilde\Btilde}, \Atilde_{\tilde\mu AB} \\[1mm]
        \varphi_{\Atilde\Btilde},\tilde\varphi_{AB} \epm \oplus
        \bpm \Phi_{AB\Ctilde\Dtilde} \\[1mm]
        \varnothing \epm\,,
    \end{equation}
    where pairs $AB$ and $\tilde A\tilde B$ of $\SU(4)$ indices are always taken to be antisymmetric.
    The first group contains the tensor field $e_{\mu\tilde\nu}$, two scalars $(e,\tilde e)$ and two auxiliary vectors $(f_\mu,\tilde f_{\tilde\mu})$. Once the doubled coordinates and Lorentz groups are identified, these fields describe the graviton, the $B$\-field and the dilaton. The second group in \eqref{DCField NSNS} features $6+6$ vectors $(A_{\mu\Atilde\Btilde},\Atilde_{\tilde\mu AB})$ associated with the $6+6$ gauge parameters of \eqref{DCLambda}, accompanied by $6+6$ auxiliary scalars $(\varphi_{\Atilde\Btilde},\tilde\varphi_{AB})$ that play a role analogous to the auxiliary scalar $\varphi$ in super Yang--Mills theory. Finally, $\Phi_{AB\Ctilde\Dtilde}$ represents $36$ matter scalars.
    % % %
    \item {\bf NS-R sector:} This sector houses all the fermions of the theory. It is convenient to divide them further into two groups:
    \begin{equation}
        \bbH_{\rm NS-R} = \bpm \psi_{\mu\Atilde}, \widebar\rho_{\Atilde}, \tilde\psi_{\tilde\mu A}, \tilde{\widebar\rho}_A \\[1mm]
        \varphi_{\Atilde},\tilde\varphi_A \epm \oplus
        \bpm \chi_{AB\Ctilde}, \tilde\chi_{\Atilde\Btilde C} \\[1mm] \varnothing\epm \,.
    \end{equation}
    The first group consists of $4+4$ spinor-vectors $(\psi_{\mu\Atilde},\tilde\psi_{\tilde\mu A})$, associated with the fermionic gauge parameters in \eqref{DCLambda}, together with $4+4$ spinors $(\widebar\rho_{\Atilde},\tilde{\widebar\rho}_A)$ and $4+4$ auxiliary spinors $(\varphi_{\Atilde},\tilde\varphi_A)$. Upon imposing the supergravity solution of the section constraint, they furnish $8$ spin\-3/2 gravitini and $8$ spin\-1/2 dilatini. The second group comprises $24+24$ matter spinors $(\chi_{AB\Ctilde}, \tilde\chi_{\Atilde\Btilde C})$. We note that all spinors listed above, with the exception of $(\widebar\rho_{\Atilde},\tilde{\widebar\rho}_A)$, are left-handed --- meaning, before identification of the two $\mathrm{Spin}(1,3)$ copies, left-handed in both spinor spaces --- whereas $(\widebar\rho_{\Atilde},\tilde{\widebar\rho}_A)$ are right-handed. For brevity, we omit the opposite-chirality counterparts obtained by complex conjugation.
    An analogous assignment of spinor representations under the doubled Lorentz group has been observed in the context of ${\cal N}=1$ double field theory \cite{Coimbra:2011nw,Hohm:2011nu,Jeon:2011sq}.
    % % %
    \item {\bf R-R sector:} The final sector of the theory is given by
    \begin{equation}
        \bbH_{\rm R-R}=\bpm F_{A\Btilde},F_A{}^{\Btilde} \\[1mm] \varnothing \epm \,,   
    \end{equation}
    describing $16+16$ bispinors. Since at this stage we are dealing with two independent copies of $\rm Spin(1,3)$, it is instructive to display the spinor index structure of these fields explicitly, together with that of their complex conjugates:
    \begin{equation}
        \big(F_{A\tilde B}\big)_{\alpha\tilde\beta}\;\stackrel{*}{\longrightarrow}\;\big(\widebar{F}^{A\tilde B}\big)_{\dot\alpha\dot{\tilde\beta}}\,, \qquad
        \big(F_{A}{}^{\tilde B}\big)_{\alpha\dot{\tilde\beta}} \;\stackrel{*}{\longrightarrow}\;\big(\widebar{F}^A{}_{\tilde B}\big)_{\dot\alpha{\tilde\beta}}\,.
    \end{equation}
    It is important to emphasise that, before the two spinor spaces are identified, these fields do not admit a rewriting in terms of the familiar Ramond--Ramond forms.
\end{itemize}

Having described the field content of the double copy, we now present the free field equations $\bbB_1(\bbH)=0$, which are gauge invariant under $\delta_{\bbLambda}\bbH=\bbB_1(\bbLambda)$. Keeping the organisation of the field content, we treat the three sectors separately, beginning with the NS-NS sector:
\begin{subequations}\label{DCEomNSNS}\begin{align}
    \Box e_{\mu\tnu} + \tilde\del_{\tilde\nu}f_\mu - \del_\mu\tilde f_{\tilde\nu} &= 0\,, & 
    & \\[1mm]
    \del_\mu\tilde e - \tilde\del^{\tilde\nu}e_{\mu\tilde\nu} - f_\mu &= 0\,, & 
    \tilde\del_{\tilde\nu}e + \del^\mu e_{\mu\tilde\nu} - \tilde f_{\tilde\nu} &= 0\,, \\[1mm]
    \Box e - \del^\mu f_\mu &= 0\,, & 
    \Box\tilde e - \tilde\del^{\tilde\mu}\tilde f_{\tilde\mu} &= 0\,, \\[1mm]
    \Box A_{\mu\Atilde\Btilde} - \del_\mu\varphi_{\Atilde\Btilde} &= 0\,, & 
    \Box\Atilde_{\tilde\mu AB} + \tilde\del_{\tilde\mu}\tilde\varphi_{AB} &= 0\,, \\[1mm]
    \del^\mu A_{\mu\Atilde\Btilde} - \varphi_{\Atilde\Btilde} &= 0\,, & 
    \tilde\del^{\tilde\mu}\Atilde_{\tilde\mu AB} + \tilde\varphi_{AB} &= 0\,, \\[1mm]
    \Box\Phi_{AB\Ctilde\Dtilde} &= 0\,. & &
\end{align}\end{subequations}
As anticipated, the vectors $f_\mu$ and $\tilde f_{\tilde\mu}$, together with the scalars $\varphi_{\Atilde\Btilde}$ and $\varphi_{\Atilde\Btilde}$, are auxiliary fields that can be removed using their algebraic equations of motion. The above equations are invariant under the gauge transformations
\begin{subequations}\label{DCgaugeNSNS}\begin{align}
    \delta e_{\mu\tnu} &= \del_\mu\tilde\Lambda_{\tilde\nu} - \tilde\del_{\tilde\nu}\Lambda_\mu\,,\ &
    & \\[1mm]
    \delta e &= \del^\mu\Lambda_\mu - \eta\,, &
    \delta\tilde e &= \tilde\del^{\tilde\mu}\tilde\Lambda_{\tilde\mu} - \eta\,, \\[1mm]
    \delta f_\mu &= \Box\Lambda_\mu - \del_\mu\eta\,, &
    \delta\tilde f_{\tilde\mu} &= \Box\tilde\Lambda_{\tilde\mu} - \tilde\del_{\tilde\mu}\eta\,, \\[1mm]
    \delta A_{\mu\Atilde\Btilde} &= \del_\mu\tilde\Lambda_{\Atilde\Btilde}\,, &
    \delta\Atilde_{\tilde\mu AB} &= - \tilde\del_{\tilde\mu}\Lambda_{AB}\,, \\[1mm]
    \delta\varphi_{\Atilde\Btilde} &= \Box\tilde\Lambda_{\Atilde\Btilde}\,, &
    \delta\tilde\varphi_{AB} &= \Box\Lambda_{AB}\,, \\[1mm]
    \delta\Phi_{AB\Ctilde\Dtilde} &= 0\,. & &
\end{align}\end{subequations}
The gauge symmetries parametrised by $(\Lambda_\mu,\tilde\Lambda_{\tilde\mu}, \eta)$ are reducible: parameters of the form $\Lambda^{\rm triv.}_\mu=\del_\mu\tau$, $\tilde\Lambda^{\rm triv.}_{\tilde\mu}=\tilde\del_{\tilde\mu}\tau$ and $\eta^{\rm triv.}=\Box\tau$ generate no transformation on the fields. Upon adopting the supergravity solution of the section constraint, this reducibility signals the presence of a two-form within $e_{\mu\tilde\nu}$. \vspace{8pt}

We now move to the NS-R sector, where the fermionic field equations read
\begin{subequations}\label{DCEomNSR}\begin{align}
    i\,\widebar\sigma\!\cdot\!\tilde\del\psi_{\mu\Atilde} - \del_\mu\bar\rho_{\Atilde} &= 0\,, &
    i\,\widebar\sigma\!\cdot\!\del\tilde\psi_{\tilde\mu A} - \tilde\del_{\tilde\mu}\tilde{\bar\rho}_A &= 0\,, \\[1mm]
    \del^\mu\psi_{\mu\Atilde} - \varphi_{\Atilde} &= 0\,, &
    \tilde\del^{\tilde\mu}\tilde\psi_{\tilde\mu A} - \tilde\varphi_A &= 0\,, \\[1mm]
    i\,\sigma\!\cdot\!\tilde\del\bar\rho_{\Atilde} + \varphi_{\Atilde} &= 0\,, &
    i\,\sigma\!\cdot\!\del\tilde{\bar\rho}_A + \tilde\varphi_A &= 0\,, \\[1mm]
    i\,\widebar\sigma\!\cdot\!\tilde\del\chi_{AB\Ctilde} &= 0\,, &
    i\,\widebar\sigma\!\cdot\!\del\tilde\chi_{\Atilde\Btilde C} &= 0\,.
\end{align}\end{subequations}
To clarify the notation, we place no tilde on the second copy of the sigma matrices and instead distinguish the two copies by the vector index they carry, e.g. $\sigma^\mu$ and $\sigma^{\tilde\mu}$.
As with the super Yang--Mills fermions, these equations are accompanied by dependent ones, which we refrain from writing explicitly. They arise from acting on \eqref{DCEomNSR} with the massless Dirac operator, in accordance with the infinite tower of trivial Noether identities encoded in $\cX_{\rm SDFT}$. The fermionic gauge symmetries take the form
\begin{subequations}\label{DCgaugeNSR}\begin{align}
    \delta\psi_{\mu\Atilde} &= \del_\mu\varepsilon_{\Atilde}\,, &
    \delta\tilde\psi_{\tilde\mu A} &= \tilde\del_{\tilde\mu}\tilde\varepsilon_A\,, \\[1mm]
    \delta\bar\rho_{\Atilde} &= i\,\widebar\sigma\!\cdot\!\tilde\del\,\varepsilon_{\Atilde}\,, &
    \delta\tilde{\bar\rho}_A &= i\,\widebar\sigma\!\cdot\!\del\,\tilde\varepsilon_A\,, \\[1mm]
    \delta\varphi_{\Atilde} &= \Box\,\varepsilon_{\Atilde}\,, &
    \delta\tilde\varphi_A &= \Box\,\tilde\varepsilon_A\,, \\[1mm]
    \delta\chi_{AB\tilde C} &=0\,, &
    \delta\tilde\chi_{\tilde A\tilde B C} &=0\,,
\end{align}\end{subequations}
which exhibit the expected transformation behaviour for the spin\-3/2 fermions. \vspace{8pt}

Finally, the Ramond--Ramond bispinors are gauge invariant and satisfy the massless Dirac equation with respect to both spinor indices:
\begin{subequations}\label{DCEomRR}\begin{align}
    i\,\widebar\sigma\!\cdot\!\del F_{A\tilde B} &= i\,\widebar\sigma\!\cdot\!\tilde\del F_{A\tilde B}=0\,, \\[1mm]
    i\,\widebar\sigma\!\cdot\!\del F_{A}{}^{\tilde B} &=i \,\sigma\!\cdot\!\tilde\del F_{A}{}^{\tilde B}=0\,.
\end{align}\end{subequations}

%%%%%%%%%%%%%%%%%%%%%%%%%%%%%%%%%
%%%%%%%%%%%%%%%%%%%%%%%%%%%%%%%%
%%%%%%%%%%%%%%%%%%%%%%%%%%%%%%%%%%
\subsection{Double copy of global supersymmetry}
\label{Subsec:DC_Global_SUSY}

\subsubsection*{General construction: Global supersymmetry}

In subSection \ref{Subsec:4D_SYM_Global_Susy} we formulated the global $\cN=4$ supersymmetry of super Yang--Mills theory as an action on the kinematic algebra $\cK$ via the multilinear maps $\rho_n(\epsilon)$. In particular, we established that the linear map $\rho_1(\epsilon)$ can be defined so as to commute with the $b$ operator. For later convenience, we collect the key properties of the maps $\rho_n(\epsilon)$ here:
\begin{subequations}\label{Recaprhon}\begin{align}
    [m_1,\rho_1(\epsilon)] &=0\,, \label{Recaprhon1}\\[1mm]
    [b,\rho_1(\epsilon)] &=0\,, \label{Recaprhon2}\\[1mm]
    [m_1,\rho_2(\epsilon)] &=[\rho_1(\epsilon),m_2]\,, \label{Recaprhon3}
\end{align}\end{subequations}
where, as before, the graded commutator between a linear operator and a bilinear product measures the failure of the operator to act as a derivation of the product. \vspace{8pt}

Given this algebraic structure on $\cK$, the natural question is how supersymmetry is realised on the double copy. To address this, it is useful to introduce a doubled global supersymmetry parameter
\begin{equation}\label{Globalepsilon8}
    \epsilon_I \defeq (\epsilon_A, \tilde\epsilon_{\tilde A}), \quad I=1,\dots,8 \,,
\end{equation}
along with its right-handed counterpart $\bar\epsilon^I$.
In analogy with the differential $\bbB_1$, we define on the double-copy theory the linear supersymmetry map
\begin{equation}\label{DCSigma1}
    \bbSigma_1(\epsilon) \defeq \rho_1(\epsilon)\otimes\tilde{\1} + \1\otimes\tilde{\rho}_1(\tilde\epsilon)\,,
\end{equation}
where the argument on the left-hand side is the doubled parameter $\epsilon_I$ defined in (\ref{Globalepsilon8}). From this definition and \eqref{Def:DC_B1} one readily verifies that $\bbB_1$ commutes with $\bbSigma_1(\epsilon)$, i.e.
\begin{equation}
    \bbB_1\circ\bbSigma_1(\epsilon) = \bbSigma_1(\epsilon)\circ\bbB_1\,,\quad{\rm or}\quad [\bbB_1,\bbSigma_1(\epsilon)]=0\,.
    \label{Prop:SUGRA_GlobalSUSY1}
\end{equation}
Indeed, using \eqref{Recaprhon1} together with $|\rho_1(\epsilon)|=0$, we find
\begin{equation}\begin{split}
\bbSigma_1(\epsilon)\bbB_1 &= \big(\rho_1(\epsilon)\otimes\tilde\1 + \1\otimes\tilde\rho_1(\tilde\epsilon)\big)(m_1\otimes\tilde\1 + \1\otimes\tilde m_1) \\
&= \rho_1(\epsilon)\,m_1\otimes\tilde{\1} + m_1\otimes\tilde\rho_1(\tilde\epsilon) + \rho_1(\epsilon)\otimes\tilde m_1 + \1\otimes\tilde\rho_1(\tilde\epsilon)\,\tilde m_1 \\
&= m_1\rho_1(\epsilon)\otimes\tilde{\1} + m_1\otimes\tilde\rho_1(\tilde\epsilon) + \rho_1(\epsilon)\otimes\tilde m_1 + \1\otimes\tilde m_1\tilde\rho_1(\tilde\epsilon) \\
&=(m_1\otimes\tilde\1 + \1\otimes\tilde m_1)\big(\rho_1(\epsilon)\otimes\tilde\1 + \1\otimes\tilde\rho_1(\tilde\epsilon)\big)\\
&= \bbB_1\bbSigma_1(\epsilon) \,,
\end{split}\end{equation}
which is \eqref{Prop:SUGRA_GlobalSUSY1}.
Since $[b,\rho_1(\epsilon)]=0$, in a similar fashion one shows that
\begin{equation}\label{bminusSigma}
[b^-,\bbSigma_1(\epsilon)]=0\,,    
\end{equation}
which guarantees that supersymmetry preserves the $b^-$ constraint and is therefore well defined on $\cX_{\rm SDFT}$. Together with \eqref{Prop:SUGRA_GlobalSUSY1}, this implies that the linearised double copy is supersymmetric, in the sense that the free field equations $\bbB_1(\bbH)=0$ are covariant under the transformations $\delta_\epsilon\bbH=\bbSigma_1(\epsilon\,|\,\bbH)$. \vspace{8pt}

In the perturbative framework, the full supersymmetry transformation is developed as a power series in the field $\bbH$,
\begin{equation}
\delta_\epsilon\bbH=\bbSigma_1(\epsilon\,|\,\bbH)+\frac12\,\bbSigma_2(\epsilon\,|\,\bbH,\bbH)+\cdots    \,,
\end{equation}
thereby defining the $n$\-linear maps $\bbSigma_n(\epsilon\,|\,\bbH,\ldots,\bbH)$. Following the same logic as in the super Yang--Mills case \eqref{Prop:SYM_GlobalSUSY2}, covariance of the theory at the next order demands a map $\bbSigma_2(\epsilon)$ satisfying
\begin{equation}\label{Prop:SUGRA_GlobalSUSY2}
[\bbB_1,\bbSigma_2(\epsilon)]=[\bbSigma_1(\epsilon),\bbB_2] \,.   
\end{equation}
Such a map can be constructed explicitly by drawing on \eqref{Recaprhon}, \eqref{bminusSigma} and the $\Cinf$ relation $[m_1,m_2]=0$, which expresses the fact that $m_1$ acts as a derivation of the product $m_2$. Starting from the double-copy two-bracket
\begin{equation}
    \bbB_2= -\tfrac12\, b^-\big(m_2\otimes\tilde m_2\big)\,,
\end{equation}
we evaluate the required commutator:
\begin{equation}\begin{split}
    [\bbSigma_1(\epsilon),\bbB_2]&=-\tfrac12\,b^-\,[\bbSigma_1(\epsilon),m_2\otimes\tilde m_2]\\
    &=-\tfrac12\,b^-\Big\{[\rho_1(\epsilon),m_2]\otimes\tilde m_2+m_2\otimes[\tilde\rho_1(\tilde\epsilon),\tilde m_2]\Big\}\\
    &=-\tfrac12\,b^-\Big\{[m_1,\rho_2(\epsilon)]\otimes\tilde m_2+m_2\otimes[\tilde m_1,\tilde\rho_2(\tilde\epsilon)]\Big\}\\
    &=-\tfrac12\,b^-\Big\{\big[m_1\otimes\tilde\1,\rho_2(\epsilon)\otimes\tilde m_2\big]+\big[\1\otimes\tilde m_1,m_2\otimes\tilde\rho_2(\tilde\epsilon)\big]\Big\}\\
    &=-\tfrac12\,b^-\Big\{\big[\bbB_1,\rho_2(\epsilon)\otimes\tilde m_2+m_2\otimes\tilde\rho_2(\tilde\epsilon)\big]\Big\}\,.
\end{split}\end{equation}
In reaching the last line, we employed $[m_1,m_2]=0$ together with its tilde counterpart to reconstruct $\bbB_1$ by inserting the missing summands $\1\otimes\tilde m_1$ and $m_1\otimes\tilde\1$. Since $\bbB_1$ commutes with $b^-$, a total commutator can be factored out, establishing \eqref{Prop:SUGRA_GlobalSUSY2} with $\bbSigma_2(\epsilon)$ given by the double-copy prescription
\begin{equation}
    \bbSigma_2(\epsilon) \defeq \tfrac12\,b^-\big( \rho_2(\epsilon)\otimes\tilde m_2+m_2\otimes\tilde\rho_2(\tilde\epsilon)\big)\,.    
\end{equation}
This result automatically ensures $b^-\bbSigma_2(\epsilon)=0$, which is required for the $b^-$ constraint to be preserved by supersymmetry at this order. \vspace{8pt}

Within this perturbative scheme, the above construction demonstrates how the double copy naturally acquires a doubled global symmetry parametrised by eight spinor parameters $\epsilon_I=(\epsilon_A,\tilde\epsilon_{\tilde A})$. By itself, this does not yet guarantee that the $\cN=8$ supersymmetry algebra is obeyed. In the next section, however, we will confirm the presence of $\cN=8$ supersymmetry both by establishing contact with the standard formulation of $\cN=8$ supergravity and by showing that the double-copy fields assemble into multiplets of the R\-symmetry group $\SU(8)$.

\subsubsection*{Explicit Example: The Free Theory}

To conclude the discussion started in the previous subsection, we now turn back to the illustration of the free theory and provide the global supersymmetry transformations for each field of the SDFT, sector by sector. \vspace{8pt}

As anticipated, the super DFT obtained from the double-copy construction is invariant under global $\cN=8$ supersymmetry. The action of the global supersymmetry on the NS-NS sector is given by
\begin{subequations}\label{DC_SUSY_transf_NS-NS}\begin{align}
    \delta_\epsilon e_{\mu\tnu} &= \epsilon_A\sigma_\mu\tilde{\widebar\psi}_\tnu{}^A + \tilde\epsilon_\Atilde\sigma_\tnu\widebar\psi_\mu{}^\Atilde \,, &
    & \\[1mm]
    \delta_\epsilon e &= -i\, \epsilon_A\tilde\rho^A \,, &
    \delta_\epsilon \tilde e &= -i\, \tilde\epsilon_\Atilde\rho^\Atilde \,,\\[1mm]
    \delta_\epsilon f_\mu &= \epsilon_A\sigma_\mu\tilde{\widebar\varphi}^A \,, &
    \delta_\epsilon \tilde f_{\tilde\mu} &= \tilde\epsilon_\Atilde\sigma_\tmu\widebar\varphi^\Atilde \,,\\[1mm]
    \delta_\epsilon A_{\mu\Atilde\Btilde} &= 2i\, \tilde\epsilon_{[\Atilde}\psi_{\mu\Btilde]} \,, &
    \delta_\epsilon \Atilde_{\tilde\mu AB} &= 2i\, \epsilon_{[A}\tilde\psi_{\tmu B]} \,,\\[1mm]
    \delta_\epsilon \varphi_{\Atilde\Btilde} &= 2i\, \tilde\epsilon_{[\Atilde}\varphi_{\Btilde]} \,, &
    \delta_\epsilon \tilde\varphi_{AB} &= 2i\, \epsilon_{[A}\tilde\varphi_{B]} \,,\\[1mm]
    \delta_\epsilon \Phi_{AB\Ctilde\Dtilde} &= 2i\, \epsilon_{[A}\chi_{B]\Ctilde\Dtilde} + 2i\, \epsilon_{[\Atilde}\chi_{\Btilde]CD} \,.
\end{align}\end{subequations}
For the NS-R sector one finds
\begin{subequations}\begin{align}
    \delta_\epsilon \psi_{\mu\Atilde} &= 2\, \tilde\epsilon_\Atilde\sigma^{\tnu\trho}\tilde\del_\tnu e_{\trho\mu} + \epsilon_B\sigma_\mu F^B{}_\Atilde \,, &
    \delta_\epsilon \tilde\psi_{\tilde\mu A} &=  2\, \epsilon_A\sigma^{\nu\rho}\del_\nu e_{\rho\tmu} + \tilde\epsilon_\Btilde\sigma_\tmu F_A{}^\Btilde \,, \\[1mm]
    \delta_\epsilon \widebar\psi_\mu{}^\Atilde &= 2\, \tilde\epsilon_\Btilde\sigma^\tnu\tilde\del_\tnu A_\mu{}^{\Atilde\Btilde} + \epsilon_B\sigma_\mu F^{\Atilde B} \,, &
    \delta_\epsilon \tilde{\widebar\psi}_\tmu{}^A &= 2\, \epsilon_B\sigma^\nu\del_\nu \Atilde_\tmu{}^{AB} + \tilde\epsilon_\Btilde\sigma_\tmu F^{A\Btilde} \,, \\[1mm]
    \delta_\epsilon \bar\rho_{\Atilde} &= \tilde\epsilon_\Atilde\sigma^\tmu\tilde\del_\tmu\tilde e - \tilde\epsilon_\Atilde \sigma^\tmu \tilde f_\tmu \,, &
    \delta_\epsilon \tilde{\bar\rho}_A &= \epsilon_A\sigma^\mu\del_\mu e - \epsilon_A \sigma^\mu f_\mu \,, \\[1mm]
    \delta_\epsilon \rho^{\Atilde} &= 2i\, \varphi^{\Atilde\Btilde}\tilde\epsilon_\Btilde \,, &
    \delta_\epsilon \tilde{\rho}^A &= 2i\, \tilde\varphi^{AB}\epsilon_B \,, \\[1mm]
    \delta_\epsilon \varphi_{\Atilde} &= 2\, \tilde\epsilon_\Atilde\sigma^{\tmu\tnu}\del_\tmu\tilde f_\tnu \,, &
    \delta_\epsilon \tilde\varphi_A &= 2\, \epsilon_A\sigma^{\mu\nu}\del_\mu f_\nu \,, \\[1mm]
    \delta_\epsilon \widebar\varphi^{\Atilde} &= 2\, \tilde\epsilon_\Btilde\sigma^\tmu\tilde\del_\mu\varphi^{\Atilde\Btilde} \,, &
    \delta_\epsilon \tilde{\widebar\varphi}^A &= 2\, \epsilon_B\sigma^\mu\del_\mu\tilde\varphi^{AB} \,, \\[1mm]
    \delta_\epsilon \chi_{AB\tilde C}&= 2i\, \epsilon_{[A}F_{B]\Ctilde} \,, &
    \delta_\epsilon \tilde\chi_{\tilde A\tilde B C} &= 2i\, \tilde\epsilon_{[\Atilde}F_{\Btilde]C} \,, \\[1mm]
    \delta_\epsilon \chi^{A\Btilde\tilde C} &= 2\, \epsilon_{D}\sigma^\mu\del_\mu\Phi^{AD\Btilde\Ctilde} \,, &
    \delta_\epsilon \chi^{AB\tilde C} &= 2\, \tilde\epsilon_\Dtilde\sigma^\tmu\tilde\del_\tmu\Phi^{AB\Ctilde\Dtilde} \,, \\[1mm]
    \delta_\epsilon \chi^{\Atilde\Btilde}{}_C &= 2\, \epsilon_C\sigma^{\mu\nu}\del_\mu A_\nu{}^{\Atilde\Btilde} \,, &
    \delta_\epsilon \chi^{AB}{}_\Ctilde &= 2\, \tilde\epsilon_\Ctilde\sigma^{\tmu\tnu}\del_\tmu \Atilde_\tnu{}^{AB} \,, \\[1mm]
    \delta_\epsilon \chi_{AB}{}^\Ctilde &= 2i\, \epsilon_{[A}F_{B]}{}^{\Ctilde} \,, &
    \delta_\epsilon \chi_{\Atilde\Btilde}{}^C &= 2i\, \tilde\epsilon_{[\Atilde}F_{\Btilde]}{}^C \,.
\end{align}\end{subequations}
Finally, the R-R sector transforms under the global supersymmetry as
\begin{subequations}\label{DC_SUSY_transf_R-R}\begin{align}
    \delta_\epsilon F_{A\Btilde} &= 2\, \epsilon_A\sigma^{\mu\nu}\del_\mu\psi_{\nu\Btilde} + 2\, \tilde\epsilon_\Btilde\sigma^{\tmu\tnu}\del_\tmu\tilde\psi_{\tnu A} \,,\\[1mm]
    \delta_\epsilon F^{A\Btilde} &= 0 \,,\\[1mm]
    \delta_\epsilon F_A{}^\Btilde &= 2\, \epsilon_A\sigma^{\mu\nu}\del_\mu\widebar\psi_\nu{}^\Btilde + \epsilon^{\Btilde\Ctilde\tilde L\tilde M}\tilde\epsilon_\Ctilde\sigma^\tmu\del_\tmu\chi_{A\tilde L\tilde M} \,,\\[1mm]
    \delta_\epsilon F^A{}_\Btilde &= 2\, \tilde\epsilon_\Btilde\sigma^{\tmu\tnu}\del_\tmu\tilde{\widebar\psi}_\tnu{}^A + \epsilon^{ACLM}\epsilon_C\sigma^\mu\del_\mu\chi_{LM\Btilde} \,.
\end{align}\end{subequations}
Notice that the field strengths residing in the R-R sector are mapped into new field strengths under supersymmetry, a feature that is manifest from the structure of the above variations.
The global transformations generated by the conjugate parameters $\bar\epsilon^A$ and $\tilde{\bar\epsilon}^\Atilde$ are understood to be added to those listed. \vspace{8pt}

In the next section we shall adopt the supergravity solution of the section constraint and establish contact with the standard formulation of $\cN=8$ supergravity at the linearised level.

%%%%%%%%%%%%%%%%%%%%%%%%%%%%%%%%%%
%%%%%%%%%%%%%%%%%%%%%%%%%%%%%%%%
%% BEGIN SECTION 3 %%%%%%%%%%%%%%%
%%%%%%%%%%%%%%%%%%%%%%%%%%%%%%%%
%%%%%%%%%%%%%%%%%%%%%%%%%%%%%%%%%%
\section{Deriving $\cN=8$ Supergravity}
\label{Sec:N=8_SUGRA_as_DC}

In this section, we first establish that the field content produced by the double copy coincides with that of $\cN=8$ supergravity, provided an explicit solution to the section constraint is adopted. With this choice, we then show that the double copy free field equations \eqref{DCEomNSNS}, \eqref{DCEomNSR} and \eqref{DCEomRR} are equivalent to the conventional supergravity equations. We conclude by illustrating how the fields organise into representations of \SU(8), the R\-symmetry group of $\cN=8$ supergravity.

%%%%%%%%%%%%%%%%%%%%%%%%%%%%%%%%%
%%%%%%%%%%%%%%%%%%%%%%%%%%%%%%%%
%%%%%%%%%%%%%%%%%%%%%%%%%%%%%%%%%%
\subsection{Spectrum of $\cN=8$ Supergravity}
\label{Subsec:Lin_N=8_SUGRA}
Let us start by testing the spectrum derived in the previous section. The section constraint is first solved by equating the coordinates $\tilde x^\tmu\equiv x^\mu$ and the Lorentz groups $\widetilde{\mathrm{Spin}}(1,3)\equiv\mathrm{Spin}(1,3)$. Concretely, this entails the identifications $\tilde\del_{\tilde\mu}\equiv\del_\mu$ for derivatives, $\tilde\mu\equiv\mu$, $\tilde\alpha\equiv\alpha$ and $\dot{\tilde\alpha}\equiv\dot{\alpha}$ for vector and spinor indices, together with $\eta_{\tilde\mu\tilde\nu}\equiv\eta_{\mu\nu}$ and $\sigma^{\tilde\mu}\equiv\sigma^\mu$ for the two copies of the Minkowski metric and sigma matrices. For the purpose of analysing the spectrum, in what follows we shall also assume that every auxiliary field has been eliminated through its own equation of motion.

\subsubsection*{NS-NS Sector}
We begin with the tensor $e_{\mu\nu}$, which can now be decomposed into its symmetric and antisymmetric parts
\begin{equation}\label{graviton defined}
e_{\mu\nu} = h_{\mu\nu} + B_{\mu\nu}\,,\quad h_{\mu\nu}\defeq e_{(\mu\nu)}\,,\quad B_{\mu\nu}
\defeq e_{[\mu\nu]}\,,
\end{equation}
where $h_{\mu\nu}$ is the metric fluctuation and $B_{\mu\nu}$ is the antisymmetric rank\-2 tensor, i.e. the $B$\-field. 
The vector gauge parameters can likewise be redefined as
\begin{equation}
\xi_\mu\defeq \tfrac12\,(\tilde\Lambda_\mu-\Lambda_\mu)\,,\quad\zeta_\mu\defeq \tfrac12\,(\tilde\Lambda_\mu+\Lambda_\mu) \,.   
\end{equation}
The gauge transformations of $h_{\mu\nu}$ and $B_{\mu\nu}$ are then the standard ones for a massless spin-two field and a two-form gauge potential:
\begin{equation}
\delta h_{\mu\nu}=\del_\mu\xi_\nu+\del_\nu\xi_\mu\,,\quad \delta B_{\mu\nu}=\del_\mu\zeta_\nu-\del_\nu\zeta_\mu\,,  
\end{equation}
confirming that $\xi_\mu$ is the linearised diffeomorphism parameter. This also accounts for the reducibility mentioned previously, since the two-form admits trivial parameters $\zeta_\mu^{\rm triv.}=\del_\mu\tau$.
In four dimensions, a two-form potential carries a single propagating degree of freedom and can be dualised on shell to a pseudo-scalar $a$ via the relation
\begin{equation}
    \del^\mu a = \frac{1}{3!}\epsilon^{\mu\nu\rho\sigma}\del_\nu B_{\rho\sigma}\,.
\end{equation}
Besides the tensor $e_{\mu\nu}$ and the auxiliary fields $f_\mu$ and $\tilde f_\mu$, the DFT subsector contains the two scalars $e$ and $\tilde e$. These can be combined to define a gauge invariant dilaton
\begin{equation}\label{dilaton defined}
\phi\defeq \tfrac12\,(\tilde e-e-h^\mu{}_\mu)\,,\quad\delta\phi=0\,,
\end{equation}
while the remaining combination is pure gauge: $\delta(\tilde e+e)=2\,\del^\mu\zeta_\mu-2\,\eta$.
As we shall see later, this combination does not appear in the equations of motion and can be gauged away by a St\"uckelberg transformation with parameter $\eta$. Notice that the gauge invariant dilaton \eqref{dilaton defined} can only be defined after solving the section constraint, as there is no way of taking the trace of $e_{\mu\tilde\nu}$ without breaking the doubled Lorentz symmetry. \vspace{8pt}

The NS-NS sector also contains the vector fields $A_{\mu AB}$ and $A_{\mu\Atilde\Btilde}$ with their standard gauge symmetry, together with the gauge invariant scalars $\Phi_{AB\Ctilde\Dtilde}$.
Altogether, this portion of the spectrum comprises one graviton $h_{\mu\nu}$, 12 vectors $A_{\mu AB}\,, A_{\mu \tilde A\tilde B}$ and 38 scalars: the 36 $\Phi_{AB\tilde C\tilde D}$ plus the dilaton $\phi$ and the axion $a$ arising from the $B$\-field.
Let us stress that this counting is for real fields. However, the reality conditions of the vectors and $\Phi_{AB\Ctilde\Dtilde}$ scalars are not straightforward and will be discussed in detail at the end of the section.

\subsubsection*{NS-R Sector}
% % % Dilatini
Prior to solving the section constraint, the vector-spinors cannot be interpreted as spin\-3/2 fermions, since their vector and spinor indices are associated with two distinct copies of the Lorentz group, as in $\psi_{\mu\tilde\alpha\,\tilde A}$. Once the two Lorentz groups are identified, $\psi_{\mu A}$ and $\psi_{\mu \tilde A}$ become genuine spin\-3/2 fermions, which are to be regarded as the eight gravitini of the supergravity theory. With the $\sigma$\-trace now available, one may define eight gauge-invariant spin\-1/2 dilatini through
\begin{equation}\label{Eq:Dilatino}    
\bar\lambda_A = \bar\rho_A -i\,\widebar\sigma^\mu\psi_{\mu A}\,,\quad
\bar\lambda_\Atilde = \bar\rho_\Atilde -i\,\widebar\sigma^\mu\psi_{\mu\Atilde}\,,
\end{equation}
together with their left-handed complex conjugates. The remaining 48 fermions $\chi_{A\tilde B\tilde C}$ and $\chi_{\tilde ABC}$ are already gauge invariant and, together with the left-handed dilatini $\lambda^A$, $\lambda^{\tilde A}$, yield a total of 56 Weyl spinors.

\subsubsection*{R-R Sector}
As we have seen in the previous section, the Ramond--Ramond sector comprises gauge-invariant bispinors which, upon identifying the Lorentz groups, exhibit the following spinor structure:
\begin{equation}
\big(F_{A\tilde B}\big)_{\alpha\beta}\,,\quad \big(F_A{}^{\tilde B}\big)_{\alpha\dot\beta}\,,    
\end{equation}
together with their complex conjugates $\bar F^{A\tilde B}$ and $\bar F^A{}_{\tilde B}$. Employing the Fierz identities
\begin{equation}\label{Eq:FierzI}
\xi_\alpha\widebar\zeta_{\dot\alpha} = \tfrac12\,\sigma^{\mu}_{\alpha\dot\alpha}\,(\xi\sigma_\mu\widebar\zeta)\,,\quad \xi_\alpha\zeta_\beta = \tfrac12\epsilon_{\alpha\beta}(\xi\zeta) + \tfrac12 \sigma^{\mu\nu}_{\alpha\beta} (\xi\sigma_{\mu\nu}\zeta)   \,, 
\end{equation}
one may decompose the bispinors into a collection of complex scalars $M_{A\tilde B}$, vectors $P_{\mu A}{}^{\tilde B}$ and self-dual two-forms $F^+\!\!\!\!\!{}_{\mu\nu A\tilde B}$ as 
\begin{equation}\label{RRFierzed}
F_A{}^{\tilde B}=\sigma^\mu P_{\mu A}{}^{\tilde B}\,, \quad F_{A\tilde B}=\epsilon\,M_{A\tilde B}+\tfrac12\,\sigma^{\mu\nu}F^+\!\!\!\!\!{}_{\mu\nu A\tilde B}  \,. 
\end{equation}
Analogously, the conjugate bispinors $\bar F^{A\tilde B}$ and $\bar F^A{}_{\tilde B}$ can be expanded in terms of the complex conjugate fields $\widebar M^{A\tilde B}$, $\widebar P_\mu^A{}_{\tilde B}$ and anti-self-dual two-forms $\bar F_{\mu\nu}^{-\,A\tilde B}$. All of these fields are gauge invariant and obey first-order equations of motion. The $P_{\mu A}{}^{\tilde B}$ are thus regarded as field strengths for 16 complex scalars $\Phi_A{}^{\tilde B}$. Likewise, the two-forms serve as field strengths for 16 self-dual vectors $A^+\!\!\!{}_{\mu A\tilde B}$, whose complex conjugates are anti-self-dual $\bar A_{\mu}^{-\,A\tilde B}$. Finally, the scalars $M_{A\tilde B}$ are topological and carry no local degrees of freedom.
The reality conditions of all these fields will be discussed in detail at the end of this section.

\subsubsection*{Complete Physical Spectrum}

To summarise, once the reality conditions are properly taken into account, the complete space of physical fields consists of:
\begin{enumerate}
 \item[$\bullet$] \textbf{1 graviton:} $h_{\mu\nu}$ ($\times 1$);  
  \item[$\bullet$] \textbf{8 gravitini:} $\psi_{\mu A}$ ($\times 4$), $\psi_{\mu \Atilde}$ ($\times 4$);
\item[$\bullet$] \textbf{28 vectors:} $A_{\mu AB}$ ($\times 6$), $A_{\mu \Atilde\Btilde}$ ($\times 6$), $(A^+\!\!\!{}_{\mu A\tilde B},\bar A_{\mu}^{-\,A\tilde B})$ ($\times 16$);
  \item[$\bullet$] \textbf{56 Weyl spinors:} $\chi_{AB\Ctilde}$ ($\times 24$), $\chi_{\Atilde\Btilde C}$ ($\times 24$), $\lambda^A$ ($\times 4$), $\lambda^{\tilde A}$ ($\times 4$);   
    \item[$\bullet$] \textbf{70 real scalars:} $a$ ($\times 1$), $\phi$ ($\times 1$), $\Phi_{AB\Ctilde\Dtilde}$ ($\times 36$), $\Phi_A{}^{\Btilde}$ ($\times 16$ complex).
\end{enumerate}
This field content coincides with the off-shell spectrum of $\cN=8$ supergravity. In what follows we shall provide further evidence that the double copy constructed here constitutes a double field theory formulation of the standard $\cN=8$ theory.

\subsection{Field equations in the supergravity basis}
\label{Subsec:FieldEq_Sugra_Basis}

In order to demonstrate that the free dynamics of the double copy coincides with that of standard supergravity, we now examine the field equations given in Section \ref{Subsec:4D_DC_Chain_Cmplx} using the field basis introduced above.
Our analysis will concentrate on the gravitational, spin\-3/2 and Ramond--Ramond sectors, as these obey unconventional field equations. As previously stated, we shall assume throughout that all auxiliary fields have been eliminated via their equations of motion.

\subsubsection*{NS-NS Sector}

Within the NS-NS sector, the equations \eqref{DCEomNSNS} for the vector and scalar fields are already cast in the conventional Maxwell and massless Klein--Gordon form:
\begin{equation}
    \del^\mu F_{\mu\nu AB}=\del^\mu F_{\mu\nu \tilde A\tilde B}=0\,,\quad\Box\Phi_{AB\tilde C\tilde D} =0\,,   
\end{equation}
expressed through the Abelian field strengths of $A_{\mu AB}$ and $A_{\mu \tilde A\tilde B}$. Employing the definitions \eqref{graviton defined} and \eqref{dilaton defined} for the graviton, $B$\-field and dilaton, the corresponding equations contained in \eqref{DCEomNSNS} become
\begin{subequations}\label{gravEom1}\begin{align}
    \Box h_{\mu\nu}-2\,\del_{(\mu}\del^\rho h_{\nu)\rho}+\del_\mu\del_\nu h+2\,\del_\mu\del_\nu\phi&=0\,,\\[1mm]
    2\,\Box\phi+\Box h-\del^\mu\del^\nu h_{\mu\nu}&=0\,,\\[1mm]
    \Box B_{\mu\nu}+2\,\del_{[\mu}\del^\rho B_{\nu]\rho}&=0\,,
\end{align}\end{subequations}
where $h\defeq h^\mu{}_\mu$ denotes the trace of the graviton fluctuation. As anticipated, only the gauge-invariant combination of the scalars $e$ and $\tilde e$ enters the field equations. \vspace{8pt}

The $B$\-field is already decoupled and its equation of motion assumes the standard form
\begin{equation}
\del^\rho H_{\rho\mu\nu}=0\,,\quad H_{\mu\nu\rho}\defeq 3\,\del_{[\mu}B_{\nu\rho]}\,,    
\end{equation}
in terms of the gauge-invariant curvature $H_{\mu\nu\rho}$. In four dimensions, this can be dualised on-shell to a scalar field satisfying the massless Klein--Gordon equation via
\begin{equation}
\frac{1}{3!}\,\epsilon_{\mu\nu\rho\sigma}\,H^{\nu\rho\sigma}=\del_\mu a\,,\quad\Box a=0\,.  
\end{equation}
The coupled graviton-dilaton system in \eqref{gravEom1} is equivalent to
\begin{equation}\label{gravEom2}
\Box h_{\mu\nu}-2\,\del_{(\mu}\del^\rho h_{\nu)\rho}+\del_\mu\del_\nu h+2\,\del_\mu\del_\nu\phi=0\,,\quad
\Box\phi=0\,,     
\end{equation}
as can be appreciated by combining the trace of the spin-two equation with the scalar one.
This form of the field equations, featuring a linear mixing of the dilaton with the graviton, indicates that the spin-two field $h_{\mu\nu}$ is what is known as the string-frame graviton. To decouple the spin-two field from the scalar we perform a linearised Weyl rescaling, defining the Einstein-frame graviton as
\begin{equation}
h_{\mu\nu}^{\rm E}\defeq h_{\mu\nu}+\eta_{\mu\nu}\,\phi\,. 
\end{equation}
The field equations are now fully decoupled and take the form
\begin{equation}
\Box h^{\rm E}_{\mu\nu}-2\,\del_{(\mu}\del^\rho h^{\rm E}_{\nu)\rho}+\del_\mu\del_\nu h^{\rm E}=0\,,\quad
\Box\phi=0\,,     
\quad\Box a=0\,.    
\end{equation}
The spin-two equation is the standard one originating from the Fierz--Pauli Lagrangian and is proportional to the linearised Ricci tensor $R^{\rm lin}_{\mu\nu}$ for the metric $g_{\mu\nu}=\eta_{\mu\nu}+h_{\mu\nu}^{\rm E}$.

\subsubsection*{NS-R Sector}

The matter fermions $\chi_{A\tilde B\tilde C}$ and $\chi_{\tilde A BC}$ are gauge invariant and satisfy the standard massless Dirac equation. We therefore concentrate on the spin\-3/2 subsector of \eqref{DCEomNSR}. After solving for the auxiliary spinors and introducing the gauge-invariant dilatini \eqref{Eq:Dilatino}, the equations of motion become
\begin{subequations}\label{sugraEom1}\begin{align}
    i\,\widebar\sigma^\mu(\del_\mu\psi_{\nu A}-\del_\nu\psi_{\mu A})-\del_\nu\bar\lambda_A&=0\,,\\[1mm]
    \del^\mu\psi_{\mu A}-\sigma^\mu\widebar\sigma^\nu\del_\mu\psi_{\nu A}+i\,\sigma^\mu\del_\mu\bar\lambda_A&=0\,,
\end{align}\end{subequations}
along with an identical set of equations for $\psi_{\mu\tilde A}$ and $\bar\lambda_{\tilde A}$. Making use of the identity 
\begin{equation}\label{sigmasigmabar}
    \sigma^\mu\widebar\sigma^\nu = \eta^{\mu\nu}-2i\,\sigma^{\mu\nu} \,, 
\end{equation}
the equations \eqref{sugraEom1} may be recast in terms of the gauge-invariant fermionic field strength $\Psi_{\mu\nu A}\defeq \del_\mu\psi_{\nu A}-\del_\nu\psi_{\mu A}$ and simplify to
\begin{equation}\label{sugraEom2}
i\,\widebar\sigma^\mu\Psi_{\mu\nu A}-\del_\nu\bar\lambda_A=0\,,\quad
i\,\sigma^{\mu\nu}\Psi_{\mu\nu A}+i\,\sigma^\mu\del_\mu\bar\lambda_A=0\,.
\end{equation}

Much as in the spin-two sector, combining the $\sigma$\-trace of the first equation above with the second reveals that \eqref{sugraEom2} is equivalent to
\begin{equation}\label{sugraEom3}
i\,\widebar\sigma^\mu\Psi_{\mu\nu A}-\del_\nu\bar\lambda_A=0\,,\quad
i\,\sigma^\mu\del_\mu\bar\lambda_A=0\,,
\end{equation}
whilst $\sigma^{\mu\nu}\Psi_{\mu\nu A}=0$ follows from taking the $\sigma$\-trace of the spin\-3/2 equation.
The dilatino now fulfills the Dirac equation, but remains coupled to the string-frame gravitino $\psi_{\mu A}$. To diagonalise the system, we perform a linearised super-Weyl transformation and define the Rarita--Schwinger gravitino by
\begin{equation}
    \psi_{\mu A}^{\rm RS} \defeq \psi_{\mu A}-\frac{i}{2}\,\sigma_\mu\,\bar\lambda_A\,,    
\end{equation}
which yields the decoupled equations
\begin{equation}\label{sugraEom4}
    i\,\widebar\sigma^\mu\big(\del_\mu\psi^{\rm RS}_{\nu A}-\del_\nu\psi^{\rm RS}_{\mu A}\big) = 0 \,,\quad
    i\,\sigma^\mu\del_\mu\bar\lambda_A = 0 \,.
\end{equation}
The above equation for the gravitino (together with its complex conjugate) is not the conventional Rarita--Schwinger equation for a massless spin\-3/2 field. Instead, it corresponds to the spin\-3/2 instance of the Fang--Fronsdal equation \cite{Fang:1978wz} for massless fermions of arbitrary spin. We shall now demonstrate, following \cite{Bouatta:2004kk}, that it is equivalent to the massless Rarita--Schwinger equation. \vspace{8pt}

In terms of the field strength $\Psi_{\mu\nu }=\del_\mu\psi_{\nu}-\del_\nu\psi_{\mu}$ for a generic spin\-3/2 field $\psi_\mu$, the Fang--Fronsdal equation reads $i\,\widebar\sigma^\mu\Psi_{\mu\nu}=0$. The vanishing of its $\sigma$\-trace further entails $\sigma^{\mu\nu}\Psi_{\mu\nu}=0$.
We now invoke the identity
\begin{equation}\label{sigmabarsigmaLorentz}
\widebar\sigma^\rho\sigma^{\mu\nu}=\tfrac12\,\epsilon^{\mu\nu\rho\lambda}\,\widebar\sigma_\lambda-i\,\widebar\sigma^{[\mu}\eta^{\nu]\rho}\,,  
\end{equation}
to recast the Fang--Fronsdal equation as
\begin{equation}
\begin{split}
0=i\,\widebar\sigma^\mu\Psi_{\mu\nu}&=i\,\widebar\sigma^{[\mu}\delta^{\rho]}_\nu\Psi_{\mu\rho}\\
&=\big(\tfrac12\,\epsilon^{\mu\rho}{}_{\nu\lambda}\,\widebar\sigma^\lambda-\widebar\sigma_\nu\sigma^{\mu\rho}\big)\,\Psi_{\mu\rho}\\
&=\tfrac12\,\epsilon^{\mu\rho}{}_{\nu\lambda}\,\widebar\sigma^\lambda\Psi_{\mu\rho}\,.
\end{split}    
\end{equation}
Expressed in terms of $\psi_\mu$, the last line is precisely the chiral Rarita--Schwinger equation. \hspace{-1cm}\vspace{8pt}

We have thus shown that the field equations \eqref{sugraEom4} are equivalent to
\begin{equation}\label{sugraEom5}
\epsilon^{\mu\nu\rho\sigma}\widebar\sigma_\nu\del_\rho\psi^{\rm RS}_{\sigma A}=0\,,\quad
i\,\sigma^\mu\del_\mu\bar\lambda_A=0\,,
\end{equation}
together with identical equations for $\psi^{\rm RS}_{\mu\tilde A}$ and $\bar\lambda_{\tilde A}$. This completes the analysis of the NS-R sector, yielding eight gravitini that obey the standard Rarita--Schwinger equation, alongside 56 Weyl fermions satisfying the chiral Dirac equation.

\subsubsection*{R-R Sector}

Once the section constraint is solved, the Ramond--Ramond bispinors satisfy the Barg-mann--Wigner equations, which amount to the massless Dirac equation acting on every spinor index:
\begin{subequations}\begin{align}
    i\,\widebar\sigma^{\mu\dot\alpha\alpha}\del_\mu \big(F_A{}^{\tilde B}\big)_\alpha{}^{\dot\beta}=i\,\sigma^\mu\!_{\beta\dot\beta}\,\del_\mu \big(F_A{}^{\tilde B}\big)_\alpha{}^{\dot\beta}&=0\,,\\[1mm]
    i\,\widebar\sigma^{\mu\dot\alpha\alpha}\del_\mu \big(F_{A\tilde B}\big)_{\alpha\beta}=i\,\widebar\sigma^{\mu\dot\alpha\alpha}\del_\mu \big(F_{A\tilde B}\big)_{\beta\alpha}&=0\,.    
\end{align}\end{subequations}
Inserting the decomposition \eqref{RRFierzed}, namely
\begin{equation}
    F_A{}^{\tilde B} = \sigma^\mu P_{\mu A}{}^{\tilde B}\,, \quad F_{A\tilde B} = \epsilon\,M_{A\tilde B}+\tfrac12\,\sigma^{\mu\nu}F^+\!\!\!\!\!{}_{\mu\nu A\tilde B} \,, 
\end{equation}
and employing the identities \eqref{sigmasigmabar} and \eqref{sigmabarsigmaLorentz}, the Bargmann--Wigner equations translate into integrability conditions and Maxwell equations for the zero-, one- and two-form field strengths
\begin{subequations}\label{RRMaxwells}\begin{align}
    \del_\mu M_{A\tilde B}&=0\,,\\[1mm]
    \del_{[\mu}P_{\nu]A}{}^{\tilde B}&=0\,,\quad\del^\mu P_{\mu A}{}^{\tilde B}\,=0\,,\\[1mm]
    \del_{[\mu}F^+\!\!\!\!\!{}_{\nu\rho] A\tilde B}&=0\,,\quad \del^\mu F^+\!\!\!\!\!{}_{\mu\nu A\tilde B}=0\,,
\end{align}\end{subequations}
together with an identical set for the complex conjugates. \vspace{8pt}

The vector field strength encodes 16 complex scalar fields through
\begin{equation}
    P_{\mu A}{}^{\tilde B}=\del_\mu\Phi_{A}{}^{\tilde B}\,,\quad \Box\Phi_{A}{}^{\tilde B}=0\,.    
\end{equation}
Similarly, the integrability condition for the two-form is resolved by introducing gauge potentials as
\begin{equation}
    F^+\!\!\!\!\!{}_{\mu\nu A\tilde B}=\del_\mu A^+\!\!\!{}_{\nu A\tilde B}-\del_\nu A^+\!\!\!{}_{\mu A\tilde B}\,. 
\end{equation}
Since the two-form is self-dual, however, Maxwell's equations are entailed by the stronger self-duality constraint
\begin{equation}
    \del_\mu A^+\!\!\!{}_{\nu A\tilde B}-\del_\nu A^+\!\!\!{}_{\mu A\tilde B}=-i\,\epsilon_{\mu\nu}{}^{\rho\sigma}\del_\rho A^+\!\!\!{}_{\sigma A\tilde B} \,,   
\end{equation}
which is to be regarded as the independent dynamical equation for the gauge fields $A^+\!\!\!{}_{\mu A\tilde B}$. In the same vein, the complex conjugate two-form $\bar F_{\mu\nu}^{-\,A\tilde B}$ is related to the anti-self-dual gauge fields $\bar A_{\mu}^{-\,A\tilde B}\equiv\big(A^+\!\!\!{}_{\mu A\tilde B}\big)^*$. Hence $A^+\!\!\!{}_{\mu A\tilde B}$ propagates 16 helicity $+1$ eigenstates, whereas $\bar A_{\mu}^{-\,A\tilde B}$ propagates the 16 helicity $-1$ CPT conjugate states. As anticipated, taken together they account for the on-shell degrees of freedom of 16 real vector fields. Their self-dual and anti-self-dual parts, however, transform in inequivalent representations of $\SU(4)\times \SU(4)$, a point we shall return to in the next subsection. \vspace{8pt}

Finally, the scalar matrix $M_{A\tilde B}$ is constant on shell and represents 16 non-propagating degrees of freedom, which may in principle be discarded. One can observe, however, that in four dimensions the scalar field strength $M_{A\Btilde}$ may alternatively be dualised into the four-form
\begin{equation}
    M_{A\Btilde} = \frac{1}{4!}\epsilon^{\mu\nu\rho\sigma}F_{\mu\nu\rho\sigma A\Btilde} \,,
\end{equation}
namely the field strength of a topological $3$\-form potential $C_{\mu\nu\rho A\tilde B}$, or as an alternative one may treat the non-propagating zero-form $M_{A\Btilde}$ as a constant mass term. In either case, retaining this field strength is tantamount to incorporating massive deformations into the theory, analogous to those arising from the compactification of $D=11$ supergravity when the 3\-form is kept in four dimensions \cite{Aurilia:1980xj}.

\subsection{Enhancement of R\-symmetry and supersymmetry}
\label{Subsec:Sym_Enhancement}

A final consistency check to confirm that what we have obtained is indeed a DFT formulation of $\cN=8$ supergravity is to demonstrate that the double copy theory exhibits the R\-symmetry enhancement 
\begin{equation}
    \SU(4) \times \SU(4) \to \SU(8)\,,
\end{equation}
once the supergravity solution of the section constraint is adopted. As far as the counting is concerned, we have already established in Section \ref{Subsec:DC_Global_SUSY} that the double copy shows invariance under eight global supersymmetries, parametrised by the doubled parameter
\begin{equation}\label{doubledparameter}
    \epsilon_I \defeq (\epsilon_A, \epsilon_{\tilde A})\,, \quad I=1,\dots,8 \,,
\end{equation}
together with the supersymmetry $n$\-linear maps $\bbSigma_n(\epsilon)$. \vspace{8pt}

Motivated by \eqref{doubledparameter}, we introduce the index $I\defeq (A,\tilde A)$, $I=1,\ldots,8$ transforming in the fundamental of $\SU(8)$. We will then demonstrate that the entire field content can be arranged into $\SU(8)$ representations. This is already a non-trivial assertion at the free level, given that the double copy is naturally endowed with an $\SU(4)\times \SU(4)$ R\-symmetry, with fundamental indices $A=1,\ldots,4$ and $\tilde A=1,\ldots,4$. Leaving aside the graviton, which is manifestly an $\SU(8)$ singlet, we begin our investigation with the gravitini.

\subsubsection*{Gravitini}

The hallmark of $\cN=8$ supergravity is the presence of eight gravitini. The left-handed fields $\psi^{\rm RS}_{\mu A}$ and $\psi^{\rm RS}_{\mu \Atilde}$ fit together neatly into the fundamental representation ${\bf 8}$ of $\SU(8)$:
\begin{equation}
    \psi_{\mu I} \defeq \big(\psi^{\rm RS}_{\mu A}, \psi^{\rm RS}_{\mu \Atilde}\big)\,,
\end{equation}
whilst their complex conjugates are right-handed and sit in the anti-fundamental $\bar{\bf 8}$
\begin{equation}
\widebar\psi_\mu^I\defeq \big(\widebar\psi_\mu^{{\rm RS}A},\widebar\psi_\mu^{{\rm RS}\tilde A}\big)\equiv(\psi_{\mu I})^\dagger\,.    
\end{equation}

\subsubsection*{Vector Fields}

The situation for the vector fields is more delicate. It proves clearer to work directly with their abelian field strengths
\begin{equation}
    F_{\mu\nu AB}\,,\quad F_{\mu\nu \tilde A\tilde B}\,,\quad F^+\!\!\!\!\!{}_{\mu\nu A\tilde B}\,,\quad \bar F_{\mu\nu}^{-\,A\tilde B}\,,    
\end{equation}
bearing in mind that the first pair originate from the NS-NS sector, whereas the self-dual and anti-self-dual ones arise from the R-R sector.
By virtue of \eqref{Eq:Reality_Cond_Scalars} and \eqref{Eq:Reality_Cond_Spinors}, they obey the reality constraints
\begin{subequations}\begin{align}
    \big(F_{\mu\nu AB}\big)^*&=\bar F_{\mu\nu}{}^{AB}=\tfrac12\,\epsilon^{ABCD}F_{\mu\nu CD}\,,\\[1mm]
    \big(F_{\mu\nu \tilde A\tilde B}\big)^*&=\bar F_{\mu\nu}{}^{\tilde A\tilde B}=\tfrac12\,\epsilon^{\tilde A\tilde B\tilde C\tilde D}F_{\mu\nu \tilde C \tilde D}\,,\\[1mm]
    \big(F^+\!\!\!\!\!{}_{\mu\nu A\tilde B}\big)^*&=\bar F_{\mu\nu}^{-\,A\tilde B}\,.
\end{align}\end{subequations}
To assemble them into a consistent $\SU(8)$ representation, we first decompose the NS-NS field strengths into their self-dual and anti-self-dual components (c.f.~(\ref{Fpmeq})):
\begin{equation}
    F_{\mu\nu AB}=F^{+}_{\mu\nu AB}+F^{-}_{\mu\nu AB}\,,\quad F_{\mu\nu \tilde A \tilde B}=F^{+}_{\mu\nu \tilde A\tilde B}+F^{-}_{\mu\nu \tilde A\tilde B} \,,
\end{equation}
which satisfy the reality conditions
\begin{subequations}\begin{align}
    \big(F^{+}_{\mu\nu AB}\big)^*&=\bar F^{-AB}_{\mu\nu}=\tfrac12\,\epsilon^{ABCD}F^-_{\mu\nu CD}\,,\\[1mm]
    \big(F^{+}_{\mu\nu \tilde A\tilde B}\big)^*&=\bar F^{-\tilde A\tilde B}_{\mu\nu}=\tfrac12\,\epsilon^{\tilde A\tilde B\tilde C\tilde D}F^-_{\mu\nu \tilde C\tilde D}\,.
\end{align}\end{subequations}
It follows that the full NS-NS field strengths are fully determined by their self-dual parts $F^+_{\mu\nu AB}$ and $F^+_{\mu\nu \tilde A\tilde B}$, along with their complex conjugates.
We are now in a position to gather all the self-dual field strengths into the {\bf 28} antisymmetric tensor representation of $\SU(8)$
\begin{equation}
F^+_{\mu\nu\, IJ}\defeq \big(F^+_{\mu\nu\, AB}\,,\,F^+_{\mu\nu\, \tilde A \tilde B}\,,\,F^+_{\mu\nu\, A\tilde B}\big)\,,    
\end{equation}
with their anti-self-dual complex conjugates $\bar F_{\mu\nu}^{-IJ}$ residing in the $\widebar{\bf 28}$.

\subsubsection*{Spin 1/2 fermions}

The left-handed Weyl fermions appearing in the theory are
\begin{equation}
\chi_{\Atilde BC}\,,\quad \chi_{A\Btilde\Ctilde}\,,\quad \lambda^{A}\,,\quad \lambda^{\Atilde}\,.
\end{equation}
The dilatini may be dualised via the $\SU(4)$ epsilon tensors according to
\begin{equation}
\chi_{ABC}\defeq \epsilon_{ABCD}\lambda^D\,,\quad\chi_{\tilde A\tilde B\tilde C}\defeq \epsilon_{\tilde A\tilde B\tilde C\tilde D}\lambda^{\tilde D}\,,
\end{equation}
which enables us to assemble all spin\-1/2 fermions into the rank-three antisymmetric tensor representation ${\bf 56}$ of $\SU(8)$ by setting
\begin{equation}
    \chi_{IJK} \defeq \big(\chi_{\Atilde BC}\,,\, \chi_{A\Btilde\Ctilde}\,,\, \chi_{ABC}\,,\, \chi_{\Atilde\Btilde\Ctilde}\big)\,,
\end{equation}
which is precisely the standard representation for the Weyl fermions of $\cN=8$ supergravity. Their right-handed complex conjugates $\bar\chi^{IJK}$ transform in the $\widebar{\bf 56}$.

\subsubsection*{Scalar Fields}

The scalar content of the theory comprises the 36 $\Phi_{AB\tilde C\tilde D}$, together with the dilaton $\phi$ and axion $a$, from the NS-NS sector, supplemented by 16 additional complex scalars $\Phi_A{}^{\tilde A}$ from the R-R sector. These fields satisfy the reality conditions
\begin{subequations}\begin{align}
    \big(\Phi_{AB\tilde C\tilde D}\big)^*&=\widebar{\Phi}^{AB\tilde C\tilde D}=\frac14\,\epsilon^{ABCD}\epsilon^{\tilde A\tilde B\tilde C\tilde D}\Phi_{CD\tilde A\tilde B}\,,\\[1mm]
    \big(\Phi_A{}^{\tilde B}\big)^*&=\widebar{\Phi}^A{}_{\tilde B}\,,
\end{align}\end{subequations}
while the axion and dilaton are real. The above suggests the definitions
\begin{subequations}\begin{align}
\Phi_{ABCD} &\defeq \epsilon_{ABCD}(\phi + ia)\,, \\[1mm]
    \Phi_{\Atilde\Btilde\Ctilde\Dtilde} &\defeq \epsilon_{\Atilde\Btilde\Ctilde\Dtilde}(\phi - ia)\,, \\[1mm]
    \Phi_{A\Btilde\Ctilde\Dtilde} &\defeq \epsilon_{\Btilde\Ctilde\Dtilde\tilde E}\,\Phi_A{}^{\tilde E}  \,,\\[1mm]
    \Phi_{ABC\Dtilde} &\defeq \epsilon_{ABCD}\widebar{\Phi}^D{}_\Dtilde\,. 
\end{align}\end{subequations}
This means that the scalars populate the rank-four antisymmetric tensor representation ${\bf 70}$ of $\SU(8)$
\begin{equation}
    \Phi_{IJKL} \defeq \big(\Phi_{ABCD}, \Phi_{\Atilde\Btilde\Ctilde\Dtilde}, \Phi_{ABC\Dtilde}, \Phi_{A\Btilde\Ctilde\Dtilde}, \Phi_{AB\Ctilde\Dtilde}\big)\,,
\end{equation}
and are subject to the reality condition
\begin{equation}
\big(\Phi_{IJKL}\big)^*=\widebar{\Phi}^{IJKL}=\frac{1}{4!}\,\epsilon^{IJKLMNPQ}\Phi_{MNPQ}\,,    
\end{equation}
which encodes 70 real scalar degrees of freedom.

%%%%%%%%%%%%%%%%%%%%%%%%%%%%%%%%%%
%%%%%%%%%%%%%%%%%%%%%%%%%%%%%%%%
%% BEGIN SECTION 4 %%%%%%%%%%%%%%%
%%%%%%%%%%%%%%%%%%%%%%%%%%%%%%%%
%%%%%%%%%%%%%%%%%%%%%%%%%%%%%%%%%%
\section{Final remarks}
\label{4D_Sec:FinalRemarks}

We have thus provided ample evidence that the double copy of maximal super Yang--Mills in four spacetime dimensions produces a double-field-theory formulation of $\cN=8$ supergravity. To establish this, we have derived the full spectrum of the theory, together with its linearised equations of motion, gauge transformations and supersymmetry transformations, the latter both at the local and global level. A final confirmation came from the fact that the entire field content can be reorganised into representations of the R\-symmetry group $\SU(8)$. The analysis could, of course, be pushed further to the third or fourth order in the interaction --- that is, up to the highest order currently accessible via our double copy prescription. Doing so, however, would merely lead to more involved computations and results without offering any new conceptual insight into our narrative.

%% file: Chapters/04_Double_Copy_10D.tex
\chapter{Double copy of maximal supersymmetry in $D=10$}
\label{Ch:DC_10D}

In this chapter, we aim to reproduce for the ten-dimensional case the computations presented in the previous chapter for the four-dimensional theory. The considerably simpler spectrum of ten-dimensional super Yang--Mills theory renders the computations required for the double copy significantly more tractable. This feature allows us to examine more in detail the behaviour of global symmetries under the double copy. \vspace{8pt}

In ten dimensions, there exists only one possible supersymmetric extension of Yang--Mills theory, known as $\cN=1$ super Yang--Mills. Indeed, this theory already possesses the maximum allowed number of supersymmetry charges for this spacetime dimension in the absence of a helicity\-2 (graviton) field. The complete set of global symmetries, besides supersymmetry, also includes invariance under Poincaré transformations generated by a Killing vector $\xi^\mu$. Collectively, these are referred to as the \emph{global super-Poincaré symmetry}. \vspace{8pt}

The double copy of $\cN=1$ super Yang--Mills theory yields a double-field-theory formulation of type-II supergravity. This is, in turn, the maximal supergravity theory that can be realised in ten spacetime dimensions --- that is, it contains the highest number of supercharges for a helicity\-2 theory compatible with the given spacetime dimension. As will be shown later, we are free to choose whether our double-copy prescription leads to a supergravity theory with a type-IIA or type-IIB-like spectrum, depending on an identification condition to be imposed on the spin groups. \vspace{8pt}

The interest in these theories stems from the fact that they can be obtained via compactification of the unique eleven-dimensional supergravity theory. More specifically, type-IIA supergravity is directly linked to M-theory through compactification on a circle, while type-IIB can then be derived by means of T-duality from type-IIA. \vspace{8pt}

Throughout the chapter, we will first recall the action for $\cN=1$ super Yang--Mills theory together with its main features. Thereafter, we will reformulate the theory in the language of homotopy algebras, with particular emphasis on the study of global super-Poincaré symmetry. At that point, we will be in a position to obtain the spectra of type-IIA and type-IIB supergravities, together with their field equations, via the double copy, at least at the linear level. The double copy of global symmetries will be further inspected and illustrated with several examples drawn from the free theory. Finally, evidence that the resulting theory is a DFT formulation of type-II supergravity will be provided by relating our results to the standard Einstein frame through suitable field redefinitions. \vspace{8pt}

This chapter is largely based on our previous work \cite{Bonezzi:2025bvl}.

% \section{Ten-dimensional super Yang--Mills theory}
% \section{Kinematic algebra of super Yang--Mills}
% \section{Receipt for the double copy of global symmetries}
% \section{Deriving type-II supergravity}

%%%%%%%%%%%%%%%%%%%%%%%%%%%%%%%%%%
%%%%%%%%%%%%%%%%%%%%%%%%%%%%%%%%
%% BEGIN SECTION 3 %%%%%%%%%%%%%%%
%%%%%%%%%%%%%%%%%%%%%%%%%%%%%%%%
%%%%%%%%%%%%%%%%%%%%%%%%%%%%%%%%%%
\section{Kinematic algebra of $D=10$ super Yang--Mills}
\label{10D_Sec:10DKinAlg}

In this section, we present the action, the equations of motion, and the (super)symmetry transformations for super Yang--Mills theory in ten dimensions. The perturbative theory is then reformulated algebraically, first in terms of an $L_\infty$ algebra and subsequently via its colour-stripped counterpart --- the `extended' $\Cinf$ algebra --- following the procedure established in the previous chapter. This yields the \emph{kinematic algebra} of $\cN=1$ super Yang--Mills, which, as we have seen, constitutes the fundamental building block underlying the double copy to a supergravity theory.

%%%%%%%%%%%%%%%%%%%%%%%%%%%%%%%%
%%%%%%%%%%%%%%%%%%%%%%%%%%%%%%
%%%%%%%%%%%%%%%%%%%%%%%%%%%%%%%%
\subsection{$\cN=1$ super Yang--Mills: Action and symmetries}
Our starting point is the action of ten\-dimensional super Yang--Mills theory:
\begin{equation}\
S_{\mathrm{SYM}} = \int d^{10}x\; \Tr\left[ -\frac14\, F_{\mu\nu}F^{\mu\nu} + \frac i2\, \chi\gamma^\mu\cD_\mu \chi \,\right]\,,
    \label{10D_Action:SYM_full}
\end{equation}
where $\mu,\nu = 0,\dots,9$ denote spacetime Lorentz indices. The field strength associated with the gauge potential $A_\mu$ is defined as $F_{\mu\nu} = 2\,\del_{[\mu}A_{\nu]} + [A_\mu,A_\nu]$, the covariant derivative reads $\cD_\mu \defeq \del_\mu + [A_\mu,-]$, and $\chi^\alpha$ stands for a real Majorana--Weyl spinor --- the \emph{gaugino} --- carrying a spinor index $\alpha=1,\dots,16$. Both the gauge field and the gaugino take values in the colour Lie algebra, so that $A_\mu=A_\mu^a\,t_a$ and $\chi^\alpha=\chi^{\alpha a}\,t_a$, with $t_a\in\mathfrak{g}$ the generators of that algebra.
The matrices $(\gamma^\mu)_{\alpha\beta}$ and $(\widebar\gamma^\mu)^{\alpha\beta}$ constitute a family of generalised Pauli matrices satisfying the standard Clifford-like algebra
\begin{equation}
    (\widebar\gamma^\mu)^{\alpha\lambda}(\gamma^\nu)_{\lambda\beta} + (\widebar\gamma^\nu)^{\alpha\lambda}(\gamma^\mu)_{\lambda\beta} = 2\,\eta^{\mu\nu}\delta^\alpha_\beta \,,
\end{equation}
in which $\eta^{\mu\nu}$ is the flat Minkowski metric. Henceforth, we will suppress the bar on the generalised Pauli matrices $\widebar\gamma^\mu$ carrying upper spinor indices, as the distinction between $\gamma^\mu$ and $\widebar\gamma^\mu$ will always be clear from the context. \vspace{8pt}

The action \eqref{10D_Action:SYM_full} enjoys invariance under (local) gauge transformations,
\begin{align}\label{4D_Gauge_Var}
    \delta_\Lambda A_\mu = \cD_\mu\Lambda\,, \quad\quad \delta_\Lambda \chi = [\chi,\Lambda]\,, 
\end{align}
as well as under the global super-Poincaré symmetries. The latter comprise Poincaré transformations
\begin{align}
    \delta_\xi A_\mu = \xi^\rho\del_\rho A_\mu + \del_\mu\xi^\rho A_\rho\,, \quad\quad \delta_\xi \chi = \xi^\mu\del_\mu\chi + \tfrac14\,\omega^{\mu\nu}\gamma_{\mu\nu}\chi\,, 
    \label{10D_Eq:Diffeos_fields}
\end{align}
generated by the Killing vector $\xi^\mu \defeq a^\mu - \omega^\mu{}_\nu x^\nu$, with constant $a^\mu$ and $\omega_{\mu\nu} = -\omega_{\nu\mu}$, together with global supersymmetry transformations generated by the fermionic parameter $\epsilon^\alpha$, namely
\begin{align}
    \delta_\epsilon A_\mu = i\,\epsilon\gamma_\mu\chi\,, \quad\quad \delta_\epsilon \chi = \frac12\,F_{\mu\nu}\gamma^{\mu\nu}\epsilon\,.
    \label{10D_Eq:GlobalSUSY_fields}
\end{align}
Here, the Lorentz spin generator acting on Majorana--Weyl spinors with upper indices is defined by
\begin{equation}
    (\gamma^{\mu\nu})^\alpha{}_\beta \coloneq \frac12 \Big[ (\widebar\gamma^\mu)^{\alpha\lambda}(\gamma^\nu)_{\lambda\beta} - (\widebar\gamma^\nu)^{\alpha\lambda}(\gamma^\mu)_{\lambda\beta} \Big] \,.
\end{equation}
Further details on the definition and properties of generalised Pauli matrices, as well as on spinor conventions in $D=10$, can be found in Appendix \ref{Sec:Conventions_10D} and in the works \cite{GuillenQuiroz:2016sla, Guillen:2019pnz}. \vspace{8pt}

Finally, the equations of motion deriving from the action \eqref{10D_Action:SYM_full} read
\begin{equation}\begin{gathered}
    \cD_\nu F^{\nu\mu} - \frac i2\, [\chi, \gamma^\mu\chi] = 0\,, \quad\quad
    i\,\gamma^\mu\cD_\mu\chi = 0\,.
\end{gathered}\end{equation}
Our next objective is to pursue the strategy laid out in sections \ref{Subsec:4D_Local_Hom_Form} and \ref{Subsec:4D_SYM_Global_Susy}, assembling all the ingredients presented so far and reshaping them into a form suited to the double copy of super Yang--Mills theory. This task will occupy us in the subsection that follows.

%%%%%%%%%%%%%%%%%%%%%%%%%%%%%%%%
%%%%%%%%%%%%%%%%%%%%%%%%%%%%%%
%%%%%%%%%%%%%%%%%%%%%%%%%%%%%%%%
\subsection{Homotopy algebra formulations}
\label{10D_Subsec:SC_Hom_Form}

We shall now reformulate super Yang--Mills theory within the homotopy algebra framework, adhering to the prescription already employed for the four-dimensional case. As before, we begin by supplying a description in terms of an $L_\infty$ algebra and subsequently strip off the colour degrees of freedom. As anticipated, this procedure yields a formulation of the theory based on a $C_\infty$ algebra equipped with an additional degree-shift operator $b$. Such a formulation singles out a sector of what is known as the kinematic algebra of the gauge theory, namely a homotopy generalisation of Batalin--Vilkovisky (BV) algebras, as discussed in Section \ref{Subsec:VBib_alg}. \vspace{8pt}

Once again, with a view to performing a local double copy using unconstrained fields, it proves advantageous to recast the free part of the gauge theory by introducing an auxiliary field $\varphi$, taken to satisfy the on-shell condition
\begin{equation}
    \varphi=\del\!\cdot\!A\,, 
\end{equation}
so that the action becomes
\begin{equation}\begin{split}
    S_{\mathrm{SYM}} = \int d^{10}x\; \Tr\,&\left[ \, \frac12 A_\mu\Box A^\mu + (\del\!\cdot\!A)\varphi - \frac12\,\varphi^2 + \frac i2\,\chi\gamma^\mu\del_\mu\chi \right. \\
    &- \del_\mu A_\nu[A^\mu,A^\nu] + \frac i2\, \chi\gamma^\mu[A_\mu,\chi] \\
    &- \left.\frac14[A_\mu,A_\nu][A^\mu,A^\nu] \, \right]\,. 
    \label{10D_Action:SYM_full_explicit}
\end{split}\end{equation}
For later convenience, we have organised the quadratic, cubic, and quartic terms on the first, second, and third lines, respectively. Upon integrating out the auxiliary scalar $\varphi$, the action reduces to the standard form \eqref{10D_Action:SYM_full}.

\subsubsection*{$L_\infty$ formulation}

The chain complex for $\cN=1$ super Yang--Mills splits into a bosonic and a fermionic sub-chain complexes:
\begin{equation}
    \cX_{\rm SYM} = \cX^{\rm B} \oplus \cX^{\rm F} \,.
\end{equation}
The bosonic chain complex takes the form
\begin{equation}
\label{10D_CC:SYM_Linf_bos_b}
   \begin{tikzcd}[row sep=0pt, column sep={2.5cm,between origins}]
        X^{\rm B}_{-1} \arrow[r,"B_1"] & X^{\rm B}_{0} \arrow[r,"B_1"]  &X^{\rm B}_{1}\arrow[r,"B_1"] &X^{\rm B}_{2} \\
        \Lambda & A_\mu & E & \\
        & \arrow[ul,"b"]\varphi & \arrow[ul,"b"]E_\mu & \arrow[ul,"b"]N
   \end{tikzcd} \,.
\end{equation}
Here, $E$ and $E_\mu$ denote the bosonic equations of motion for $A_\mu$ and $\varphi$, whilst $N$ stands for the bosonic Noether identity. Acting with $B_1$ on the gauge parameter $\Lambda$ yields the linearised gauge variations of the fields,
\begin{equation}
    B_1(\Lambda) = \bpm \del_\mu\Lambda \\[1mm] \Box\Lambda \epm \,\in X_0^{\rm B} \,,  
\end{equation}
so that $\delta_\Lambda^{\rm lin}\cA = B_1(\Lambda)$. On the fields, instead, one finds
\begin{equation}
    B_1 \bpm A_\mu \\[1mm] \varphi \epm =
    \bpm \del\cdott A - \varphi \\[1mm] \Box A_\mu - \del_\mu\varphi \epm \, \in\,X_1^{\rm B} \,,
\end{equation}
which encodes the bosonic linearised equations of motion as $B_1(\cA_{\rm B}) = 0$, where $\cA_{\rm B}$ denotes the collection of all bosonic fields. Finally, applying $B_1$ to the equations of motion,
\begin{equation}
    B_1 \bpm E \\[1mm] E^\mu \epm =
    \bpm \varnothing \\[1mm] \Box E - \del_\mu E^\mu \epm \, \in\,X_2^{\rm B}
\end{equation}
produces the Noether identity in the form $B_1(\cE_{\rm B}) = 0$, with $\cE_{\rm B}=B_1(\cA_{\rm B})$ being the bosonic equation of motion. \vspace{8pt}

The explicit action of the operator $b$ on the bosonic elements of the complex reads
\begin{subequations}\begin{align}
    b\bpm \varnothing \\[1mm] N \epm &= \bpm N \\[1mm] 0 \epm \,\in\, X_1^{\rm B} \,, \\[2mm]
    b\bpm E \\[1mm] E_\mu \epm &= \bpm E_\mu \\[1mm] 0 \epm \,\in\, X_0^{\rm B}\,, \\[2mm]
    b\bpm A_\mu \\[1mm] \varphi \epm &= \bpm \varphi \\[1mm] \varnothing \epm \,\in\, X_{-1}^{\rm B}\,,
\end{align}\end{subequations}
thereby making manifest the isomorphism linking the two lines of the complex, as depicted in \eqref{10D_CC:SYM_Linf_bos_b}.
We stress once more that this operator constitutes an essential ingredient of the kinematic algebra. Its straightforward action as a degree shift --- which is precisely the motivation for introducing the auxiliary field $\varphi$ --- renders the construction of a \emph{local} double copy based on this gauge theory considerably more tractable. \vspace{8pt}

Turning to the fermionic chain complex, a conventional formulation of $D=10$ SYM would involve only the spaces of spinor fields and their associated equations of motion:
\begin{equation}
   \begin{tikzcd}[row sep=0pt, column sep={2.5cm,between origins}]
        0 \arrow[r] & X^{\rm F}_{0} \arrow[r,"B_1"]  &X^{\rm F}_{1}\arrow[r] &0 \\
        & \chi & \cE_\chi &
   \end{tikzcd}
\end{equation}
with the sole non-vanishing action $B_1(\chi)=i\gamma^\mu\del_\mu\chi\in X_1^{\rm F}$. A fermionic complex of this type would, however, lead one to define an operator $b$, still satisfying \eqref{Linf_b_def} and \eqref{Linf_b_comm}, as
\begin{equation}\label{10D_b_naive}
    b(\cE_\chi) = -i\,\gamma^\mu\del_\mu \cE_\chi\,\in\,X_0^{\rm F}\,,\quad b(\chi) = 0\,,
\end{equation}
but this choice would result in a double copy theory whose fields are subject to undesirable differential constraints. A viable remedy, already tested in the four-dimensional setting, consists in suitably modifying the action of the differential $B_1$ on the gaugino $\chi$, so that the space of fermionic equations of motion acquires a second, \emph{redundant} component, which clearly leaves the dynamics unaffected. This approach defines a doublet of spinors in the subspace $X_1^{\rm F}$, namely
\begin{equation}\label{10D_B1_ferm}
    B_1(\chi) = \bpm i\,\gamma^\mu\del_\mu\chi \\[1mm] \Box\chi \epm\,\in\,X_1^{\rm F}
\end{equation}
and permits the operator $b$ to be realised as a degree shift on the fermionic chain complex as well:
\begin{equation}\label{10D_b_ferm}
    b \bpm \cE_\chi \\[1mm] E_\chi \epm = E_\chi\,\in\,X_0^{\rm F}\,, \quad b(\chi)=0\,.
\end{equation}
The price one pays for this procedure is that \eqref{10D_B1_ferm} forces the fermionic chain complex to become semi-infinite, thereby generating a semi-infinite tower of cascading (redundant) Noether identities stemming from the presence of two dependent equations of motion, as illustrated schematically below:
\begin{equation}
\label{10D_CC:SYM_Linf_fer}
   \begin{tikzcd}[row sep=10pt, column sep={2.5cm,between origins}]
        0 \arrow[r] & X^{\rm F}_{0} \arrow[r,"B_1"]  &X^{\rm F}_{1}\arrow[r,"B_1"] &X^{\rm F}_{2}\arrow[r,"B_1"] & \cdots \\
        & \chi \arrow[r,"i\,\gamma^\mu\del_\mu"]\arrow[dr,"\Box"] & \cE_\chi \arrow[r,"i\,\gamma^\nu\del_\nu"] & \cN_\chi \arrow[r,"i\,\gamma^\rho\del_\rho"]\arrow[dr,"\Box"] & \cdots \\
        & & E_\chi \arrow[ru,"1"]\arrow[r,"-i\,\gamma^\mu\del_\mu"] & N_\chi \arrow[r,"-i\,\gamma^\nu\del_\nu"] & \cdots
   \end{tikzcd}\quad.
\end{equation}
Nonetheless, the resulting formulation enables the introduction of the operator $b$ as a uniform degree shift acting on the entire chain complex
\begin{equation}
\label{10D_CC:SYM_Linf_full}
   \begin{tikzcd}[row sep=0pt, column sep={2.5cm,between origins}]
        X_{-1} \arrow[r,"B_1"] & X_{0} \arrow[r,"B_1"]  &X_{1}\arrow[r,"B_1"] &X_{2}\arrow[r,"B_1"] & \cdots \\
        \Lambda & A_\mu, \chi & E, \cE_\chi & \cN_\chi & \cdots \\
        & \arrow[ul,"b"]\varphi & \arrow[ul,"b"]E_\mu, E_\chi & \arrow[ul,"b"]N, N_\chi & \cdots
   \end{tikzcd}
\end{equation}
which bears a local double copy constructed entirely from unconstrained fields. \vspace{8pt}

As regards the non-linear structure of the theory, we now display the action of the brackets $B_2$ and $B_3$ on the space of fields, as read from the action principle \eqref{10D_Action:SYM_full_explicit}:
\begin{subequations}\begin{align}
    B_{2\,\mu}(A,A) &= 2\,[\del\cdot A, A_\mu] + 4\,[A^\nu, \del_\nu A_\mu]  + 2\,[\del_\mu A_\nu, A^\nu] \,, \\[1mm]
    B_2(A,\chi) &= i\,\gamma^\mu [A_\mu,\chi] \,, \\[1mm]
    B_{2\,\mu}(\chi,\chi) &= -i\, [\chi,\gamma_\mu\chi] \,, \\[2mm]
    % % %
    B_{3\,\mu}(A,A,A) &= 6\,[A^\nu, [A_\nu, A_\mu]] \,.
\end{align}\end{subequations}
The action of $B_2$ on fields and gauge parameters can be read off from the gauge transformations \eqref{4D_Gauge_Var}, which translate into the $\Linf$ language as
\beq
    B_2(\Uplambda,\cA) = \bpm [A_\mu,\Lambda] \,, [\chi,\Lambda] \\
    \del^\mu[A_\mu, \Lambda] \epm \,.
\eeq
We omit the action of the $\Linf$-algebra operators on the remaining elements of the graded vector space $\cX_\SYM$, as they will not play a central role in the discussion that follows.

%As regards the non-linear structure of the theory, we will not display the action of the brackets $B_2$, $B_3$ and their relations explicitly here, since they have been thoroughly examined in the previous chapter for the case of super Yang--Mills theory in four dimensions.

\subsubsection*{Kinematic algebra}

The next step towards constructing the double copy of ten-dimensional super Yang--Mills consists in spelling out its kinematic algebra $(\cK_\SYM, \{m_n\}, b)$. The colour-stripped chain complex likewise factorises into its bosonic and fermionic sectors, $\cK_{\rm SYM}=\cK^{\rm B}\oplus\cK^{\rm F}$, which together give the semi-infinite complex
\begin{equation}
\label{10D_CC:SYM_Cinf_full}
   \begin{tikzcd}[row sep=0pt, column sep={2.5cm,between origins}]
        K_{0} \arrow[r,"m_1"] & K_{1} \arrow[r,"m_1"]  &K_{2}\arrow[r,"m_1"] &K_{3}\arrow[r,"m_1"] & \cdots \\
        \Lambda & A_\mu, \chi & E, \cE_\chi & \cN_\chi & \cdots \\
        & \arrow[ul,"b"]\varphi & \arrow[ul,"b"]E_\mu, E_\chi & \arrow[ul,"b"]N, N_\chi & \cdots
   \end{tikzcd}
\end{equation}
where we retain the same symbols as in \eqref{10D_CC:SYM_Linf_full} to label the colour-stripped elements.
As before, the space of fields is assigned $\Cinf$\-degree $1$, so that the fields of the resulting double-copy theory reside in an even-degree subspace of $(\cX_\SDFT, \{\bbB_n\})$. \vspace{8pt}

It is worth emphasising that also the kinematic algebra $(\cK_\SYM,\{m_n\},b)$ of ten-dimensio-nal SYM theory possesses only non-vanishing products $m_1$, $m_2$, and $m_3$, whose physical interpretation has already been discussed in Section \ref{Subsec:Cinf_alg}. These $C_\infty$ products are extracted from the $L_\infty$ brackets $\{B_n\}$ via the relations \eqref{Eq:Linf_VS_Cinf}.

%%%%%%%%%%%%%%%%%%%%%%%%%%%%%%%%
%%%%%%%%%%%%%%%%%%%%%%%%%%%%%%
%%%%%%%%%%%%%%%%%%%%%%%%%%%%%%%%
\subsection{Action of the super-Poincar\'e algebra}
\label{10D_Subsec:SC_Glob_Sym}
We now shift our attention to the algebra of global symmetries and recast it in the homotopy algebra language, so that it dovetails with the two descriptions supplied above for the gauge algebra.
We propose an interpretation of the super-Poincar\'e algebra as a homotopy action on the $L_\infty$ algebra $(\cX_\SYM,\{B_n\})$, thereby generalising the familiar notion of a representation of a Lie algebra.
In this framework, relations typically hold only up to homotopy corrections. In the case at hand, these will capture well-known features of symmetry actions in field theory, such as the fact that global symmetries close only on shell, or only up to gauge transformations. \vspace{8pt}

All such `homotopy-type' maps can be included in the action of a newly introduced set of multilinear operators
\begin{equation}
H_{m,n}(\Xi_1,\dots,\Xi_m)\,: \cX_{\rm SYM}^{\otimes n}\;\longrightarrow\;\cX_{\rm SYM}\,,   
\end{equation}
which depend on $m$ parameters $\{\Xi_i\}_{i=1}^m$ belonging to the super-Poincar\'e algebra and act on $n$ elements of the $L_\infty$ algebra $\cX_{\rm SYM}$. This aspect of the homotopy algebra framework accommodates the concept of \emph{representations up to homotopy} of the global symmetry algebra, whose significance and utility will become more apparent in the following. \vspace{8pt}

Finally, upon stripping off the colour degrees of freedom and incorporating the operator $b$, as required by our double-copy prescription, we will determine the super-Poincar\'e action on the kinematic algebra of super Yang--Mills theory. This will enable us to trace the fate of the global (super)symmetries under the double copy.

\subsubsection*{Action on the $L_\infty$ algebra}

In standard representation theory, a vector space $X$ carries a representation of a Lie algebra $\cG$ if, for every element $\Xi\in\cG$, there exists a linear map $\Sigma(\Xi):X\rightarrow X$ satisfying the closure condition $[\Sigma(\Xi_1),\Sigma(\Xi_2)]=\Sigma([\Xi_1,\Xi_2]_{\cG})$. In a field theory, however, the symmetry transformations $\delta_\Xi\varphi^i=\cR^i(\Xi,\varphi)$ may depend non-linearly on the fields. This prompts a first generalisation of the ordinary notion of a representation. \vspace{8pt}

Let us define, in close analogy with what was done in \eqref{Def:4D_Susy_Maps}, a set of (possibly infinitely many) graded-symmetric $n$\-linear maps
\begin{equation}\label{10D_Def:SC_Sigmas}
    \Sigma_n(\Xi) \;:\; \cX_{\rm SYM}^{\otimes n} \longrightarrow \cX_{\rm SYM} \,,\quad |\Sigma_n(\Xi)| = 0 \,, \quad n\ge 1\,,
\end{equation}
depending on the global super-Poincar\'e parameter $\Xi=(\xi^\mu,\epsilon^\alpha)$ and acting on $n$ elements of the chain complex $\cX_{\rm SYM}$. Their action on the fields $\cA$ is defined by expanding the symmetry variations in powers of $\cA$ according to
\begin{equation}
    \delta_\Xi\cA \eqdef \Sigma_1(\Xi\|\cA) + \frac12 \Sigma_2(\Xi\|\cA,\cA) + \cdots \,.
\end{equation}
At the lowest order, the requirement that the field equations transform covariantly under the global symmetries and that the latter remain compatible with the gauge transformations forces the linear map $\Sigma_1(\Xi)$ to commute with the $L_\infty$ differential $B_1$.
Imposing $[B_1, \Sigma_1(\Xi)]=0$ in general allows one to extend the definition of $\Sigma_1(\Xi)$ to the entire chain complex $\cX_{\rm SYM}$, yielding
\begin{subequations}\label{10D_Eq:Diff_SC}\begin{align}
    \Sigma_1(\xi\,|\,\Uplambda) &= \bpm \xi\cdott\del\Lambda \\ \varnothing \epm \,\in\,X_{-1} \,, \\[2mm]
    %% %% %%
    \Sigma_1(\xi\,|\,\cA) &=
    \bpm \xi\cdott\del A_\mu + \del_\mu\xi\cdott A \,,\; \xi\cdott\del\chi + \frac14\omega_{\mu\nu}\gamma^{\mu\nu}\chi \\[1mm] \xi\cdott\del\varphi \epm \, \in\,X_0\,, \\[2mm]
    %% %% %%
    \Sigma_1(\xi\,|\,\cE) &=
    \bpm \xi\cdott\del E \,,\; \xi\cdott\del\cE_\chi + \frac14\omega_{\mu\nu}\gamma^{\mu\nu}\cE_\chi \\[1mm] \xi\cdott\del E_\mu + \del_\mu\xi^\nu E_\nu \,,\; \xi\cdott\del E_\chi + \frac14\omega_{\mu\nu}\gamma^{\mu\nu}E_\chi \epm \, \in\,X_1 \,, \\[2mm]
    %% %% %%
    \Sigma_1(\xi\,|\,\cN) &= \bpm \xi\cdott\del\cN_\chi + \frac14\omega_{\mu\nu}\gamma^{\mu\nu}\cN_\chi \\[1mm] \xi\cdott\del N \,,\; \xi\cdott\del N_\chi + \frac14\omega_{\mu\nu}\gamma^{\mu\nu}N_\chi \epm \,\in\,X_2\,, 
\end{align}\end{subequations}
for a Poincar\'e transformation with parameter $\xi^\mu$, whereas it gives
\begin{subequations}\label{10D_Eq:SUSY_SC_linear}\begin{gather}
    \Sigma_1(\epsilon\,|\,\Uplambda) = 0 \,,    \\[3mm]
    % % % %
    \Sigma_1(\epsilon\,|\,\cA_B) =
    \bpm \del_\mu A_\nu\gamma^{\mu\nu}\epsilon \\[1mm] \varnothing \epm \, \in\,X_0^{\rm F}\,, \quad
    \Sigma_1(\epsilon\,|\,\cA_F) = \bpm i\,\epsilon\gamma_\mu\chi \\[1mm] 0 \epm \,\in\,X_0^{\rm B} \\[2mm]
    % % % %
    \Sigma_1(\epsilon\,|\,\cE_B) =
    \bpm i\,(E_\mu-\del_\mu E)\gamma^\mu\epsilon \\[1mm] \del_\mu E_\nu\gamma^{\mu\nu}\epsilon \epm \, \in\,X_1^{\rm F}\,, \quad
    \Sigma_1(\epsilon\,|\,\cE_F) = \bpm \epsilon\,\cE_\chi \\[1mm] i\,\epsilon\gamma_\mu E_\chi \epm \,\in\,X_1^{\rm B}    \\[2mm]
    % % % %
    \Sigma_1(\epsilon\,|\,\cN_B) =
    \bpm N\epsilon \\[1mm] -i\,\delslash N\epsilon \epm \, \in\,X_2^{\rm F}\,, \quad
    \Sigma_1(\epsilon\,|\,\cN_F) = \bpm \varnothing \\[1mm] \epsilon\,N_\chi \epm \,\in\,X_2^{\rm B}    
\end{gather}\end{subequations}
for a global supersymmetry transformation with parameter $\epsilon^\alpha$. We should point out that the condition $[B_1, \Sigma_1(\Xi)]=0$ does not determine $\Sigma_1(\Xi)$ uniquely, since one is free to shift it by an exact term, i.e.~$\Sigma_1(\Xi)\rightarrow\Sigma_1(\Xi)+[B_1,\Theta_1(\Xi)]$. The specific choice displayed in \eqref{10D_Eq:Diff_SC} and \eqref{10D_Eq:SUSY_SC_linear} has been made so that the maps $\Sigma_1(\Xi)$ also commute with the operator $b$, a property that will prove relevant later on for the double copy, as already pointed out for the four-dimensional case. \vspace{8pt}

The global supersymmetry transformations at higher orders in the fields yield
\begin{subequations}\begin{align}
    \Sigma_2(\epsilon\,|\,A,A) &= [A_\mu,A_\nu]\gamma^{\mu\nu}\epsilon\,,
\end{align}\end{subequations}
with all other brackets vanishing. \vspace{8pt}

Requiring the theory to be covariant under the global symmetries, order by order in fields, gauge parameters, and so forth, leads one to postulate the following relations between the multilinear maps $\Sigma_n(\Xi)$ and the $L_\infty$ brackets $B_k$ introduced earlier:
\begin{subequations}\begin{align}
    &B_1\Sigma_1(\Xi|x)=\Sigma_1\big(\Xi|B_1(x)\big)\,, \\[3mm]
    &B_1\Sigma_2(\Xi|x_1,x_2)+B_2\big(\Sigma_1(\Xi|x_1),x_2\big)+B_2\big(x_1,\Sigma_1(\Xi|x_2)\big) \nonumber \\
    &=\Sigma_1\big(\Xi|B_2(x_1,x_2)\big)+\Sigma_2\big(\Xi|B_1(x_1),x_2\big)+(-1)^{x_1}\Sigma_2\big(\Xi|x_1,B_1(x_2)\big)\,, \\[3mm]
    &B_1\Sigma_3(\Xi|x_1,x_2,x_3)+B_2\big(\Sigma_2(\Xi|x_1,x_2),x_3\big)+\text{two permutations of 123} \nonumber \\
    &+B_3\big(\Sigma_1(\Xi|x_1),x_2,x_3\big) + \text{two permutations of 123} \\
    &=\Sigma_1\big(\Xi|B_3(x_1,x_2,x_3)\big)+\Sigma_2\big(\Xi|B_2(x_1,x_2),x_3\big) + \text{two permutations of 123} \,, \nonumber \\[1mm]
    &\;\; \vdots \nonumber
\end{align}\end{subequations}
where $x_i\in\cX_{\rm SYM}$ denote arbitrary elements of the $L_\infty$ algebra. These relations admit a compact summary as
\begin{equation}\label{10D_BSigma compatibility}
    \sum_{i+j = n}[B_i,\Sigma_j(\Xi)] =0  \,,\quad \forall \, n \ge 2 \,,
\end{equation}
in which any $k$\-linear graded-symmetric map, with $k<n$, is understood to act in all inequivalent ways on the symmetrised tensor product of the inputs $x_1\wedge\dots\wedge x_n$. 
As remarked earlier, the relations above encode, in a precise algebraic form, the perturbative covariance of the gauge theory under a global symmetry transformation. \vspace{8pt}

As is customary, one can probe the algebra of global symmetries by evaluating the commutator of two successive transformations. In the simple case where $\Sigma(\Xi)$ furnishes a representation of the symmetry algebra $\cG$, successive transformations close according to
\begin{equation}
[\Sigma(\Xi_1),\Sigma(\Xi_2)]=\Sigma([\Xi_1,\Xi_2]_{\cG})\,,    
\end{equation}
with $[\Xi_1,\Xi_2]_{\cG}$ the Lie bracket in $\cG$. In a gauge theory, however, we are allowed to relax such closure relations in different ways. Typically, the commutator of two global symmetries may close only on shell and only up to gauge transformations. Given the collection of maps $\Sigma_n(\Xi)$ and the $L_\infty$ brackets, the first closure relations are found to be
\begin{subequations}\label{10D_Eq:GlobSym_SC_Closure_Relations}\begin{align}
    [\Sigma_1(\Xi_1),\Sigma_1(\Xi_2)] &= \Sigma_1(\Xi_{12}) + [B_1,H_{2,1}(\Xi_1,\Xi_2)] \,, \\[2mm]
    2\,[\Sigma_1(\Xi_{[1}),\Sigma_2(\Xi_{2]})] &= \Sigma_{2}(\Xi_{12}) + [B_1,H_{2,2}(\Xi_1,\Xi_2)] + [H_{2,1}(\Xi_1,\Xi_2),B_2] \,,
\end{align}\end{subequations}
where $\Xi_{12} = [\Xi_1\,,\Xi_2]_{\rm s-Poinc}$ stands for the composite parameter obtained from the super-Poincar\'e bracket. One sees that strict closure of the maps $\Sigma_n(\Xi_i)$ is relaxed by the appearance of homotopies $H_{m,n}$ of degree $|H_{m,n}|=1-m$. These maps accept $m$ parameters $\{\Xi_i\}$ of the global symmetry algebra and $n$ elements of the $L_\infty$ algebra $\cX_{\rm SYM}$ as inputs, and return a single element of $\cX_{\rm SYM}$:
\begin{equation}\label{10D_Def:SC_H}
    H_{m,n}(\Xi_1, \dots, \Xi_m) \;:\; \cX_{\rm SYM}^{\otimes n} \longrightarrow \cX_{\rm SYM} \,, \quad m,n\ge 1 \,.
\end{equation}
\emph{De facto}, they extend the definition \eqref{10D_Def:SC_Sigmas} of the $n$\-linear maps $\Sigma_n(\Xi)$. \vspace{8pt}

Let us examine the closure of the supersymmetry algebra by means of the relations \eqref{10D_Eq:GlobSym_SC_Closure_Relations}, which in the present case read
\begin{subequations}\label{10D_Eq:SUSY_SC_Closure_Relations}\begin{align}
    &[\Sigma_1(\epsilon_1),\Sigma_1(\epsilon_2)] = \Sigma_1(a_{12}) + [B_1,H_{2,1}(\epsilon_1,\epsilon_2)] \,, \\[2mm]
    &[\Sigma_1(\epsilon_1),\Sigma_2(\epsilon_2)] \!-\! [\Sigma_1(\epsilon_2),\Sigma_2(\epsilon_1)] = [B_1,H_{2,2}(\epsilon_1,\epsilon_2)] + [H_{2,1}(\epsilon_1,\epsilon_2),B_2] \,,
\end{align}\end{subequations}
where $a^\mu_{12} \defeq -2i\,\epsilon_1\gamma^\mu\epsilon_2$ is the global translation parameter that emerges upon composing two successive supersymmetry transformations. Introducing the antisymmetric constant tensors
\begin{subequations}\begin{align}
    \epsilon_{12}^{\mu[n]} &\defeq \epsilon_1\gamma^{\mu[n]}\epsilon_2 \equiv \epsilon_1\gamma^{\mu_1\dots\mu_n}\epsilon_2\,, \\[2mm]
    \slashed{\Upsilon}_{12} &\defeq \frac78\, \epsilon_{12}^\mu\gamma_\mu - \frac1{16}\frac1{5!}\epsilon_{12}^{\mu[5]}\gamma_{\mu[5]} \,, 
\end{align}\end{subequations}
one may express the linearised closure relations for all elements of the chain complex as follows:
\begin{fleqn}\begin{subequations}\label{10D_Eq:SUSY_SC_linear_Closure}\begin{align}
    [\Sigma_1(\epsilon_1),\Sigma_1(\epsilon_2)]\Uplambda &= \Sigma_1(a_{12} \| \Uplambda) + H_{2,1}(\epsilon_1,\epsilon_2 \| B_1\Uplambda) \\[3mm]
    % % % %
    [\Sigma_1(\epsilon_1),\Sigma_1(\epsilon_2)]\cA_{\rm B} &= \Sigma_1(a_{12} \| \cA_{\rm B})) + B_1H_{2,1}(\epsilon_1,\epsilon_2 \| \cA_{\rm B}) + H_{2,1}(\epsilon_1,\epsilon_2 \| B_1\cA_{\rm B}) \hspace{-1cm} \\[3mm]
    % % % %
    [\Sigma_1(\epsilon_1),\Sigma_1(\epsilon_2)]\cA_{\rm F} &= \Sigma_1(a_{12} \| \cA_{\rm F})) + H_{2,1}(\epsilon_1,\epsilon_2 \| B_1\cA_{\rm F}) \\[3mm]
    % % % %
    [\Sigma_1(\epsilon_1),\Sigma_1(\epsilon_2)]\cE_{\rm B} &= \Sigma_1(a_{12} \| \cE_{\rm B})) + B_1H_{2,1}(\epsilon_1,\epsilon_2 \| \cE_{\rm B}) \\[3mm]
    % % % %
    [\Sigma_1(\epsilon_1),\Sigma_1(\epsilon_2)]\cE_{\rm F} &= \Sigma_1(a_{12} \| \cE_{\rm F})) + B_1H_{2,1}(\epsilon_1,\epsilon_2 \| \cE_{\rm F}) + H_{2,1}(\epsilon_1,\epsilon_2 \| B_1\cE_{\rm F}) \\[3mm]
    % % % %
    [\Sigma_1(\epsilon_1),\Sigma_1(\epsilon_2)]\cN_{\rm B} &= \Sigma_1(a_{12} \| \cN_{\rm B})) \\[3mm]
    % % % %
    [\Sigma_1(\epsilon_1),\Sigma_1(\epsilon_2)]\cN_{\rm F} &= \Sigma_1(a_{12} \| \cN_{\rm F})) + B_1H_{2,1}(\epsilon_1,\epsilon_2 \| \cN_{\rm F}) + H_{2,1}(\epsilon_1,\epsilon_2 \| B_1\cN_{\rm F}) \hspace{-1cm} \\[2mm]
    &\;\;\vdots \nonumber
\end{align}\end{subequations}\end{fleqn}
where the explicit action of the homotopy maps $H_{2,1}(\Xi_1,\Xi_2)$ is specified by
\begin{subequations}\label{10D_Eq:SUSY_SC_linear_Homotopies}\begin{align}
    \Sigma_1(a_{12} \| -) &\defeq a_{12}^\mu\del_\mu (-) \,, \\[3mm]
    %% On fields
    H_{2,1}(\epsilon_1,\epsilon_2 \| \cA_{\rm B}) &\defeq \bpm \Lambda_{12} \\[1mm] \varnothing \epm \in X_{-1}^{\rm B} \,, & \Lambda_{12}&\defeq 2i\,\epsilon_{12}^\mu\,A_\mu \,, \\[3mm]
    %% On bos e.o.m.'s
    H_{2,1}(\epsilon_1,\epsilon_2 \| \cE_{\rm B}) &\defeq \bpm 0 \\[1mm] \varphi_{12} \epm \in X_0^{\rm B} \,, & \varphi_{12}&\defeq -2i\,\epsilon_{12}^\mu\, E_\mu \,, \\[3mm]
    %% On fer e.o.m.'s
    H_{2,1}(\epsilon_1,\epsilon_2 \| \cE_{\rm F}) &\defeq \bpm \chi_{12} \\[1mm] \varnothing \epm \in X_0^{\rm F} \,, & \chi_{12} &\defeq \slashed{\Upsilon}_{12}\cE_\chi \,, \\[3mm]
    %% On bos Noether id.'s
    H_{2,1}(\epsilon_1,\epsilon_2 \| \cN_{\rm F}) &\defeq \bpm \cE_{\chi}^{12} \\[1mm] E_{\chi}^{12} \epm \in X_1^{\rm F} \,, & &\hspace{-7.5mm}\begin{matrix}\cE_{\chi}^{12} \defeq \epsilon_{12}^\mu\gamma_\mu\,\cN_\chi \\[1mm] \;E_{\chi}^{12} \defeq - \slashed{\Upsilon}_{12}N_\chi \end{matrix} \,, \\[3mm]
    %% On fer Noether id.'s
    H_{2,1}(\epsilon_1,\epsilon_2 \| \cR_{\rm F}) &\defeq \bpm \cN_{\chi}^{12} \\[1mm] N_{\chi}^{12} \epm \in X_2^{\rm F}\,, & &\hspace{-8mm}\begin{matrix} \hspace{-4mm}\cN_{\chi}^{12} \defeq \epsilon_{12}^\mu\gamma_\mu\cR_\chi \\[1mm] \;N_{\chi}^{12} \defeq - \epsilon_{12}^\mu\gamma_\mu R_\chi \end{matrix} \,.
\end{align}\end{subequations}
For brevity, we present the closure at the quadratic level only for gauge parameters and fields, where it assumes the following form:
\begin{fleqn}\begin{subequations}\label{10D_Eq:SUSY_SC_quadratic_Closure}\begin{align}
    2\,[\Sigma_1(\epsilon_{[1}),\Sigma_2(\epsilon_{2]})](\Uplambda,\Uplambda) &= 0 \,, \\[3mm]
    % % % %
    2\,[\Sigma_1(\epsilon_{[1}),\Sigma_2(\epsilon_{2]})](\cA_{\rm B},\cA_{\rm B}) &= H_{2,1}(\epsilon_1,\epsilon_2\| B_2(A,A)) + 2 B_2(A, H_{2,1}(\epsilon_1,\epsilon_2 \| A)) \,, \hspace{-1cm} \\[3mm]
    % % % %
    2\,[\Sigma_1(\epsilon_{[1}),\Sigma_2(\epsilon_{2]})](\cA_{\rm B},\cA_{\rm F}) &= H_{2,1}(\epsilon_1,\epsilon_2 \| B_2(A,\chi)) + B_2(\chi, H_{2,1}(\epsilon_1,\epsilon_2 \| A)) \,, \hspace{-1cm} \\[3mm]
    % % % %
    2\,[\Sigma_1(\epsilon_{[1}),\Sigma_2(\epsilon_{2]})](\cA_{\rm F},\cA_{\rm F}) &= H_{2,1}(\epsilon_1,\epsilon_2 \| B_2(\chi,\chi)) \,,
\end{align}\end{subequations}\end{fleqn}
the relevant homotopy maps being supplied by the preceding formulas \eqref{10D_Eq:SUSY_SC_linear_Homotopies}.
Observe that, for this particular gauge theory, all the bilinear maps $H_{2,2}(\epsilon_1,\epsilon_2)$ vanish. \vspace{8pt}

An analogous reasoning applies to the simpler case of the closure of the Poincar\'e subalgebra, where the only non-vanishing maps $\Sigma_{n}(\xi)$ are the linear ones and we obtain strict closure, as expected:
\begin{equation}
    [\Sigma_1(\xi_{1}),\Sigma_1(\xi_{2})] = \Sigma_1(\xi_{12}) \,,\quad \xi_{12} = \cL_{\xi_1}\xi_2^\mu \,.
\end{equation}
Likewise, the commutator of a supersymmetry transformation with a Poincar\'e transformation closes strictly:
\begin{equation}
    [\Sigma_1(\xi),\Sigma_1(\epsilon)]= \Sigma_1(\epsilon_{\rm eff}) \,,
\end{equation}
in terms of a rotated global supersymmetry parameter
\begin{equation}
    \epsilon_{\rm eff} \defeq \frac14\omega_{\mu\nu}\gamma^{\mu\nu}\epsilon \,.
\end{equation}

\subsubsection*{Action on the kinematic algebra}

Having established the super-Poincar\'e action on the $L_\infty$ algebra $\cX_{\rm SYM}$, we now proceed to strip off the colour degrees of freedom and construct a corresponding action of the global symmetries on the kinematic algebra $\cK_{\rm SYM}$. To this end, we introduce maps $\rho_n(\Xi)$ and homotopies $h_{m,n}(\Xi_1,\dots,\Xi_m)$, which serve as the colour-stripped counterparts of $\Sigma_n(\Xi)$ and $H_{m,n}(\Xi_1,\dots,\Xi_m)$ and act on the kinematic algebra according to
\begin{subequations}\begin{align}
    \rho_{n}(\Xi) \;&:\; \cK_{\rm SYM}^{\otimes n} \longrightarrow \cK_{\rm SYM} \,,\quad |\rho_{n}(\Xi)| = 1-n \,, \\[2mm]
    h_{m,n}(\Xi_1, \dots, \Xi_m) \;&:\; \cK_{\rm SYM}^{\otimes n} \longrightarrow \cK_{\rm SYM} \,,\quad |h_{m,n}(\Xi_1, \dots, \Xi_m)| = 2-m-n \,,
\end{align}\end{subequations}
with $m,n \ge 1$. In close parallel with the prescription adopted in \eqref{Eq:Linf_Cinf_relations}, the `representation maps' $\Sigma_n$ and $\rho_n$, as well as the homotopies $H_{m,n}$ and $h_{m,n}$, are linked by essentially the same relations that connect the $L_\infty$ brackets $B_n$ to the $C_\infty$ products $m_n$:
\begin{subequations}\label{10D_Eq:Linf_Cinf_SUSY_relations}\begin{align}
    \Sigma_1(\Xi \| x) &= \rho_1(\Xi \| u^a)\otimes t_a \,, \\[2mm]
    \Sigma_2(\Xi \| x_1,x_2) &= (-1)^{x_1}f^a{}_{bc}\,\rho_2(\Xi \| u_1^b,u_2^c)\otimes t_a \,,
\end{align}\end{subequations}
where a generic element $x\in\cX_{\rm SYM}$ has been expanded as $x=u^a\otimes t_a$, with $u^a\in\cK_{\rm SYM}$, as already explained for the four-dimensional case.
The homotopy maps $h_{2,n}$ are defined in an entirely analogous fashion, that is to say
\begin{subequations}\label{10D_Eq:Linf_Cinf_HOM_relations}\begin{align}
    H_{2,1}(\Xi_1,\Xi_2 \| x) &= h_{2,1}(\Xi_1,\Xi_2 \| u^a)\otimes t_a \,, \\[2mm]
    H_{2,2}(\Xi_1,\Xi_2 \| x_1,x_2) &= (-1)^{x_1}f^a{}_{bc}\,h_{2,2}(\Xi_1,\Xi_2 \| u_1^b,u_2^c)\otimes t_a \,.
\end{align}\end{subequations}

The maps and homotopies introduced in this way endow the $C_\infty$ algebra on $\cK_{\rm SYM}$ with a consistent action of the global symmetries.
To extract the kinematic algebra that is truly relevant, however, one must first incorporate the operator $b$, whose role was examined at length in Section \ref{Sec:KinAlg}.
The linear maps $\rho_1(\Xi)$ and $h_{2,1}(\Xi_1,\Xi_2)$ defined above are not automatically guaranteed to satisfy simple commutation relations with $b$. For example, from $[m_1,\rho_1(\Xi)]=0$ --- that is the colour-stripped version of $[B_1,\Sigma_1(\Xi)]=0$ --- one can only infer that $[b,\rho_1(\Xi)]$ is $m_1$\-closed, which in turn suggests that it is exact, $[b,\rho_1(\Xi)]=[m_1,\Theta_1(\Xi)]$, with $\Theta_1(\Xi)$ a further homotopy of degree $-2$, as was demonstrated in Chapter \ref{Ch:DC_4D} for $\cN=4$ super-Yang--Mills theory in four dimensions.
Both $\rho_1(\Xi)$ and $h_{2,1}(\Xi_1,\Xi_2)$ are understood as equivalence classes, since they may be shifted by $m_1$\-exact terms without spoiling their defining properties. It turns out that one can select representatives for which the commutation relations hold strictly, i.e.
\begin{equation}\label{10D_Cinf_Comm_Conditions}
    [b,\rho_1(\Xi)] = [b,h_{2,1}(\Xi_1,\Xi_2)] = 0\,,
\end{equation}
by choosing the action of the super-Poincaré maps as specified in \eqref{10D_Eq:SUSY_SC_linear}.
This property will prove essential for the double copy, where the $b^-$ constraint \eqref{Eq:b-_constr} must be imposed to ensure the correct field spectrum in the resulting theory.
We stress once more that, within the homotopy algebra framework, relations such as \eqref{10D_Cinf_Comm_Conditions} rarely hold in a strict sense. Rather, they typically hold only up to homotopy. This feature gives rise to a family of \emph{homotopy equivalent representations} of a given map and thereby offers a certain freedom in choosing among them --- that is, one may select the most convenient representative.

%%%%%%%%%%%%%%%%%%%%%%%%%%%%%%%%%%
%%%%%%%%%%%%%%%%%%%%%%%%%%%%%%%%
%% BEGIN SECTION 2 %%%%%%%%%%%%%%%
%%%%%%%%%%%%%%%%%%%%%%%%%%%%%%%%
%%%%%%%%%%%%%%%%%%%%%%%%%%%%%%%%%%
\section{Deriving type-II supergravity}
\label{10D_Sec:DC_Sugra}
In this section, we implement the double copy of ten-dimensional super Yang--Mills theory to construct a super double field theory formulation of ${\cal N} = 2$ supergravity (for type II double field theories, see \cite{Hohm:2011zr,Hohm:2011dv,Jeon:2011sq,Jeon:2012hp}). We examine the resulting theory both in terms of its local dynamics and the action of global symmetries. The theory accommodates the gauge symmetries associated with linearised diffeomorphisms and local supersymmetries, together with $p$\-form gauge symmetries. We demonstrate that the double copy furthermore manifests a doubled super-Poincar\'e algebra of global symmetries, as expected from the perturbative expansion of a double field theory around a flat background.
Afterwards, we show that, through a suitable identification of the spin groups together with an appropriate redefinition of the double-copied fields, both type-IIA and type-IIB supergravities are recovered.

%%%%%%%%%%%%%%%%%%%%%%%%%%%%%%%%
%%%%%%%%%%%%%%%%%%%%%%%%%%%%%%
%%%%%%%%%%%%%%%%%%%%%%%%%%%%%%%%
\subsection{Double copy and local symmetries: The spectrum}

Applying the procedure outlined in Section \ref{Subsec:Off-shell_DC} to ten-dimensional super Yang--Mills, one obtains a larger --- and still semi-infinite --- chain complex for an SDFT formulation of $\cN = 2$ supergravity, associated with a novel $L_\infty$ algebra $(\cX_\SDFT, \{\bbB_n\})$. Before selecting a particular identification for the spin groups and investigating the action of global symmetries, we examine the gauge parameters and the SDFT spectrum produced by the double copy, presenting the gauge transformations and equations of motion that define the resulting theory. As usual, we maintain the convention whereby the fields reside in the subspace $X_0$ of $L_\infty$ degree zero. \vspace{8pt}

\subsubsection*{Gauge parameters}
The collection of gauge parameters
\begin{equation}\label{10D_DC_Gauge_Param}
    \bbLambda = \bpm \Lambda_{\mu} \,,\tilde\Lambda_{\tilde\mu} \\[1mm] \eta\epm
    \oplus
    \bpm \varepsilon^\talpha \,, \tilde\varepsilon^\alpha \\[1mm] \varnothing \epm
\end{equation}
comprises a bosonic and a fermionic sector. The bosonic sector contains two vector parameters and one scalar parameter, which admits a trivialisation of the form
\begin{equation}
    \Lambda_\mu^{\rm triv} = \del_\mu\tau\,, \quad
    \tilde\Lambda_{\tilde\mu}^{\rm triv} = \tilde\del_{\tilde\mu}\tau\,, \quad
    \eta^{\rm triv} = \Box\tau \,.
\end{equation}
The fermionic sector, on the other hand, consists of the two local supersymmetry parameters $\varepsilon$, $\tilde\varepsilon$.

\subsubsection*{Field content}
The field content can be examined in the three customary sectors, namely Neveu--Schwarz--Neveu--Schwarz (NS-NS), Neveu--Schwarz--Ramond (NS-R) and Ramond--Ramond (R-R):
\begin{equation}\label{10D_DC_Field_NSNS}
    \bbH = \bbH_{\rm NS-NS} \oplus \bbH_{\rm NS-R} \oplus \bbH_{\rm R-R} \,.
\end{equation}
The NS-NS sector
\begin{equation}
    \bbH_{\rm NS-NS} = \bpm e_{\mu\tnu} \,, e \,, \tilde e \\[1mm]
    f_\mu \,, \tilde f_{\tilde\mu} \epm
\end{equation}
consists of a tensor $e_{\mu\tnu}$ and two scalars $e$, $\tilde e$, which furnish the graviton, the $B$\-field and the dilaton upon identifying the spacetime coordinates. It also includes two auxiliary vector fields $f_\mu$, $\tilde f_\tmu$, akin to the original formulation of DFT arising from string field theory \cite{Hull:2009mi}. Collectively, they satisfy the linearised field equations $\bbB_1(\bbH_{\rm NS-NS}) = 0$ given by
\begin{subequations}\label{10D_DCEomNSNS}\begin{align}
    \Box e_{\mu\tnu} + \tilde\del_{\tilde\nu}f_\mu - \del_\mu\tilde f_{\tilde\nu} &= 0\,, & 
    & \\[1mm]
    \del_\mu\tilde e - \tilde\del^{\tilde\nu}e_{\mu\tilde\nu} - f_\mu &= 0\,, & 
    \tilde\del_{\tilde\nu}e + \del^\mu e_{\mu\tilde\nu} - \tilde f_{\tilde\nu} &= 0\,, \\[1mm]
    \Box e - \del^\mu f_\mu &= 0\,, & 
    \Box\tilde e - \tilde\del^{\tilde\mu}\tilde f_{\tilde\mu} &= 0\,,
\end{align}\end{subequations}
which are invariant under the linearised gauge transformations $\bbB_1(\bbLambda) = \delta_\bbLambda^{\rm lin}\bbH_{\rm NS-NS}$:
\begin{subequations}\label{10D_DCgaugeNSNS}\begin{align}
    \delta_\bbLambda e_{\mu\tilde\nu} &= \del_\mu\tilde\Lambda_{\tilde\nu} - \tilde\del_{\tilde\nu}\Lambda_\mu\,,\ &
    & \\[1mm]
    \delta_\bbLambda e &= \del^\mu\Lambda_\mu - \eta\,, &
    \delta_\bbLambda\tilde e &= \tilde\del^{\tilde\mu}\tilde\Lambda_{\tilde\mu} - \eta\,, \\[1mm]
    \delta_\bbLambda f_\mu &= \Box\Lambda_\mu - \del_\mu\eta\,, &
    \delta_\bbLambda\tilde f_{\tilde\mu} &= \Box\tilde\Lambda_{\tilde\mu} - \tilde\del_{\tilde\mu}\eta\,.
\end{align}\end{subequations}\vspace{8pt}

The fermions reside in the NS-R sector, whose field content
\begin{equation}
    \bbH_{\rm NS-R} = \bpm \psi_\mu{}^\talpha, \rho_\talpha \,; \, \tilde \psi_\tmu{}^\alpha, \tilde\rho_\alpha \\[1mm]
    \varphi^\talpha \,; \,\tilde\varphi^\alpha \epm
\end{equation}
includes the two gravitini $\psi_\mu{}^\talpha$, $\psi_\tmu{}^\alpha$ and the two DFT dilatini $\rho_\talpha$, $\tilde\rho_\alpha$, along with a pair of auxiliary fermions $\varphi^\talpha$, $\tilde\varphi^\alpha$. Their linearised equations of motion read
\begin{subequations}\label{10D_DC_Eom_NSR}\begin{align}
    \gamma^\tnu\tilde\del_\tnu\psi_\mu - \del_\mu\rho &= 0\,, &
    \gamma^\nu\del_\nu\tilde\psi_{\tilde\mu} - \tilde\del_{\tilde\mu}\tilde{\rho} &= 0\,, \\[1mm]
    \del^\mu\psi_\mu - \varphi &= 0\,, &
    \tilde\del^{\tilde\mu}\tilde\psi_{\tilde\mu} - \tilde\varphi &= 0\,, \\[1mm]
    \gamma^\tmu\tilde\del_\tmu\rho - \varphi &= 0\,, &
    \gamma^\mu\del_\mu\tilde\rho - \tilde\varphi &= 0\,,
\end{align}\end{subequations}
and are invariant under the linearised transformations
\begin{subequations}\label{10D_DC_gauge_NSR}\begin{align}
    \delta_\bbLambda\psi_\mu &= \del_\mu\varepsilon\,, &
    \delta_\bbLambda\tilde\psi_{\tilde\mu} &= \tilde\del_{\tilde\mu}\tilde\varepsilon\,, \\[1mm]
    \delta_\bbLambda\rho &= \gamma^\tmu\tilde\del_\tmu\varepsilon\,, &
    \delta_\bbLambda\tilde\rho &=\gamma^\mu\del_\mu\tilde\varepsilon\,, \\[1mm]
    \delta_\bbLambda\varphi &= \Box\varepsilon\,, &
    \delta_\bbLambda\tilde\varphi &= \Box\tilde\varepsilon\,.
\end{align}\end{subequations}\vspace{8pt}

Finally, the R-R sector 
\begin{equation}
    \bbH_{\rm R-R} = \bpm F^{\alpha\tbeta} \\[1mm]
    \varnothing \epm
\end{equation}
contains solely a gauge-invariant bispinor satisfying the Bargmann--Wigner equations, namely the massless Dirac equation in both indices
\begin{equation}\label{10D_DC_Eom_RR}
    \gamma^\tmu\tilde\del_\tmu F = 0\,, \quad\quad \gamma^\mu\del_\mu F = 0\,.
\end{equation}
In the basis presented above, all fields and gauge parameters are taken to be real.

%%%%%%%%%%%%%%%%%%%%%%%%%%%%%%%%
%%%%%%%%%%%%%%%%%%%%%%%%%%%%%%
%%%%%%%%%%%%%%%%%%%%%%%%%%%%%%%%
\subsection{Double copy of global symmetries}
Let us now investigate the behaviour of global symmetries upon performing the double copy. It proves convenient to introduce a collective global parameter
\begin{equation}
    \bfXi \defeq (\Xi,\tilde\Xi) \equiv (\upxi, \upepsilon) \,,
\end{equation}
where $\upxi^M \defeq (\xi^\mu,\tilde\xi^\tmu)$ and $\upepsilon \defeq (\epsilon,\tilde\epsilon)$ denote, respectively, the global parameters for doubl-ed Poincar\'e transformations and global supersymmetry. Mirroring the construction in \eqref{Def:DC_B}, we introduce the new $n$\-linear maps
\begin{subequations}\begin{align}
    \bbSigma_1(\bfXi) &\defeq \rho_1(\Xi)\otimes\tilde{\1} + \1\otimes\tilde{\rho}_1(\tilde\Xi)\,, \\[1mm]
    \bbSigma_2(\bfXi) &\defeq \tfrac12\,b^-\big(\rho_2(\Xi)\otimes\tilde m_2+m_2\otimes\tilde\rho_2(\tilde\Xi)\big)\,,
\end{align}\end{subequations}
which encode the action of the doubled global (super)symmetries on the super-DFT fields. By definition, they fulfil the covariance relations
\begin{equation}\label{10D_double global covariance}
[\bbB_1,\bbSigma_1(\bfXi)]=0 \,,\quad [\bbB_1,\bbSigma_2(\bfXi)]=[\bbSigma_1(\bfXi),\bbB_2] \,,
\end{equation}
which are the direct analogues of the gauge-theory conditions \eqref{10D_BSigma compatibility}.
Furthermore, they satisfy the homotopy closure relations
\begin{subequations}\begin{align}
[\bbSigma_1(\bfXi_1),\bbSigma_1(\bfXi_2)] &= \bbSigma_1(\bfXi_{12}) + [\bbB_1, \bbH_{2,1}(\bfXi_1,\bfXi_2)] \\[1mm]
    2\,[\bbSigma_1(\bfXi_{[1}), \bbSigma_2(\bfXi_{2]})] &= \bbSigma_2(\bfXi_{12}) + [\bbB_1,\, \bbH_{2,2}(\bfXi_1,\bfXi_2)] + [\bbH_{2,1}(\bfXi_1,\bfXi_2),\, \bbB_2]
\end{align}\end{subequations}
where the $\bbH_{m,n}(\bfXi_1,\dots,\bfXi_m)$ are \emph{homotopy $n$\-linear maps} that perform, within the double-copy theory, the same function as their single-copy analogues \eqref{10D_Def:SC_H}. They too admit a construction in terms of the gauge-theory kinematic products and the super-Poincar\'e action, namely
\begin{subequations}\begin{align}
    \bbH_{2,1}(\bfXi_1,\bfXi_2) &\defeq h_{2,1}(\Xi_1,\Xi_2) \otimes\tilde\1 + \1\otimes\tilde{h}_{2,1}(\tilde\Xi_1,\tilde\Xi_2) \,, \label{10D_Eq:DC_Glob_Sym_Rel_1}\\[1mm]
    \bbH_{2,2}(\bfXi_1,\bfXi_2) &\defeq -\tfrac12\,b^- \Big( h_{2,2}(\Xi_1,\Xi_2) \otimes \tilde m_2 + m_2 \otimes \tilde h_{2,2}(\tilde\Xi_1,\tilde\Xi_2) \label{10D_Eq:DC_Glob_Sym_Rel_2}\\[1mm]
    &\hspace{1.8cm}+ \rho_2(\Xi_1)\otimes\tilde\rho_2(\tilde\Xi_2) - \rho_2(\Xi_2)\otimes\tilde\rho_2(\tilde\Xi_1) \Big) \,.\nonumber
\end{align}\end{subequations}
We now confirm that the first closure relation is indeed obeyed:
\begin{equation}\begin{split}
    [\bbSigma_1(\bfXi_1),\bbSigma_1(\bfXi_2)] &= [\rho_1(\Xi_1)\otimes\tilde{\1} + \1\otimes\tilde{\rho}_1(\tilde\Xi_1),\, \rho_1(\Xi_2)\otimes\tilde{\1} + \1\otimes\tilde{\rho}_1(\tilde\Xi_2)] \\
    &= \bigl\{ \rho_1(\Xi_{12}) + [m_1,\, h_{2,1}(\Xi_1,\Xi_2)] \bigr\} \otimes \tilde{\1} \\
    &\quad + \1\otimes \bigl\{ \tilde\rho_1(\tilde\Xi_{12}) + [\tilde{m}_1,\, \tilde{h}_{2,1}(\tilde\Xi_1,\tilde\Xi_2)] \bigr\} \\
    &= \bigl\{ \rho_1(\Xi_{12})\otimes\tilde{\1} + [m_1\otimes\tilde{\1} + \1\otimes\tilde m_1,\, h_{2,1}(\Xi_1,\Xi_2)\otimes\tilde{\1}] \bigr\} \\
    &\quad + \bigl\{ \1\otimes\tilde\rho_1(\tilde\Xi_{12}) + [m_1\otimes\tilde\1 + \1\otimes\tilde{m}_1,\, \1\otimes\tilde{h}_{2,1}(\tilde\Xi_1,\tilde\Xi_2)] \bigr\} \\
    &= \bbSigma_1(\bfXi_{12}) + [\bbB_1, \bbH_{2,1}(\bfXi_1,\bfXi_2)] \,,
\end{split}\end{equation}
having exploited, in the third step, the fact that $\tilde m_1$ commutes with $h_{2,1}(\Xi_1,\Xi_2)$ and $m_1$ commutes with $\tilde h_{2,1}(\tilde\Xi_1,\tilde\Xi_2)$.
A similar line of reasoning leads to the proof of the second closure relation
\begin{equation}\label{10D_Eq:DC_Glob_Sym_Rel_2_Proof}\begin{split}
    [\bbSigma_1&(\bfXi_1), \bbSigma_2(\bfXi_2)] - (1\leftrightarrow2) = \\
    &= \big[\rho_1(\Xi_1)\otimes\tilde{\1} + \1\otimes\tilde{\rho}_1(\tilde\Xi_1),\, \tfrac12\,b^-\big(\rho_2(\Xi_2)\otimes\tilde m_2 + m_2\otimes\tilde\rho_2(\tilde\Xi_2)\big)\big] - (1\leftrightarrow2) \\
    &= \tfrac12\,b^- \Big\{\Big( \rho_2(\Xi_{12}) + [m_1,\, h_{2,2}(\Xi_1,\Xi_2)] + [h_{2,1}(\Xi_1,\Xi_2),\,m_2]\Big) \otimes \tilde m_2 \\
    &\hspace{1.2cm} - \rho_2(\Xi_1) \otimes [\tilde m_1,\, \tilde\rho_2(\tilde\Xi_2)] - (1\leftrightarrow2) + [m_1,\,\rho_2(\Xi_1)] \otimes \tilde\rho_2(\tilde\Xi_2) - (1\leftrightarrow2) \\
    &\hspace{1.2cm} + m_2 \otimes \Big( \tilde\rho_2(\tilde\Xi_{12}) + [\tilde m_1,\, \tilde h_{2,2}(\tilde\Xi_1,\tilde\Xi_2)] + [\tilde h_{2,1}(\tilde\Xi_1,\tilde\Xi_2),\,\tilde m_2]\Big) \Big\} \\
    &= \bbSigma_2(\bfXi_{12}) + [\bbB_1,\, \bbH_{2,2}(\bfXi_1,\bfXi_2)] + [\bbH_{2,1}(\bfXi_1,\bfXi_2),\, \bbB_2]
\end{split}\end{equation}
by means of the same algebraic steps.
Observe that the derivation \eqref{10D_Eq:DC_Glob_Sym_Rel_2_Proof} relies on the property
\begin{equation}\label{10D_strict commutation}
    [b,\, \rho_1(\Xi)] = [b,\, h_{2,1}(\Xi_1,\Xi_2)] = 0 \,,
\end{equation}
which coincides with the condition \eqref{10D_Cinf_Comm_Conditions}. 
Were \eqref{10D_strict commutation} to hold only up to homotopy, one could still construct double copy maps $\bbSigma_n(\bfXi)$ complying with \eqref{10D_double global covariance}. Such maps, however, would not be compatible with the constraint $b^-\Omega=0$ placed on the super-DFT chain complex. This, in the end, is the rationale behind the choice of representatives satisfying the strict condition \eqref{10D_Cinf_Comm_Conditions}, as explained at the close of Section \ref{10D_Sec:10DKinAlg} and previously noted in Chapter \ref{Ch:DC_4D}. \vspace{8pt}

To conclude, we supply a few explicit instances of global symmetry transformations for the free theory. Under doubled Poincar\'e transformations, the fields transform in the canonical manner,
\begin{equation}
    \delta_\upxi\bbH = \cL_\upxi\bbH \,,
\end{equation}
with $\cL_\upxi$ the Lie derivative along the parameter $\upxi^M$. Of greater interest, the linearised double copy theory turns out to be invariant under the following global supersymmetry transformations:
\begin{fleqn}\begin{subequations}\label{10D_DC_Glob_SUSY_trans}\begin{align}
    \delta_\upepsilon e_{\mu\tnu} &= i\,\tepsilon^\talpha\gamma_{\tnu\;\talpha\tbeta}\,\psi_\mu{}^\tbeta - i\,\epsilon^\alpha\gamma_{\mu\;\alpha\beta}\,\tilde\psi_\tnu{}^\beta \,, \hspace{-0.4cm}& & \\[1mm]
    \delta_\upepsilon e &= i\,\epsilon^\alpha\trho_\alpha \,, \hspace{-0.4cm}&
    \delta_\upepsilon {\tilde e}  &=i\, \tepsilon^\talpha\rho_\talpha \,, \\[1mm]
    \delta_\upepsilon f_\mu &= i\,\epsilon^\alpha\gamma_{\mu\;\alpha\beta}\,\tilde\varphi^\beta \,, \hspace{-0.4cm}& 
    \delta_\upepsilon \tilde f_\tmu &= i\,\tepsilon^\talpha\gamma_{\tmu\;\talpha\tbeta}\,\varphi^\tbeta \,; \\[3mm]
    % % % %
    \delta_\upepsilon \psi_\mu{}^\talpha &= \tdel_\tnu e_{\mu\trho}(\gamma^{\tnu\trho}\,\tepsilon)^\talpha -\epsilon^\beta\gamma_{\mu\;\beta\lambda}F^{\lambda\talpha} \,, \hspace{-0.4cm}& 
    \delta_\upepsilon \tpsi_\tmu{}^\alpha &= \!-\, \del_\nu e_{\rho\tmu}(\gamma^{\nu\rho}\,\epsilon)^\alpha \!-\tepsilon^\tbeta\gamma_{\tmu\;\tbeta\tlambda}F^{\alpha\tlambda} ,\!\!\!\! \\[1mm]
    \delta_\upepsilon \rho_\talpha &= \tilde f_\tmu\gamma^\tmu{}_{\talpha\tbeta}\,\tepsilon^\tbeta - \tdel_\tmu \te\gamma^\tmu{}_{\talpha\tbeta}\,\tepsilon^\tbeta \,, \hspace{-0.4cm}& 
    \delta_\upepsilon \trho_\alpha &= f_\mu\gamma^\mu{}_{\alpha\beta}\,\epsilon^\beta - \del_\mu e\gamma^\mu{}_{\alpha\beta}\,\epsilon^\beta \,, \\[1mm]
    \delta_\upepsilon \varphi^\talpha &= \tdel_\tmu\tilde f_\tnu\gamma^{\tmu\tnu\;\talpha}{}_\tbeta\,\tepsilon^\tbeta \,, \hspace{-0.4cm}& 
    \delta_\upepsilon \tilde\varphi^\alpha &= \del_\mu f_\nu\gamma^{\mu\nu\;\alpha}{}_\beta\,\epsilon^\beta \,; \\[3mm]
    % % % %
    \delta_\upepsilon F^{\alpha\tbeta} &= i\,\del_\mu\psi_\nu{}^\tbeta\gamma^{\mu\nu\;\alpha}{}_\lambda\epsilon^\lambda +i\, \tilde\del_\tmu\tilde\psi_\tnu{}^\alpha\gamma^{\tmu\tnu\;\tbeta}{}_\tlambda\tilde\epsilon^\tlambda \,, \hspace{-0.4cm}& &
\end{align}\end{subequations}\end{fleqn}
where the supersymmetry parameters $(\epsilon^\alpha,\tilde\epsilon^{\tilde\alpha})$ are real Majorana--Weyl spinors.
In the upcoming subsection we will relate this theory to type-II supergravity.

%%%%%%%%%%%%%%%%%%%%%%%%%%%%%%%%
%%%%%%%%%%%%%%%%%%%%%%%%%%%%%%
%%%%%%%%%%%%%%%%%%%%%%%%%%%%%%%%
\subsection{Type-IIA and type-IIB supergravities}
We shall now establish the relationship between type-IIA and type-IIB supergravities and the super double field theory obtained via the double-copy procedure. To achieve this, we enforce the section constraint \eqref{Eq:Section_Constr} and identify the two sets of coordinates $x^\mu \equiv \tilde x^\tmu$ and derivatives $\del_\mu \equiv \tdel_\tmu$ --- hence picking the supergravity solution of the constraint itself --- together with the corresponding Lorentz groups ${\rm SO}(1,9)\equiv\widetilde{\rm SO}(1,9)$.
The choice of spinor representations, combined with a detailed examination of the field content, will then yield the two expected theories.

\subsubsection*{Field redefinitions}
Let us begin by examining the NS-NS sector with the aim of recovering the graviton $h_{\mu\nu}$, the $B$\-field $B_{\mu\nu}$ and a gauge-invariant dilaton $\phi$. For this purpose, we decompose the tensor $e_{\mu\nu}$ into its symmetric and antisymmetric constituents
\begin{equation}
    e_{\mu\nu} = h_{\mu\nu} + B_{\mu\nu} \,,\quad\text{where}\quad h_{\mu\nu} \defeq e_{(\mu\nu)} \,,\quad B_{\mu\nu} \defeq e_{[\mu\nu]}\,.
\end{equation}
The linearised gauge transformations of the graviton and the $B$\-field then take the form
\begin{equation}
    \delta_\bbLambda h_{\mu\nu} = \del_\mu\lambda_\nu + \del_\nu\lambda_\mu \,,\quad \delta_\bbLambda B_{\mu\nu} = \del_\mu\zeta_\nu - \del_\nu\zeta_\mu 
\end{equation}
upon redefining the two vector gauge parameters $\Lambda_\mu$, $\tilde\Lambda_\mu$ as
\begin{equation}
    \lambda_\mu \defeq \tfrac12(\tilde\Lambda_\mu - \Lambda_\mu) \,,\quad \zeta_\mu \defeq \tfrac12(\tilde\Lambda_\mu + \Lambda_\mu)\,.
\end{equation}
The gauge-invariant dilaton can be expressed as a linear combination of the two scalar fields $e$, $\tilde e$ together with the trace $h$ of the graviton $h_{\mu\nu}$,
\begin{equation}
    \phi \defeq \tfrac12(\tilde e - e - h)\,.
\end{equation}
A pair of real gauge-invariant dilatini $\lambda_\talpha$, $\tlambda_\alpha$ is provided by the linear combinations
\begin{equation}
    \lambda_\talpha \defeq \rho_\talpha - (\gamma^\mu)_{\talpha\tbeta}\,\psi_\mu{}^\tbeta \,,\qquad
    \tlambda_\alpha \defeq \trho_\alpha - (\gamma^\mu)_{\alpha\beta}\,\tilde\psi_\mu{}^\beta \,,
\end{equation}
where all spinor indices have been written out explicitly for clarity. It is worth noting, in particular, that the identification of the two Lorentz groups does not equate $(\gamma^\mu)_{\alpha\beta}$ with $(\gamma^\mu)_{\talpha\tbeta}$, since the spinor representations appropriate to the solution of the section constraint have not yet been specified.
To diagonalise the free theory, we redefine the gravitini as
\begin{equation}
    \psi^{\rm RS}_\mu \defeq \psi_\mu + \frac 18\,\gamma_\mu\lambda \,,\quad \tilde\psi^{\rm RS}_\mu \defeq \tilde\psi_\mu + \frac 18\,\gamma_\mu\tilde\lambda\,,
\end{equation}
and move to the Einstein frame, where the graviton reads
\begin{equation}
    h_{\mu\nu}^{\rm E} \defeq h_{\mu\nu} + \frac14\,\eta_{\mu\nu}\,\phi \,.
\end{equation}
In this basis, all fields belonging to the NS-NS and NS-R sectors are decoupled and satisfy the conventional free field equations already reported in Section \ref{Subsec:FieldEq_Sugra_Basis} for the four-dimensional case. The interpretation of the R-R bispinor $F^{\alpha\tbeta}$, on the other hand, strongly depends on the choice of spinor representations.

\subsubsection*{Type-IIB supergravity}
Let us identify the two spin groups
\begin{equation}
    {\rm Spin}(1,9) \equiv \widetilde{\rm Spin}(1,9)
\end{equation}
and choose both spinor copies to lie in the same Majorana--Weyl representation, which amounts to setting $\alpha\equiv\talpha$. 
The R-R bispinor $F^{\alpha\beta}$ may then be decomposed by means of the Fierz identity \eqref{10D_Fierz2}, which we restate here as
\begin{equation}
    F^{\alpha\beta} = (\gamma^\mu)^{\alpha\beta}F_\mu + \frac1{3!}(\gamma^{\mu\nu\rho})^{\alpha\beta}F_{\mu\nu\rho} + \frac{1}{2\cdot5!}(\gamma^{\mu\nu\rho\sigma\tau})^{\alpha\beta}F_{\mu\nu\rho\sigma\tau} \,,
\end{equation}
thereby extracting a one-form $F_{[1]}$, a three-form $F_{[3]}$ and a self-dual five-form $F_{[5]}$ gauge-invariant field strengths. These are respectively associated with a zero-form scalar potential $C_{[0]}$, a two-form potential $C_{[2]}$ and a four-form potential $C_{[4]}$ endowed with a self-dual field strength. Indeed, 
the field equation \eqref{10D_DC_Eom_RR} implies that these field strengths must satisfy the Bianchi identities and Maxwell equations
\begin{subequations}\begin{align}\label{10D_IIB_RR_Eoms}
    \del_{[\mu} F_{\nu]} &= 0 \,, & \del^\mu F_\mu &= 0 \,, \\[1mm]
    \del_{[\mu} F_{\nu\rho\sigma]} &= 0 \,, & \del^\mu F_{\mu\nu\rho} &= 0 \,, \\[1mm]
    \del_{[\mu} F_{\nu\rho\sigma\tau\omega]} &= 0 \,, & \del^\mu F_{\mu\nu\rho\sigma\tau} &= 0 \,.
\end{align}\end{subequations}
In the case of the five-form, the Bianchi identity and the Maxwell equation are equivalent, owing to the self-duality constraint. \vspace{8pt}

With the two spinor representations identified, the resulting theory is chiral and contains a doublet $(\psi^{{\rm RS}\,\alpha}_\mu,\tilde\psi^{{\rm RS}\,\alpha}_\mu)$ of real Majorana--Weyl gravitini alongside the dilatini $(\lambda_\alpha,\tilde\lambda_\alpha)$. Together with the NS-NS fields and the Ramond--Ramond forms described above, they reproduce the expected spectrum of type-IIB supergravity. In this theory, the R\-symmetry group $\SO(2)\simeq \rm U(1)$ mixes fields from the NS-NS and R-R sectors in a non-trivial way. To cast the supersymmetry transformations in a manifestly R\-symmetry covariant form, we first introduce the chiral Weyl spinor parameter $ \upepsilon\defeq \epsilon+i\,\tilde\epsilon$, carrying R\-charge $+1/2$. We then assemble the following complex field combinations with definite R\-charge:
\begin{subequations}\begin{align}
    \uppsi_\mu &\defeq \psi^{\rm RS}_\mu + i\,\tilde\psi^{\rm RS}_\mu\,,\hspace{-1cm}  & {\rm R}&=1/2\,,\\
    \uplambda &\defeq \lambda - i\,\tilde\lambda\,,\hspace{-1cm}  & {\rm R}&=3/2\,,\\
    A&\defeq\phi-4i\,C\,,\hspace{-1cm}  & {\rm R}&=2\,,\\
    A_{\mu\nu}&\defeq B_{\mu\nu}+2i\,C_{\mu\nu}\,, & {\rm R}&=1\,,
\end{align}\end{subequations}
whereas the Einstein frame graviton $h^{\rm E}_{\mu\nu}$ and the four-form $C_{\mu\nu\rho\sigma}$ are real and carry vanishing R\-charge. After performing all field redefinitions, the supersymmetry transformations \eqref{10D_DC_Glob_SUSY_trans} obtained from the double copy can be reorganised into the following form, which respects the R\-charge assignments (see e.g. \cite{Schwarz:1983wa}):
\begin{subequations}\begin{align}
    % Graviton
    \delta_\upepsilon h^{\rm E}_{\mu\nu} &= \tfrac{1}{2}\left(\upepsilon\gamma_{(\mu}\uppsi^*_{\nu)}-\upepsilon^*\gamma_{(\mu}\uppsi_{\nu)}\right) \,, \\
    % Scalar
    \delta_\upepsilon A &= \tfrac{1}{2}\,\upepsilon\uplambda \,, \\
    % 2-form
    \delta_\upepsilon A_{\mu\nu} &=  -\upepsilon\gamma_{[\mu}\uppsi_{\nu]}-\tfrac{1}{8}\,\upepsilon^*\gamma_{\mu\nu}\uplambda \,, \\
    % 4-form
    \delta_\upepsilon C_{\mu\nu\rho\sigma} &= \tfrac{i}{2} \left( \upepsilon^*\gamma_{[\mu\nu\rho}\uppsi_{\sigma]}+\upepsilon\gamma_{[\mu\nu\rho}\uppsi^*_{\sigma]} \right) \,, \\
    % Dilatino
    \delta_\upepsilon \uplambda &=-2i\,\gamma^\mu\del_\mu A\,\upepsilon^*-\tfrac{i}{3}\gamma^{\mu\nu\rho}{\bf F}_{\mu\nu\rho}\,\upepsilon \,, \\
    % Gravitino
    \delta_\upepsilon \uppsi_\mu &=-i\,\del_\nu h^{\rm E}_{\mu\rho}\,\gamma^{\nu\rho}\upepsilon+\tfrac{i}{24}\left(\gamma_\mu{}^{\nu\rho\sigma}{\bf F}_{\nu\rho\sigma}-9\,\gamma^{\nu\rho}{\bf F}_{\mu\nu\rho}\right)\upepsilon^*-\tfrac{1}{2\cdot 5!}\,\gamma^{\nu[5]}\gamma_\mu F_{\nu[5]}\upepsilon \,,
\end{align}\end{subequations}
where we have introduced the complex field strength ${\bf F}_{\mu\nu\rho}\defeq 3\,\del_{[\mu}A_{\nu\rho]}$ and used the fact that the self-dual field strength for the four-form reads $F_{\mu_1\dots\mu_5}=5\,\del_{[\mu_1}C_{\mu_2\dots\mu_5]}$.

\subsubsection*{Type-IIA supergravity}
Let us instead assign the $\widetilde{\rm Spin}(1,9)$ fields to the anti-fundamental representation of ${\rm Spin}(1,9)$. Upon identifying the two spin groups, a generic Majorana--Weyl spinor $\tilde X^\talpha$ of the second copy is then mapped to
\begin{equation}
    \tilde X^\talpha \equiv \tilde X_\alpha \,.
\end{equation}
With this choice, the spectrum always contains one chiral and one anti-chiral copy of each spinor.
Accordingly, the physical NS-R fields can be reorganised into a single Majorana gravitino and a single Majorana dilatino,
\begin{equation}
    \Psi_\mu{} \defeq (\psi^{{\rm RS}\,\alpha}_\mu\,,\tilde\psi^{\rm RS}_{\mu\,\alpha}) \,,\quad
    \uplambda \defeq (\lambda_\alpha\,,\tilde\lambda^\alpha) \,,
\end{equation}
which satisfy, respectively, the massless Rarita--Schwinger and Dirac equations. \vspace{8pt}

The R-R bispinor now takes the form $F^\alpha{}_\beta$ and its Fierz expansion, given by \eqref{10D_Fierz1}, reads
\begin{equation}\label{10D_DC_Fierz_IIA}
    F^\alpha{}_\beta = \delta^\alpha_\beta F + \frac1{2!}(\gamma^{\mu\nu})^\alpha{}_\beta F_{\mu\nu} + \frac1{4!}(\gamma^{\mu\nu\rho\sigma})^\alpha{}_\beta F_{\mu\nu\rho\sigma} \,.
\end{equation}
This decomposition furnishes a non-propagating scalar field strength $F_{[0]}$, together with a two-form $F_{[2]}$ and a four-form $F_{[4]}$ field strengths. These are tied, respectively, to the existence of a one-form gauge potential $C_{[1]}$ and a three-form gauge potential $C_{[3]}$. These field strengths must preserve the gauge invariance of the original bispinor $F^\alpha{}_\beta$ and satisfy the field equations
\begin{subequations}\begin{align}\label{10D_IIA_RR_Eoms}
    \del_\mu F &= 0 \,, & & \\[1mm]
    \del_{[\mu} F_{\nu\rho]} &= 0 \,, & \del^\mu F_{\mu\nu} &= 0 \,, \\[1mm]
    \del_{[\mu} F_{\nu\rho\sigma\tau]} &= 0 \,, & \del^\mu F_{\mu\nu\rho\sigma} &= 0 \,,
\end{align}\end{subequations}
a set of Bianchi identities and Maxwell equations that emerge directly from substituting \eqref{10D_DC_Fierz_IIA} into the field equation \eqref{10D_DC_Eom_RR}. Taken together with the Majorana gravitino and the dilatino, and supplemented by the bosonic NS-NS sector, this Ramond--Ramond content reproduces exactly the field spectrum of type-IIA supergravity.

%%%%%%%%%%%%%%%%%%%%%%%%%%%%%%%%%%
%%%%%%%%%%%%%%%%%%%%%%%%%%%%%%%%
%% BEGIN SECTION 3 %%%%%%%%%%%%%%%
%%%%%%%%%%%%%%%%%%%%%%%%%%%%%%%%
%%%%%%%%%%%%%%%%%%%%%%%%%%%%%%%%%%
\section{Final remarks}
Throughout this chapter, we have exploited the comparatively simpler ten-dimensional framework to deepen our understanding of how the global super-Poincaré symmetry acts on the kinematic algebra of super Yang--Mills theory. This analysis has led us to a formulation of the gravitational double-copy theory, cast in the language of an $\Linf$ algebra, which highlights the role played by global symmetries in this context. This extends our earlier results on the double copy of maximal supersymmetry, previously established in four dimensions. Finally, we have provided explicit evidence that the resulting theory is an SDFT formulation of type-II supergravity. In particular, we have shown that, depending on how one chooses to solve the section constraint --- i.e., on the identification of the two copies of the spin group --- the SDFT can be related, through suitable field redefinitions, to either type-IIA or type-IIB supergravity.

%% file: Chapters/05_Deformations.tex
\chapter{Type-II backgrounds from deformed coset CFTs}
\label{Ch:Deformations}
In the preceding two chapters, we have constructed supergravity theories as the double copy of two identical gauge theories. Our results include maximal supergravity in four and ten dimensions. Specifically, these are the well-known $\cN=8$, type-IIA and type-IIB supergravities, which are obtainable from straightforward compactification of the unique eleven-dimensional supergravity, the type-IIB case additionally requiring the application of T-duality. These results can in principle be extended to other (including non-maximal) supergravities in various dimensions, often arising from the double copy of two different gauge theories, as illustrated in tables~2 and~3 of \cite{Anastasiou:2015vba}.
However, to date a systematic mechanism for producing supergravity solutions as the double copy of gauge-theory solutions within the homotopy algebra framework has remained elusive. \vspace{8pt}

In this new chapter, we propose an alternative method to obtain such solutions that does not involve the double-copy procedure. In particular, we focus on the construction of type-II supergravity solutions based on a class of integrable $\sigma$\-models known as $\lambda$\-deformations \cite{Sfetsos:2013wia}. These models can be viewed as deformations of two-dimensional conformal field theories interpolating between a (gauged) \emph{Wess--Zumino--Witten} (\emph{WZW}) model and the \emph{non-Abelian T-dual} (\emph{NATD}) of a \emph{Principal Chiral Model} (\emph{PCM}). \vspace{8pt}

Aiming to bring these models into contact with ideas of the AdS/CFT correspondence, we construct a plethora of type-II backgrounds whose geometries exhibit undeformed AdS spaces and are completed by the target spaces of specific $\lambda$\-deformed $\sigma$\-models:
\beq\label{GeometriesInGeneral}
    \cM_{10 - d} \times {\rm CS}^{n_1}_{\lambda} \times \ldots \times {\rm CS}^{n_k}_{\lambda} \,, \qquad d = n_1 + \ldots + n_k \,.
\eeq
Here, $\cM_{10 - d}$ is either a $(10-d)$\-dimensional AdS space or a direct product of an AdS space with some Einstein manifolds, such as tori, spheres, hyperbolic spaces, and complex projective spaces. \vspace{8pt}

In doing so, we extend existing results \cite{Itsios:2019izt, Itsios:2024gqr} by constructing novel type-II solutions based on multiple copies and mixtures of the $\lambda$\-deformed coset CFTs of different dimensionality. In particular we focus on deformations of conformal cosets based on orthogonal groups
\beq
    \CSl^n \defeq \frac{\mathrm{SO}(n+1)_k}{\mathrm{SO}(n)_k} \qquad\text{for}\qquad n = 2, 3, 4 \,,
\eeq
where $k$ is the WZW level. Our approach relies on proposing \emph{educated} ans\"atze for the Neveu--Schwarz and Ramond--Ramond sectors. This reduces the supergravity equations of motion to an algebraic system for constant parameters, rather than a system of non-linear PDEs. The requirement that the ten-dimensional solutions be real imposes bounds on the allowed values of the deformation parameter $\lambda$. In some cases, this excludes the conformal point and/or the non-Abelian T-dual limit. \vspace{8pt}

In the rest of the chapter, we will first recall some basic notions of $\sigma$\-models, providing two crucial examples --- the PCM with its non-Abelian T-dual, and the WZW model --- which will serve as the building blocks for constructing our $\lambda$\-deformed $\sigma$\-model.
Subsequently, we will present three instances of deformed coset CFTs based on the $\lambda$\-models introduced previously. At this point, we will have all the necessary ingredients to build AdS-like solutions of type-II supergravities. We will present representative solutions for each class of geometry obtained, without aiming at an exhaustive classification of them. \vspace{8pt}

This chapter is largely based on the previous work \cite{Casale:2025jgm}.

% --------------------------------------------------
% --------------------------------------------------
% --------------------------------------------------
% SECTION 1: Intro to lambda deformations
% --------------------------------------------------
% --------------------------------------------------
% --------------------------------------------------
\section{$\lambda$\-deformations of non-linear $\sigma$\-models}
In this first section, we present the action of a non-linear $\sigma$\-model and then focus on two specific examples in which the fields parametrise a group manifold: the principal chiral model and the Wess--Zumino--Witten model. Using these as building blocks, we construct deformed $\sigma$\-models controlled by a constant matrix $\bblamb$, which serves as deformation parameter. For particular choices of this matrix $\bblamb$, the target spaces of these $\sigma$\-models are deformations of group or symmetric coset spaces. Next, we study their behaviour in different limits of the deformation matrix parameter $\bblamb$ and illustrate these deformations with selected examples. Finally, we close the section by providing the background fields of the $\lambda$\-deformed cosets $\nicefrac{\mathrm{SO}(n+1)_k}{\mathrm{SO}(n)_k}$, for $n = 2, 3, 4$, which will prove essential in finding the solutions of interest.

% --------------------------------------------------
% --------------------------------------------------
% --------------------------------------------------
\subsection{Non-linear $\sigma$\-models}
\label{Subsec:NonLin_Sigma}

The non-linear $\sigma$\-model emerged as an important tool in the context of string theory --- see, e.g., the Polyakov action --- and is described by the action
\beq\label{NLSM_Action}
    S_\NLSM[X] = -4T\int_\Sigma d^2\xi \, (G_{\mu\nu} + B_{\mu\nu}) \del_+X^\mu \del_-X^\nu \,,
\eeq
where $\xi^a = (\tau,\sigma)$ are the coordinates on the worldsheet $\Sigma$, while $\sigma^a = (\sigma_+,\sigma_-)$ are the light-cone coordinates, with $\sigma_\pm \defeq \tau \pm \sigma$ and $\del_+\defeq\nicefrac{\del}{\del\sigma_+}$, $\del_-\defeq\nicefrac{\del}{\del\sigma_-}$. The fields $X^\mu$ are a map from the worldsheet $\Sigma$ to the $d$\-dimensional target space $\cG$,
\beq
    X^\mu \;:\; \Sigma \longrightarrow \cG \,,
\eeq
with $\mu = 0, \dots, d-1$. The theory is further characterised by a metric $G_{\mu\nu}$, an antisymmetric field $B_{\mu\nu}$ and a coupling constant, which in string theory corresponds to the tension of the string
\beq
    T = \frac1{2\pi\alpha'} \,.
\eeq
The principal chiral model and the Wess--Zumino--Witten model constitute two particular examples of non-linear $\sigma$\-models, whose fields $X^\mu$ parametrise a group manifold. We review both models below. \vspace{8pt}

In what follows, we restrict our discussion to models built on a target space $\cG \equiv \G$, where $\G$ is a Lie group. The discussion can, however, be generalised to coset spaces $\G/\H$, with $\H\subset\G$, without any noteworthy change --- if not at the formal level. Whenever the distinction between the two cases becomes crucial, namely from Section \ref{Subsec:Build_lambda} onward, the target space $\cG$ will always be specified explicitly.

\subsubsection*{Principal chiral model (PCM)}

The principal chiral model is a non-linear $\sigma$\-model whose fields $g:\Sigma\longrightarrow\G$ take values in a Lie group $\G$. In its general form, the dynamics of the field $g$ is described by the action principle
\beq\label{PCM_Action_l-inv}
    S_\PCM[g] = \frac1\pi \int_\Sigma d^2\xi \, L^A_+E_{AB}L^B_- \,, \qquad g\in\G \,.
\eeq
Here, we have introduced the left-invariant Maurer--Cartan one-forms
\beq\label{def:L-inv}
    iL \defeq g^{-1}dg \,, \qquad
    L = L^A t^A \,, \qquad
    L^A = -i\,\Tr(g^{-1}dg\,t^A) \,,
\eeq
where $t^A$ are the generators of the Lie group $\G$ normalised such that $\Tr(t^At^B) = \delta^{AB}$, with $A,B = 1, \dots, \dim(\G)$. Its light-cone components read
\beq
    L^A_\pm = L^A_\mu\del_\pm X^\mu \,.
\eeq
Finally, $E$ is a $\dim(\G)\!\times\!\dim(\G)$ matrix, which for the moment we only assume to be symmetric in its group indices. This property ensures that the model is characterised by a target-space metric $G_{\mu\nu} \,\propto\, L^A_\mu E_{AB} L^B_\nu$ and a vanishing $B$\-field. \vspace{8pt}
% \beq\label{PCM_Action}
%     S_\PCM[g] = -\frac{\kappa^2}\pi \int_\Sigma d^2\xi \, \Tr \left[ g^{-1}\del_+g \, g^{-1}\del_-g \right] \,, \qquad g\in\G \,,
% \eeq

The above action is invariant under the global left action of the group $\G$
\beq
    g \mapsto ug \,, \quad u\in\G \quad \implies \quad L^A \mapsto L^A \,.
\eeq
One may also define the right-invariant one-form
\beq\label{def:R-inv}
    iR \defeq dg\,g^{-1} \,, \qquad
    R = R^A t^A \,, \qquad
    L^A = -i\,\Tr(g^{-1}dg\,t^A) \,,
    R^A_\pm = R^A_\mu\del_\pm X^\mu \,,
\eeq
with light-cone components
\beq
    R^A_\pm = R^A_\mu\del_\pm X^\mu \,,
\eeq
which is related to $L$ via
\beq\label{rel_R_VS_L}
    L = D_g^TR \quad\Longleftrightarrow\quad R = D_gL \,.
\eeq
The matrix $D^{AB}[g] \defeq \Tr(g^{-1}t^Agt^B)$ defines the adjoint representation of $\G$. In particular, for any element $g\in\G$ in the group $\G$ and any $X\in\frak g$ in the associated algebra $\frak g = \Lie(\G)$,
\begin{equation}\begin{split}
    D:\; G\times{\frak g} &\longrightarrow {\frak g} \\
    (g,X) &\longmapsto g^{-1}Xg \eqdef D^T_g X \,.
\end{split}\end{equation}
Additionally, the matrix $D$ satisfies the following properties:
\begin{equation}\label{D_properties}
    D_\1 = \1 \,, \qquad
    D^{-1}_g = D_{g^{-1}} \,, \qquad
    D_{g_1g_2} = D_{g_1}D_{g_2} \,, \qquad
    D_gD_g^T = D_g^TD_g = \1 \,.
\end{equation}

The action \eqref{PCM_Action_l-inv} can be rewritten in terms of the right-invariant one-forms as
\beq\label{PCM_Action_r-inv}
    S_\PCM[g] = \frac1\pi \int_\Sigma d^2\xi \, R_+D_gED_g^TR_- \,.
\eeq
In view of equation \eqref{D_properties}, the above action is also invariant under the global right action of the group $\G$
\beq
    g \mapsto gu \,, \quad u\in\G \quad \implies \quad
    \begin{cases}
        L^A \mapsto D^{AB}_{u^{-1}}L^B = L^BD^{BA}_u \\
        R^A \mapsto R^A
    \end{cases}
\eeq
% amounts to further imposing the condition
provided that
\beq\label{r-inv_cond}
    D_gED_g^T = E \,.
\eeq
% on the matrix $E$.
In the following, however, we will not assume global right invariance to be a property of the model.

% \vspace{24pt}
% $\kappa^2>0$ being the coupling constant --- also known as ``radius''. The model is invariant under global left and right action of the group:
% \beq
%     g \mapsto g_Lgg_R \,, \qquad g_L,g_R\in\G \,.
% \eeq
% Finally, one can show that this model is also characterised by a vanishing $B$\-field. This is manifest if we rewrite the action \eqref{PCM_Action} by means of the left- and right-invariant one-forms
% \beq
%     L^A \defeq -i\,\Tr(g^{-1}dg\,t^A) \,, \qquad
%     R^A \defeq -i\,\Tr(dg\,g^{-1} t^A) \,,
% \eeq
% whose light-cone components are
% \beq
%     L^A_\pm = L^A_\mu\del_\pm X^\mu \,, \qquad
%     R^A_\pm = R^A_\mu\del_\pm X^\mu \,,
% \eeq
% $t^A \in \Lie(\G)$ being the generator of the Lie group $\G$ obeying the property $\Tr(t^at^B)=\delta^{AB}$, with $A,B=1,\dots,\dim(\G)$. In terms of $L^A$ and $R^A$ the action becomes
% \beq\label{PCM_Action_2}
%     S_\PCM[g] = \frac{\kappa^2}\pi \int_\Sigma d^2\xi \, \delta_{AB}L^A_+L^B_-
%     = \frac{\kappa^2}\pi \int_\Sigma d^2\xi \, \delta_{AB}R^A_+R^B_- \,,
% \eeq
% $G_{\mu\nu} = \delta_{AB}L^A_\mu L^B_\nu = \delta_{AB}R^A_\mu R^B_\nu$ being the metric of the target space.

\subsubsection*{Non-Abelian T-dual of the PCM}
Another non-linear $\sigma$\-model that arises naturally in the construction presented later is the non-Abelian T-dual of the principal chiral model \cite{delaOssa:1992vci,Giveon:1993ai}. We derive this dual model below. \hspace{-1cm}\vspace{8pt}

The first step consists in gauging the left action of the group via the minimal coupling $d \mapsto d - A$. In terms of the left-invariant one-form $L$, this reads $L \mapsto -i\,g^{-1}(d-A)g$ or, using the matrix $D$,
\beq
    L \mapsto L + i\,D_g^TA \,.
\eeq
In this way, the gauged action reads\footnote{From now on, we will omit the subscript $g$ from the matrix $D$ whenever it is not strictly necessary.}
\beq\label{PCM_Action_gauged}
    S^{\rm g}_\PCM[g,A] = \frac1\pi \int_\Sigma d^2\xi \, \Big[ L_+EL_- + i\,A_+DEL_- + i\,L_+ED^TA_- - A_+DED^TA_- \Big] \,.
\eeq
Note that we are not imposing invariance under the global right action of the group $\G$. Hence, the condition \eqref{r-inv_cond} need not hold. \vspace{8pt}

The next step involves the introduction of $\dim(\G)$ Lagrange multiplier terms in the form
\beq\label{PCM_Lagr_mult}
    S_{\rm L.M.}[v,A] = -\frac1\pi \int_\Sigma d^2\xi \, i\,v^AF^A_\pm \,, \qquad v = v^At^A\in\Lie(\G)\,,
\eeq
with $F_\pm \defeq \del_+A_- - \del_-A_+ - [A_+,A_-]$. Gauge invariance of the theory requires that $F_\pm \mapsto DF_\pm$ and $v \mapsto D\,v$, and suggests fixing $g$ to the identity,
% $F_\pm \mapsto g_LF_\pm g_L^{-1}$ and $v \mapsto g_Lvg_L^{-1}$. 
% Notice that adding a Lagrange multiplier term amounts to introducing extra (non-propagating) $\dim(\G)$ degrees of freedom into our theory, which can be eliminated by gauge-fixing
\beq
    g = \1 \quad\implies\quad L=0\,, \quad D=\1 \,.
\eeq
The resulting gauge-fixed action reads
\beq\label{PCM_Action_gauge-fix}\begin{split}
    S^{\rm g.f.}_\PCM[v,A] &= -\frac1\pi \int_\Sigma d^2\xi \, \Big[ A_+DED^TA_- + i\,vF_{\pm} \Big] \\
    &= -\frac1\pi \int_\Sigma d^2\xi \, \Big[ A_+DED^TA_- - i\,\del_+vA_- + i\,\del_-vA_+ - i\,v[A_+,A_-] \Big] \,,
\end{split}\eeq
where in the second step we have integrated by parts.
We can further eliminate $\dim(\G)$ non-propagating degrees of freedom by integrating out either the Lagrange multipliers or the gauge fields, using the respective equations of motion. The first option, however, is not so intriguing as it would lead us back to the original PCM action \eqref{PCM_Action_l-inv}. We therefore focus on the second one, which leads to a more interesting theory. The field equations for $A_\pm$ read:
\begin{fleqn}\begin{subequations}\begin{align}
    &\delta A^A_+ \;:\; DED^TA_- + i\,\del_- v + \bbF A_- = 0 \quad\implies\quad (DED^T + \bbF)A_- = -i\,\del_-v \,, \hspace{-1cm} \\
    &\delta A^A_- \;:\; A_+DED^T - i\,\del_+ v - A_+ \bbF = 0 \quad\implies\quad A_+(DED^T - \bbF) = +i\,\del_+v \,, \hspace{-1cm}
\end{align}\end{subequations}\end{fleqn}
with $\bbF^{AB} \defeq f^{ABC}v^C$, where $f^{ABC}$ are the structure constants of the Lie group $\G$. Inserting the above field equations into \eqref{PCM_Action_gauge-fix}, we obtain a $\sigma$\-model with action
\beq\label{NATD_Action}
    S_\NATD[v] = \frac1\pi \int_\Sigma d^2\xi \, \del_+v\,(M^{-1})\,\del_-v \,, \qquad M \defeq E + \bbF \,,
\eeq
which is precisely what is known in the literature as the action for the non-Abelian T-dual of the principal chiral model. We note that the NATD model is defined solely by the structure constants of the Lie group $\G$. Moreover, its target-space coordinates are identified with the Lagrange multipliers $v$. \vspace{8pt}

A final remark on the model is that the metric and the $B$\-field are given, respectively, by the symmetric and antisymmetric parts of $(M^{-1})^{AB}$.

\subsubsection*{Wess--Zumino--Witten (WZW) model}

Another example of a non-linear $\sigma$\-model --- whose fields again take values in a Lie group $\G$ --- is the Wess--Zumino--Witten model \cite{Witten:1983ar}. It is described by the action principle
\beq\label{WZW_Action}
    S_\WZW[g] = \frac k{2\pi} \int_\Sigma d^2\xi \, \delta_{AB}L^A_+L^B_-
    + \frac{k}{24\pi} \int_\cM f_{ABC}L^A\!\wedge\!L^B\!\wedge\!L^C \,,
\eeq
% \beq\label{WZW_Action}
%     S_\WZW[g] = -\frac{k}{2\pi} \int_\Sigma d^2\xi \, \Tr \left[ g^{-1}\del_+g \, g^{-1}\del_-g \right]
%     + \frac{k}{12\pi} \int_\cM \Tr \left[ g^{-1}dg \wedge g^{-1}dg \wedge g^{-1}dg \right] \,,
% \eeq
where the worldsheet $\Sigma = \del\cM$ is the boundary of a three-dimensional manifold $\cM$ and the coupling parameter $k\in\bbZ_+$ is known as the \emph{WZW level}. The model is invariant under the global left and right actions of the group:
\beq
    g \mapsto g_Lgg_R \,, \qquad g_L,g_R\in\G \,.
\eeq
Furthermore, it is straightforward to observe that this model is a generalisation of the previous PCM, incorporating a topological term --- known as the Wess--Zumino term --- which renders it conformal. Moreover, this Wess--Zumino term does not depend on how one extends the worldsheet $\Sigma$ to the volume $\cM$. As for the coupling $\nicefrac{k}{24\pi}$, it is fixed by the requirement of conformal invariance. \vspace{8pt}

The presence of a Wess--Zumino term induces a non-trivial $B$\-field, such that $dB = -\frac k6\,f_{ABC}L^A\!\wedge\!L^B\!\wedge\!L^C$. Indeed, the second term in the action \eqref{WZW_Action} can be read as
\begin{equation}\begin{split}
    \frac{k}{24\pi} \int_\cM f_{ABC}L^A\!\wedge\!L^B\!\wedge\!L^C &\overset{!}{=}
    - \frac{1}{4\pi} \int_\cM dB = - \frac{1}{4\pi} \int_\Sigma B \\
    &= - \frac{1}{4\pi} \int_\Sigma d\sigma_+\!\wedge d\sigma_- \, B_{\mu\nu}\del_+X^\mu\del_-X^\nu \\
    &= - \frac{1}{2\pi} \int_\Sigma d^2\xi \, B_{\mu\nu}\del_+X^\mu\del_-X^\nu \,,
\end{split}\end{equation}
which reproduces exactly a $B$\-term of the kind contained in \eqref{NLSM_Action} for $T=\nicefrac{1}{8\pi}$. Finally, the target-space metric will be given by $G_{\mu\nu} = k\,\delta_{AB}L^A_\mu L^B_\nu$.

% --------------------------------------------------
% --------------------------------------------------
% --------------------------------------------------
\subsection{Building a $\lambda$\-model}
\label{Subsec:Build_lambda}

Having introduced some key examples of non-linear $\sigma$\-models, we now want to use them to construct a family of integrability-preserving deformations. Such deformations are known as $\lambda$\-models \cite{Sfetsos:2013wia}. \vspace{8pt}
%, which have proved useful in the construction of supergravity solutions. These deformations are known as $\lambda$\-models. \vspace{8pt}

% The construction proceeds as follows: we first gauge the left action of the PCM and the diagonal action of the WZW model, using the same gauge field $A_\pm$ for both, and then couple the two theories by simply summing their actions. After a few final adjustments, we will obtain a model endowed with the correct number of degrees of freedom. \vspace{8pt}

The construction of the $\lambda$\-model closely follows that of the non-Abelian T-dual of the PCM. The main difference is the inclusion of a WZW model in place of the Lagrange multiplier term. More precisely, one couples a PCM and a WZW model by taking the sum of their actions and gauging the left action of the group in the PCM together with the diagonal action of the group on the WZW model using the same gauge field. In the PCM, the gauging is implemented by means of minimal coupling, whereas in the WZW model it is achieved by replacing the original action with the corresponding gauged WZW action. Although the PCM and WZW model together possess $2\dim(\G)$ degrees of freedom, gauging removes $\dim(\G)$ redundant degrees of freedom, leaving a $\sigma$\-model with $\dim(\G)$ target-space coordinates. \vspace{8pt}

The gauging of the PCM was already carried out in the previous subsection and yields the action
% \beq\label{PCM_Action_gauged_2}
%     S_\PCM[\tg,A] = -\frac{\kappa^2}\pi \int_\Sigma d^2\xi \, \Tr \left[ \tg^{-1}\Dcov_+\tg \, \tg^{-1}\Dcov_-\tg \right] \,.
% \eeq
\beq\label{PCM_Action_gauged_2}
    S^{\rm g}_\PCM[\tg,A] = \frac1\pi \int_\Sigma d^2\xi \, \Big[ \tL_+E\tL_- + i\,A_+\tD E\tL_- + i\,\tL_+E\tD^TA_- - A_+\tD E\tD^TA_- \Big] \,,
\eeq
where we have used tildes to indicate quantities evaluated on $\tg$. The above action is invariant under
\beq\label{gPCM_symmetry}
    \tg \mapsto u\tg \,, \qquad u,\tg\in\G\,,.
\eeq
On the other hand, the gauged WZW model
\begin{equation}\label{WZW_Action_gauged}
    S^{\rm g}_\WZW[g,A] = S_\WZW[g] + S_{\rm extra}[g,A]
\end{equation}
consists of the ungauged action $S_\WZW[g]$ plus an extra term
\begin{equation}
    S_{\rm extra}[g,A] = \frac{k}{\pi} \int_\Sigma d^2\xi \, \left[ i\,A_+L_- - i\,R_+A_- + A_+(D^T-\1)A_- \right] \,,
\end{equation}
% \begin{equation}
%     S_{\rm extra}[g,A] = \frac{k}{\pi} \int_\Sigma d^2\xi \, \Tr \left[ \del_+g\,g^{-1}A_- - A_+g^{-1}\del_-g + A_+g^{-1}A_-g - A_+A_- \right] \,,
% \end{equation}
which is instead invariant under the local vectorial action
\begin{equation}\label{gWZW_symmetry}
    g \mapsto u^{-1}gu \,, \qquad A_\pm \mapsto u^{-1}(A_\pm - \del_\pm)u \,, \qquad u,g \in \G \,.
\end{equation}
The total gauged action is given by the sum of \eqref{PCM_Action_gauged_2} and \eqref{WZW_Action_gauged},
\begin{equation}
    S_{\rm TOT}[g,\tg,A] = S^{\rm g}_\PCM[\tg,A] + S^{\rm g}_\WZW[g,A] \,,
\end{equation}
which is invariant under the local symmetries \eqref{gPCM_symmetry} and \eqref{gWZW_symmetry}, where $u\in\G$ is a common group element. \vspace{8pt}

The gauge invariance allows to fix the PCM field to the identity, i.e. $\tg = \1$, leaving
\begin{equation}\begin{split}
    S^{\rm g.f.}_{\rm TOT}[g,A] =  S_\WZW[g] + \frac{k}{\pi} \int_\Sigma d^2\xi \, \left[ i\,A_+L_- - i\,R_+A_- + A_+(D^T - \bblamb)A_- \right] \,,
\end{split}\end{equation}
where we have introduced the new matrix parameter
\begin{equation}\label{lambda_def}
    \bblamb^{-1} = \1 + \frac{E}{k} \,.
\end{equation}
Since the gauge field is non-propagating, it can be integrated out by means of its equations of motion, thereby eliminating further $\dim(\G)$ redundant degrees of freedom. The field equations for $A_\pm$ are:
\begin{fleqn}\begin{subequations}\begin{align}
    &\delta A^A_+ \;:\; +i\,L_- + (D^T_g - \bblamb^{-1})A_- = 0 \quad\implies\quad A_- = -i\, (D^T_g - \bblamb^{-1})^{-1}L_- \,, \\
    &\delta A^A_- \;:\; -i\,R_+ + A_+(D^T_g - \bblamb^{-1}) = 0 \quad\implies\quad A_+ = +i\,R_+ (D^T_g - \bblamb^{-1})^{-1} \,.
\end{align}\end{subequations}\end{fleqn}
% Here, the matrices $D^{AB}[g] \defeq \Tr[g^{-1}t^Agt^B]$ define the adjoin representation of $\G$. In particular, for any two elements $g\in\G$ in the group $\G$ and $X\in\frak g$ in the algebra $\frak g$ related to the group,
% \begin{equation}\begin{split}
%     D:\; G\times{\frak g} &\longrightarrow {\frak g} \\
%     (g,X) &\longmapsto g^{-1}Xg \eqdef D^T_g X \,.
% \end{split}\end{equation}
% Additionally, the matrix $D$ is required to obey the following properties:
% \begin{equation}
%     D_\1 = \1 \,, \qquad
%     D^{-1}_g = D_{g^{-1}} \,, \qquad
%     D_{g_1g_2} = D_{g_1}D_{g_2} \,.
% \end{equation}
Finally, substituting the equations of motion for $A_\pm$ into $S^{\rm g.f.}_{\rm TOT}[g,A]$ leaves us with
\begin{equation}\label{lambda_Action}
    S_{\lambda,k}[g] =  S_\WZW[g] - \frac{k}{\pi} \int_\Sigma d^2\xi \, R_+ (D^T_g - \bblamb^{-1})^{-1} L_- \,.
\end{equation}
The resulting action describes what is known in the literature as the $\lambda$\-model. It consists of the action for the Wess--Zumino--Witten model on the group $\G$ --- or on the coset $\G/\H$, with $\H\subset\G$ --- plus a deformation term governed by the matrix parameter $\bblamb$. From \eqref{lambda_Action} it is clear that the WZW action is recovered in the absence of deformations \cite{Sfetsos:2013wia}. More precisely, when the construction is carried out on a group $\G$, and the matrix $\bblamb = \lambda\1$ is taken proportional to the identity, with $\lambda$ a real parameter, one obtains the (ungauged) Wess--Zumino--Witten model at $\lambda = 0$. If instead one considers a \emph{symmetric} coset\footnote{For a coset $\G/\H$ to be considered \emph{symmetric}, its underlying algebra $\frak g$ must admit a `Cartan decomposition' into an unbroken part $\frak h$ and a broken part $\frak m$ such that $\frak{[h,m]\subset m}$, $\frak{[m,m]\subset h}$ and $\frak{[h,h]\subset h}$. Geometrically, this means that the space possesses an inversion symmetry about every point. \label{sym_cosets}} $\G/\H$, together with a block-diagonal matrix $\bblamb = {\rm diag}(\lambda\,\1_{\dim(\G/\H)}, \1_{\dim(\H)})$, the result at $\lambda = 0$ is the $\G/\H$ gauged WZW model. Both cases will be addressed in detail later on. \vspace{8pt}

From this action one can derive the background fields of the model \cite{Itsios:2025fkx}. These comprise the metric of the target space $\cG$, a two-form, and a scalar. The metric is given by the sum of the WZW-model metric and an extra term proportional to the symmetric part of the matrix $(D^T - \bblamb^{-1})^{-1}$. The corresponding line element reads
\beq\label{metric_coset}
    ds^2 = k\,L^T(D-\bblamb)^{-1}(\1-\bblamb\bblamb^T)(D-\bblamb)^{-T}L \,.
\eeq
Likewise, the two-form $B$\-field consists of the WZW-model two-form, which we now denote by $B_\WZW$, plus an additional contribution related to the antisymmetric part of the matrix $(D^T - \bblamb^{-1})^{-1}$:
\beq\label{Bfield_coset}
    B = B_\WZW - \frac{k}{2}\,L^T\left[(\1-\bblamb^{-1}D)^{-1} - (\1-\bblamb^{-1}D)^{-T}\right]\!\wedge L \,,
\eeq
where summation over the group indices is understood. Finally, the model includes a scalar field $\Phi$ given by
\beq
    e^{-2\,\Phi} = k^{\dim(\cG)}\det(D^T - \bblamb^{-1}) \,.
\eeq
This last field arises from the gauging procedure employed in the construction of the $\lambda$\-model. In particular, it is obtained by integrating out the non-dynamical gauge fields in the path integral. \vspace{8pt}

Interestingly, the $\lambda$\-model enjoys a number of notable properties, which we illustrate below.
\begin{enumerate}
    % % %
    % Strong/weak duality
     \item The action \eqref{lambda_Action} is invariant under the simultaneous transformations
    \begin{equation}\label{W/S_symmetry}
        g \mapsto g^{-1} \,, \qquad
        k \mapsto -k \,, \qquad
        \bblamb \mapsto \bblamb^{-1} \,,
    \end{equation}
    which constitute a weak/strong coupling symmetry. This symmetry is reflected in the background fields derived above, and will also be manifest in the backgrounds that we employ in the following sections for the construction of supergravity solutions.
    % % %
    % Integrability
    \item For certain choices of the deformation matrix $\bblamb$, the equations of motion can be expressed in terms of a flat \emph{Lax connection}, thereby establishing the classical integrability of the model. In particular, this is the case when $\bblamb = \lambda\1$ is proportional to the identity, corresponding to the $\lambda$\-deformation of the WZW model on a group $\G$ \cite{Sfetsos:2013wia}, and when $\bblamb$ takes the block-diagonal form $\bblamb = {\rm diag}(\lambda\,\1_{\dim(\G/\H)}, \1_{\dim(\H)})$, corresponding to the $\lambda$\-deformation of the gauged WZW model on the symmetric coset space $\G/\H$ \cite{Sfetsos:2013wia,Hollowood:2014rla}. In all remaining cases, integrability is not guaranteed as a property.
    % % %
    % 1-loop renormalisability
    \item Such models have been shown to be $1$\-loop renormalisable. The one-loop $\beta$\-function of the deformation parameter has indeed been computed both for the group case \cite{Itsios:2014lca} and for the symmetric coset case \cite{Appadu:2015nfa}.
    % % %
    % Limit +1
    \item As is evident from the action \eqref{lambda_Action}, the point $\bblamb = \1$ is singular because $D_g$ is an orthogonal matrix with eigenvalues $\pm 1$. To circumvent this divergence and study the behaviour of the action as $\bblamb \to \1$, one may expand both the group element $g$ and the matrix parameter $\bblamb$ around the identity for large values of $k$ as
    \beq
        g = \1 + i\frac{v}{k} + \cO(k^{-2}) \,, \qquad
        \bblamb = \1 - \frac Ek + \cO(k^{-2}) \,,
    \eeq
    with $v\in\Lie(\G)$. Substituting these expansions into the $\lambda$\-model action \eqref{lambda_Action} and taking the limit $k\to\infty$, one recovers precisely the action \eqref{NATD_Action} for the NATD of the principal chiral model \cite{Sfetsos:2013wia}.
    % % %
    % Limit -1
    \item Another limit, which we note as an observation of potential interest, arises when one extends the action \eqref{lambda_Action} to values of the matrix parameter $\bblamb$ beyond the range that would naturally follow from the derivation of the model. In particular, in the limit $\bblamb\to -\1$ the action again becomes singular, owing to the fact that $D_g$ is orthogonal with eigenvalues $\pm1$. Proceeding in a similar fashion to the previous case, we can expand both the group element $g$ and the matrix parameter $\bblamb$ around minus the identity. The resulting action describes the so-called \emph{Nappi model}, first discovered in 1979 \cite{Nappi:1979ig}. This model is classically equivalent to the PCM, in the sense the two are related by a canonical transformation. At the quantum level, however, the two models are not equivalent, as the $\beta$\-functions for their couplings come with opposite signs.
\end{enumerate}

From this discussion we conclude that \emph{$\lambda$\-models constitute a family of (integrable) deformations of two-dimensional CFTs that interpolate between the (gauged) Wess--Zumino--Witten model and the non-Abelian T-dual of a principal chiral model}. As already anticipated, however, integrability is not always preserved under such deformations. \vspace{8pt}

In what follows, we present the two cases in which the models are constructed on a group $\G$ or on a coset space $\G/\H$, and illustrate them with a selection of examples.

% --------------------------------------------------
% --------------------------------------------------
% --------------------------------------------------
\subsection{Case 1: $\lambda$\-model for groups}
\label{Subsec:GroupCase}

Let us begin with the simpler example of a $\lambda$\-model constructed on a Lie group $\G$. This amounts to requiring the matrix $E$ to be proportional to the identity,
\beq\label{E_group}
    E_{AB} = \kappa^2\delta_{AB} \,,
\eeq
where $\kappa^2>0$ is the coupling constant --- or \emph{radius} --- of the principal chiral model \eqref{PCM_Action_l-inv}. As a consequence of this choice for $E$, the matrix parameter $\bblamb$ is also proportional to the identity, $\bblamb = \lambda\1$, with
\beq\label{Def:Lambda_par_group}
    \lambda^{-1} \defeq 1 + \frac{\kappa^2}k \quad\Longleftrightarrow\quad \lambda = \frac{k}{k + \kappa^2} \,, \qquad 0 \leq \lambda < 1 \,. 
\eeq
In this case, the conformal limit $\lambda = 0$ clearly corresponds to $\kappa^2 \gg k$, for any finite, constant value of $k$, and yields the (ungauged) Wess--Zumino--Witten model. The NATD limit $\lambda \to 1$, on the other hand, corresponds to taking $k \gg \kappa^2$, for any finite, constant value of $\kappa^2$. \vspace{8pt}

As an example, we now turn to the $\SU(2)$ model. We will first construct the principal chiral model and its NATD on this group, together with the corresponding WZW models, before finally arriving at its $\lambda$\-deformed version.

\subsubsection*{Example: The PCM of $\SU(2)$}
Let us begin by normalising the $\SU(2)$ generators and structure constants as follows:
\beq
    t^A \defeq \frac1{\sqrt{2}}\sigma^A \,, \qquad f^{ABC} \defeq \sqrt{2}\,\epsilon^{ABC} \,,
\eeq
where $\sigma^A$ ($A=1,2,3$) are the Pauli matrices and $\Tr(t^At^B) = \delta^{AB}$. 
For the group element $g\in\SU(2)$, we choose the parametrisation
\beq
    g = \exp(i\,\alpha n^A\sigma^A) \,, \qquad
    n \defeq (\sin\beta\cos\gamma, \sin\beta\sin\gamma, \cos\beta) \,.
\eeq
The left-invariant Maurer--Cartan forms then take the rather involved form
\beq
    \bpm L^1 \\ L^2 \\ L^3 \epm = \cR
    \bpm \ell^1 \\ \ell^2 \\ \ell^3 \epm\,,
\eeq
where $\cR$ is the orthogonal matrix
\beq
    \cR = \bpm
    - \sin\alpha\cos\beta\cos\gamma -\cos\alpha\sin\gamma &
    \cos\alpha\cos\beta\cos\gamma -\sin\alpha\sin\gamma &
    \sin\beta\cos\gamma \\
    % % %
    - \sin\alpha\cos\beta\sin\gamma + \cos\alpha\cos\gamma &
    \cos\alpha\cos\beta\sin\gamma + \sin\alpha\cos\gamma &
    \sin\beta\sin\gamma \\
    % % %
    \sin\alpha\sin\beta &
    - \cos\alpha\sin\beta & \cos\beta
    \epm \,.
\eeq
The matrix $\cR$ relates the Maurer--Cartan forms $L^A$ to the simpler one-forms $\ell^A$, with
\beq\begin{split}
    \ell^1 &= \sqrt{2}\,\sin\alpha\sin\beta\,d\gamma \,, \\
    \ell^2 &= \sqrt{2}\,\sin\alpha\,d\beta \,, \\
    \ell^3 &= \sqrt{2}\,d\alpha \,,
\end{split}\eeq
by a rotation. Since $\cR$ preserves $\delta^{AB}$ and $\epsilon^{ABC}$ (up to a sign), namely the invariant symbols of $\SU(2)$, we may interchangeably use either the left-invariant forms $L^A$ or $\ell^A$. \vspace{8pt}
% \beq
%     g = \exp{\left(\frac i2 \phi\,\sigma^3\right)} \exp{\left( \frac i2 \theta\,\sigma^2\right)} \exp{\left( \frac i2 \psi\,\sigma^3\right)} \,.
% \eeq
% so that the Maurer--Cartan forms read
% \beq\begin{split}
%     L^1 &= \frac1{\sqrt{2}}\left( \sin{\theta}\cos{\psi}\,d\phi - \sin{\psi}\,d\theta \right) \,, \\
%     L^2 &= \frac1{\sqrt{2}}\left( \sin{\theta}\sin{\psi}\,d\phi + \cos{\psi}\,d\theta \right) \,, \\
%     L^3 &= \frac1{\sqrt{2}}\left( \cos{\theta}\,d\phi + d\psi \right) \,.
% \end{split}\eeq

The fields of the non-linear $\sigma$\-model are instead taken to be the angles
\beq
    X^\mu = (\alpha,\beta,\gamma) \,, \quad\text{with}\quad \alpha,\beta\in[0,\pi]\,,\quad \gamma\in[0,2\pi) \,.
\eeq
We further choose the matrix $E$ to be as in \eqref{E_group}, so that the metric of the model takes the form
\beq
    G_{\mu\nu} = \kappa^2\delta_{AB}L^A_\mu L^B_\nu = \kappa^2\delta_{AB}\ell^A_\mu\ell^B_\nu \,.
\eeq
This yields a line element of the kind
\beq
    ds^2 = 2\kappa^2\left[ d\alpha^2 + \sin^2\alpha (d\beta^2 + \sin^2\beta\, d\gamma^2) \right]\,,
\eeq
which is that of the round three-sphere. Finally, as anticipated, the PCM does not include a non-trivial $B$\-field.

\subsubsection*{Example: The NATD of $\SU(2)$}
In the group case, with $E$ defined as in \eqref{E_group}, the matrix $M$ appearing in the NATD action \eqref{NATD_Action} reads
\beq
    M^{AB} = \kappa^2\delta^{AB} + \bbF^{AB} = \kappa^2\delta^{AB} + \sqrt{2}\,\epsilon^{ABC}v^C \,.
\eeq
Upon defining $x^A \defeq \sqrt{2}\,v^A$, with
\beq\label{x_param_group}\begin{split}
    x^1 &\defeq r\sin\beta\cos\gamma \,, \\
    x^2 &\defeq r\sin\beta\sin\gamma \,, \\
    x^3 &\defeq r\cos\beta \,,
\end{split}\eeq
we can rewrite the matrix $M$ and its inverse $M^{-1}$ as:
\beq\begin{split}
    M^{AB} &= \kappa^2\delta^{AB} + \epsilon^{ABC}x^C \,, \\
    (M^{-1})^{AB} &= \frac{1}{\kappa^2(\kappa^4 + r^2)} \left( \kappa^4\delta^{AB} + x^Ax^B - \kappa^2\epsilon^{ABC}x^C \right) \,.
\end{split}\eeq
As stated in Section \ref{Subsec:NonLin_Sigma}, the metric and the $B$\-field of the NATD model are given, respectively, by the symmetric and antisymmetric parts of the matrix $M^{-1}$. Consequently, our line element now reads
\beq\begin{split}
    ds^2 &= \frac{1}{\kappa^2(\kappa^4 + r^2)} \left( \kappa^4\delta^{AB} + x^Ax^B \right) dx^Adx^B \\
    &= \frac{1}{\kappa^2(\kappa^4 + r^2)} \left( \kappa^4(dr^2 + r^2d\Omega_2^2) + r^2dr^2 \right) \\
    &= \frac{dr^2}{\kappa^2} + \frac{\kappa^2r^2}{\kappa^4 + r^2}d\Omega_2^2 \,,
\end{split}\eeq
$d\Omega_2^2 = d\beta^2 + \sin^2\beta\,d\gamma^2$ being the standard line element on the two-sphere. The $B$\-field is instead given by
\beq
    B = -\frac12 \frac{\epsilon^{ABC}}{\kappa^4 + r^2} x^C dx^A\!\wedge\!x^B = - \frac{r^3}{\kappa^4 + r^2} {\rm Vol}(\Omega_2) \,,
\eeq
where ${\rm Vol}(\Omega_2) = \sin\beta\,d\beta\!\wedge\!d\gamma$ is the volume form of the unit two-sphere.

\subsubsection*{Example: The WZW model of $\SU(2)$}
As we have seen, the Wess--Zumino--Witten model is a conformal extension of the principal chiral model that also includes a non-trivial $B$\-field. Hence, adopting the same conventions and parametrisations as before, the model is characterised by the line element
\beq
    ds^2 = 2k \left[ d\alpha^2 + \sin^2\alpha (d\beta^2 + \sin^2\beta\, d\gamma^2) \right]\,,
\eeq
which is identical to that obtained in the PCM case.
As for the two-form, we know that its field strength is given by
\beq\begin{split}
    dB &= -\frac k6\,f_{ABC}L^A\!\wedge\!L^B\!\wedge\!L^C \\[3mm]
    &= +\frac k6\,f_{ABC}\ell^A\!\wedge\!\ell^B\!\wedge\!\ell^C \\[3mm]
    &= -4k\, \sin^2\alpha\sin\beta\,d\alpha\!\wedge\!d\beta\!\wedge\!d\gamma \,.
\end{split}\eeq
As a result, the final expression for the $B$\-field reads
\beq
    B = -2k\,(\alpha - \sin\alpha\cos\alpha)\sin\beta\,d\beta\!\wedge\!d\gamma \,.
\eeq

\subsubsection*{Example: The $\lambda$\-model of $\SU(2)$}
Using again the same conventions and parametrisations as for the PCM, the $\lambda$\-model action \eqref{lambda_Action} yields the line element
\beq
    ds^2 = 2k \left[ \frac{1+\lambda}{1-\lambda}d\alpha^2 + \frac{1-\lambda^2}{\Delta(\alpha)}\sin^2\alpha(d\beta^2 + \sin^2\beta\,d\gamma^2) \right]
\eeq
with $\Delta(\alpha) \defeq 1 + \lambda^2 - 2\,\lambda\cos{2\alpha}$, together with a $B$\-field
\beq
    B = - 2k \left( \alpha - \frac{(1-\lambda)^2}{\Delta(\alpha)}\sin\alpha\cos\alpha \right) \sin\beta\,d\beta\!\wedge\!d\gamma \,,
\eeq
both given by \eqref{metric_coset} and \eqref{Bfield_coset}, respectively. \vspace{8pt}

Let us now analyse the limits of this model. When the deformation parameter vanishes, one clearly recovers the conformal case, namely the results obtained for the (ungauged) WZW model. \vspace{8pt}

As for the NATD limit $\lambda\to1$, to avoid divergences one must instead expand for large values of $k$
\beq
    \lambda = 1 - \frac{\kappa^2}{k} + \cO(k^{-2}) \,, \qquad \alpha = \frac{r}{2k} + \cO(k^{-2}) \,.
\eeq
Substituting these expansions into the above metric and $B$\-field and taking $k\to\infty$ yields
\begin{subequations}\begin{align}
    ds^2 &= \frac{dr^2}{\kappa^2} + \frac{\kappa^2r^2}{\kappa^4 + r^2}(d\beta^2 + \sin^2\beta\,d\gamma^2) \,, \\
    B &= - \frac{r^3}{\kappa^4 + r^2} \sin\beta\,d\beta\!\wedge\!d\gamma \,,
\end{align}\end{subequations}
which are the same results found previously in the NATD case.

\subsection{Case 2: $\lambda$\-model for symmetric cosets}
\label{Subsec:CosetCase}

The other --- and, for our purposes, more interesting --- example of $\lambda$\-models is that of a model built on a coset space $\G/\H$. To illustrate this case, it is convenient to first split the generators of $\G$ as
\beq
    t^A = (t^\alpha,t^a) \,, \qquad t^a\in{\frak h} \,, \qquad t^\alpha\in{\frak m} \,,
\eeq
where ${\frak h}$ is the Lie algebra associated with the subgroup $\H\subset\G$ and ${\frak m}$ is its complement. Accordingly, the group index $A$ has been split into the Greek index $\alpha = 1, \dots, \dim(\G)-\dim(\H)$, labelling the coset $\G/\H$, and the lowercase Latin index $a = \dim(\G)-\dim(\H) + 1, \dots, \dim(\G)$, labelling the subgroup $\H$. In addition, we will assume the coset space $\G/\H$ to be symmetric (see footnote \ref{sym_cosets}). \vspace{8pt}

% It is convenient to choose the matrix $E$ to be of the form
% \beq\label{E_coset}
%     E^{AB} = \begin{pmatrix}
%         \cE^{\alpha\beta} & \0 \\
%         \0 & s\,\delta^{ab}
%     \end{pmatrix}\,,
% \eeq
% where $s$ is a parameter that is to be sent to zero after inserting \eqref{E_coset} into the $\lambda$\-model action \eqref{lambda_Action}. In this way, the action develops a local $\H$\-invariance, provided that the submatrix $\cE$ is invariant under the action of the group $\G$. As a result, the $\lambda$\-model now possesses $\dim(\H)$ redundant degrees of freedom, which must be eliminated by an appropriate choice of the group element $g$. \mc{(SEE BETTER WHY THIS HAPPENS)} \vspace{8pt}

% Consequently, after taking $s\to0$, the matrix parameter $\bblamb$ assumes the diagonal form
For this instance, we can chose the matrix $\bblamb$ to assume the form
\beq
    \bblamb^{AB} = \begin{pmatrix}
        \lambda\,\delta^{\alpha\beta} & \0 \\
        \0 & \delta^{ab}
    \end{pmatrix} \,, \qquad
    0 \leq \lambda < 1 \,,
\eeq
with the inverse of the scalar parameter given again by \eqref{Def:Lambda_par_group}.
% \beq
%     \lambda^{-1}\delta^{\alpha\beta} \defeq \delta^{\alpha\beta} + \frac{\cE^{\alpha\beta}}{k} \,.
% \eeq
This amounts to picking a matrix $E$ with non-vanishing components only in the coset directions, $E^{\alpha\beta} = \kappa^2\delta^{\alpha\beta}$. \vspace{8pt}

Setting $\lambda = 0$ yields the $\G/\H$ gauged Wess--Zumino--Witten model, whilst the limit $\lambda \to 1$ reduces to the non-Abelian T-dual of the principal chiral model on $\G/\H$, with the duality acting on the isometry group \(\G\). \vspace{8pt}

For this case,
% we will not dive into the  explicit examples of the construction of the models on a specific coset, as this would only involve more convoluted computations compared to the previous case.
we present the background fields of the $\lambda$\-deformed \emph{conformal} spheres\footnote{The conformal spheres differ from the geometric spheres in that they are obtained by gauging the diagonal action of the group --- as done for the WZW model --- rather than the left (or right) action, as occurs in the geometric case.} \cite{Demulder:2015lva}
\beq
    \CSl^n = \frac{\mathrm{SO}(n+1)_k}{\mathrm{SO}(n)_k} \qquad\text{for}\qquad n = 2, 3, 4 \,,
\eeq
which will be employed in deriving the type-II supergravity solutions presented in the upcoming sections. Here, once again, $k$ denotes the WZW level, while $\lambda$ is the usual deformation parameter, taking values in the interval $[0,1)$. However, this time we will not dive into the details of the construction, as this would only involve more convoluted computations.

\subsubsection{$\CSl^2$ model}
\label{Subsec:CS2_Model}

We begin by analysing the $\nicefrac{{\rm SO}(3)_k}{{\rm SO}(2)_k}$ model. This corresponds to a $\sigma$\-model whose target space is two-dimensional, parametrised by the coordinates $x$ and $\omega$, and whose antisymmetric field vanishes identically. \vspace{8pt}

It is convenient to introduce the frame
\begin{subequations}\label{Eq:frame2}\begin{align}
    {\frak e}^1 &= -2\,\lambda_- \left(\frac{dx}{\omega}-\frac{x\,d\omega}{\omega_+^2}\right) \,, \\
    {\frak e}^2 &= -2\,\lambda_+ \left(\frac{x\,dx}{\sqrt{\cal D}\,\omega}+\frac{\sqrt{\cal D}\,d\omega}{\omega_+^2}\right) \,,
\end{align}\end{subequations}
where, for brevity, we have defined the functions and constants
\begin{align}\label{Eq:functions2}
    {\cal D} \defeq 1 - x^2 \,, \qquad
    \omega_\pm \defeq \sqrt{1\pm\omega^2} \,, \qquad
    \lambda_\pm \defeq \sqrt{k\, \frac{1 \pm \lambda}{1 \mp \lambda}} \,.
\end{align}
The model also contains a scalar field, given by
\begin{equation}\label{scalarCS2}
    \Phi = - \frac12 \log \left( \frac{2\omega^2}{\omega_+^2} \right) \,.
\end{equation}
When evaluated in the frame \eqref{Eq:frame2}, the geometry and the scalar obey the relations
\begin{subequations}\label{betaFuncs2}\begin{align}
    \beta_\Phi &= R + 4\nabla^2\Phi - 4(\del\Phi)^2 = \nu \,, \label{betaScalar2} \\
    \beta_{g\,ab} &= R_{ab} + 2\nabla_a\nabla_b\Phi = - \mu \, \eta_{ab} \,, \label{betaMetric2}
\end{align}\end{subequations}
where $R$ and $R_{ab}$ denote, respectively, the Ricci scalar and the Ricci tensor. For later convenience, we have also defined the constants
\begin{equation}\label{defmunu}
    \mu \defeq \frac{1}{k}\frac{\lambda}{1-\lambda^2} \,, \qquad
    \nu \defeq \frac{1}{k}\frac{1+\lambda^2}{1-\lambda^2} \,.
\end{equation}
and we have set $\eta_{ab}={\rm diag}(-1,+1)$. \vspace{8pt}

From \eqref{betaMetric2} it is evident that the undeformed limit $\lambda=0$ yields $\beta_{g\,ab}=0$, signalling that the model becomes conformal in the absence of deformation. The underlying $\sigma$\-model enjoys the invariance
\begin{equation}\label{symmetrylambdak}
    \lambda \mapsto \lambda^{-1} \,, \qquad
    k \mapsto -k \,.
\end{equation}
which is manifest both in the frame \eqref{Eq:frame2} and in the quantities $\beta_\Phi$ and $\beta_{g\,ab}$. This reflects the symemtry \eqref{W/S_symmetry} of the $\lambda$\-model action. \vspace{8pt}

Furthermore, the frame forms satisfy the identities
\begin{equation}\label{conditionsCS2lambda}
    d(e^{-\Phi}{\frak e}^1) =  d(e^{-\Phi}{\frak e}^2) = 0 \,,
\end{equation}
a property that will prove essential when constructing the ans\"atze for the RR fields. \vspace{8pt}

Notably, in contrast to the $\SO(3)$ isometries present on a round two-sphere $\S^2$, the conformal sphere $\CSl^2$ only preserves a $\rm U(1)$ isometry for $\lambda=0$. In the presence of deformations, however, even this last continuous isometry is broken.

\subsubsection{$\CSl^3$ model}
\label{Subsec:CS3_Model}

We next consider the $3$\-dimensional case, $\nicefrac{{\rm SO}(4)_k}{{\rm SO}(3)_k}$. The target-space geometry, parametrised by the coordinates $x$, $y$ and $\omega$, can be described by the following set of dreibein:
\begin{subequations}\label{Eq:frame3}\begin{align}
    {\frak e}^1 &= \frac{2\,\lambda_-}{\sqrt{\cA}} \left(-\omega x\,dx + \frac{y}{\omega}dy + \frac{\cA}{\omega^2_+}d\omega \right) \,, \\
    {\frak e}^2 &= \frac{2\,\lambda_+}{\sqrt{\cA\cD}} \left(\cD\omega\,dx - \frac{xy}{\omega}dy + \frac{\cA x}{\omega^2_-}d\omega \right) \,, \\
    {\frak e}^3 &= \frac{2\,\lambda_+}{\sqrt{\cD}} \left(\frac{dy}{\omega} + \frac{y}{\omega^2_-}d\omega \right) \,,
\end{align}\end{subequations}
where $\cal D$, $\omega_\pm$ and $\lambda_\pm$ are defined in \eqref{Eq:functions2}, and we have further introduced
\begin{equation}\label{Eq:functions3}
    {\cal A} \defeq 1-x^2-y^2 \,.
\end{equation}
As in the previous case, the antisymmetric field is trivial and the model contains a scalar field, which now reads
\begin{equation}\label{scalarCS3}
    \Phi = -\frac12 \log \left(8\,\frac{\cA\omega^2}{\omega_+^4}\right) \,.
\end{equation}
Evaluated in the frame \eqref{Eq:frame3}, the quantities $\beta_\Phi$ and $\beta_{g\,ab}$ take the form
\begin{subequations}\label{betaFuncs3}\begin{align}
    \beta_\Phi &= R + 4\nabla^2\Phi - 4(\del\Phi)^2 = 3\,\nu \,, \label{betaScalar3}\\
    \beta_{g\,ab} &= R_{ab} + 2\nabla_a\nabla_b\Phi = - 2\mu \,\hat\eta_{ab} \,, \label{betaMetric3}
\end{align}\end{subequations}
with $\mu$ and $\nu$ given in \eqref{defmunu} and $\hat\eta_{ab} = {\rm diag}(-1,+1,+1)$. Both $\beta_\Phi$ and $\beta_{g\,ab}$, as well as the frame \eqref{Eq:frame3}, respect the symmetry \eqref{symmetrylambdak}. Once again, $\beta_{g\,ab}$ vanishes at $\lambda = 0$, confirming that the model becomes conformal in the undeformed limit. \vspace{8pt}

Moreover, the frame \eqref{Eq:frame3} satisfies the identities
\begin{equation}\label{conditionsCS3lambda}
    d(e^{-\Phi}{\frak e}^1) = 0 \,, \qquad
    d(e^{-\Phi}{\frak e}^1\wedge{\frak e}^3) = d(e^{-\Phi}{\frak e}^2\wedge{\frak e}^3) = 0 \,.
\end{equation}
the first and third of which will be crucial for the construction of type-II supergravity solutions. \vspace{8pt}

In this case, in contrast to the $\SO(4)$ isometries present on a round three-sphere $\S^3$, the conformal sphere $\CSl^3$ does not preserve any continuous isometry, not even in the absence of deformations.

\subsubsection{$\CSl^4$ model}
\label{Subsec:CS4_Model}

The final case we examine is the $\lambda$\-deformation of the $\nicefrac{{\rm SO}(5)_k}{{\rm SO}(4)_k}$ WZW model. Its four-dimensional target space, with coordinates $x$, $y$, $z$ and $\omega$, is described by the vierbein
\begin{subequations}\label{Eq:frame4}\begin{align}
    {\frak e}^1 &= -\frac{2\,\lambda_-}{\sqrt{\cA\cB\cD}} \left(\frac{\cB\cD}{\omega y}dx + x \left(\frac{\cD z^2}{\omega y^2} + \omega y^2\right)dy - \frac{\cA xz}{\omega y}dz - \frac{\cA\cB}{\omega_+^2 y}d\omega \right) \,, \\
    {\frak e}^2 &= \frac{2\,\lambda_+}{\sqrt{\cA\cB}} \left( \frac{\cB x}{\omega y}dx + \left(\frac{x^2z^2}{\omega y^2} - \omega y^2\right)dy + \frac{\cA z}{\omega y}dz + \frac{\cA\cB}{\omega_+^2 y}d\omega \right) \,, \\
    {\frak e}^3 &= \frac{2\,\lambda_-}{\sqrt{\cB\cD}} \left( \omega y\,dy + \frac{z}{\omega}dz + \frac{\cB}{\omega_+^2}d\omega \right) \,, \\
    {\frak e}^4 &=  -2\,\lambda_+ \left( \frac{dz}{\omega y} - \frac{z}{\omega_+^2 y}d\omega \right) \,,
\end{align}\end{subequations}
where $\cD$, $\omega_\pm$ and $\lambda_\pm$ are as in \eqref{Eq:functions2}, $\cA$ is as in \eqref{Eq:functions3}, and we have further defined
\begin{equation}
    \cB \defeq y^2 - z^2 \,.
\end{equation}
As is characteristic of this family of models, the antisymmetric field vanishes. The scalar field takes the form
\begin{equation}\label{scalarCS4}
    \Phi = - \frac12 \log \left(64\,\frac{\cA\cB\omega^4}{\omega_+^6} \right)
\end{equation}
and, together with the metric, satisfies
\begin{subequations}\label{betaFuncs4}\begin{align}
    \beta_\Phi &= R + 4\nabla^2\Phi - 4(\del\Phi)^2 = 6\,\nu \,, \label{betaScalar4}\\
    \beta_{g\,ab} &= R_{ab} + 2\nabla_a\nabla_b\Phi = - 3 \mu \, \tilde\eta_{ab} \,, \label{betaMetric4}
\end{align}\end{subequations}
with $\mu$ and $\nu$ given in \eqref{defmunu} and $\tilde\eta_{ab} = {\rm diag}(+1,-1,+1,-1)$. The symmetry \eqref{symmetrylambdak} remains valid for both the $\beta$\-functions above and the frame \eqref{Eq:frame4}, and the conformal case is again recovered in the limit $\lambda = 0$. \vspace{8pt}

As in the two previous examples, the frame obeys a set of useful identities, namely
\begin{equation}\label{conditionsCS4lambda}
    d(e^{-\Phi}{\frak e}^1\wedge{\frak e}^3) = d(e^{-\Phi}{\frak e}^2\wedge{\frak e}^4) = 0 \,, \qquad
    d(e^{-\Phi}{\frak e}^1\wedge{\frak e}^3\wedge{\frak e}^4) = 0 \,.
\end{equation}
Finally, in contrast to the $\SO(5)$ isometries present on a round four-sphere $\S^4$, the conformal sphere $\CSl^4$ does not preserve any continuous isometry, not even in the absence of deformations. \vspace{8pt}

In the following sections, we turn to the explicit construction of supergravity solutions, concentrating on geometries that contain undeformed $\AdS$ factors --- in particular, those of the form \eqref{GeometriesInGeneral}. As we will see, the properties \eqref{betaFuncs2}, \eqref{conditionsCS2lambda}, \eqref{betaFuncs3}, \eqref{conditionsCS3lambda}, \eqref{betaFuncs4} and \eqref{conditionsCS4lambda} are precisely what allows us to propose suitable ans\"atze for the supergravity fields.

% --------------------------------------------------
% --------------------------------------------------
% --------------------------------------------------
% SECTION 2: Solutions
% --------------------------------------------------
% --------------------------------------------------
% --------------------------------------------------
\section{Generating solutions: The recipe}
\label{Sec:Sols_recipe}

We now turn to the construction of solutions of type-IIA and type-IIB supergravities. For this purpose, the present section outlines the method that will be applied across the remainder of the chapter. As will shortly become clear, the strength of this approach lies in adopting ans\"atze for the Ramond--Ramond (RR) fields, thereby converting the task of solving relatively complicated partial differential equations into a considerably simpler one: solving algebraic systems for a finite set of constant parameters $\{c_i\}$. \vspace{8pt}

Let us consider a solution whose geometry takes the direct-product form
\beq
    \cM_{10-d} \times \CSl^{n_1} \times \dots \times \CSl^{n_k} \,, \qquad d = n_1 + \dots + n_k \,,
\eeq
where $\cM_{10-d}$ denotes a $(10-d)$\-dimensional Riemannian manifold and $\CSl^{n_i}$ are the $\lambda$\-deformed conformal spheres introduced at the end of the previous section, with $n_i = 2,3,4$. Because the target spaces $\CSl^{n_i}$ carry Euclidean signature, the timelike direction must be accommodated within $\cM_{10-d}$. Accordingly, the spacetime line-element can be expressed through a frame $(e^0,\dots,e^{10-d-1})$ as
\beq
    ds^2_\cM = - (e^0)^2 + (e^1)^2 + \dots + (e^{9-d})^2 \,.
\eeq
The remaining $d$ directions are identified with the frames of the respective $\CSl^{n_i}$ models, given in \eqref{Eq:frame2}, \eqref{Eq:frame3} or \eqref{Eq:frame4}. It is important to adopt distinct labellings for the coordinates of each $\CSl^{n_i}$ so that the different models can be kept clearly distinguished. \hspace{-1cm}\vspace{8pt}

We must now make some assumptions about the background fields. For simplicity, we will always take the Neveu--Schwarz (NS) two-form to be trivial, and the dilaton to be given by the sum of the scalars \eqref{scalarCS2}, \eqref{scalarCS3} and/or \eqref{scalarCS4} that characterise the subspaces $\CSl^{n_i}$:
\beq
    \Phi = \Phi_1 + \dots + \Phi_k \,, \qquad \Phi_i\in\CSl^{n_i} \,.
\eeq
This choice of dilaton, together with the vanishing of the NS two-form, is motivated by the dilaton equation \eqref{dilatonEOM} and by the properties \eqref{betaScalar2}, \eqref{betaScalar3} and \eqref{betaScalar4}, bearing in mind that the ten-dimensional geometry is a direct product of subspaces. It allows us to rewrite equation \eqref{dilatonEOM} as the sum of the beta-functions $\beta_{\Phi}$ associated with each $\lambda$\-model appearing in the embedding --- which are constants --- plus the Ricci scalar of the external space $\cM_{10-d}$. Similarly, the Einstein equations \eqref{EinsteinEOMs} simplify considerably owing to the properties \eqref{betaMetric2}, \eqref{betaMetric3} and \eqref{betaMetric4}. Notably, we will also find that this dilaton choice enables us to exploit the relations \eqref{conditionsCS2lambda}, \eqref{conditionsCS3lambda} and \eqref{conditionsCS4lambda} so as to construct suitable ans\"atze for the RR fields. \vspace{8pt}

Notice that, in principle, one could switch on an NS two-form. However, we refrain from doing so, since this would introduce further complications in the dilaton equation \eqref{dilatonEOM}, in the Einstein equations \eqref{EinsteinEOMs} and in the field equation \eqref{fieldeqnH}, where its field strength $H$ couples to the dilaton. The same reasoning will be adopted for every example throughout this chapter. \vspace{8pt}

The result of combining the equation of motion \eqref{dilatonEOM} for the dilaton and the properties \eqref{betaScalar2}, \eqref{betaScalar3} and \eqref{betaScalar4} is a constant negative curvature
\beq
    R_\cM \,\propto\, -\nu
\eeq
on $\cM_{10-d}$, holding for all values of the deformation parameter $\lambda$ in its fundamental domain $[0,1)$. \vspace{8pt}

The crucial point of our prescription, however, is the introduction of a specific ansatz for the RR fields
\begin{equation}\label{RRfields_generic}\begin{split}
    F_2 \,,\quad F_4 \qquad\qquad &\text{for type IIA} \,, \\
    F_1 \,,\quad F_3 \,, \quad F_5 \qquad\qquad &\text{for type IIB} \,,
\end{split}\end{equation}
expressed in terms of a set of real constant parameters $\{c_i\}$. This step will prove essential in yielding further information about the structure of $\cM_{10-d}$. \vspace{8pt}

The rationale behind the above choice lies in the specific form of the dilaton, written as the sum of the scalars $\Phi_i$, together with the properties \eqref{conditionsCS2lambda}, \eqref{conditionsCS3lambda} and \eqref{conditionsCS4lambda}. In particular, the ansatz is built from a \emph{closed} form supported entirely on the internal space $\CSl^{n_1} \times\dots\times \CSl^{n_k}$, whose Hodge dual with respect to the internal geometry is also closed. Such a form can be constructed as a suitable linear combination of wedge products of the internal frame components, weighted by $e^{-\Phi}$ --- owing again to the properties \eqref{conditionsCS2lambda}, \eqref{conditionsCS3lambda} and \eqref{conditionsCS4lambda}. The factor $e^{-\Phi}$ is essential, as it guarantees that $\cT_{\mu\nu}$ in equation~\eqref{EinsteinEOMsTmn}, and consequently the right-hand side of equation~\eqref{EinsteinEOMs}, is constant. The coefficients $\{c_i\}$, which are fixed by the equations of motion, appear as free parameters in these linear combinations. \vspace{8pt}

This ansatz simplifies considerably the Bianchi identities and Maxwell equations for the RR fields \eqref{RRformsEOM}. Together with equations~\eqref{betaMetric2}, \eqref{betaMetric3} and \eqref{betaMetric4}, it reduces the problem to a set of algebraic conditions, thereby eliminating the need to solve non-linear partial differential equations. Furthermore, the Ricci tensor of the external manifold then depends only on the constant parameters $\{c_i\}$,which permits external spaces that are direct products of Einstein manifolds. \vspace{8pt}
%  thereby allowing us to consider external spaces that are direct products of Einstein manifolds.

% In particular, we exploit these properties to construct a \emph{closed} form supported entirely on the internal space --- namely, on the $\CSl^{n_1} \times\dots\times \CSl^{n_k}$ sector of the geometry --- whose Hodge dual (taken within the internal space) is also closed. Furthermore, as will become explicit in the subsequent sections, the ansatz for each RR form includes a factor $e^{-\Phi}$ to ensure that $\cT_{\mu\nu}$ in equation~\eqref{EinsteinEOMsTmn}, and hence the right-hand side of equation~\eqref{EinsteinEOMs}, is constant. This constitutes a useful simplification which, in conjunction with equations~\eqref{betaMetric2}, \eqref{betaMetric3} and \eqref{betaMetric4}, allows us to avoid solving non-linear partial differential equations and instead focus on the transverse space $\cM_{10-d}$, which can be expressed as a direct product of Einstein manifolds. \vspace{8pt}

We now proceed to determine the constraints imposed by the type-II supergravity equations of motion on the constant parameters $\{c_i\}$ and the external space $\cM_{10-d}$. We begin by examining the RR field equations \eqref{RRformsEOM}. In view of the properties \eqref{conditionsCS2lambda}, \eqref{conditionsCS3lambda}, and \eqref{conditionsCS4lambda}, these translate into differential constraints on the wedge products constructed from the frame components of the external space. These constraints determine whether the transverse space admits a decomposition into a direct product of subspaces. \vspace{8pt}

Further information about the external space follows from the dilaton equation of motion \eqref{dilatonEOM}. Taking into account that the ten-dimensional geometry is the direct product of the $\lambda$\-deformed target spaces and $\cM_{10-d}$, together with the properties \eqref{betaScalar2}, \eqref{betaScalar3}, and \eqref{betaScalar4}, one obtains an expression for the Ricci curvature of $\cM_{10-d}$ in terms of the deformation parameter $\lambda$. \vspace{8pt}

A additional set of algebraic constraints arises from substituting our ansatz for the RR forms into the field equations \eqref{fieldeqnH} for the NS three-form field strength. \vspace{8pt}

Next, we turn to the internal components of the Einstein equations \eqref{EinsteinEOMs} and \eqref{EinsteinEOMsTmn}. Using the properties \eqref{betaMetric2}, \eqref{betaMetric3} and \eqref{betaMetric4}, these reduce to algebraic constraints on the constant parameters $\{c_i\}$. Similarly, the external components of the Einstein equations express the Ricci tensor\footnote{For convenience, we work in the basis $e^a$ $(a = 0 , \ldots , 9)$, so that the indices $a$, $b$ are flat.} $R_{ab}$ of $\cM_{10-d}$ in terms of the constants $\{c_i\}$. Consistency then demands that this expression agree with the one obtained from the dilaton equation. \vspace{8pt}

% We now wish to determine the constant parameters $\{c_i\}$ in such a way as to characterise the external manifold. A first set of (differential) constraints comes from inspecting equation~\eqref{RRformsEOM}, in view of equation~\eqref{conditionsCS2lambda}, and dictates how the transverse directions can be factorised. A further set is obtained by combining the Einstein equations \eqref{EinsteinEOMs} and \eqref{EinsteinEOMsTmn} with the identities \eqref{betaMetric2}, \eqref{betaMetric3} and \eqref{betaMetric4}, which yields the components of the Ricci tensor\footnote{For convenience, we work in the basis $e^a$ $(a = 0 , \ldots , 9)$, so that the indices $a$, $b$ are flat.} $R_{ab}$ on $\cM_{10-d}$ expressed in terms of the parameters $c_i$. Finally, a last set of (algebraic) constraints arises from substituting our ansatz for the RR forms into the remaining Einstein equations and into the field equations \eqref{fieldeqnH} for the NS three-form field strength. \vspace{8pt}

Crucially, the requirement that the RR fields be real imposes a restriction on the permitted range of $\lambda$. Depending on the case, this restriction may exclude the conformal limit $\lambda=0$, the non-Abelian T-dual limit $\lambda\to1$, or both. \vspace{8pt}

In the following sections, we will provide some explicit examples of type-II solutions in order to make the above steps clearer. We stress once more that our purpose is not to supply an exhaustive classification of all possible solutions, but rather to offer representative examples of each distinct type of geometry that we have uncovered.

% --------------------------------------------------
% --------------------------------------------------
% --------------------------------------------------
% SECTION 3: Solutions
% --------------------------------------------------
% --------------------------------------------------
% --------------------------------------------------
\section{Solutions involving only $\CSl^2$}
\label{Sec:Only_CS2}

We begin our presentation of solutions by discussing the construction of type-II backgrounds built from multiple copies of the two-dimensional model $\CSl^2$, introduced in Section \ref{Subsec:CS2_Model}. In order to make the general recipe of the previous section as transparent as possible, we will walk through the first examples regarding type IIA and type IIB in full detail. For the remaining solutions we will state the results, omitting some lengthy intermediate steps. The interested reader can refer to the paper \cite{Casale:2025jgm} for further technical details. We will not comment on those candidate solutions that, upon inspection, proved incompatible with our chosen framework. The same approach will then be adopted in the following sections for the higher-dimensional cases $\CSl^3$ and $\CSl^4$.  \vspace{8pt}

%%%%%%%%%%%%%%%%%%%%%%%%%%%%%%%%%%%

\subsection{Type-IIA on $\cM_6 \times \CSl^2 \times \CSl^2$}
\label{Subsubsec:IIA_M6CS2CS2}

To illustrate the procedure, we start from the case involving two copies of $\CSl^2$. The ten-dimensional geometry is taken to be of the direct-product form $\cM_6 \times \CSl^2 \times \CSl^2$, where the six-dimensional manifold $\cM_6$ will be characterised in due course. Since the time-like direction is placed within $\cM_6$, the corresponding line element, expressed in terms of the frame $(e^0 , \ldots , e^5)$, reads
\begin{equation}
    ds^2_{\cM_6} = - (e^0)^2 + (e^1)^2 + \ldots + (e^5)^2 \,.
\end{equation}
For the remaining four directions of the ten-dimensional spacetime we make the identifications $e^6 \to \mathfrak{e}^1$, $e^7 \to \mathfrak{e}^2$, $e^8 \to \mathfrak{e}^1$ and $e^9 \to \mathfrak{e}^2$, where $\mathfrak{e}^1$ and $\mathfrak{e}^2$ are given in \eqref{Eq:frame2}. In order to keep the two $\CSl^2$ factors distinct, we label their coordinates independently: $(x_1 , \omega_1)$ will parametrise the $\CSl^2$ space spanned by $(e^6 , e^7)$, and $(x_2 , \omega_2)$ the one spanned by $(e^8 , e^9)$. \vspace{8pt}

Two further working assumptions are introduced at this stage. The first --- which will be retained throughout all subsequent examples --- is that the Neveu--Schwarz (NS) two-form is set to zero. The second concerns the dilaton, which we take to be the sum of two copies of the scalar \eqref{scalarCS2}:
\begin{equation}
 \Phi = \Phi_1(\omega_1) + \Phi_2(\omega_2) = -\frac12 \log \left( \frac{2\omega_1^2}{\omega_{1+}^2} \right) - \frac12 \log \left( \frac{2\omega_2^2}{\omega_{2+}^2} \right) \,.
\end{equation}
Combining the property \eqref{betaScalar2} with the dilaton equation of motion \eqref{dilatonEOM} determines the curvature
\begin{equation}\label{curvatureM6}
    R_{\cM_6} = - 2 \nu \,,
\end{equation}
on $\cM_6$, which is constant and negative for every value of the parameter $\lambda$ in the interval $[0 , 1)$. \vspace{8pt}

More detailed information about the structure of $\cM_6$ emerges once a concrete ansatz for the RR fields is supplied. For the example at hand we choose
\begin{subequations}
\label{RRansatzEx311}
 \begin{align}
  F_2 & = 2\, e^{-\Phi} \big( c_1 e^{68} + c_2 e^{69} + c_3 e^{78} + c_4 e^{79} \big) \,,
  \\
  F_4 & = 2\, e^{-\Phi} e^{01} \wedge \big( c_5 e^{68} + c_6 e^{69} + c_7 e^{78} + c_8 e^{79} \big)
  \nonumber \\
  & + 2\, e^{-\Phi} e^{23} \wedge \big( c_9 e^{68} + c_{10} e^{69} + c_{11} e^{78} + c_{12} e^{79} \big)
  \\
  & + 2\, e^{-\Phi} e^{45} \wedge \big( c_{13} e^{68} + c_{14} e^{69} + c_{15} e^{78} + c_{16} e^{79} \big) \,, \nonumber
 \end{align}
\end{subequations}
where the coefficients $c_i$ $(i = 1 , \ldots , 16)$ are constants. To lighten the notation in our ans\"atze, we adopt the shorthand $e^{a_1\dots a_p} \defeq e^{a_1}\wedge\dots\wedge e^{a_p}$. \vspace{8pt}

The reasoning that motivates this ansatz was already outlined in the previous section and rests on the additive structure of the dilaton together with the properties \eqref{conditionsCS2lambda}. In the present context, and with \eqref{conditionsCS2lambda} in mind, we build a closed two-form that is entirely supported on the internal $\CSl^2 \times \CSl^2$ factor and consists of a linear combination of
\begin{equation*}
    e^{-\Phi} e^{68}\,, \qquad e^{-\Phi} e^{69}\,, \qquad e^{-\Phi} e^{78}\,, \qquad e^{-\Phi} e^{79}\,,
\end{equation*}
with constant relative coefficients. Indeed, by means of equation~\eqref{conditionsCS2lambda} one can show that
\[
d \left( e^{-\Phi} e^{68} \right) 
= \cancelto{0}{d \left( e^{-\Phi_1} e^6 \right)} \wedge \left( e^{-\Phi_2} e^8 \right) 
- \left( e^{-\Phi_1} e^6 \right) \wedge \cancelto{0}{d \left( e^{-\Phi_2} e^8 \right)} 
= 0 \, .
\]
An analogous argument holds for $e^{-\Phi} e^{69}$, $e^{-\Phi} e^{78}$, and $e^{-\Phi} e^{79}$, as well as for their Hodge duals taken within the internal space. 
In type-IIA supergravity this closed two-form can play the role of the RR flux $F_2$. A four-form flux $F_4$ is then generated by wedging it with two-forms that live on the external manifold $\cM_6$. As will become clear in the analysis that follows, the type-IIA equations of motion for the RR fields translate into constraints on the transverse space $\cM_6$. \vspace{8pt}

Equation~\eqref{RRformsEOM}, together with the property \eqref{conditionsCS2lambda}, shows that the equation of motion for $F_2$ is identically satisfied. The equation for $F_4$, on the other hand, yields the conditions
\begin{subequations}\label{dconstraintsM6CS2CS2_4}\begin{align}
    & de^{01} = 0 \quad\text{if at least one between}\quad c_5,c_6,c_7,c_8 \quad\text{is not zero,} \\
    & de^{23} = 0 \quad\text{if at least one between}\quad c_9,c_{10},c_{11},c_{12} \quad\text{is not zero,} \\
    & de^{45} = 0 \quad\text{if at least one between}\quad c_{13},c_{14},c_{15},c_{16} \quad\text{is not zero.}
\end{align}\end{subequations}
In an analogous manner, the equation for $F_6$ imposes
\begin{subequations}\label{dconstraintsM6CS2CS2_6}\begin{align}
    & de^{2345} = 0 \quad\text{if at least one between}\quad c_5,c_6,c_7,c_8 \quad\text{is not zero,} \\
    & de^{0145} = 0 \quad\text{if at least one between}\quad c_9,c_{10},c_{11},c_{12} \quad\text{is not zero,} \\
    & de^{0123} = 0 \quad\text{if at least one between}\quad c_{13},c_{14},c_{15},c_{16} \quad\text{is not zero.}
\end{align}\end{subequations}
The equation for $F_8$ further requires
\begin{equation}\label{dconstraintsM6CS2CS2_8}
    de^{012345}=0 \,,
\end{equation}
provided any of the coefficients $c_1 , \dots , c_4$ differs from zero. It is worth noting that equations~\eqref{dconstraintsM6CS2CS2_4} and \eqref{dconstraintsM6CS2CS2_6} together already imply equation~\eqref{dconstraintsM6CS2CS2_8}, so the latter holds whenever any RR form is turned on. Concrete realisations in which each of the above conditions is fulfilled will be presented later on. \vspace{8pt}

Turning to the gravitational sector, the Einstein equations \eqref{EinsteinEOMs}, \eqref{EinsteinEOMsTmn} combined with the identity \eqref{betaMetric2} determine the components of the Ricci tensor on $\cM_6$ in terms of the parameters $c_i$:
\begin{fleqn}\begin{subequations}\label{curvaturesM6CS2CS2}\begin{equation}
    R_{ab} = - \big( c^2_1 + \ldots + c^2_{16} \big) \eta_{ab} \eqdef -r_1\eta_{ab} \,, \quad\quad\;\, a, b = 0, 1 \,,
\end{equation}\begin{equation}\begin{split}
    R_{ab} &= \big( c^2_5 + c^2_6 + c^2_7 + c^2_8 + c^2_9 + c^2_{10} + c^2_{11} + c^2_{12} - c^2_1 - c^2_2 - c^2_3 - c^2_4 - c^2_{13} - c^2_{14} \\
    &- c^2_{15} - c^2_{16} \big) \delta_{ab} \eqdef r_2\delta_{ab} \,, \qquad\qquad\qquad\quad\;\, a, b = 2, 3 \,,
\end{split}\end{equation}\begin{equation}\begin{split}
    R_{ab} &= \big( c^2_5 + c^2_6 + c^2_7 + c^2_8 + c^2_{13} + c^2_{14} + c^2_{15} + c^2_{16} - c^2_1 - c^2_2 - c^2_3 - c^2_4 - c^2_9 - c^2_{10} \\ 
    &- c^2_{11} - c^2_{12} \big) \delta_{ab} \eqdef r_3\delta_{ab} \,, \qquad\qquad\qquad\quad\;\, a, b = 4, 5 \,.
\end{split}\end{equation}\end{subequations}\end{fleqn}
The remaining components of the Einstein equations give rise to the following constraints among the constants:
\begin{fleqn}\begin{subequations}\label{CconstraintsM6CS2CS2_2}\begin{equation}\begin{split}
    \mu &= c^2_1 + c^2_2 - c^2_3 - c^2_4 - c^2_5 - c^2_6 + c^2_7 + c^2_8 + c^2_9 + c^2_{10} - c^2_{11} - c^2_{12} + c^2_{13} + c^2_{14} \\
    & - c^2_{15} - c^2_{16} \,,
\end{split}\end{equation}\begin{equation}\begin{split}
    \mu &= c^2_1 - c^2_2 + c^2_3 - c^2_4 - c^2_5 + c^2_6 - c^2_7 + c^2_8 + c^2_9 - c^2_{10} + c^2_{11} - c^2_{12} + c^2_{13} - c^2_{14} \\
    &+ c^2_{15} - c^2_{16} \,,
\end{split}\end{equation}\begin{equation}\begin{split}
    0 &= c_1c_3 + c_2c_4 - c_5c_7 - c_6c_8 + c_9c_{11} + c_{10}c_{12} + c_{13}c_{15} + c_{14}c_{16} \,,
\end{split}\end{equation}\begin{equation}\begin{split}
    0 &= c_1c_2 + c_3c_4 - c_5c_6 - c_7c_8 + c_9c_{10} + c_{11}c_{12} + c_{13}c_{14} + c_{15}c_{16} \,.
\end{split}\end{equation}\end{subequations}\end{fleqn}
Finally, the field equation \eqref{fieldeqnH} for the NS three-form translates into
\begin{subequations}\label{CconstraintsM6CS2CS2_1}\begin{align}
    &c_8c_9 - c_7c_{10} - c_6c_{11} + c_5c_{12} - c_1c_{13} - c_2c_{14} - c_3c_{15} - c_4c_{16} = 0 \,, \\
    &c_1c_9 + c_2c_{10} + c_3c_{11} + c_4c_{12} - c_8c_{13} + c_7c_{14} + c_6c_{15} - c_5c_{16} = 0 \,, \\
    &c_1c_5 + c_2c_6 + c_3c_7 + c_4c_8 + c_{12}c_{13} - c_{11}c_{14} - c_{10}c_{15} + c_9c_{16} = 0 \,.
\end{align}\end{subequations}
The form of the Ricci tensor \eqref{curvaturesM6CS2CS2}, together with the differential conditions \eqref{dconstraintsM6CS2CS2_4}, \eqref{dconstraintsM6CS2CS2_6}, and \eqref{dconstraintsM6CS2CS2_8}, dictates whether the six-dimensional manifold $\cM_6$ factorises into a direct product of lower-dimensional spaces. We will construct explicit examples corresponding to some of the possibilities collected in table \eqref{Tab:SplitM6}.
\begin{longtable}{|c|c|c|}
    \hline
    \textbf{Split of $\cM_6$} & \textbf{Spacetime directions} & \textbf{Conditions} \\
    \hline\hline
    $\cM^t_6$ & $\cM^t_6: \quad e^0 , \ldots , e^5$ &   $de^{012345}=0 \quad \& \quad r_1 = -r_2 = -r_3$ \\
    \hline
    \multirow{2}{*}{$\cM^t_4 \times \cM_2$} & $\cM^t_4: \quad e^0 , \ldots , e^3$ & \multirow{2}{*}{$de^{0123} = de^{45} = 0 \quad \& \quad r_1 = - r_2$} \\
     & $\cM_2: \quad e^4 , \, e^5$ & \\
    \hline
    \multirow{2}{*}{$\cM^t_2 \times \cM_4$} & $\cM^t_2: \quad e^0 , \, e^1$ & \multirow{2}{*}{$de^{01} = de^{2345} = 0 \quad \& \quad r_2 = r_3$} \\
     & $\cM_4: \quad e^2 , \ldots , e^5$ & \\
    \hline
    \multirow{3}{*}{$\cM^t_2 \times \cM_2 \times \cM'_2$} & $\cM^t_2: \quad e^0 , \, e^1$ & \multirow{3}{*}{$de^{01} = de^{23} = de^{45} = 0$} \\
     & $\cM_2: \quad e^2 , \, e^3$ & \\
     & $\cM'_2: \quad e^4 , \, e^5$ &\\
     \hline
\caption{Decomposition of $\cM_6$ into subspaces and the associated conditions.}
    \label{Tab:SplitM6}
\end{longtable}
In the table, the superscript $t$ marks the factor that contains the time-like direction. The conditions listed in the third column amount to setting certain subsets of the coefficients $c_i$ to zero. For example, enforcing $de^{012345} = 0$ without separately demanding either of equations~\eqref{dconstraintsM6CS2CS2_4} or \eqref{dconstraintsM6CS2CS2_6} forces $c_5 = \ldots = c_{16} = 0$, which in turn guarantees $r_1 = - r_2 = - r_3$. Conversely, imposing $r_1 = - r_2 = - r_3$ from the outset leads to the same vanishing of those coefficients. In this situation $\cM^t_6$ can be chosen to be $\AdS_6$, or a direct product of a lower-dimensional AdS factor with hyperbolic spaces. Similar considerations apply to the other entries of the table. \vspace{8pt}

We also observe that the Ricci tensor \eqref{curvaturesM6CS2CS2} points to each subspace being an Einstein manifold, with
\begin{equation}\label{rconstraintsM6CS2CS2}
    -r_1 + r_2 + r_3 = -\nu \,, \qquad r_1>0 \,.
\end{equation}
This relation follows directly from equations~\eqref{curvatureM6} and \eqref{curvaturesM6CS2CS2}. \vspace{8pt}

In what follows we solve the system formed by \eqref{curvaturesM6CS2CS2}, \eqref{CconstraintsM6CS2CS2_2}, \eqref{CconstraintsM6CS2CS2_1} and \eqref{rconstraintsM6CS2CS2} in a selection of concrete cases. Taken together, these amount to $11$ independent constraints on a total of $19$ parameters, leaving a considerable freedom that we shall not exhaust. Although the symmetries of the equations could in principle be employed to narrow the parameter space, our strategy is instead to set to zero a chosen subset of the $c_i$ according to the specific factorisation of the external space that we wish to realise in each instance.

\subsubsection*{Example 1: $\cM_6 \simeq {\AdS_6,\; \AdS_4 \times H_2,\; \AdS_3\times H_3,\; \AdS_2 \times H_4,\; \AdS_2 \times H_2 \times H'_2}$}
\label{Example3111}

We begin by considering the case in which $F_4$ is set to zero, i.e. $c_5 = c_6 = \dots = c_{16} = 0$. The rationale for this choice was outlined below Table~\ref{Tab:SplitM6}. Under this assumption, equations~\eqref{CconstraintsM6CS2CS2_1} are trivially satisfied, while equations~\eqref{curvaturesM6CS2CS2} reduce to
\begin{equation}
    r_1 = - r_2 = - r_3 = c^2_1 + c^2_2 + c^2_3 + c^2_4 \,.
\end{equation}
Thus the Ricci tensor on $\cM_6$ is proportional to the Minkowski metric,
\begin{equation}
    R_{ab} = - r_1\eta_{ab}\,, \qquad a,b = 0,\dots,5\,,
\end{equation}
and one can choose $\cM_6$ to be one of the following geometries: ${\AdS_6}$, ${\AdS_4 \times H_2}$, ${\AdS_3\times H_3}$, ${\AdS_2 \times H_4}$ or ${\AdS_2 \times H_2 \times H'_2}$. The rest of the constraints become
\begin{subequations}\begin{align}
    & \mu = c^2_1 + c^2_2 - c^2_3 - c^2_4 = c^2_1 - c^2_2 + c^2_3 - c^2_4 \,, \\
    & 0 = c_1c_3 + c_2c_4 \,, \\
    & 0 = c_1c_2 + c_3c_4 \,, \\
    & r_1 = \frac\nu 3 \,.
\end{align}\end{subequations}
A simple solution to this system is obtained by retaining only $c_1$ and $c_4$ as non-zero constants:
\begin{align}
    c_1 = s_1 \sqrt{\frac\nu6 + \frac\mu2} \,, \qquad
    c_4 = s_4 \sqrt{\frac\nu6 - \frac\mu2} \,,
\end{align}
where $s_i = \pm 1$. The two sign choices reflect the invariance of the supergravity equations of motion under $F_p \to - F_p$, which in the present example acts independently on each component of the RR fields. These choices are not always physically innocuous: in supersymmetric settings, for instance, they can alter the amount of preserved supersymmetry. \vspace{8pt}

Demanding that the RR fields be real places a restriction on the allowed range of $\lambda$. Concretely, one needs $\nu \geq 3 \mu$, which is equivalent to
\begin{equation}
    0 \leq \lambda \leq \frac{1}{2} \big( 3 - \sqrt{5} \big) \,.
\end{equation}
This bound in particular excludes the non-Abelian T-dual limit $\lambda \to 1$.

\subsubsection*{Example 2: $\cM_6 \simeq {\AdS_4 \times (S^2, H_2)}$}
\label{Example3112}

When seeking a factorisation of the form $\cM_6 \simeq {\AdS_4} \times \cM_2$, equations~\eqref{dconstraintsM6CS2CS2_4} and \eqref{dconstraintsM6CS2CS2_6} dictate that one should set $c_5 = \dots = c_{12} = 0$. The reason is that keeping any of these coefficients non-zero would enforce $de^{01} = de^{23} = de^{2345} = de^{0145} = 0$, conditions that are incompatible with the desired product structure. An equivalent route to the same conclusion is to impose $r_1 = - r_2$ in equation~\eqref{curvaturesM6CS2CS2}, which once again forces $c_5 , \, \ldots \, , c_{12}$ to vanish. With this choice, the Ricci tensor on $\cM_6$ decomposes into two blocks,
\begin{subequations}\begin{align}
    R_{ab} &= -r_1\eta_{ab} \,, \qquad\;\, a, b = 0, 1, 2, 3 \,,
    \label{curvaturesM6CS2CS2Ex2AdS4}\\
    R_{ab} &= r_3\delta_{ab} \,, \qquad\quad\,\, a, b = 4, 5 \,, \label{curvaturesM6CS2CS2Ex2S2}
\end{align}\end{subequations}
where the curvature radii are given by
\begin{subequations}\begin{align}
    r_1 &= - r_2 = c^2_1 + c^2_2 + c^2_3 + c^2_4 + c^2_{13} + c^2_{14} + c^2_{15} + c^2_{16} \,,
    \\
    r_3 &= - c^2_1 - c^2_2 - c^2_3 - c^2_4 + c^2_{13} + c^2_{14} + c^2_{15} + c^2_{16} \,.
\end{align}\end{subequations}
The system of constraints on $c_i$ and $r_i$ that remains to be solved then reads
\begin{subequations}\begin{align}
    \mu & = c^2_1 + c^2_2 - c^2_3 - c^2_4 + c^2_{13} + c^2_{14} - c^2_{15} - c^2_{16} \,,
    \\
    \mu & = c^2_1 - c^2_2 + c^2_3 - c^2_4 + c^2_{13} - c^2_{14} + c^2_{15} - c^2_{16} \,,
    \\
    0 &= c_1c_3 + c_2c_4 + c_{13}c_{15} + c_{14}c_{16} \,,
    \\
    0 &= c_1c_2 + c_3c_4 + c_{13}c_{14} + c_{15}c_{16} \,,
    \\
    \nu & = 2 r_1 - r_3 \,.
\end{align}\end{subequations}
A natural starting point is to search for configurations with $r_3 > 0$, so that the two-dimensional factor can be taken to be a sphere. The simplest route is to switch off the RR two-form entirely, which yields
\begin{equation}\begin{gathered}
    c_{13} = s_{13} \sqrt{\frac{\nu + \mu}{2}} \,, \qquad
    c_{16} = s_{16} \sqrt{\frac{\nu - \mu}{2}} \,, \qquad
    r_1 = r_3 = \nu \,,
\end{gathered}\end{equation}
with $s_i = \pm 1$ and all other $c_i$ vanishing. This solution stays real throughout the fundamental domain $\lambda \in [0,1)$, and both $r_1$ and $r_3$ remain strictly positive there. Consequently, one may safely take $\cM_6 \simeq \rm{AdS_4 \times S^2}$, with the ${\AdS_4}$ factor normalised as in \eqref{curvaturesM6CS2CS2Ex2AdS4} and the $S^2$ as in \eqref{curvaturesM6CS2CS2Ex2S2}. \vspace{8pt}

A second family of solutions is obtained by keeping only $c_2$, $c_3$ and $c_{13}$ non-zero. Explicitly, we set
\begin{equation}\begin{gathered}
    c_2 = s_2 \sqrt{\frac\nu6 - \frac\mu6} \,, \qquad
    c_3 = s_3 \sqrt{\frac\nu6 - \frac\mu6} \,, \qquad
    c_{13} = s_{13} \sqrt{\mu} \,, \\
    r_1 = \frac13 (2\mu+\nu) \,, \qquad
    r_3 = \frac13 (4\mu-\nu)\,,
\end{gathered}\end{equation}
where the $s_i$ are sign choices. The requirement that $c_2$ and $c_3$ be real, together with the condition $r_3 > 0$, restricts $\lambda$ to the interval $[2-\sqrt{3}, 1)$. Within this range $\cM_2$ can be identified with $\rm S^2$. Note that the conformal point $\lambda=0$ lies outside this interval. At the boundary value $\lambda = 2-\sqrt{3}$ one has $r_3 = 0$, meaning that $\cM_2$ degenerates to a flat two-dimensional space. If instead one allows for a negatively curved internal factor, $r_3 < 0$, the parameter $\lambda$ is constrained to the complementary range $[0, 2-\sqrt{3})$. In this latter scenario the NATD limit $\lambda\to1$ is excluded, and $\cM_2$ can be chosen to be $\rm H_2$.

\subsubsection*{Example 3: $\cM_6 \simeq {\AdS_2 \times (T^4,\, \mathbb{CP}^2,\, S^4,\, S^2\!\times\!S'^2)}$}
\label{Example3113}

Setting $c_9 = c_{10} = \dots = c_{16} = 0$ steers the construction towards manifolds of the type ${\AdS_2 \times} \cM_4$, as can be read off from equations~\eqref{dconstraintsM6CS2CS2_4}, \eqref{dconstraintsM6CS2CS2_6} and \eqref{dconstraintsM6CS2CS2_8}. The virtue of this choice is that it avoids having to impose $de^{23} = de^{45} = de^{0145} = de^{0123} = 0$, which would be incompatible with the intended factorisation. The Ricci tensor on $\cM_6$ then splits according to
\begin{subequations}\label{RicciEx33}\begin{align}
    &R_{ab} = -r_1\eta_{ab} \,, \qquad\;\, a,b = 0,1 \,, \\
    &R_{ab} = r_2\delta_{ab} \,, \qquad\quad\; a,b = 2,3,4,5 \,,
\end{align}\end{subequations}
where the two curvature scales are expressed as
\begin{subequations}\begin{align}
    r_1 &= c^2_1 + c^2_2 + c^2_3 + c^2_4 + c^2_5 + c^2_6 + c^2_7 + c^2_8 \,,
    \\
    r_2 &= r_3 = - c^2_1 - c^2_2 - c^2_3 - c^2_4 + c^2_5 + c^2_6 + c^2_7 + c^2_8 \,.
\end{align}\end{subequations}
The remaining constraints relating the parameters $c_i$ and the $r_i$ are
\begin{subequations}\begin{align}
    \mu & = c^2_1 + c^2_2 - c^2_3 - c^2_4 - c^2_5 - c^2_6 + c^2_7 + c^2_8 \,,
    \\
    \mu & = c^2_1 - c^2_2 + c^2_3 - c^2_4 - c^2_5 + c^2_6 - c^2_7 + c^2_8 \,,
    \\
    0 &= c_1c_3 + c_2c_4 - c_5c_7 - c_6c_8 \,,
    \\
    0 &= c_1c_2 + c_3c_4 - c_5c_6 - c_7c_8 \,,
    \\
    0 &= c_1c_5 + c_2c_6 + c_3c_7 + c_4c_8 \,,
    \\
    \nu & = r_1 - 2r_2 \,.
\end{align}\end{subequations}
Among the various branches of solutions, a convenient one is obtained by setting $c_1 = c_4 = c_6 = c_7 = 0$, which leads to
\begin{equation}\begin{gathered}
    c_2 = s_2 \sqrt{\frac{\mu + \nu}{6} + \frac{c^2_5}{3}} \,, \qquad
    c_3 = s_3 \sqrt{\frac{\mu + \nu}{6} + \frac{c^2_5}{3}} \,, \qquad
    c_8 = s_8 \sqrt{\mu + c^2_5} \,, \\
    r_1 = \frac{1}{3} \big( 4 \mu + \nu + 8 c^2_5 \big) \,, \qquad
    r_2 = \frac{1}{3} \big( 2 \mu - \nu + 4 c^2_5 \big) \,,
\end{gathered}\end{equation}
with $s_i = \pm 1$ and $c_5$ left as a free parameter. This configuration stays real over the entire interval $\lambda \in [0 , 1)$, and the condition $r_2 \geq 0$ is met as long as
\begin{equation}
    c^2_5 \geq \frac{\nu - 2 \mu}{4} \geq 0 \,.
\end{equation}
Hence, for $c_5^2 > \frac{\nu - 2\mu}{4}$, the four-dimensional manifold $\cM_4$ may be identified with a four-sphere $\rm S^4$, a product of two two-spheres $\rm S^2 \times S'^2$, or the complex projective plane $\mathbb{CP}^2$. At the threshold value $c_5^2 = \frac{\nu - 2\mu}{4}$, one can instead regard $\cM_4$ as a four-torus $\rm T^4$.

\subsubsection*{Example 4: $\cM_6 \simeq {\AdS_2 \times \mathbb{CP}^2}$}
\label{Example3114}

As a final illustration within this class of backgrounds, we turn to the case defined by the relations $c_{13} = -c_9$, $c_{14} = - c_{10}$, $c_{15} = - c_{11}$ and $c_{16} = - c_{12}$. With this identification, the flux equation \eqref{RRformsEOM} for $F_4$ no longer implies \eqref{dconstraintsM6CS2CS2_4}, but rather
\begin{subequations}\begin{align}
    & de^{01} = 0 \qquad\qquad\,\, \text{if at least one between}\; c_5,c_6,c_7,c_8 \;\text{is not zero,} \\
    & d \big( e^{23} - e^{45} \big) = 0 \quad\text{if at least one between}\; c_9,c_{10},c_{11},c_{12} \;\text{is not zero,} \label{dconstraintsM6CS2CS2_4_CP2}
\end{align}\end{subequations}
while the equation for $F_6$ yields, in place of \eqref{dconstraintsM6CS2CS2_6},
\begin{subequations}\begin{align}
    & de^{2345} = 0 \qquad\qquad\qquad\quad\, \text{if at least one between}\; c_5,c_6,c_7,c_8 \;\text{is not zero,} \\
    & d\!\left( e^{01} \wedge \big( e^{23} - e^{45} \big) \right) = 0 \quad\text{if at least one between}\; c_9,c_{10},c_{11},c_{12} \;\text{is not zero.}
\end{align}\end{subequations}
The condition \eqref{dconstraintsM6CS2CS2_8}, on the other hand, continues to hold unchanged. \vspace{8pt}

The Ricci tensor retains the block-diagonal structure \eqref{RicciEx33}, but the values of $r_1$ and $r_2$ are now given by
\begin{subequations}\begin{align}
    r_1 &= c^2_1 + c^2_2 + c^2_3 + c^2_4 + c^2_5 + c^2_6 + c^2_7 + c^2_8 + 2c^2_9 + 2c^2_{10} + 2c^2_{11} + 2c^2_{12} \,,
    \\
    r_2 &= r_3 = - c^2_1 - c^2_2 - c^2_3 - c^2_4 + c^2_5 + c^2_6 + c^2_7 + c^2_8 \,.
\end{align}\end{subequations}
This pattern already suggests that the six-dimensional manifold factorises into the direct product of two Einstein spaces, of dimension two and four, with the two-dimensio-nal factor possessing negative curvature and including the time-like direction. The remaining algebraic constraints on the flux parameters read
\begin{subequations}\begin{align}
    \mu &= c_1^2 + c_2^2 - c_3^2 - c_4^2 - c_5^2 - c_6^2 + c_7^2 + c_8^2 + 2 c_9^2 + 2 c_{10}^2 - 2 c_{11}^2 - 2 c_{12}^2 \,, \\
    \mu &= c_1^2 - c_2^2 + c_3^2 - c_4^2 - c_5^2 + c_6^2 - c_7^2 + c_8^2 + 2 c_9^2 - 2 c_{10}^2 + 2 c_{11}^2 - 2 c_{12}^2 \,, \\
    0 &= c_1 c_9 + c_8 c_9 + c_2 c_{10} - c_7 c_{10} + c_3 c_{11} - c_6 c_{11} + c_4 c_{12} + c_5 c_{12} \,, \\
    0 &= c_1 c_5 + c_2 c_6 + c_3 c_7 + c_4 c_8 + 2 c_{10} c_{11} - 2 c_9 c_{12} \,, \\
    0 &= c_1 c_3 + c_2 c_4 - c_5 c_7 - c_6 c_8 + 2 c_9 c_{11} + 2 c_{10} c_{12} \,, \\
    0 &= c_1 c_2 + c_3 c_4 - c_5 c_6 - c_7 c_8 + 2 c_9 c_{10} + 2 c_{11} c_{12} \,, \\
    \nu &= r_1 - 2 r_2 \,.
\end{align}\end{subequations}
A viable solution is obtained through the following assignment of the constants,
\begin{equation}\begin{gathered}
    c_4 = s_4 \frac{\mu + \nu}{\sqrt{8\mu + 4\nu}} \,, \qquad
    c_8 = s_8 \frac{3\mu + \nu}{\sqrt{8\mu + 4\nu}} \,, \qquad
    c_{10} = s_{10} \frac{\sqrt{3\mu^2 + 4\mu\nu + \nu^2}}{2\sqrt{8\mu + 4\nu}} \,, \\[2mm]
    c_{11} = s_{11} \frac{\sqrt{3\mu^2 + 4\mu\nu + \nu^2}}{2\sqrt{8\mu + 4\nu}} \,, \qquad
    r_1 = 2\mu + \nu \,, \qquad
    r_2 = \mu \,,
\end{gathered}\end{equation}
with all other $c_i$ set to zero. Here $s_i = \pm 1$ and the signs obey $s_4s_8 + s_{10}s_{11} = 0$. The deformation parameter $\lambda$ ranges over the full interval $[0,1)$, and the solution remains real throughout this domain. According to the form of the Ricci tensor \eqref{RicciEx33}, the subspaces spanned by $(e^0 , e^1)$ and $(e^2 , e^3 , e^4 , e^5)$ are Einstein manifolds of negative and positive curvature, respectively. Moreover, the differential condition \eqref{dconstraintsM6CS2CS2_4_CP2} demands that the two-form $e^{23} - e^{45}$ be closed. Taken together, these facts permits the identification $\cM_6 = \AdS_2 \times \mathbb{CP}^2$, where the $\mathbb{CP}^2$ factor extends along $(e^2 , e^3 , e^4 , e^5)$ and $e^{23} - e^{45}$ plays the role of its K\"ahler form (see appendix~\ref{Sec:Appendix_Single_CS2s} for further details).

%%%%%%%%%%%%%%%%%%%%%%%%%%%%%%%%%%%

\subsection{Type-IIA on $\cM_4 \times \CSl^2 \times \CSl^2 \times \CSl^2$}
\label{Subsubsec:IIA_M4CS2CS2CS2}

A natural extension of the construction discussed so far is obtained by taking three copies of the $\CSl^2$ model (see Section \ref{Subsec:CS2_Model}). From the ten-dimensional perspective, the spacetime geometry then becomes the direct product
\begin{equation}
    \cM_4 \times \CSl^2 \times \CSl^2 \times \CSl^2 \,.
\end{equation}
The line element on $\cM_4$ --- which, as before, hosts the time-like direction --- is written in terms of the frame $(e^0,\dots,e^3)$ as
\begin{equation}
    ds^2_{\cM_4} = - (e^0)^2 + (e^1)^2 + (e^2)^2 + (e^3)^2 \,.
\end{equation}
The remaining six directions are accounted for by the identifications $e^4 \to \mathfrak{e}^1$, $e^5 \to \mathfrak{e}^2$; $e^6 \to \mathfrak{e}^1$, $e^7 \to \mathfrak{e}^2$; and $e^8 \to \mathfrak{e}^1$, $e^9 \to \mathfrak{e}^2$, with $\mathfrak{e}^1 , \, \mathfrak{e}^2$ taken from \eqref{Eq:frame2}. The three $\CSl^2$ factors are distinguished by three independent pairs of coordinates, which we denote by $(x_1,\omega_1)$, $(x_2,\omega_2)$ and $(x_3,\omega_3)$. We continue to work with a vanishing NS two-form and take the dilaton
\begin{equation}\label{Dilaton_222}
    \Phi = - \frac12 \log \left(\frac{2\omega_1^2}{\omega_{1+}^2}\right) - \frac12 \log \left(\frac{2\omega_2^2}{\omega_{2+}^2}\right) - \frac12 \log \left(\frac{2\omega_3^2}{\omega_{3+}^2}\right)
\end{equation}
to be the sum of the individual scalars of each $\CSl^2$ block. \vspace{8pt}

Using the dilaton equation of motion \eqref{dilatonEOM} together with \eqref{betaScalar2}, one deduces the scalar curvature of the four-dimensional factor $\cM_4$,
\begin{equation}\label{curvatureM4_222}
    R_{\cM_4} = -3\nu \,,
\end{equation}
which is constant and negative throughout the whole range $\lambda\in[0,1)$ of the deformation parameter. \vspace{8pt}

To probe the geometry of $\cM_4$ further, we recommend an explicit ansatz for the RR fields, guided by the logic laid out in section~\ref{Sec:Sols_recipe} below Equation~\eqref{RRfields_generic} and by the property \eqref{conditionsCS2lambda}. That is to say, one seeks a form that is supported entirely on the internal $\CSl^2 \times \CSl^2 \times \CSl^2$ factor, is closed, and whose internal Hodge dual is likewise closed. In the present setting, such a form can be built as a linear combination of the eight basis elements
\begin{equation*}\begin{split}
    e^{-\Phi} e^{468}\,,\qquad e^{-\Phi} e^{469}\,,\qquad e^{-\Phi} e^{478}\,,\qquad e^{-\Phi} e^{479}\,, \\
    e^{-\Phi} e^{568}\,,\qquad e^{-\Phi} e^{569}\,,\qquad e^{-\Phi} e^{578}\,,\qquad e^{-\Phi} e^{579}\,,
\end{split}\end{equation*}
with constant relative coefficients. It is essential that each term carries one leg in every $\CSl^2$ factor. Omitting any of the three would prevent the form from being closed, precisely because the dilaton \eqref{Dilaton_222} is the sum of all three scalars. As a result, the basic building block for the RR fluxes in this case is a three-form. The two-form $F_2$ lacks sufficient rank to accommodate legs in all three copies of $\CSl^2$ simultaneously, and we therefore set it to zero. The natural candidate in the type-IIA case is thus the RR four-form $F_4$. We adopt the ansatz
\begin{equation}\begin{split}
    F_4 & = 2\,e^{-\Phi} e^{2} \wedge \big( c_1 e^{468} + c_2 e^{469} + c_3 e^{478} + c_4 e^{479} \\
    & \hspace{1.8cm} + c_5 e^{568} + c_6 e^{569} + c_7 e^{578} + c_8 e^{579} \big) \\
    & +\, 2\,e^{-\Phi} e^{3} \wedge \big( c_9 e^{468} + c_{10} e^{469} + c_{11} e^{478} + c_{12} e^{479} \\
    &\hspace{1.8cm} + c_{13} e^{568} + c_{14} e^{569} + c_{15} e^{578} + c_{16} e^{579} \big) \,,
\end{split}\end{equation}
where the coefficients $c_i \, (i = 1 , \dots , 16)$ are constants. \vspace{8pt}

The equation of motion \eqref{RRformsEOM} for $F_4$, together with the identity \eqref{conditionsCS2lambda}, imposes the differential conditions
\begin{subequations}\label{dconstraintsM4CS2CS2CS2_4}\begin{align}
    & de^{2} = 0 \quad\text{if at least one between}\quad c_1, \dots, c_8 \quad\text{is not zero,} \\
    & de^{3} = 0 \quad\text{if at least one between}\quad c_9, \dots, c_{16} \quad\text{is not zero.}
\end{align}\end{subequations}
In complete analogy, the field equation for the RR six-form yields
\begin{subequations}\label{dconstraintsM4CS2CS2CS2_6}\begin{align}
    & de^{012} = 0 \quad\text{if at least one between}\quad c_9, \dots, c_{16} \quad\text{is not zero,} \\
    & de^{013} = 0 \quad\text{if at least one between}\quad c_1, \dots, c_8 \quad\text{is not zero.}
\end{align}\end{subequations}
Furthermore, the equation of motion \eqref{fieldeqnH} for the NS three-form $H$ translates into the single constraint
\begin{equation}\label{CconstraintsM4CS2CS2CS2_1}
    c_1c_{16} - c_2c_{15} - c_3c_{14} + c_4c_{13} - c_5c_{12} + c_6c_{11} + c_7c_{10} - c_8c_9 = 0 \,.
\end{equation}
From the Einstein equations \eqref{EinsteinEOMs}, \eqref{EinsteinEOMsTmn} one extracts the non-zero components of the Ricci tensor on $\cM_4$,
\begin{subequations}\label{curvaturesM4CS2CS2CS2_IIA}\begin{align}
    R_{ab} &= -\left( c_1^2 + \dots + c_{16}^2 \right) \eta_{ab} \eqdef -r_1\eta_{ab} \,, \qquad\quad a,b = 0,1 \,, \\
    R_{22} &= -R_{33} = c_1^2 + \dots + c_{8}^2 - c_9^2 - \dots - c_{16}^2 \,, \\
    R_{23} &= R_{32} = 2\,(c_1 c_9+c_2 c_{10}+c_3 c_{11}+c_4 c_{12}+c_5 c_{13}+c_6 c_{14}+c_7 c_{15}+c_8 c_{16}) \,.
\end{align}\end{subequations}
% The remaining Einstein equations, when combined with equation \eqref{betaMetric2}, give the following constraints
% \begin{fleqn}\begin{subequations}\label{CconstraintsM4CS2CS2CS2_2}\begin{equation}
%     0 = c_8c_9 - c_7c_{10} - c_6c_{11} + c_5c_{12} - c_4c_{13} + c_3c_{14} + c_2c_{15} - c_1c_{16} \,,
% \end{equation}\begin{equation}
%     0 = c_1 c_5+c_2 c_6+c_3 c_7+c_4 c_8+c_9 c_{13}+c_{10} c_{14}+c_{11} c_{15}+c_{12} c_{16} \,,
% \end{equation}\begin{equation}
%     0 = c_1 c_3+c_2 c_4+c_5 c_7+c_6 c_8+c_9 c_{11}+c_{10} c_{12}+c_{13} c_{15}+c_{14} c_{16} \,,
% \end{equation}\begin{equation}\begin{split}
%     0 &= c_1 c_2+c_3 c_4+c_5 c_6+c_7 c_8+c_9 c_{10}+c_{11} c_{12}+c_{13} c_{14}+c_{15} c_{16} \,,
% \end{split}\end{equation}\begin{equation}\begin{split}
%     \mu &= c_1^2+c_2^2+c_3^2+c_4^2-c_5^2-c_6^2-c_7^2-c_8^2+c_9^2+c_{10}^2+c_{11}^2+c_{12}^2 \\
%     &-c_{13}^2-c_{14}^2-c_{15}^2-c_{16}^2 \,,
% \end{split}\end{equation}\begin{equation}\begin{split}
%     \mu &= c_1^2+c_2^2-c_3^2-c_4^2+c_5^2+c_6^2-c_7^2-c_8^2+c_9^2+c_{10}^2-c_{11}^2-c_{12}^2 \\
%     &+c_{13}^2+c_{14}^2-c_{15}^2-c_{16}^2 \,,
% \end{split}\end{equation}\begin{equation}\begin{split}
%     \mu &= c_1^2-c_2^2+c_3^2-c_4^2+c_5^2-c_6^2+c_7^2-c_8^2+c_9^2-c_{10}^2+c_{11}^2-c_{12}^2 \\
%     &+c_{13}^2-c_{14}^2+c_{15}^2-c_{16}^2 \,.
% \end{split}\end{equation}\end{subequations}\end{fleqn}
The conditions \eqref{dconstraintsM4CS2CS2CS2_4} point naturally to a factorisation of $\cM_4$ into $\cM_4 = \cM^t_2 \times {\rm T^2}$, where $\cM^t_2$ is spanned by $(e^0 , \, e^1)$ and the torus occupies the $(e^2 , \, e^3)$ directions. In this situation the components $R_{22}, \, R_{33}, \, R_{23}$ and $R_{32}$ must all vanish, which amounts to two extra constraints. Combining \eqref{curvaturesM4CS2CS2CS2_IIA} with \eqref{curvatureM4_222} then gives
\begin{equation}\label{r1M4CS2CS2CS2_IIA}
    r_1 = \frac32 \nu \,.
\end{equation}
Taking into account also the relations that follow from the remaining Einstein equations --- which we omit here for brevity and refer to \cite{Casale:2025jgm} ---, one arrives at the solution
\begin{equation}\label{SolSec312}\begin{gathered}
    c_2 = s_2 \sqrt{\frac{\nu}{4} + \frac{\mu}{6}} \,, \qquad
    c_7 = s_7 \sqrt{\frac{\nu}{2} - \frac{\mu}{6}} \,, \qquad
    c_9 = s_9 \sqrt{\frac{\nu}{4} + \frac{2 \mu}{3}} \,, \\[5pt]
    c_{12} = s_{12} \sqrt{\frac{\nu}{4} - \frac{\mu}{3}} \,, \qquad
    c_{14} = s_{14} \sqrt{\frac{\nu}{4} - \frac{\mu}{3}} \,.
\end{gathered}\end{equation}
where all other $c_i$ are zero and the $s_i$ denote independent signs. This configuration remains real for every $\lambda \in [0,1)$. The structure of the Ricci tensor \eqref{curvaturesM4CS2CS2CS2_IIA} together with \eqref{r1M4CS2CS2CS2_IIA} shows that $\cM^t_2$ is an Einstein space of constant negative curvature, which makes ${\AdS_2}$ the natural identification. The full four-dimensional manifold is therefore $\cM_4 = {\AdS_2 \times T^2}$.

%%%%%%%%%%%%%%%%%%%%%%%%%%%%%%%%%%%

\subsection{Type-IIB on $\cM_4 \times \CSl^2 \times \CSl^2 \times \CSl^2$}
\label{Subsubsec:IIB_M4CS2CS2CS2}

The NS sector employed in the previous example \ref{Subsubsec:IIA_M4CS2CS2CS2} also furnishes solutions of type-IIB supergravity. The curvature of $\cM_4$ follows, as before, from the dilaton equation \eqref{dilatonEOM} and retains the same value reported in \eqref{curvatureM4_222}. What distinguishes the IIB setting is the choice of ansatz for the RR fields $F_1$, $F_3$ and $F_5$. \vspace{8pt}

Since the form degree of $F_1$ is too low to support legs along all three $\CSl^2$ factors --- as explained earlier, a form of at least rank three is required --- we set it to zero. For the remaining RR fluxes we propose
\begin{subequations}\label{M4CS2CS2CS2IIBRRAnsatz}\begin{align}
    F_3 & = 2\,e^{-\Phi} \big( c_1 e^{468} + c_2 e^{469} + c_3 e^{478} + c_4 e^{479} \nonumber \\
    & \hspace{1cm} + c_5 e^{568} + c_6 e^{569} + c_7 e^{578} + c_8 e^{579} \big) \,, \\
    % % %
    F_5 & = 2\,e^{-\Phi} (1 + \star) \, e^{23} \wedge \big( c_9 e^{468} + c_{10} e^{469} + c_{11} e^{478} + c_{12} e^{479} \nonumber \\
    & \hspace{1cm} + c_{13} e^{568} + c_{14} e^{569} + c_{15} e^{578} + c_{16} e^{579} \big) \,,
\end{align}\end{subequations}
where $c_1, \dots, c_{16}$ are constants to be fixed by the equations of motion. \vspace{8pt}

The field equation \eqref{RRformsEOM} for the self-dual five-form, combined with the property \eqref{conditionsCS2lambda}, leads to
\begin{equation}\label{dconstraintsM4CS2CS2CS2_5}
    de^{01} = 0 \,, \quad de^{23} = 0 \,,
\end{equation}
provided at least one of the coefficients $c_9, \dots, c_{16}$ is non-zero. Similarly, the equation for the RR seven-form demands
\begin{equation}\label{dconstraintsM4CS2CS2CS2_7}
    de^{0123} = 0
\end{equation}
whenever the RR sector is non-trivial. \vspace{8pt}

The field equations \eqref{fieldeqnH} for the NS three-form $H$ translate into the two algebraic conditions
% \begin{equation}\label{CconstraintsM4CS2CS2CS2_1_IIB}\begin{split}
%     0 &= c_1 (c_{16} - c_9) - c_2 (c_{15} + c_{10}) - c_3 (c_{14} + c_{11}) + c_4 (c_{13} - c_{12}) \\
%     &- c_5 (c_{13} + c_{12}) - c_6 (c_{14} - c_{11}) - c_7 (c_{15} - c_{10}) - c_8 (c_9 + c_{16}) \,,
% \end{split}\end{equation}
\begin{subequations}\label{CconstraintsM4CS2CS2CS2_1_IIB}\begin{align}
    0 &= c_1c_9 + c_2c_{10} + c_3c_{11} + c_4c_{12} + c_5c_{13}\ + c_6c_{14} + c_7c_{15} + c_8c_{16} \,, \\
    0 &= c_1c_{16} - c_2c_{15} - c_3c_{14} + c_4c_{13} - c_5c_{12} + c_6c_{11} + c_7c_{10} - c_8c_9 \,.
\end{align}\end{subequations}

The Ricci tensor on $\cM_4$ is extracted from the Einstein equations \eqref{EinsteinEOMs}, \eqref{EinsteinEOMsTmn} and takes the form
\begin{subequations}\label{curvaturesM4CS2CS2CS2_IIB}\begin{align}
    R_{ab} &= -\left( c_1^2 + \dots + c_{16}^2 \right) \eta_{ab} \eqdef -r_1\eta_{ab} \,, \hspace{3.55cm} a,b = 0,1 \,, \\
    R_{ab} &= -\left( c_1^2 + \dots + c_{8}^2 - c_9^2 - \dots - c_{16}^2 \right) \delta_{ab} \eqdef r_2\delta_{ab} \,, \qquad\quad\; a,b = 2,3 \,.
\end{align}\end{subequations}
The remaining components of the Einstein equations, together with the identity \eqref{betaMetric2}, yield the further constraints
\begin{fleqn}\begin{subequations}\label{CconstraintsM4CS2CS2CS2_2_IIB}\begin{equation}
    0 = c_1 c_5 + c_2 c_6 + c_3 c_7 + c_4 c_8 + c_9 c_{13} + c_{10} c_{14} + c_{11} c_{15} + c_{12} c_{16} \,,
\end{equation}\begin{equation}
    0 = c_1 c_3 + c_2 c_4 + c_5 c_7 + c_6 c_8 + c_9 c_{11} + c_{10} c_{12} + c_{13} c_{15} + c_{14} c_{16} \,,
\end{equation}\begin{equation}
    0 = c_1 c_2 + c_3 c_4 + c_5 c_6 + c_7 c_8 + c_9 c_{10} + c_{11} c_{12} + c_{13} c_{14} + c_{15} c_{16} \,,
\end{equation}\begin{equation}\begin{split}
    \mu &= c_1^2 + c_2^2 + c_3^2 + c_4^2 - c_5^2 - c_6^2 - c_7^2 - c_8^2 + c_9^2 + c_{10}^2 + c_{11}^2 + c_{12}^2 \\
    &- c_{13}^2 - c_{14}^2 - c_{15}^2 - c_{16}^2 \,,
\end{split}\end{equation}\begin{equation}\begin{split}
    \mu &= c_1^2 + c_2^2 - c_3^2 - c_4^2 + c_5^2 + c_6^2 - c_7^2 - c_8^2 + c_9^2 + c_{10}^2 - c_{11}^2 - c_{12}^2 \\
    &+ c_{13}^2 + c_{14}^2 - c_{15}^2 - c_{16}^2 \,,
\end{split}\end{equation}\begin{equation}\begin{split}
    \mu &= c_1^2 - c_2^2 + c_3^2 - c_4^2 + c_5^2 - c_6^2 + c_7^2 - c_8^2 + c_9^2 - c_{10}^2 + c_{11}^2 - c_{12}^2 \\
    &+ c_{13}^2 - c_{14}^2 + c_{15}^2 - c_{16}^2 \,.
\end{split}\end{equation}\end{subequations}\end{fleqn}
Moreover, combining \eqref{curvaturesM4CS2CS2CS2_IIB} with \eqref{curvatureM4_222} one obtains the relation
\begin{equation}
    r_2 = r_1 - \frac32\nu \,.
\end{equation}
We now present a selection of explicit solutions to this system of equations.

\subsubsection*{Example 1: $\cM_4 \simeq \AdS_2\times S^2$}
\label{Example3131}
A first solution emerges from the choice
\begin{equation}\begin{gathered}
    c_5 = \frac12 s_5 \sqrt{\frac{3\nu(4\mu + 3\nu)}{4\mu + 6\nu}} \,,\qquad
    c_8 = s_8 \frac{3\nu}{2\sqrt{4\mu + 6\nu}} \,,\qquad
    c_9 = s_9 \frac{4\mu + 3\nu}{2\sqrt{4\mu + 6\nu}} \,,\\[2mm]
    c_{12} = \frac12 s_{12} \sqrt{\frac{3\nu(4\mu + 3\nu)}{4\mu + 6\nu}} \,,\qquad
    r_1 = \mu + \frac{3\nu}{2} \,,\qquad 
    r_2 = \mu \,,
\end{gathered}\end{equation}
with all remaining $c_i$ set to zero. The sign factors $s_i = \pm 1$ satisfy $s_8 s_9 = s_5 s_{12}$. In view of \eqref{dconstraintsM4CS2CS2CS2_5}, the four-dimensional manifold $\cM_4$ can be taken to split as $\AdS_2 \times S^2$, where the $\AdS_2$ factor is aligned with $(e^0 , e^1)$ and is normalised according to $R_{ab} = - r_1 \eta_{ab}$, while the $S^2$ lies along $(e^2 , e^3)$ with $R_{ab} = r_2 \delta_{ab}$. The full ten-dimensional geometry is then $\AdS_2 \times S^2 \times \CSl^2 \times \CSl^2 \times \CSl^2$, and the configuration remains real throughout the whole range $\lambda \in [0 , 1)$.

\subsubsection*{Example 2: $\cM_4 \simeq \AdS_2\times T^2$}
\label{Example3132}
A further interesting possibility is obtained by setting $r_2 = 0$. In this case the Ricci tensor \eqref{curvaturesM4CS2CS2CS2_IIB} suggests that $\cM_4$ factorises as $\cM^t_2 \times {\rm T^2}$, where $\cM^t_2$ is a negatively curved Einstein space spanned by $(e^0 , e^1)$ and the torus $\rm T^2$ occupies the $(e^2 , e^3)$ directions. The natural choice for $\cM^t_2$ is $\AdS_2$, normalised so that $R_{ab} = - r_1 \eta_{ab}$. A consistent assignment of the flux parameters is then
\begin{equation}\label{SolSec313Ex2}\begin{gathered}
    c_1 = s_1 \sqrt{\frac{3 \nu}{8} + \frac{\mu}{2}} \,, \qquad
    c_8 = s_8 \sqrt{\frac{3 \nu}{8} - \frac{\mu}{2}} \,, \\[5pt]
    c_{11} = s_{11} \sqrt{\frac{3 \nu}{8}} \,, \qquad
    c_{14} = s_{14} \sqrt{\frac{3 \nu}{8}} \,, \qquad
    r_1 = \frac{3\nu}2 \,.
\end{gathered}\end{equation}
with $s_i = \pm 1$. This configuration is real for every $\lambda \in [0,1)$ and yields a ten-dimensional geometry of the form $\AdS_2 \times T^2 \times \CSl^2 \times \CSl^2 \times \CSl^2$.

\subsubsection*{Comment}
It is worth mentioning that the solution presented above is not the T-dual of the one given in equation~\eqref{SolSec312}. Of course, the type-IIB equations of motion can also be solved by taking the $c_i$ exactly as in \eqref{SolSec312}, in which case the two backgrounds become T-dual partners. On the other hand, also the example of section~\ref{Subsubsec:IIA_M4CS2CS2CS2} admits an alternative branch where the parameters are chosen as in \eqref{SolSec313Ex2}, and this branch is precisely the T-dual of the type-IIB solution given here.

\subsubsection*{Example 3: $\cM_4 \simeq \AdS_2\times H_2$}
\label{Example3133}
A third branch is identified by taking
\begin{equation}\begin{gathered}
    c_3 = s_3 \sqrt{\frac{3\nu}8} \,, \qquad
    c_6 = s_6 \sqrt{\frac{3\nu}8} \,, \qquad
    c_9 = s_9 \sqrt{\mu} \,, \\[5pt]
    r_1 = \frac14(4\mu + 3\nu) \,, \qquad
    r_2 = \frac14(4\mu - 3\nu) \,,
\end{gathered}\end{equation}
with $s_i = \pm 1$ and all other $c_i$ vanishing. This configuration is real over the entire interval $0 \leq \lambda < 1$. One observes, however, that $r_1 > 0$ whereas $r_2 < 0$ for every $\lambda \in [0 , 1)$. In the light of this, and bearing in mind the differential condition \eqref{dconstraintsM4CS2CS2CS2_5} together with the block structure of the Ricci tensor \eqref{curvaturesM4CS2CS2CS2_IIB}, one may legitimately choose the factorisation $\cM_4 = {\AdS_2 \times H_2}$. The resulting ten-dimensional geometry is therefore $\AdS_2 \times H_2 \times \CSl^2 \times \CSl^2 \times \CSl^2$.

\subsubsection*{Example 4: $\cM_4 \simeq \AdS_4$}
\label{Example3134}
Finally, one may seek a configuration in which the external space contains an $\AdS_4$ factor. Inspecting \eqref{M4CS2CS2CS2IIBRRAnsatz}, \eqref{dconstraintsM4CS2CS2CS2_5} and the form of the Ricci tensor \eqref{curvaturesM4CS2CS2CS2_IIB}, it becomes clear that this requires switching off the self-dual five-form entirely and imposing $r_2 = - r_1$. A solution fulfilling these requirements is given by
\begin{equation}\begin{gathered}
    c_1 = s_1 \sqrt{\frac{3 \nu}{8} + \frac{\mu}{2}} \,, \qquad
    c_8 = s_8 \sqrt{\frac{3 \nu}{8} - \frac{\mu}{2}} \,, \qquad
    r_1 = - r_2 = \frac{3 \nu}{4} \,,
\end{gathered}\end{equation}
\noindent where $s_i = \pm 1$ and all other $c_i$ vanish. The constants $c_1$ and $c_8$ stay real throughout the whole range $\lambda \in [0,1)$. The resulting ten-dimensional background is of the type $\AdS_4 \times \CSl^2 \times \CSl^2 \times \CSl^2$.

%%%%%%%%%%%%%%%%%%%%%%%%%%%%%%%%%%%

\subsection{Type-IIA on $\cM_2 \times \CSl^2 \times \CSl^2 \times \CSl^2 \times \CSl^2$}
\label{Subsubsec:IIA_M2CS2CS2CS2CS2}

We now proceed, following the same logic as in the previous subsections, to embed four copies of $\CSl^2$ into type-IIA supergravity. The ten-dimensional spacetime is taken to be the direct product
\begin{equation}
    \cM_2 \times \CSl^2 \times \CSl^2 \times \CSl^2 \times \CSl^2 \,.
\end{equation}
The two-dimensional manifold $\cM_2$ is spanned by $(e^0,\,e^1)$ and its line element reads
\begin{equation}
    ds^2_{\cM_2} = - (e^0)^2 + (e^1)^2 \,.
\end{equation}
The remaining eight directions are obtained by identifying $e^2 \to \mathfrak{e}^1$, $e^3 \to \mathfrak{e}^2$; $e^4 \to \mathfrak{e}^1$, $e^5 \to \mathfrak{e}^2$; $e^6 \to \mathfrak{e}^1$, $e^7 \to \mathfrak{e}^2$; and $e^8 \to \mathfrak{e}^1$, $e^9 \to \mathfrak{e}^2$. Each $\CSl^2$ factor is parametrised by its own pair of coordinates $(x_i,\omega_i)$, with $i = 1, \dots, 4$. The dilaton is again a sum of the individual scalars,
\begin{equation}\label{Dilaton_2222}
    \Phi = - \frac12 \log \left(\frac{2\omega_1^2}{\omega_{1+}^2}\right) - \frac12 \log \left(\frac{2\omega_2^2}{\omega_{2+}^2}\right) - \frac12 \log \left(\frac{2\omega_3^2}{\omega_{3+}^2}\right) - \frac12 \log \left(\frac{2\omega_4^2}{\omega_{4+}^2}\right) \,,
\end{equation}
and the NS two-form is, as always, set to zero. \vspace{8pt}

The scalar curvature of $\cM_2$ follows from the dilaton equation of motion \eqref{dilatonEOM} together with the identity \eqref{betaScalar2}, giving
\begin{equation}\label{curvatureM4_2222}
    R_{\cM_2} = -4\nu \,.
\end{equation}
As in all previous examples, this curvature is constant and negative across the entire range $\lambda \in [0,1)$ of the deformation parameter. \vspace{8pt}

To extract further information about $\cM_2$, we need to suggest an ansatz for the RR sector. Because a form must carry at least one leg in each of the four $\CSl^2$ copies to be closed --- a consequence of the dilaton being the sum of all four scalars --- the lowest admissible rank is four. We therefore set $F_2 = 0$ and propose
\begin{equation}\begin{split}
    F_4 & = 2\,e^{-\Phi} \big( c_1 e^{2468} + c_2 e^{2469} + c_3 e^{2478} + c_4 e^{2479} + c_5 e^{2568} + c_6 e^{2569} \\
    &\hspace{1.1cm}+ c_7 e^{2578} + c_8 e^{2479} + c_9 e^{3468} + c_{10} e^{3469} + c_{11} e^{3478} + c_{12} e^{3479} \\
    &\hspace{1.1cm}+ c_{13} e^{3568} + c_{14} e^{3569} + c_{15} e^{3578} + c_{16} e^{3479} \big) \,.
\end{split}\end{equation}
Here $c_1,\dots,c_{16}$ are constants to be fixed by the equations of motion. By virtue of \eqref{conditionsCS2lambda}, the Bianchi identity \eqref{RRformsEOM} for $F_4$ is identically satisfied. The equation for the RR six-form, on the other hand, imposes the differential condition
\begin{equation}\label{dconstraintsM2CS2CS2CS2CS2_4}
    de^{01} = 0 \,,
\end{equation}
whenever $F_4$ is non-vanishing.
% Moreover, the second formula in \eqref{fieldeqnH} gives
% \begin{equation}\label{CconstraintsM2CS2CS2CS2CS2_1}
%     0 = c_1c_{16} - c_2c_{15} - c_3c_{14} + c_4c_{13} - c_5c_{12} + c_6c_{11} + c_7c_{10} - c_8c_9 \,.
% \end{equation}
The Einstein equations \eqref{EinsteinEOMs} and \eqref{EinsteinEOMsTmn}, combined with \eqref{betaMetric2}, determine the Ricci tensor on $\cM_2$,
\begin{equation}\label{curvatureM2CS2CS2CS2CS2}
    R_{ab} = -\left( c_1^2 + \dots + c_{16}^2 \right) \eta_{ab} \eqdef -r\eta_{ab} \,, \qquad a,b = 0,1 \,.
\end{equation}
Thus $\cM_2$ is an Einstein space of constant negative curvature, and making use of \eqref{curvatureM4_2222} one obtains the relation
\begin{equation}\label{rcurvatureM2CS2CS2CS2CS2}
    r = 2\nu \,.
\end{equation}

Taking into account also the remaining Einstein equations and the field equations for the NS two-form, the full system is solved by
\begin{equation}\begin{gathered}
    c_1 = s_1 \sqrt{\frac{\nu}{2} + \frac{3 \mu}{4}} \,, \qquad
    c_4 = s_4 \sqrt{\frac{\nu}{2} - \frac{\mu}{4}} \,, \\[5pt]
    c_{14} = s_{14} \sqrt{\frac{\nu}{2} - \frac{\mu}{4}} \,, \qquad
    c_{15} = s_{15} \sqrt{\frac{\nu}{2} - \frac{\mu}{4}} \,,
\end{gathered}\end{equation}
with $s_i = \pm 1$ and all remaining $c_i$ set to zero. This configuration is real for every $\lambda \in [0,1)$. Identifying $\cM_2$ with ${\AdS_2}$, normalised according to \eqref{curvatureM2CS2CS2CS2CS2} and \eqref{rcurvatureM2CS2CS2CS2CS2}, the full ten-dimensional geometry becomes $\AdS_2 \times \CSl^2 \times \CSl^2 \times \CSl^2 \times \CSl^2$.

% --------------------------------------------------
% --------------------------------------------------
% --------------------------------------------------
% SECTION 4: Solutions
% --------------------------------------------------
% --------------------------------------------------
% --------------------------------------------------
% \section{Solutions involving only $\CSl^3$ or $\CSl^4$}
\section{Other classes of solutions}
\label{Sec:Other_Sols}
We now turn to further AdS backgrounds that arise as new families of solutions to type-II supergravity. These are characterised by an internal space built from factors that are exclusively $\CSl^3$, exclusively $\CSl^4$, or mixings of $\CSl^n$ with $n=2,3,4$. As before, for the sake of conciseness we will sometimes omit the full list of derived constraints on the constant parameters $c_i$, and record only those most relevant for understanding the physics and geometry of the solution. For further technical details of the computation, we refer the reader to \cite{Casale:2025jgm}.

%%%%%%%%%%%%%%%%%%%%%%%%%%%%%%%%%%%

\subsection{Type-IIA on $\cM_4 \times \CSl^3 \times \CSl^3$}
\label{Subsubsec:IIA_M4CS3CS3}
We begin with the $\CSl^3$ model of Sec.~\ref{Subsec:CS3_Model} and construct type-IIA solutions on the ten-dimensional product $\cM_4 \times \CSl^3 \times \CSl^3$. In terms of the frame $(e^0,\dots,e^3)$ the metric on the four-dimensional manifold $\cM_4$ reads
\begin{equation}
    ds^2_{\cM_4} = - (e^0)^2 + (e^1)^2 + (e^2)^2 + (e^3)^2 \,.
\end{equation}
For the remaining six directions we make the identifications $e^4\to\mathfrak{e}^1$, $e^5\to\mathfrak{e}^2$, $e^6\to\mathfrak{e}^3$, $e^7\to\mathfrak{e}^1$, $e^8\to\mathfrak{e}^2$ and $e^9\to\mathfrak{e}^3$, with $\frak e^1$, $\frak e^2$ and $\frak e^3$ given by \eqref{Eq:frame3}. The two $\CSl^3$ factors are distinguished by the coordinate sets $(x_1, y_1, \omega_1)$ and $(x_2, y_2, \omega_2)$. We take the dilaton to be
\begin{equation}
    \Phi = - \frac12 \log \left(8\,\frac{\cA_1\omega_1^2}{\omega_{1+}^4}\right) - \frac12 \log \left(8\,\frac{\cA_2\omega_2^2}{\omega_{2+}^4}\right) \,,
\end{equation}
i.e.\ a sum of two copies of the scalar \eqref{scalarCS3}. \vspace{8pt}

As in the previous section, the NS sector already reveals key features of $\cM_4$. The dilaton equation \eqref{dilatonEOM} together with \eqref{betaScalar3} forces
\begin{equation}\label{curvatureM4_CS3CS3}
    R_{\cM_4} = - 6\nu \,.
\end{equation}
showing that $\cM_4$ has constant negative curvature for the whole range $\lambda\in[0,1)$. \vspace{8pt}

To learn more about $\cM_4$ we turn to the RR sector. Motivated by \eqref{conditionsCS3lambda} we set
\begin{subequations}\begin{align}
    F_2 & = 2\,e^{-\Phi} \, c_1 e^4 \wedge e^7 \,, \\
    % % %
    F_4 & = 2\,e^{-\Phi} \big( c_2 e^{5689} + c_3 e^{0147} + c_4 e^{2347} + c_5 e^{3567} + c_6 e^{3489} \big) \,,
\end{align}\end{subequations}
with constant parameters $c_1,\dots,c_6$. Equation \eqref{RRformsEOM} together with \eqref{conditionsCS3lambda} then imposes
\begin{subequations}\label{dconstraintsM4CS3CS3_4}\begin{align}
    & de^{0123} = 0 \qquad\quad\,\, \text{if at least one of the}\; c_1, c_2 \;\text{is not zero,} \label{dconstraintsM4CS3CS3_4eq1} \\
    & de^{01} = de^{23} = 0 \quad\text{if at least one of the}\; c_3, c_4 \;\text{is not zero,} \label{dconstraintsM4CS3CS3_4eq2} \\
    & de^{012} = de^3 = 0 \quad\text{if at least one of the}\; c_5, c_6 \;\text{is not zero.} \label{dconstraintsM4CS3CS3_4eq3}
\end{align}\end{subequations}
Notice that \eqref{dconstraintsM4CS3CS3_4eq2} and \eqref{dconstraintsM4CS3CS3_4eq3} each individually imply \eqref{dconstraintsM4CS3CS3_4eq1}, therefore \eqref{dconstraintsM4CS3CS3_4eq1} holds automatically for any non-trivial RR configuration. \vspace{8pt}

From the $H$ equation of motion \eqref{fieldeqnH} we extract two constraints on $c_1,\dots,c_4$:
\begin{subequations}\label{CconstraintsM4CS3CS3_1}\begin{align}
    0 &= c_1c_4 + c_2c_3 \,, \\
    0 &= c_1c_3 - c_2c_4 \,.
\end{align}\end{subequations}
Merging the Einstein equations \eqref{EinsteinEOMs} and \eqref{EinsteinEOMsTmn} with \eqref{betaMetric3} yields the non-zero Ricci components on $\cM_4$,
\begin{subequations}\label{curvatureM4CS3CS3_1}\begin{align}
    R_{ab} &= -\left( c_1^2 + c_2^2 + c_3^2 + c_4^2 + c_5^2 + c_6^2 \right) \eta_{ab} \eqdef - r_1\eta_{ab} \,, \qquad a,b = 0,1 \,, \\
    R_{33} &= - c_1^2 - c_2^2 + c_3^2 + c_4^2 - c_5^2 - c_6^2 \eqdef r_2 \,, \\
    R_{44} &= - c_1^2 - c_2^2 + c_3^2 + c_4^2 + c_5^2 + c_6^2 \eqdef r_3 \,.
\end{align}\end{subequations}
The quantities $r_1$, $r_2$, $r_3$ are related by \eqref{curvatureM4_CS3CS3}:
\begin{equation}\label{CconstraintsM4CS3CS3r1r2r3}
    2 r_1 - r_2 - r_3 = 6 \nu \,.
\end{equation}
In addition, from the remaining Einstein equations we obtain
\begin{subequations}\label{CconstraintsM4CS3CS3_2}\begin{align}
    2\mu &= c_1^2 - c_2^2 - c_3^2 + c_4^2 - c_5^2 + c_6^2 \,, \\
    2\mu &= c_1^2 - c_2^2 - c_3^2 + c_4^2 + c_5^2 - c_6^2 \,.
\end{align}\end{subequations}

In what follows we present two distinct solutions of the algebraic system formed by \eqref{CconstraintsM4CS3CS3_1}, \eqref{curvatureM4CS3CS3_1}, \eqref{CconstraintsM4CS3CS3r1r2r3} and \eqref{CconstraintsM4CS3CS3_2}.

%%%%%%%%%%%%%%%%%%%%%%%%%%%%%%%%%%%

\subsubsection*{Example 1: $\cM_4 \simeq \AdS_4, \; \AdS_2\times\H_2$}
\label{Example3211}
If we look for geometries containing a four-dimensional that does not factorise into subspaces, a solution to the above system is obtained by taking $c_3 = \dots = c_6 = 0$ and
\begin{equation}\begin{gathered}
    c_1 = s_1 \sqrt{\frac{3\nu}{4} + \mu} \,, \qquad
    c_2 = s_2 \sqrt{\frac{3\nu}{4} - \mu}\,, \qquad
    r_1 = - r_2 = - r_3 = \frac{3\nu}2 > 0 \,,
\end{gathered}\end{equation}
with $s_i = \pm1$. The parameters $c_1$ and $c_2$ are real for every value of the deformation parameter $\lambda \in [0,1)$. The structure of the Ricci tensor \eqref{curvatureM4CS3CS3_1} on $\cM_4$ then allows the two possibilities $\cM_4 \simeq \AdS_4$ and $\cM_4 \simeq \AdS_2 \times \H_2$, which correspond respectively to the ten-dimensional geometries $\AdS_4 \times \CSl^3 \times \CSl^3$ and $\AdS_2 \times \H_2 \times \CSl^3 \times \CSl^3$.

%%%%%%%%%%%%%%%%%%%%%%%%%%%%%%%%%%%

\subsubsection*{Example 2: $\cM_4 \simeq \AdS_3 \times \S^1$}
\label{Example3212}
A second interesting example follows from the choice $r_2 = - r_1$, $r_3 = 0$ and $c_3 = c_4 = 0$. The remaining parameters are then fixed as
\begin{equation}\begin{gathered}
    c_1 = s_1 \sqrt{\frac\nu2 + \mu} \,, \qquad
    c_2 = s_2 \sqrt{\frac\nu2 - \mu} \,, \\[5pt]
    c_5 = s_4 \sqrt{\frac\nu2} \,, \qquad
    c_6 = s_6 \sqrt{\frac\nu2} \,, \qquad 
    r_1 = -r_2 = 2\nu \,,
\end{gathered}\end{equation}
where $s_i = \pm1$ are signs. This solution is real for all $\lambda \in [0,1)$. The form of the Ricci tensor \eqref{curvatureM4CS3CS3_1} on $\cM_4$ now admits the case $\cM_4 \simeq \AdS_3 \times \S^1$, consistent with equation~\eqref{dconstraintsM4CS3CS3_4}. Correspondingly, the ten-dimensional geometry is $\AdS_3 \times \S^1 \times \CSl^3 \times \CSl^3$.

% %%%%%%%%%%%%%%%%%%%%%%%%%%%%%%%%%%%
% %%%%%%%%%%%%%%%%%%%%%%%%%%%%%%%%
% %%%%%%%%%%%%%%%%%%%%%%%%%%%%%%%%%%%
% \subsection{Solutions involving only $\CSl^4$}
% \label{Subsec:Only_CS4}
% Continuing the search of $\rm AdS$ backgrounds we will consider the embedding of two copies of the $\CSl^4$ model in type-II supergravity. Such a configuration is quite restrictive due to the fact that the $\CSl^4 \times \CSl^4$ geometry is eight-dimensional. We will show that one can nevertheless propose a type-IIA ansatz that admits an $\rm AdS$ solution, which in this case can only be $\rm AdS_2$.

%%%%%%%%%%%%%%%%%%%%%%%%%%%%%%%%%%%

\subsection{Type-IIA on $\cM_2 \times \CSl^4 \times \CSl^4$}
\label{Subsubsec:IIA_M2CS4CS4}
We continue the search for AdS backgrounds by embedding two copies of the $\CSl^4$ model into type-II supergravity. The configuration is rather constrained, since the $\CSl^4 \times \CSl^4$ geometry already spans eight dimensions. We will show that a type-IIA ansatz can nonetheless be formulated which admits an AdS solution --- in this case necessarily $\AdS_2$. \vspace{8pt}

Our starting point is the deformed four-sphere $\CSl^4$ introduced in Sec.~\ref{Subsec:CS4_Model}, and we look for type-IIA solutions with geometry of the form
\beq
    \cM_2 \times \CSl^4 \times \CSl^4\,.
\eeq
The line element on $\cM_2$ is expressed through the frame $(e^0, e^1)$, where $e^0$ is the time-like direction, as
\begin{equation}
    ds^2_{\cM_2} = - (e^0)^2 + (e^1)^2 \,.
\end{equation}
The eight remaining dimensions are given by two copies of \eqref{Eq:frame4}, through the identifications $e^2 \to \frak{e}^1$, $e^3 \to \frak{e}^2$, $e^4 \to \frak{e}^3$, $e^5 \to \frak{e}^4$; $e^6 \to \frak{e}^1$, $e^7 \to \frak{e}^2$, $e^8 \to \frak{e}^3$ and $e^9 \to \frak{e}^4$. To distinguish the two $\CSl^4$ factors we label them by the coordinate sets $(x_1, y_1, z_1, \omega_1)$ and $(x_2, y_2, z_2, \omega_2)$ respectively. The Kalb--Ramond field is taken to be trivial, as in the previous cases, while the dilaton $\Phi$ is the sum of the scalars \eqref{scalarCS4} for each $\CSl^4$:
\begin{equation}\label{dilaton44}
    \Phi = - \frac12 \log \left(64\,\frac{\cA_1\cB_1\omega_1^4}{\omega_{1+}^6} \right) - \frac12 \log \left(64\,\frac{\cA_2\cB_2\omega_2^4}{\omega_{2+}^6} \right) \,.
\end{equation}

Further information about the geometry of $\cM_2$ follows from the dilaton equation \eqref{dilatonEOM}. Combining it with \eqref{betaScalar4} gives the curvature
\begin{equation}\label{curvatureM2CS4CS4}
    R_{\cM_2} = - 12\nu \,,
\end{equation}
which is constant and negative for the whole range $\lambda \in [0 , 1)$. \vspace{8pt}

As for the RR sector, we set $F_2 = 0$ and adopt the following ansatz for the four-form:
\begin{equation}
    F_4 = 2\,e^{-\Phi} \big( c_1 e^{2468} + c_2 e^{2479} + c_3 e^{3568} + c_4 e^{3579} \big) \,,
\end{equation}
with constant parameters $c_1, \dots, c_4$. By virtue of \eqref{conditionsCS4lambda}, the Bianchi equation \eqref{RRformsEOM} for $F_4$ is then satisfied identically. The corresponding equation for the RR six-form yields
\begin{subequations}\label{dconstraintsM2CS4CS4_4}\begin{align}
    de^{01} &= 0
\end{align}\end{subequations}
whenever any of $c_1, \dots, c_4$ is non-zero. The four-form sources the equation of motion \eqref{fieldeqnH} for the NS three-form, which imposes the constraint
\begin{equation}\label{CconstraintsM2CS4CS4_1}
    c_1 c_4 + c_2 c_3 = 0
\end{equation}
on the $c_i$. \vspace{8pt}

A careful treatment of the Einstein equations \eqref{EinsteinEOMs}, \eqref{EinsteinEOMsTmn}, together with \eqref{betaMetric4}, shows that the Ricci tensor on $\cM_2$ can be written in terms of the parameters $c_i$ as
\begin{equation}\label{curvatureM2CS4CS4_1}
    R_{ab} = - (c^2_1 + c^2_2 + c^2_3 + c^2_4) \eta_{ab} \eqdef - r\eta_{ab} \,, \qquad a,b = 0,1 \,. 
\end{equation}
The constant $r$ is fixed by \eqref{curvatureM2CS4CS4} to be
\begin{equation}\label{CconstraintsM2CS4CS4r}
    r = 6\nu > 0 \,.
\end{equation}
which identifies $\cM_2 \simeq \AdS_2$. The remaining Einstein equations give
\begin{subequations}\label{CconstraintsM2CS4CS4_2}\begin{align}
    3\mu &= c_1^2 + c_2^2 - c_3^2 - c_4^2 \,, \\
    3\mu &= c_1^2 - c_2^2 + c_3^2 - c_4^2 \,.
\end{align}\end{subequations}

The system made of the above-derived constraints is solved by
\begin{equation}\begin{gathered}
    c_1 = s_1 \sqrt{\frac{3}{8\nu}}\,(\mu + 2\nu) \,, \qquad
    c_2 = s_2 \sqrt{\frac{3}{8\nu}\,(4\nu^2 - \mu^2)} \,, \\[5pt]
    c_3 = s_3 \sqrt{\frac{3}{8\nu}\,(4\nu^2 - \mu^2)} \,, \qquad
    c_4 = s_4 \sqrt{\frac{3}{8\nu}}\,(\mu - 2\nu) \,,
\end{gathered}\end{equation}
with $s_i = \pm 1$ subject to $s_2 s_3 - s_1 s_4 = 0$. The parameters $c_i$ are real for all $\lambda \in [0,1)$. The resulting ten-dimensional background is the direct product $\AdS_2 \times \CSl^4 \times \CSl^4$.

% --------------------------------------------------
% --------------------------------------------------
% --------------------------------------------------
% SECTION 5: Solutions
% --------------------------------------------------
% --------------------------------------------------
% --------------------------------------------------
% \section{Solutions mixing $\CSl^2$ and $\CSl^4$}
\subsection{Type-IIA on $\cM_4 \times \CSl^2 \times \CSl^4$}
\label{Subsubsec:IIA_M4CS2CS4}
We now turn to the construction of type-II supergravity backgrounds that incorporate $\lambda$\-models of different dimensionality. In particular, we present solutions in which the $\CSl^2$ and $\CSl^4$ models are combined within the same internal space. \vspace{8pt}

The first example we analyse is the one where the internal sector is taken to be the product $\CSl^2 \times \CSl^4$, with $\CSl^2$ and $\CSl^4$ as introduced in sections \ref{Subsec:CS2_Model} and \ref{Subsec:CS4_Model}, respectively. The ten-dimensional geometry therefore reads
\beq
    \cM_4 \times \CSl^2 \times \CSl^4\,,
\eeq
and the line element on the four-dimensional manifold $\cM_4$ is written in terms of the frame $(e^0 , \dots , e^3)$ as
\begin{equation}\label{M4CS2CS4ds2M4}
    ds^2_{\cM_4} = - (e^0)^2 + (e^1)^2 + (e^2)^2 + (e^3)^2 \,.
\end{equation}
For the internal directions we make the identifications $e^4 \to \frak{e}^1, \; e^5 \to \frak{e}^2$, where $\frak e^1, \; \frak e^2$ are defined in \eqref{Eq:frame2}, together with $e^6 \to \frak{e}^1$, $e^7 \to \frak{e}^2$, $e^8 \to \frak{e}^3$ and $e^9 \to \frak{e}^4$, with $\frak{e}^1, \dots, \frak{e}^4$ taken from \eqref{Eq:frame4}. In this setup, the pair $(e^4, e^5)$ describes the $\CSl^2$ factor, parametrised by $(x_1,\omega_1)$, while $(e^6 , \dots , e^9)$ corresponds to the $\CSl^4$ factor, for which we adopt the coordinates $(x_2, y_2, z_2, \omega_2)$. The dilaton
\begin{equation}\label{dilaton24}
    \Phi = - \frac12 \log \left(\frac{2\omega_1^2}{\omega_{1+}^2}\right) - \frac12 \log \left(64\,\frac{\cA_2\cB_2\omega_2^4}{\omega_{2+}^6} \right) \,,
\end{equation}
is taken to be the sum of the two scalars \eqref{scalarCS2} and \eqref{scalarCS4}. \vspace{8pt}

The scalar curvature of $\cM_4$ is obtained from the dilaton equation \eqref{dilatonEOM} by exploiting the identities \eqref{betaScalar2} and \eqref{betaScalar4},
\begin{equation}\label{curvatureM4CS2CS4}
    R_{\cM_4} = - 7\nu \,.
\end{equation}
Thus, $\cM_4$ is again a manifold of constant negative curvature, for every $\lambda$ in the range $0 \leq \lambda < 1$. \vspace{8pt}

As for the RR sector, we restrict our attention to type-IIA supergravity and turn on only the four-form flux, which we parametrise as
\begin{equation}\begin{split}
    F_4 &= 2\,e^{-\Phi} e^2 \wedge \big( c_1 e^{468} + c_2 e^{568} + c_3 e^{479} + c_4 e^{579} \big) \\
    &+ 2\,e^{-\Phi} e^3 \wedge \big( c_5 e^{468} + c_6 e^{568} + c_7 e^{479} + c_8 e^{579} \big) \,,
\end{split}\end{equation}
where $c_1 , \dots , c_8$ are constants to be fixed later by the equations of motion. \hspace{-1cm}\vspace{8pt}

With this ansatz, and in view of the properties \eqref{conditionsCS2lambda} and \eqref{conditionsCS4lambda}, the Bianchi identity \eqref{RRformsEOM} for $F_4$ is automatically satisfied, provided that
\begin{subequations}\label{dconstraintsM4CS2CS4_4}\begin{align}
    de^2 &= 0 \quad\text{if at least one between}\; c_1, \dots, c_4 \;\text{is not zero,} \\
    de^3 &= 0 \quad\text{if at least one between}\; c_5, \dots, c_8 \;\text{is not zero.}
\end{align}\end{subequations}
In complete analogy, the field equation for the RR six-form yields
\begin{subequations}\label{dconstraintsM4CS2CS4_6}\begin{align}
    de^{013} &= 0 \quad\text{if at least one between}\; c_1, \dots, c_4 \;\text{is not zero,} \\
    de^{012} &= 0 \quad\text{if at least one between}\; c_5, \dots, c_8 \;\text{is not zero.}
\end{align}\end{subequations}

The Einstein equations \eqref{EinsteinEOMs} and \eqref{EinsteinEOMsTmn} determine the non-vanishing components of the Ricci tensor on $\cM_4$,
\begin{subequations}\label{curvatureM4CS2CS4IIA_1}\begin{align}
    R_{ab} &= - \left( c_1^2 + \dots + c_8^2 \right) \eta_{ab} \eqdef - r\eta_{ab} \,, \qquad\qquad\qquad a,b = 0,1 \,, \label{curvatureM4CS2CS4_1M2} \\[3mm]
    R_{22} &= - R_{33} = c_1^2 + \dots + c_4^2 - c_5^2 - \dots - c_8^2 \,, \\[3mm]
    R_{23} &= 2 \left( c_1 c_5 + c_2 c_6 + c_3 c_7 + c_4 c_8 \right) \,,
\end{align}\end{subequations}
while the remaining Einstein equations together with the equation of motion \eqref{fieldeqnH} for the NS three-form $H$ impose the further relations
\begin{subequations}\label{CconstraintsM4CS2CS4_2}\begin{align}
    0 &= c_1 c_8 - c_2 c_7 + c_3 c_6 - c_4 c_5 \,, \\
    0 &= c_1 c_2 + c_3 c_4 + c_5 c_6 + c_7 c_8 \,, \\
    \mu &= c_1^2 - c_2^2 + c_3^2 - c_4^2 + c_5^2 - c_6^2 + c_7^2 - c_8^2 \,, \\
    3\mu &= c_1^2 + c_2^2 - c_3^2 - c_4^2 + c_5^2 + c_6^2 - c_7^2 - c_8^2 \,.
\end{align}\end{subequations}

At this stage, it is natural to consider a factorisation of $\cM_4$ of the type $\cM_4 \simeq \AdS_2 \times \T^2$, where the $\AdS_2$ factor is aligned with $(e^0, e^1)$ and normalised as in \eqref{curvatureM4CS2CS4_1M2}, while the torus extends along $(e^2, e^3)$. This choice is motivated by the fact that we confine our analysis to geometries belonging to the class \eqref{GeometriesInGeneral}. Concretely, if one assumes that each factor is an Einstein space, the form of the Ricci tensor \eqref{curvatureM4CS2CS4IIA_1} forces $R_{22} = R_{33} = 0$ and $R_{23} = 0$. Hence the $(e^2 ,\, e^3)$ subspace is flat and can legitimately be regarded as a two-torus. This picture is fully consistent with the differential conditions \eqref{dconstraintsM4CS2CS4_4}, which already indicate that $e^2$ and/or $e^3$ are flat directions. Meanwhile, equation~\eqref{curvatureM4CS2CS4_1M2} tells us that the $(e^0 ,\, e^1)$ subspace is an Einstein manifold of negative curvature containing the time direction, so it can be chosen to be $\AdS_2$. Combining \eqref{curvatureM4CS2CS4} and \eqref{curvatureM4CS2CS4IIA_1} one also obtains
\begin{equation}
    r = \frac{7 \nu}{2} \, .
\end{equation}
The full set of constraints is then solved by
\begin{equation}\label{SolSec341}\begin{gathered}
    c_2 = s_2 \sqrt{\frac{7\nu}{8} + \frac\mu2} \,, \qquad
    c_3 = s_3 \sqrt{\frac{7\nu}{8} - \frac\mu2} \,, \\[5pt]
    c_5 = s_5 \sqrt{\frac{7\nu}{8} + \mu} \,, \qquad
    c_8 = s_8 \sqrt{\frac{7\nu}{8} - \mu} \,,
\end{gathered}\end{equation}
where the $s_i$ are independent signs and all other parameters vanish. The constants $c_2$, $c_3$, $c_5$ and $c_8$ remain real throughout the entire range $\lambda \in [0 , 1)$. The resulting ten-dimensional background has geometry $\AdS_2 \times \T^2 \times \CSl^2 \times \CSl^4$.

%%%%%%%%%%%%%%%%%%%%%%%%%%%%%%%%%%%

\subsection{Type-IIB on $\cM_4 \times \CSl^2 \times \CSl^4$}
\label{Subsubsec:IIB_M4CS2CS4}
We next consider the type-IIB counterpart of the ten-dimensional configuration with geometry $\cM_4 \times \CSl^2 \times \CSl^4$. The line element of $\cM_4$ is once again given by \eqref{M4CS2CS4ds2M4}, while its detailed geometric properties will be determined in the course of the analysis. The six directions orthogonal to $\cM_4$, together with the full NS sector, are identical to those employed in Section \ref{Subsubsec:IIA_M4CS2CS4}. Since the NS sector is common to the IIA and IIB cases, the dilaton equation \eqref{dilatonEOM} continues to yield the same scalar curvature \eqref{curvatureM4CS2CS4}. \vspace{8pt}

To complete the specification of the background, an ansatz for the type-IIB RR fields must be provided. We take $F_1 = 0$, as its rank is not big enough to be accommodated in the present construction, and parametrise the remaining fluxes as
\begin{subequations}\begin{align}
    F_3 &= 2\,e^{-\Phi} \big( c_1 e^{468} + c_2 e^{568} + c_3 e^{479} + c_4 e^{579} \big) \,, \\
    F_5 &= 2\,e^{-\Phi} (1 + \star) e^{23} \wedge \big( c_5 e^{468} + c_6 e^{568} + c_7 e^{479} + c_8 e^{579} \big) \,,
\end{align}\end{subequations}
where $c_1 , \dots , c_8$ are constants to be fixed shortly. \vspace{8pt}

With this choice, the Bianchi identity \eqref{RRformsEOM} for $F_3$ holds identically. The corresponding equation for the self-dual five-form, on the other hand, imposes
\begin{equation}\label{dconstraintsM4CS2CS4_5}
    de^{01} = de^{23} = 0 \,,
\end{equation}
whenever $F_5$ represents a non-trivial flux. The Bianchi identity \eqref{RRformsEOM} for $F_7$ --- assuming $F_3$ is non-zero --- further requires
\begin{equation}\label{dconstraintsM4CS2CS4_7}
    de^{0123} = 0 \,,
\end{equation}
which is, in fact, already implied by \eqref{dconstraintsM4CS2CS4_5}. \vspace{8pt}

The first two algebraic constraints among the $c_i$ arise from the equation of motion \eqref{fieldeqnH} for the NS three-form $H$,
\begin{subequations}\label{CconstraintsM4CS2CS4_1_IIB}\begin{align}
    c_1 c_5 + c_2 c_6 + c_3 c_7 + c_4 c_8 = 0 \,, \\
    c_1 c_8 - c_2 c_7 + c_3 c_6 - c_4 c_5 = 0 \,.
\end{align}\end{subequations}

Further insight into the geometry of $\cM_4$ comes from solving the Einstein equations \eqref{EinsteinEOMs} and \eqref{EinsteinEOMsTmn} in the external directions, which determine the non-zero components of the Ricci tensor as
\begin{subequations}\label{curvatureM4CS2CS4_1_IIB}\begin{align}
    R_{ab} &= - \left( c_1^2 + \dots + c_8^2 \right) \eta_{ab} \eqdef - r_1\eta_{ab} \,, \qquad\qquad\qquad\; a,b = 0,1 \,, \\
    R_{ab} &= \left( c_5^2 + \dots + c_8^2 - c_1^2 - \dots - c_4^2 \right)\delta_{ab} \eqdef r_2\delta_{ab} \,, \qquad a,b = 2,3 \,.
\end{align}\end{subequations}
The two constants $r_1$ and $r_2$ are not independent. Using \eqref{curvatureM4CS2CS4} one finds
\begin{equation}
    r_1 = r_2 + \frac{7 \nu}{2} \,.
\end{equation}
Finally, by incorporating the identities \eqref{betaMetric2} and \eqref{betaMetric4}, the remaining Einstein equations yield the supplementary conditions
\begin{subequations}\label{CconstraintsM4CS2CS4_2_IIB}\begin{align}
    0 &= c_1 c_2 + c_3 c_4 + c_5 c_6 + c_7 c_8 \,, \\
    \mu &= c_1^2 - c_2^2 + c_3^2 - c_4^2 + c_5^2 - c_6^2 + c_7^2 - c_8^2 \,, \\
    3\mu &= c_1^2 + c_2^2 - c_3^2 - c_4^2 + c_5^2 + c_6^2 - c_7^2 - c_8^2 \,.
\end{align}\end{subequations}

In what follows, we present a selection of representative solutions to the system of equations for the parameters $c_1 , \dots , c_8$ and $r_1 , r_2$.

\subsubsection*{Example 1: $\cM_4 \simeq \rm AdS_2 \times S^2$}
\label{Example3421}
A first solution is obtained by taking
\begin{equation}\begin{gathered}
    c_1 = s_1 \sqrt{\frac{7\nu}{8} + \mu} \,, \qquad
    c_4 = s_4 \sqrt{\frac{7\nu}{8} - \mu} \,, \qquad
    c_6 = s_6 \sqrt{\frac{7\nu}{8} + \mu} \,, \\[2mm]
    c_7 = s_7 \sqrt{\frac{7\nu}{8}} \,, \qquad
    r_1 = \mu + \frac{7\nu}2 \,, \qquad
    r_2 = \mu \,,
\end{gathered}\end{equation}
where the $s_i$ are independent signs and all other constants vanish. The parameters $c_1$, $c_4$, $c_6$ and $c_7$ remain real over the entire fundamental domain $\lambda \in [0,1)$. Moreover, both $r_1$ and $r_2$ are positive, indicating --- by inspection of \eqref{curvatureM4CS2CS4_1_IIB} --- that $\cM_4$ factorises into the product of two Einstein spaces, one of negative and one of positive constant curvature. One may therefore identify $\cM_4 \simeq \AdS_2 \times \S^2$, leading to the ten-dimensional geometry $\AdS_2 \times \S^2 \times \CSl^2 \times \CSl^4$.

\subsubsection*{Example 2: $\cM_4 \simeq \AdS_2 \times \T^2$}
\label{Example3422}
A representative solution corresponding to a configuration in which $\cM_4$ factorises as $\cM^t_2 \times \T^2$, with the torus aligned along $(e^2 , e^3)$, is given by
\begin{equation}\label{SolSec342Ex2}\begin{gathered}
    c_1 = s_1 \sqrt{\frac{7\nu}{8} + \mu} \,, \qquad
    c_4 = s_4 \sqrt{\frac{7\nu}{8} - \mu} \,, \qquad
    c_6 = s_6 \sqrt{\frac{7\nu}{8} + \frac\mu2} \,, \\[2mm]
    c_7 = s_7 \sqrt{\frac{7\nu}{8} - \frac\mu2} \,, \qquad 
    r_1 = \frac{7\nu}2 \,, \qquad
    r_2 = 0 \,.
\end{gathered}\end{equation}
As before, $s_i = \pm 1$ and all remaining $c_i$ vanish. The four non-zero constants are real for every $\lambda \in [0 , 1)$. Since $r_1 > 0$, one may legitimately identify $\cM^t_2 \simeq \AdS_2$, obtaining the ten-dimensional background on $\AdS_2 \times \T^2 \times \CSl^2 \times \CSl^4$.

\subsubsection*{Comment}
It is worth remarking that the solution presented here and that of equation~\eqref{SolSec341} are not T-dual to one another. However, the type-IIB equations of motion do of course allow a further branch in which the $c_i$ are chosen exactly as in \eqref{SolSec341}, and in that case the two backgrounds become T-dual partners. Similarly, the example discussed in Section \ref{Subsubsec:IIA_M4CS2CS4} possesses an alternative branch with the parameters taken from \eqref{SolSec342Ex2}, which is precisely the T-dual of the IIB configuration given here.

\subsubsection*{Example 3: $\cM_4 \simeq \AdS_2 \times \H_2$}
\label{Example3423}
A third branch of solutions emerges from the choice
\begin{equation}\begin{gathered}
    c_1 = s_1 \sqrt{\frac{7\nu}{8} + \mu} \,, \qquad
    c_4 = s_4 \sqrt{\frac{7\nu}{8} - \mu} \,, \qquad
    c_6 = s_6 \sqrt{\mu} \,, \\[2pt]
    r_1 = \mu + \frac{7\nu}4 \,, \qquad
    r_2 = \mu - \frac{7\nu}4 \,,
\end{gathered}\end{equation}
with $s_i = \pm 1$ and $c_2 = c_3 = c_5 = c_7 = c_8 = 0$. The non-vanishing constants are real for every $\lambda \in [0 , 1)$. In this interval, however, the constants $r_1$ and $r_2$ satisfy $r_1 > 0$ and $r_2 < 0$. This fact, in view of \eqref{curvatureM4CS2CS4_1_IIB}, allows the identification $\cM_4 \simeq {\AdS_2 \times \H_2}$. The full ten-dimensional geometry is therefore $\rm AdS_2 \times \H_2 \times \CSl^2 \times \CSl^4$.

\subsubsection*{Comment: $\cM_4 \simeq \rm AdS_4$}
\label{Example3424}
One may also investigate whether a solution with $\cM_4 \simeq \AdS_4$ exists. To realise this, the self-dual five-form must be switched off. Doing so removes the differential condition \eqref{dconstraintsM4CS2CS4_5} and, through \eqref{curvatureM4CS2CS4_1_IIB}, enforces $r_1 = - r_2$. However, solving the resulting algebraic system for $c_1$, $c_2$, $c_3$, $c_4$ and $r_1$ yields a three-form flux with purely imaginary components. This obstruction is an artefact of the normalisations adopted for $\CSl^2$ and $\CSl^4$, and it can be removed by a suitable rescaling of the internal directions. Concretely, one introduces the rescalings $(e^4 , e^5) \to L_2 (e^4 , e^5)$ and $(e^6 , \dots , e^9) \to L_4 (e^4 , \dots , e^9)$, where $L_2$ and $L_4$ are the radii of $\CSl^2$ and $\CSl^4$, which must then satisfy an appropriate relation to one another.

%%%%%%%%%%%%%%%%%%%%%%%%%%%%%%%%%%%

\subsection{Type-IIA on $\cM_2 \times \CSl^2 \times \CSl^2 \times \CSl^4$}
\label{Subsubsec:IIA_M2CS2CS2CS4}
We close with an example that combines two copies of $\CSl^2$ together with one copy of $\CSl^4$. The ten-dimensional geometry is then of the form
\begin{equation}
    \cM_2 \times \CSl^2 \times \CSl^2 \times \CSl^4 \,,
\end{equation}
where the two-dimensional manifold $\cM_2$ is parametrised by the frame $(e^0, e^1)$ through the line element
\begin{equation}
    ds^2_{\cM_2} = - (e^0)^2 + (e^1)^2 \,.
\end{equation}
The eight internal directions are distributed as follows: $e^2 \to \frak e^1$, $e^3 \to \frak e^2$, $e^4 \to \frak e^1$ and $e^5 \to \frak e^2$, with $\frak e^1, \frak e^2$ taken from \eqref{Eq:frame2}; and $e^6 \to \frak e^1$, $e^7 \to \frak e^2$, $e^8 \to \frak e^3$ and $e^9 \to \frak e^4$, with $\frak e^1, \dots, \frak e^4$ defined in \eqref{Eq:frame4}. The two $\CSl^2$ factors occupy the pairs $(e^2 , e^3)$ and $(e^4 , e^5)$, and are distinguished by the coordinate sets $(x_1, \omega_1)$ and $(x_2, \omega_2)$. The $\CSl^4$ factor extends along $(e^6 , \dots , e^9)$ and is labelled by $(x_3, y_3, z_3, \omega_3)$. As in all previous cases, the NS two-form is taken to vanish, while the dilaton
\begin{equation}\label{dilaton224}
    \Phi = - \frac12 \log \left(\frac{2\omega_1^2}{\omega_{1+}^2}\right) - \frac12 \log \left(\frac{2\omega_2^2}{\omega_{2+}^2}\right) - \frac12 \log \left(64\,\frac{\cA_3\cB_3\omega_3^4}{\omega_{3+}^6} \right)
\end{equation}
is the sum of the scalars \eqref{scalarCS2} and \eqref{scalarCS4} associated with the three internal building blocks. \vspace{8pt}

The scalar curvature of $\cM_2$ is once more derived from the dilaton equation \eqref{dilatonEOM} together with \eqref{betaScalar2} and \eqref{betaScalar4},
\begin{equation}\label{curvatureM4CS2CS2CS4}
    R_{\cM_2} = - 8\nu \,.
\end{equation}
Hence, $\cM_2$ is a space of constant negative curvature throughout the interval $\lambda \in [0 , 1)$. \hspace{-1cm}\vspace{8pt}

To complete the supergravity configuration we must specify the RR sector. In type-IIA, the properties \eqref{conditionsCS2lambda} and \eqref{conditionsCS4lambda} select the four-form as the only viable flux. We adopt the ansatz
\begin{equation}\begin{split}
    F_4 = 2\,e^{-\Phi} \big( &c_1 e^{2468} + c_2 e^{2479} + c_3 e^{2568} + c_4 e^{2579} \\
    +\; &c_5 e^{3468} + c_6 e^{3479} + c_7 e^{3568} + c_8 e^{3579} \big) \,.
\end{split}\end{equation}
where $c_1 , \dots , c_8$ are constants to be fixed by the field equations. This ansatz guarantees that the Bianchi identity \eqref{RRformsEOM} for $F_4$ holds automatically, while the corresponding equation for $F_6$ yields the differential condition
\begin{equation}\label{dconstraintsM4CS2CS2CS4}
    de^{01} = 0 \,,
\end{equation}
provided the RR sector is non-trivial. \vspace{8pt}

From the Einstein equations \eqref{EinsteinEOMs} -- \eqref{EinsteinEOMsTmn} one extracts the Ricci tensor on $\cM_2$, expressed in terms of the flux parameters as
\begin{equation}\label{curvatureM4CS2CS4_2}
    R_{ab} = - \left( c_1^2 + \dots + c_8^2 \right) \eta_{ab} \eqdef - r\eta_{ab} \,, \qquad\qquad a,b = 0,1 \,,
\end{equation}
which confirms that $\cM_2$ is an Einstein space and justifies the identification $\cM_2 \simeq \AdS_2$. The curvature scale $r$ is fixed by combining this with \eqref{curvatureM4CS2CS2CS4},
\begin{equation}\label{CconstraintsM4CS2CS2CS4_3}
    r = 4\nu > 0 \,.
\end{equation}

The remaining Einstein equations, together with the identities \eqref{betaMetric2} and \eqref{betaMetric4}, impose a further set of constraints. Also the equation of motion \eqref{fieldeqnH} for the NS three-form $H$ receives a contribution from the RR four-form, which translates into an algebraic constraint. Altogether, they yield
\begin{subequations}\label{CconstraintsM4CS2CS2CS4_4}\begin{align}
    0 &= c_1 c_8 + c_2 c_7 - c_3 c_6 - c_4 c_5 \,, \\
    0 &= c_1 c_5 + c_2 c_6 + c_3 c_7 + c_4 c_8 \,, \\
    0 &= c_1 c_3 + c_2 c_4 + c_5 c_7 + c_6 c_8 \,, \\
    \mu &= c_1^2 + c_2^2 + c_3^2 + c_4^2 - c_5^2 - c_6^2 - c_7^2 - c_8^2 \,, \\
    \mu &= c_1^2 + c_2^2 - c_3^2 - c_4^2 + c_5^2 + c_6^2 - c_7^2 - c_8^2 \,, \\
    3\mu &= c_1^2 - c_2^2 + c_3^2 - c_4^2 + c_5^2 - c_6^2 + c_7^2 - c_8^2 \,.
\end{align}\end{subequations}
The full system comprised of \eqref{curvatureM4CS2CS4_2} -- \eqref{CconstraintsM4CS2CS2CS4_4} admits the solution
\begin{equation}\begin{gathered}
    c_1 = s_1 \sqrt{\nu + \frac{5\mu}4} \,, \qquad
    c_4 = s_4 \sqrt{\nu - \frac{3\mu}4} \,, \\\
    c_6 = s_6 \sqrt{\nu - \frac{3\mu}4} \,, \qquad
    c_7 = s_7 \sqrt{\nu + \frac\mu4} \,,
\end{gathered}\end{equation}
where the $s_i$ are independent signs and all other $c_i$ vanish. The non-zero constants remain real for every value of the deformation parameter in the range $0 \leq \lambda < 1$. The resulting ten-dimensional geometry is $\AdS_2 \times \CSl^2 \times \CSl^2 \times \CSl^4$.

\newpage

% --------------------------------------------------
% --------------------------------------------------
% --------------------------------------------------
% SECTION 5: Final remarks
% --------------------------------------------------
% --------------------------------------------------
% --------------------------------------------------
\section{Final remarks}
In this final chapter, we introduced the notion of $\lambda$\-models as a class of deformed non-linear $\sigma$\-models controlled by a deformation matrix $\bblamb$ and built from the PCM and the (gauged) WZW model. For suitable choices of this matrix, these models admit a Lax formulation and are therefore classically integrable. \vspace{8pt}

Building on the analyses of \cite{Itsios:2019izt, Itsios:2024gqr}, we have constructed new solutions of type-II supergravity on backgrounds that contain an undeformed $\AdS$ factor. The remaining internal directions have been realised as the direct product of several copies of the $n_i$\-dimensional target spaces $\CSl^n$, which represent the deformed conformal spheres arising from the aforementioned $\lambda$\-models on the cosets $\nicefrac{\SO(n+1)_k}{SO(n)_k}$. For each distinct class of solutions that emerged from our investigation, we have presented at least one representative example, and the full catalogue is summarised in table \eqref{Tab:Geometry&Sugra}. \vspace{8pt}

To complement the programme initiated in \cite{Itsios:2019izt, Itsios:2024gqr}, we have also supplied additional solutions that involve only a single deformed coset CFT $\CSl^n$. These are collected in appendix \ref{Sec:Appendix_Single_CS2s} for the interested reader.

\newpage

\begin{longtable}{|c|c|c|c|}
    \hline
        \textbf{Geometry} & \textbf{Range of $\lambda$} & \textbf{Supergravity} & \textbf{Example} \\
    \hline\hline
        %%%% EX 3.1.1.1 %%%%
        $\AdS_6 \times \CS^2_\lambda \times \CS^2_\lambda$                         & \multirow{5}{*}{$[0,\frac12(3-\sqrt5)]$} & \multirow{5}{*}{IIA}  & \multirow{5}{*}{Sec. \ref{Subsubsec:IIA_M6CS2CS2} Ex. 1} \\*
        $\AdS_4 \times \H_2 \times \CS^2_\lambda \times \CS^2_\lambda$              &  &  &  \\*
        $\AdS_3 \times \H_3 \times \CS^2_\lambda \times \CS^2_\lambda$              &  &  &  \\*
        $\AdS_2 \times \H_4 \times \CS^2_\lambda \times \CS^2_\lambda$              &  &  &  \\*
        $\AdS_2 \times \H_2 \times H'_2 \times \CS^2_\lambda \times \CS^2_\lambda$  &  &  &  \\
    \hline
        %%%% EX 3.1.1.2 %%%%
        $\AdS_4 \times \S^2 \times \CS^2_\lambda \times \CS^2_\lambda$              & $[0,1)$ & \multirow{2}{*}{IIA}  & \multirow{2}{*}{Sec. \ref{Subsubsec:IIA_M6CS2CS2} Ex. 2} \\*
        $\AdS_4 \times \H_2 \times \CS^2_\lambda \times \CS^2_\lambda$              & $[0,2-\sqrt3)$ &  & \\
    \hline
        %%%% EX 3.1.1.3 %%%%
        $\AdS_2 \times \T^4 \times \CS^2_\lambda \times \CS^2_\lambda$              & \multirow{3}{*}{[0,1)}  & \multirow{3}{*}{IIA}  & \multirow{3}{*}{Sec. \ref{Subsubsec:IIA_M6CS2CS2} Ex. 3} \\*
        $\AdS_2 \times \S^4 \times \CS^2_\lambda \times \CS^2_\lambda$              &  &  &  \\*
        $\AdS_2 \times \S^2 \times S'^2 \times \CS^2_\lambda \times \CS^2_\lambda$  &  &  &  \\
    \hline
        %%%% EX 3.1.1.4 %%%%
        $\AdS_2 \times \bbC\bbP^2 \times \CS^2_\lambda \times \CS^2_\lambda$       & $[0,1)$ & IIA  & Sec. \ref{Subsubsec:IIA_M6CS2CS2} Ex. 4 \\
    \hline
        %%%% EX 3.1.2 %%%%
        $\AdS_2 \times \T^2 \times \CS^2_\lambda \times \CS^2_\lambda \times \CS^2_\lambda$ & $[0,1)$ & IIA & Sec. \ref{Subsubsec:IIA_M4CS2CS2CS2} \\
    \hline
        %%%% EX 3.1.3 %%%%
        $\AdS_2 \times \S^2 \times \CS^2_\lambda \times \CS^2_\lambda \times \CS^2_\lambda$ & \multirow{4}{*}{$[0,1)$} & \multirow{4}{*}{IIB} & \multirow{4}{*}{Sec. \ref{Subsubsec:IIB_M4CS2CS2CS2} Ex. 1 -- 4} \\*
        $\AdS_2 \times \T^2 \times \CS^2_\lambda \times \CS^2_\lambda \times \CS^2_\lambda$ &  &  &  \\*
        $\AdS_2 \times \H_2 \times \CS^2_\lambda \times \CS^2_\lambda \times \CS^2_\lambda$ &  &  &  \\*
        $\AdS_4 \times \CS^2_\lambda \times \CS^2_\lambda \times \CS^2_\lambda$ &  &  &  \\
    \hline
        %%%% EX 3.1.4 %%%%
        $\AdS_2 \times \CS^2_\lambda \times \CS^2_\lambda \times \CS^2_\lambda \times \CS^2_\lambda$ & $[0,1)$ & IIA & Sec. \ref{Subsubsec:IIA_M2CS2CS2CS2CS2} \\
    \hline\hline
        %%%% EX 3.2.1 %%%%
        $\AdS_4 \times \CS^3_\lambda \times \CS^3_\lambda$ & \multirow{3}{*}{$[0,1)$} & \multirow{3}{*}{IIA} & \multirow{3}{*}{Sec. \ref{Subsubsec:IIA_M4CS3CS3} Ex. 1 -- 2} \\*
        $\AdS_2 \times \H_2 \times \CS^3_\lambda \times \CS^3_\lambda$ &  &  &  \\*
        $\AdS_3 \times \S^1 \times \CS^3_\lambda \times \CS^3_\lambda$ &  &  &  \\
    \hline
        %%%% EX 3.3.1 %%%%
        $\AdS_2 \times \CS^4_\lambda \times \CS^4_\lambda$ & $[0,1)$ & IIA & Sec. \ref{Subsubsec:IIA_M2CS4CS4} \\
    \hline\hline
        %%%% EX 3.4.1 %%%%
        $\AdS_2 \times \T^2 \times \CS^2_\lambda \times \CS^4_\lambda$ & $[0,1)$ & IIA & Sec. \ref{Subsubsec:IIA_M4CS2CS4} \\
    \hline
        %%%% EX 3.4.2 %%%%
        $\AdS_2 \times \S^2 \times \CS^2_\lambda \times \CS^4_\lambda$ & $[0,1)$ & \multirow{4}{*}{IIB} & \multirow{4}{*}{Sec. \ref{Subsubsec:IIB_M4CS2CS4} Ex. 1 -- 4} \\*
        $\AdS_2 \times \T^2 \times \CS^2_\lambda \times \CS^4_\lambda$ & $[0,1)$ &  &  \\*
        $\AdS_2 \times \H_2 \times \CS^2_\lambda \times \CS^4_\lambda$ & $[0,1)$ &  &  \\
        % *
        % \AdS_4 \times \CS^2_\lambda \times \CS^4_\lambda$ & - - - &  &  \\
    \hline
        %%%% EX 3.4.3 %%%%
        $\AdS_2 \times \CS^2_\lambda \times \CS^2_\lambda \times \CS^4_\lambda$ & $[0,1)$ & IIA & Sec. \ref{Subsubsec:IIA_M2CS2CS2CS4} \\
    \hline\hline
        %%%% APPENDIX %%%%
        %%%% EX B.1.1 %%%%
        $\AdS_2 \times \S^2 \times \bbC\bbP^2 \times \CS^2_\lambda$ & $(2-\sqrt3,1)$ & \multirow{4}{*}{IIB} & \multirow{4}{*}{App. \ref{Subsubsec:IIB_M4CP2CS2} Ex. 1 -- 4} \\*
        $\AdS_2 \times \T^2 \times \bbC\bbP^2 \times \CS^2_\lambda$ & $(2-\sqrt3,1)$ &  &  \\*
        $\AdS_2 \times \H_2 \times \bbC\bbP^2 \times \CS^2_\lambda$ & $(2-\sqrt3,1)$ &  &  \\*
        $\AdS_4 \times \bbC\bbP^2 \times \CS^2_\lambda$ & $[0,1)$ &  &  \\
    \hline
        %%%% EX B.1.2 %%%%
        $\AdS_2 \times \bbC\bbP^2 \times \CS^4_\lambda$ & $[0,1)$ & IIA & App. \ref{Subsubsec:IIA_M2CP2CS4} \\
    \hline
    \caption{Type-II backgrounds and their locations in the main text and appendix.}
    \label{Tab:Geometry&Sugra}
\end{longtable}

%% file: Chapters/06_Conclusions.tex
\chapter{Conclusions and outlook}
\label{Ch:Conclusions}

In this thesis, we have explored two distinct but complementary paths within the landscape of supergravity: the construction of maximally supersymmetric theories via the off-shell double copy, and the generation of new type II supergravity backgrounds based on integrability-preserving deformations on non-linear $\sigma$\-models. Both approaches are unified by the central role played by algebraic and geometric structures --- homotopy algebras in the former, and $\lambda$\-deformed coset CFTs in the latter --- in revealing the underlying symmetries and dynamics of the theories. \vspace{8pt}

The first part of this work, presented in Chapters \ref{Ch:DC_4D} and \ref{Ch:DC_10D}, addressed the long-standing challenge of formulating the double copy as a local, gauge-invariant, and off-shell field-theoretic operation. By employing the language of $\Linf$, $\Cinf$, and $\BVib$ algebras, we developed a systematic prescription that extends the known bosonic double copy to include fermionic field content and global (super)symmetry. We explicitly demonstrated that the double copy of $\cN=4$ super Yang--Mills in $D=4$ yields a double field theory formulation of $\cN=8$ supergravity, and similarly, that the double copy of $\cN=1$ super Yang--Mills in $D=10$ produces type IIA and type IIB supergravities. \vspace{8pt}

A key achievement of this analysis was the structural elucidation of how global symmetries are transmitted through the double copy. We showed that the $\cN=4$ supersymmetry of the gauge theory naturally doubles to the $\cN=8$ supersymmetry of the gravitational theory, and that the super-Poincaré algebra of the gauge theory generates a doubled global symmetry in the resulting supergravity. This was accomplished by introducing homotopy maps that encode the action of global symmetries on the kinematic algebra. Our construction, while up to cubic order in fields for the supersymmetry transformations and up to quartic order for the gauge algebra, provides a rigorous algebraic framework that establishes the equivalence of the double-copied theory with standard supergravity, at least at the linearised level. \vspace{8pt}

The second part of the thesis, detailed in Chapter \ref{Ch:Deformations}, focused on a complementary method for constructing explicit supergravity solutions. We embedded the background fields of the $\lambda$\-models' target spaces, consisting of a metric and a scalar, into a ten-dimensional setting by extending the geometry with an additional external space, who-se properties were determined as part of the construction. Furthermore, we assumed a vanishing NS two-form and made suitable ans\"atze for the RR fields. This strategy reduces the task of solving non-linear partial differential equations to that of solving algebraic systems for constant flux parameters. We presented a wide catalogue of novel type-IIA and -IIB backgrounds, whose geometries take the form \[\mathcal{M}_{10-d} \times \CSl^{n_1} \times \dots \times \CSl^{n_k}\,, \] where $\CSl^{n_i}$ are the $n_i$\-dimensional target spaces of the $\lambda$\-models and the external space $\mathcal{M}_{10-d}$ was shown to factorise into products of $\mathrm{AdS}$ spaces and other Einstein manifolds. The requirement that these solutions be real imposes stringent bounds on the deformation parameter $\lambda$, in some cases excluding the conformal point $\lambda=0$ or the non-Abelian T-dual limit $\lambda \to 1$. \vspace{8pt}

While our analysis covers a broad spectrum of geometries, certain combinations --- such as mixing $\mathrm{CS}_\lambda^2$ with $\mathrm{CS}_\lambda^3$ or $\mathrm{CS}_\lambda^3$ with $\mathrm{CS}_\lambda^4$ --- are missing. This omission arises either because the ans\"atze lacked sufficient free parameters to satisfy the field equations without being overconstrained, or because the resulting formal solutions proved non-real. We believe our survey has exhausted all viable configurations within the present assumptions. Notably, $\mathrm{AdS}_5$ backgrounds remain elusive, consistent with earlier studies restricted to single $\mathrm{CS}_\lambda^n$ factors \cite{Itsios:2019izt,Itsios:2024gqr}. \vspace{8pt}

Looking forward, the results presented in this thesis open several paths for future research. \vspace{8pt}

\textbf{All-order structure of the double copy.}
The most pressing challenge in the homotopy algebra approach to the double copy is to extend the construction to all orders in fields. A promising route is to derive the $\BVib$ algebra of the kinematic algebra from a more fundamental and simpler structure, such as a strict algebra of vertex operators on a worldline \cite{Bonezzi:2024fhd,Bonezzi:2025bgv}. Such a derivation would not only provide a rigorous proof of the colour--kinematics duality and of the double copy to all orders, but would also potentially simplify the construction of the higher $\Linf$ brackets. In this direction, it has been recently conjectured that the Yang--Mills kinematic algebra can be obtained as a quotient of the algebra of differential forms on a superspace, where the complement of the kinematic subspace forms an ideal up to homotopy \cite{Bonezzi:2026qxf}. This suggests that a similar derived construction may ultimately yield the full $\BVib$ algebra, thereby providing a first-principle proof of colour--kinematics duality directly from field theory. \vspace{8pt}

\textbf{Action principle and the Ramond--Ramond sector.}
A major shortcoming of our pres-ent construction is the lack of an action principle for the double-copied theory. The redundant formulation of the fermionic chain complex, while necessary to maintain locality and avoid differential constraints, precludes the existence of a cyclic $\Linf$ structure from which an action can be derived. Developing a new scheme that allows for a Lagrangian description --- particularly one that treats the Ramond--Ramond fields as gauge potentials rather than field strengths --- is a crucial goal. Insights from type II string field theory, such as the formulation proposed by Sen \cite{Sen:2015nph}, may provide valuable guidance in this direction. \vspace{8pt}

\textbf{Exploration of other supersymmetric theories and symmetries.}
The programme initiated here can be naturally extended to other dimensions and supergravity theories. The double copy of the $\cN=(2,0)$ theory in $D=6$ is a particularly compelling example, as it has been conjectured to yield the exotic $\cN=(4,0)$ supergravity \cite{Hull:2000zn,Borsten:2017jpt}. In this regard, some partial results can already be found in \cite{Henneaux:2017xsb,Bertrand:2020nob,Bertrand:2022pyi,Andrianopoli:2022bzr}. Investigating the fate of global symmetries beyond the super-Poincaré algebra, such as the superconformal symmetries of the $\cN=4$ SYM theory in $D=4$ --- which has no counterpart in the double-copied $\cN=8$ supergravity ---, could reveal hidden structures on the gravitational side. Similarly, understanding how the global U-duality symmetry $E_{7(7)}$ of maximal supergravity in $D=4$ emerge from the double copy construction remains an open question. \vspace{8pt}

\textbf{UV-finiteness and the quantum structure of maximal supergravity.} 
Perhaps the most tantalising prospect offered by the double copy is the potential to investigate the ultraviolet properties of maximal supergravity, as a very long-term goal. While $\cN=4$ super Yang--Mills is famously finite to all orders \cite{Brink:2015ust}, the question of whether $\cN=8$ supergravity shares this property remains one of the longest-standing open problems (see \cite{Nicolai:2024hqh, Bern:2012uf, Bern:2017ucb, Bern:2017yxu} for advances in this direction). The double copy suggests that the divergences of the gravity theory are intricately tied to its gauge-theory building blocks. However, the precise mechanism by which $\cN=8$ might evade non-renormalisability remains elusive. A rigorous, off-shell field-theoretic formulation, as developed here via homotopy algebras, offers a novel vantage point from which to address this issue. By encoding the full quantum dynamics, such an approach may reveal hidden cancellations or constraints that are obscured in standard formulations. \vspace{8pt} % The programme of Costello and Gwilliam, which reformulates QFT in terms of factorisation algebras \cite{Costello:2016vjw,Costello:2021jvx}, complements this perspective. \vspace{8pt}

\textbf{Stability, holographic interpretation and brane origins.}
The supergravity backgro-unds constructed from $\lambda$\-models deserve a deeper investigation from the perspective of gauge/gravity duality. A systematic analysis of the preserved supersymmetry is required, as the deformations of the internal geometry are likely to break all supersymmetries. Furthermore, establishing the stability of these backgrounds might further constrain the admissible range of the deformation parameter $\lambda$. An attempt in this direction has already been initiated in \cite{Itsios:2021xwh}. Moreover, while non-supersymmetric solutions are commonly expected to be unstable, recent studies have provided evidence for stable configurations of this type \cite{Guarino:2020flh}. Computing observables such as the central charge, entanglement entropy, and Page charges would be essential steps towards identifying their holographic duals. Finally, determining whether these solutions arise as near-horizon limits of brane intersections would provide a physical interpretation for the geometries and potentially link them to the broader web of AdS/CFT dualities. Similar studies have already been done in different setups, see for example \cite{Maurelli:2025ueo}. \vspace{8pt}

\textbf{Generalising the $\lambda$\-model framework.}
While our construction has exploited the simplifying features of $\lambda$\-models on orthogonal cosets, it would be worthwhile to extend this analysis to a broader class of deformed backgrounds. One natural direction is to investigate models on non-compact cosets, such as $\nicefrac{\mathrm{SO}(1,2)_{-k}}{\mathrm{SO}(2)_{-k}}$, $\nicefrac{\mathrm{SO}(1,3)_{-k}}{\mathrm{SO}(3)_{-k}}$, and $\nicefrac{\mathrm{SO}(1,4)_{-k}}{\mathrm{SO}(4)_{-k}}$, which can be obtained from their compact counterparts by sending $\omega \to i\omega$ and $k\to-k$. Furthermore, exploring $\lambda$\-models on other cosets, such as the $\nicefrac{\mathrm{SU}(3)_k}{\mathrm{U}(2)_k}$ coset studied in \cite{Itsios:2025fkx}, remains an open problem. Although group-based $\lambda$\-deformations have been realised in supergravity for $\mathrm{SU}(2)$ and $\mathrm{SL}(2,\mathbb{R})$ \cite{Itsios:2023kma,Itsios:2023uae}, these examples feature deformed AdS factors. It would therefore be interesting to examine whether warped-product geometries could accommodate embeddings that retain undeformed AdS spaces. \vspace{8pt}

\textbf{Integrability and the non-Abelian T-dual limit.}
A further compelling direction is to probe the integrability properties of the full supergravity backgrounds. While the underlying $\sigma$\-models are known to be integrable, it is not guaranteed that this property survives in the presence of fluxes. In the limit $\lambda \to 1$, however, our solutions are expected to capture the non-Abelian T-duals of known integrable backgrounds. A prominent example is the geometry $\mathrm{AdS}_3 \times S^1 \times \mathrm{CS}_\lambda^3 \times \mathrm{CS}_\lambda^3$ discussed in Section~\ref{Subsubsec:IIA_M4CS3CS3}, which yields the non-Abelian T-dual of a type IIA background supported by a RR four-form flux, with a type-IIB counterpart obtained by T-duality along the $S^1$.
% The resulting theory preserves 16 supercharges and is known to be integrable \cite{Babichenko:2009dk}. This limit is realised by taking $k \to \infty$ after the substitutions
% \begin{equation}
%     \begin{aligned}
%     & \omega_i = \frac{u_{i,1}}{2\sqrt{2}k} \, , \qquad x_i = \frac{u_{i,2}}{2\sqrt{2}k} \, , \qquad y_i = 1 - \frac{u_{i,2}^2 + u_{i,3}^2}{16 k^2} \, , \\
%     & \lambda = 1 - \frac{1}{k} \, ,
%     \end{aligned}
% \end{equation}
% for $i=1,2$. This transformation acts on the $\mathrm{SO}(4)$ isometry groups of the underlying three-spheres, completely breaking their isometries.
A comprehensive study of integrability and its interplay with T-duality would therefore be a significant contribution to this line of research. \vspace{8pt}

In conclusion, this thesis has advanced the formal understanding of the double copy and has expanded the known landscape of supergravity solutions. The interplay be-tween homotopy algebras and integrable deformations underscores the richness of the mathematical structures that govern supergravity, and the results presented here provide a solid foundation for future investigations into the deep connections between gauge theories, gravity, and string theory.

%% file: Appendices/A1_Appendix.tex
\chapter{Appendix A: Double copy}
\label{App:Double_Copy}

In this Appendix we collect all general and spinor conventions employed in Chapters~\ref{Ch:DC_4D} and~\ref{Ch:DC_10D}. The first section summarises the conventions adopted in four dimensions, while the second section covers the ten-dimensional setting and includes various extensions to a generic $D$\-dimensional framework.

%%%%%%%%%%%%%%%%%%%%%%%%%%%%%%%%%%
%%%%%%%%%%%%%%%%%%%%%%%%%%%%%%%%
%% BEGIN APPENDIX A.1 %%%%%%%%%%%%
%%%%%%%%%%%%%%%%%%%%%%%%%%%%%%%%
%%%%%%%%%%%%%%%%%%%%%%%%%%%%%%%%%%
\section{Conventions and identities in 4D}
\label{Sec:Conventions_4D}

Throughout this work, the four-dimensional setting employs a mostly-minus metric signature, so that the Minkowski metric takes the form
\begin{equation}
    \eta_{\mu\nu} ={\rm diag} (1,-1,-1,-1) \,,
\end{equation}
with $\mu,\nu=0,\dots,3$. The totally antisymmetric Levi--Civita tensor $\epsilon_{\mu\nu\rho\sigma}$ is fixed by
\begin{equation}
    \epsilon^{0123} = -\epsilon_{0123} = 1\,, \quad \epsilon^{\mu\nu\rho\sigma}\epsilon_{\mu\nu\rho\sigma} = -4!\,,
\end{equation}
while the Hodge duality operator $\star$ acts on a $p$\-form $\omega$ as
\begin{equation}
    (\star\omega)_{\mu_1\dots\mu_{4-p}} \defeq \frac{1}{p!}\epsilon_{\mu_1\dots\mu_{4-p}\nu_1\dots\nu_{p}}\omega^{\nu_1\dots\nu_{p}} \,.
\end{equation}
The self-dual and anti-self-dual projections of a two-form $F_{\mu\nu}$ are introduced as
\begin{equation}\label{Fpmeq}
    F^{\pm}_{\mu\nu} = \frac{1}{2}\left(F_{\mu\nu} \mp i \star\!F_{\mu\nu}\right) = \frac{1}{2}\left(F_{\mu\nu} \mp \frac{i}{2}\epsilon_{\mu\nu}{}^{\rho\sigma}F_{\rho\sigma}\right)\,,
\end{equation}
so that any two-form admits the decomposition $F_{\mu\nu}=F^+_{\mu\nu}+F^-_{\mu\nu}$, with
\begin{equation}
    \star F^\pm_{\mu\nu} = \pm\, iF^\pm_{\mu\nu}\,.
\end{equation}

%%%%%%%%%%%%%%%%%%%%%%%%%%%%%%%%%
%%%%%%%%%%%%%%%%%%%%%%%%%%%%%%%%
%%%%%%%%%%%%%%%%%%%%%%%%%%%%%%%%%%
\subsubsection*{Spinor conventions}

Left-handed spinor indices are denoted by $\alpha,\beta,\cdots=1,2$, while right-handed spinor indices carry dotted labels $\dot\alpha,\dot\beta,\ldots=\dot1,\dot2$.
The $\SL(2,\mathbb{C})$ invariant symbols are chosen as
\begin{equation}
    \epsilon^{\alpha\beta} = \epsilon^{\dot\alpha\dot\beta} \defeq \begin{pmatrix}
        0 & 1 \\ -1 & 0
    \end{pmatrix}, \quad
    \epsilon_{\alpha\beta} = \epsilon_{\dot\alpha\dot\beta} \defeq \begin{pmatrix}
        0 & -1 \\ 1 & 0
    \end{pmatrix}
\end{equation}
and serve to raise and lower spinor indices according to
\begin{equation}
    \lambda^\alpha \defeq \epsilon^{\alpha\beta}\lambda_\beta \,, \quad \lambda_\alpha \defeq \epsilon_{\alpha\beta}\lambda^\beta \,.
\end{equation}
Contractions of left- and right-handed spinors are performed, respectively, as
\begin{equation}
    \lambda\,\xi \defeq \lambda^\alpha\,\xi_\alpha, \quad \widebar\lambda\,\widebar\xi \defeq \widebar\lambda_{\dot\alpha}\,\widebar\xi^{\dot\alpha}\,.
\end{equation}

%%%%%%%%%%%%%%%%%%%%%%%%%%%%%%%%
%%%%%%%%%%%%%%%%%%%%%%%%%%%%%%
%%%%%%%%%%%%%%%%%%%%%%%%%%%%%%%%
\subsubsection*{Sigma matrices}

The $\SL(2,\mathbb{C})$ sigma matrices read
\begin{equation}
    (\sigma^\mu)_{\alpha\dot\alpha} = (\1;\Vec{\sigma})_{\alpha\dot\alpha}\,,\quad   (\widebar\sigma^\mu)^{\dot\alpha\alpha} = (\1;-\Vec{\sigma})^{\dot\alpha\alpha}\,, 
\end{equation}
where $\Vec{\sigma}\equiv(\sigma^1,\sigma^2,\sigma^3)$ denote the usual Pauli matrices. The Lorentz generators for the left- and right-handed spinor representations are expressed as
\begin{equation}
    (\sigma^{\mu\nu})_{\alpha}{}^{\beta} \defeq \frac i4\left( \sigma^\mu\widebar\sigma^\nu - \sigma^\nu\widebar\sigma^\mu \right)_{\alpha}{}^{\beta} \,, \quad (\widebar\sigma^{\mu\nu})^{\dot\alpha}{}_{\dot\beta} \defeq \frac i4 \left(\widebar\sigma^\mu\sigma^\nu - \widebar\sigma^\nu\sigma^\mu \right)^{\dot\alpha}{}_{\dot\beta} \,,
\end{equation}
and they satisfy the (anti)-self-duality relations
\begin{equation}\begin{split}
    \sigma^{\mu\nu} = -\frac i2\epsilon^{\mu\nu\rho\sigma}\sigma_{\rho\sigma} \,, \quad \widebar\sigma^{\mu\nu} = \frac i2\epsilon^{\mu\nu\rho\sigma}\widebar\sigma_{\rho\sigma} \,.
\end{split}\end{equation}
For later reference, we collect several useful identities involving products of sigma matrices:
\begin{subequations}\begin{align}
    (\sigma^\mu)_{\alpha\dot\alpha}(\widebar\sigma_\mu)^{\dot\beta\beta} &= 2\delta_{\alpha}^{\beta}\delta_{\dot\alpha}^{\dot\beta}\,, \\[1mm]
    (\sigma^{\mu\nu})_\alpha{}^\beta(\sigma_{\mu\nu})_\gamma{}^\delta &= \epsilon_{\alpha\gamma}\epsilon^{\beta\delta} + \delta_\alpha^\delta\delta_\gamma^\beta\,, \\[1mm]
    \sigma^\mu\widebar\sigma^\nu &= \eta^{\mu\nu} - 2i\sigma^{\mu\nu}\,, \\[1mm]
    \widebar\sigma^\mu\sigma^\nu &= \eta^{\mu\nu} - 2i\widebar\sigma^{\mu\nu}\,, \\[1mm]
    \sigma^{\mu\nu}\sigma^\rho &= - \frac12\epsilon^{\mu\nu\rho\gamma}\sigma_\gamma + i\sigma^{[\mu}\eta^{\nu]\rho}\,, \\[1mm]
    \widebar\sigma^{\mu\nu}\widebar\sigma^\rho &= + \frac12\epsilon^{\mu\nu\rho\gamma}\widebar\sigma_\gamma + i\widebar\sigma^{[\mu}\eta^{\nu]\rho}\,, \\[1mm]
    \sigma^\rho\widebar\sigma^{\mu\nu} &= - \frac12\epsilon^{\mu\nu\rho\gamma}\sigma_\gamma - i\sigma^{[\mu}\eta^{\nu]\rho}\,, \\[1mm]
    \widebar\sigma^\rho\sigma^{\mu\nu} &= + \frac12\epsilon^{\mu\nu\rho\gamma}\widebar\sigma_\gamma - i\widebar\sigma^{[\mu}\eta^{\nu]\rho} \,,\\[1mm]
    \sigma^\mu\widebar\sigma^\nu\sigma^\rho - \sigma^\rho\widebar\sigma^\nu\sigma^\mu &= +2i \epsilon^{\mu\nu\rho\sigma}\sigma_\sigma\,, \\[1mm]
    \widebar\sigma^\mu\sigma^\nu\widebar\sigma^\rho - \widebar\sigma^\rho\sigma^\nu\widebar\sigma^\mu &= -2i \epsilon^{\mu\nu\rho\sigma}\widebar\sigma_\sigma \,.
\end{align}\end{subequations}

%%%%%%%%%%%%%%%%%%%%%%%%%%%%%%%%%%
%%%%%%%%%%%%%%%%%%%%%%%%%%%%%%%%
%% BEGIN APPENDIX A.2 %%%%%%%%%%%%
%%%%%%%%%%%%%%%%%%%%%%%%%%%%%%%%
%%%%%%%%%%%%%%%%%%%%%%%%%%%%%%%%%%
\section{Conventions and identities in 10D}
\label{Sec:Conventions_10D}
The analysis presented in Chapter~\ref{Ch:DC_10D} adopts the mostly-plus signature convention, so that the ten-dimensional Minkowski metric is taken to be
\begin{equation}
    \eta_{\mu\nu} \defeq (-1\,,1\,,\dots\,,1) \,,
\end{equation}
with spacetime indices $\mu,\nu=0,\dots,9$. The completely antisymmetric Levi--Civita symbol $\epsilon_{\mu[10]} \defeq \epsilon_{\mu_1,\dots,\mu_{10}}$ is normalised according to
\begin{equation}
    \epsilon^{0123456789} = -\epsilon_{0123456789} = 1\,, \quad \epsilon^{\mu_1,\dots,\mu_{10}}\epsilon_{\mu_1,\dots,\mu_{10}} = -10! \,.
\end{equation}
We now turn to a systematic description of spinors in ten dimensions. More extensive discussions can be found in~\cite{GuillenQuiroz:2016sla,Guillen:2019pnz}.

%%%%%%%%%%%%%%%%%%%%%%%%%%%%%%%%
%%%%%%%%%%%%%%%%%%%%%%%%%%%%%%
%%%%%%%%%%%%%%%%%%%%%%%%%%%%%%%%
\subsubsection*{Spinors in 10 dimensions}
Let a ten-dimensional Dirac spinor be denoted by $\Psi_{\hat\alpha}$, with $\hat\alpha=1,\dots,32$, and let $\Gamma^\mu$ stand for the associated $32\times32$ gamma matrices satisfying the Clifford algebra
\begin{equation}
    \{\Gamma^\mu,\Gamma^\nu\} = 2\,\eta^{\mu\nu} \,.
\end{equation}
In $D = 10$ the Dirac representation can be reduced by simultaneously imposing a Weyl projection and a Majorana reality condition,
\begin{equation}
    \Psi^C \defeq \Psi^T C = \Psi^\dagger\Gamma_0 \,,
\end{equation}
where $\Psi^C$ is the charge-conjugate spinor and the charge-conjugation matrix $C$ is chosen as
\begin{equation}
    C \defeq \begin{pmatrix}
        0 & \delta_\alpha{}^{\dot\beta} \\ -\delta^{\dot\beta}{}_\gamma & 0
    \end{pmatrix}\,.
\end{equation}
Accordingly, the Dirac spinor decomposes into chiral and anti-chiral components as
\begin{equation}
    \Psi \eqdef \bpm \chi^\alpha \\[1mm] \bar\chi_{\dot\beta} \epm \,,
\end{equation}
with $\bar\chi = \chi^*$ and $\alpha, \dot\alpha = 1, \dots, 16$, so that the composite index splits as $\hat\alpha = (\alpha, \dot\alpha)$.

%%%%%%%%%%%%%%%%%%%%%%%%%%%%%%%%
%%%%%%%%%%%%%%%%%%%%%%%%%%%%%%
%%%%%%%%%%%%%%%%%%%%%%%%%%%%%%%%
\subsubsection*{Generalised Dirac and Pauli matrices}
In order to work directly with the $16$\-component spinor $\chi$, we introduce a set of $16\times16$ generalised Pauli matrices $\gamma^\mu$ through
\begin{equation}
    C\,\Gamma^\mu \eqdef \bpm (\gamma^\mu)_{\alpha\beta} & 0 \\ 0 & (\widebar\gamma^\mu)^{\dot{\beta}\dot{\alpha}} \epm \,.
\end{equation}
In the $(1,9)$ signature, spinors carrying dotted and undotted indices placed in the same position (both up or both down) share the same Lorentz transformation properties~\cite{GuillenQuiroz:2016sla}. This fact permits the identification of dotted with undotted indices and allows one to multiply $\gamma$ with $\widebar\gamma$, leading to the Clifford-like relation
\begin{equation}
    (\gamma^\mu)_{\alpha\lambda}(\widebar\gamma^\nu)^{\lambda\beta} + (\gamma^\nu)_{\alpha\lambda}(\widebar\gamma^\mu)^{\lambda\beta} = 2\,\eta^{\mu\nu}\delta_\alpha^\beta \,.
\end{equation}

Henceforth we drop the bar symbol and define the fully antisymmetrised products of generalised Pauli matrices as
\begin{equation}
    \gamma^{\mu[n]} = \gamma^{\mu_1\dots\mu_n} \defeq \gamma^{[\mu_1}\dots\gamma^{\mu_n]} \,, \quad n\leq D \,.
\end{equation}
Their symmetry properties with respect to the spinor labels are summarised in Table~\ref{10D_Tab:SymmetryGammaMatrix}, and they also satisfy the Fierz-type identity
\begin{equation}
    (\gamma^\mu)_{\alpha(\beta}(\gamma_\mu)_{\lambda\delta)} = 0 \,.
\end{equation}
% % %
\begin{table}[b]
    \centering
    \begin{tabular}{|c|c||c|} 
        \hline
        $n=\text{even}$ & $n=\text{odd}$ & Symmetry \\
        \hline\hline
        0 & 1 & S \\
        2 & 3 & A \\
        4 & 5 & S \\
        6 & 7 & A \\
        8 & 9 & S \\
        10 & -- & A \\
        \hline
    \end{tabular}
    \caption{Symmetry of the gamma matrices $\gamma^{\mu[n]}$ in $D=10$.
    }
    \label{10D_Tab:SymmetryGammaMatrix}
\end{table}
% % %
Furthermore, the following duality relations hold:
\begin{subequations}\begin{align}
    % % % % 10
    (\gamma^{[10]})_\alpha{}^\beta &= -\epsilon^{[10]}\delta_\alpha{}^\beta \,, &
    (\gamma^{[10]})^\alpha{}_\beta &= +\epsilon^{\mu[10]}\delta^\alpha{}_\beta \,, \\[1mm]
    % % % % 9
    (\gamma^{\mu[9]})_{\alpha\beta} &= -\epsilon^{\mu[9]\nu[1]}(\gamma_{\nu[1]})_{\alpha\beta} \,, &
    (\gamma^{\mu[9]})^{\alpha\beta} &= +\epsilon^{\mu[9]\nu[1]}(\gamma_{\nu[1]})^{\alpha\beta} \,, \\[1mm]
    % % % % 8
    (\gamma^{\mu[8]})_\alpha{}^\beta &= +\frac12\epsilon^{\mu[8]\nu[2]}(\gamma_{\nu[2]})_\alpha{}^\beta \,, &
    (\gamma^{\mu[8]})^\alpha{}_\beta &= -\frac12\epsilon^{\mu[8]\nu[2]}(\gamma_{\nu[2]})^\alpha{}_\beta \,, \\[1mm]
    % % % % 7
    (\gamma^{\mu[7]})_{\alpha\beta} &= +\frac1{3!}\epsilon^{\mu[7]\nu[3]}(\gamma_{\nu[3]})_{\alpha\beta} \,, &
    (\gamma^{\mu[7]})^{\alpha\beta} &= -\frac1{3!}\epsilon^{\mu[7]\nu[3]}(\gamma_{\nu[3]})^{\alpha\beta} \,, \\[1mm]
    % % % % 6
    (\gamma^{\mu[6]})_\alpha{}^\beta &= -\frac1{4!}\epsilon^{\mu[6]\nu[4]}(\gamma_{\nu[4]})_\alpha{}^\beta \,, &
    (\gamma^{\mu[6]})^\alpha{}_\beta &= +\frac1{4!}\epsilon^{\mu[6]\nu[4]}(\gamma_{\nu[4]})^\alpha{}_\beta \,, \\[1mm]
    % % % % 5
    (\gamma^{\mu[5]})_{\alpha\beta} &= -\frac1{5!}\epsilon^{\mu[5]\nu[5]}(\gamma_{\nu[5]})_{\alpha\beta} \,, &
    (\gamma^{\mu[5]})^{\alpha\beta} &= +\frac1{5!}\epsilon^{\mu[5]\nu[5]}(\gamma_{\nu[5]})^{\alpha\beta} \,.
\end{align}\end{subequations}
Making use of the Weyl projections and the matrices $\gamma^\mu$, one obtains two further fundamental Fierz rearrangements:
\begin{subequations}\begin{align}
    \xi_\alpha\chi^\beta &= \frac1{16}\delta^\beta_\alpha(\xi\chi) + \frac1{2!}\frac1{16}(\gamma^{\mu\nu})_\alpha{}^\beta(\xi\gamma_{\mu\nu}\chi) + \frac1{4!}\frac1{16}(\gamma^{\mu\nu\rho\sigma})_\alpha{}^\beta(\xi\gamma_{\mu\nu\rho\sigma}\chi) \,, \label{10D_Fierz1}\\[1mm]
    % % %
    \xi^\alpha\chi^\beta &= \frac1{16}(\gamma^\mu)^{\alpha\beta}(\xi\gamma_\mu\chi) + \frac1{3!}\frac1{16}(\gamma^{\mu\nu\rho})^{\alpha\beta}(\xi\gamma_{\mu\nu\rho}\chi) + \frac1{5!}\frac1{32}(\gamma^{\mu\nu\rho\sigma\tau})^{\alpha\beta}(\xi\gamma_{\mu\nu\rho\sigma\tau}\chi) \,, \label{10D_Fierz2}
\end{align}\end{subequations}
both valid in the ten-dimensional context.

%%%%%%%%%%%%%%%%%%%%%%%%%%%%%%%%
%%%%%%%%%%%%%%%%%%%%%%%%%%%%%%
%%%%%%%%%%%%%%%%%%%%%%%%%%%%%%%%
\subsubsection*{Useful Properties in dimension $D$}
We compile below a list of frequently used algebraic properties of the $\gamma$\-matrices. The product of an arbitrary element $\gamma^{\mu_1\dots\mu_p}$ with a single $\gamma^\mu$ yields
\begin{subequations}\begin{align}
    \gamma^\mu\gamma^\nu &= \gamma^{\mu\nu} + \eta^{\mu\nu} \,, &
    \gamma^\mu\gamma_\mu &= D \,, \\[1mm]
    \gamma^{\mu\nu}\gamma^\rho &= \gamma^{\mu\nu\rho} + 2\,\gamma^{[\mu}\eta^{\nu]\rho} \,, &
    \gamma^{\mu\nu}\gamma_\nu &= (D-1)\,\gamma^\mu \,, \\[1mm]
    \gamma^{\mu\nu\rho}\gamma^\sigma &= \gamma^{\mu\nu\rho\sigma} + 3\,\gamma^{[\mu\nu}\eta^{\rho]\sigma} \,, &
    \gamma^{\mu\nu\rho}\gamma_\rho &= (D-2)\,\gamma^{\mu\nu} \,, \\[1mm]
    \gamma^{\mu\nu\rho\sigma}\gamma^\tau &= \gamma^{\mu\nu\rho\sigma\tau} + 4\,\gamma^{[\mu\nu\rho}\eta^{\sigma]\tau} \,, &
    \gamma^{\mu\nu\rho\sigma}\gamma_\sigma &= (D-3)\,\gamma^{\mu\nu\rho} \,, \\[1mm]
    \gamma^{\mu\nu\rho\sigma\tau}\gamma^\lambda &= \gamma^{\mu\nu\rho\sigma\tau\lambda} + 5\,\gamma^{[\mu\nu\rho\sigma}\eta^{\tau]\lambda} \,, &
    \gamma^{\mu\nu\rho\sigma\tau}\gamma_\tau &= (D-4)\,\gamma^{\mu\nu\rho\sigma} \,, \\
    &\hspace{2mm}\vdots & &\hspace{2mm}\vdots \nonumber \\
    \gamma^{\mu_1\dots\mu_p}\gamma^\nu &= \gamma^{\mu_1\dots\mu_p\nu} + p\,\gamma^{[\mu_1\dots\mu_{p-1}}\eta^{\mu_p]\nu} \,, &
    \gamma^{\mu_1\dots\mu_p\nu}\gamma_{\nu} &= (D-p)\,\gamma^{\mu_1\dots\mu_p} \,,
\end{align}\end{subequations}
where the dimension is kept as $D$ for the trace evaluations. \vspace{8pt}

Contracting the above relations with an additional $\gamma$\-matrix and antisymmetrising gives the series
\begin{subequations}\begin{align}
    \gamma_{\mu\nu}\gamma^{\rho\sigma} &= \gamma_{\mu\nu}{}^{\rho\sigma} - 4\,\gamma_{[\mu}{}^{[\rho}\delta_{\nu]}^{\sigma]} - 2\,\delta^{\rho\sigma}_{\mu\nu} \,, \\[1mm]
    \gamma_{\mu\nu\rho}\gamma^{\sigma\tau} &= \gamma_{\mu\nu\rho}{}^{\sigma\tau} - 6\,\gamma_{[\mu\nu}{}^{[\sigma}\delta_{\rho]}^{\tau]} - 6\,\gamma_{[\mu}\delta^{\sigma\tau}_{\nu\rho]} \,, \\[1mm]
    \gamma_{\mu\nu\rho\sigma}\gamma^{\tau\omega} &= \gamma_{\mu\nu\rho\sigma}{}^{\tau\omega} - 8\,\gamma_{[\mu\nu\rho}{}^{[\tau}\delta_{\sigma]}^{\omega]} - 12\,\gamma_{[\mu\nu}\delta^{\tau\omega}_{\rho\sigma]} \,, \\[1mm]
    \gamma_{\mu\nu\rho\sigma\tau}\gamma^{\omega\lambda} &= \gamma_{\mu\nu\rho\sigma\tau}{}^{\omega\lambda} - 10\,\gamma_{[\mu\nu\rho\sigma}{}^{[\omega}\delta_{\tau]}^{\lambda]} - 20\,\gamma_{[\mu\nu\rho}\delta^{\omega\lambda}_{\sigma\tau]} \,, \\
    &\hspace{2mm}\vdots \nonumber \\
    \gamma_{\mu_1\dots\mu_p}\gamma^{\nu\rho} &= \gamma_{\mu_1\dots\mu_p}{}^{\nu\rho} - 2p\,\gamma_{[\mu_1\dots\mu_{p-1}}{}^{[\nu}\delta_{\mu_p]}^{\rho]} - p(p-1)\gamma_{[\mu_1\dots\mu_{p-2}}\delta_{\mu_{p-1}\mu_p]}^{\nu\rho} \,.
\end{align}\end{subequations}
Finally, a further set of partial trace identities is provided by
\begin{subequations}\begin{align}
    \gamma_{\mu\rho}\gamma^{\rho\nu} &= (D-1)\delta_\mu^\nu + (D-2)\gamma_\mu{}^\nu \,, \\[1mm]
    \gamma_{\mu\nu}\gamma^{\mu\nu} &= (1-D)D \,, \\[1mm]
    \gamma^\mu\gamma^\nu\gamma_\mu &= (2-D)\gamma^\nu \,, \\[1mm]
    \gamma^\mu\gamma^\nu\gamma^\rho\gamma_\mu &= (D-4)\gamma^{\nu\rho} + D\eta^{\nu\rho} \,, \\[1mm]
    \gamma_{\mu\nu}\gamma_\rho\gamma^{\mu\nu} &= -(D-1)(D-4)\gamma_\rho \,, \\[1mm]
    \gamma_{\rho\sigma}\gamma^{\mu\nu}\gamma^{\rho\sigma} &= -[(D-7)(D-2)+2]\gamma^{\mu\nu} \,, \\[1mm]
    \gamma^\nu\gamma_{\mu[p]}\gamma_\nu &= -(D+(-1)^p\,2p)\gamma_{\mu[p]} \,, \\[1mm]
    \gamma^\nu\gamma_{\mu[5]}\gamma_\nu &= 0 \quad \text{for} \quad D=10\,,\quad p=5 \,.
\end{align}\end{subequations}

%% file: Appendices/A2_Appendix.tex
\chapter{Appendix B: $\lambda$\-deformations}
\label{App:Lambda_def}

This second appendix aims to supplement the constructions developed in Chapter~\ref{Ch:Deformations} with additional technical material. We begin by listing the complete set of field equations and Bianchi identities of type-II supergravity, and subsequently present a selection of further solution examples that extend the catalogue given in~\cite{Itsios:2019izt,Itsios:2024gqr}. \vspace{8pt}

Throughout this appendix, we have adopted the same conventions for the metric and the Levi--Civita symbol as in appendix \ref{Sec:Conventions_10D}.

%%%%%%%%%%%%%%%%%%%%%%%%%%%%%%%%%%
%%%%%%%%%%%%%%%%%%%%%%%%%%%%%%%%
%% BEGIN APPENDIX 1 %%%%%%%%%%%%%%
%%%%%%%%%%%%%%%%%%%%%%%%%%%%%%%%
%%%%%%%%%%%%%%%%%%%%%%%%%%%%%%%%%%
\section{Equations of motion of type-II supergravities}
\label{Sec:Appendix_Eoms}
In this first section we collect the equations of motion for both type-IIA and type-IIB supergravities, employing the conventions established in~\cite{Itsios:2024gqr}. The presentation makes use of the so-called \emph{democratic formalism}~\cite{Bergshoeff:2001pv}, whereby the higher-rank RR field strengths are associated with the lower-rank ones through the duality relation
\begin{equation}
    F_p = (-1)^{\lfloor \nicefrac{p}{2} \rfloor}\star F_{10-p} \,.
\end{equation}
Odd values of the rank $p$ correspond to the type-IIB theory, whereas even ranks belong to type IIA. \vspace{8pt}

The gravitational sector is governed by the Einstein equations, which take the form
\begin{equation}\label{EinsteinEOMs}
    R_{\mu\nu} + 2\,\nabla_\mu\nabla_\nu\Phi - \frac14 (H^2)_{\mu\nu} = \cT_{\mu\nu} \,,
\end{equation}
with the stress-energy tensor expressed as
\begin{equation}\label{EinsteinEOMsTmn}
    \cT_{\mu\nu} \defeq \frac{e^{2\Phi}}{4} \sum_{p\leq10} \left( \frac{1}{(p-1)!}(F_p^2)_{\mu\nu} - \frac1{2\cdot p!} g_{\mu\nu}\, F_p^2 \right) \,.
\end{equation}
Here it is implied that $p$ runs over $1,3,5,7,9$ for type IIB and over $2,4,6,8$ for type IIA.
The dilaton equation of motion involves solely fields in the Neveu--Schwarz sector and reads
\begin{equation} \label{dilatonEOM}
    R + 4\,\nabla^2\Phi - 4\,(\del\Phi)^2 - \frac{H^2}{12} = 0 \,,
\end{equation}
where $H=dB$ denotes the field strength of the Kalb--Ramond two-form. The corresponding three-form satisfies the Bianchi identity together with its own field equation,
\begin{equation}\label{fieldeqnH}
    dH=0 \,, \quad d(e^{-2\Phi }H) = \frac12\sum_{p\leq 8} F_p\wedge\star F_{p+2} \,.
\end{equation}
Finally, the Ramond--Ramond fields obey
\begin{equation}\label{RRformsEOM}
    dF_{p+2} = H\wedge F_p \,,
\end{equation}
with the same even/odd splitting between type IIA and type IIB indicated above.

%%%%%%%%%%%%%%%%%%%%%%%%%%%%%%%%%%
%%%%%%%%%%%%%%%%%%%%%%%%%%%%%%%%
%% BEGIN APPENDIX 2 %%%%%%%%%%%%%%
%%%%%%%%%%%%%%%%%%%%%%%%%%%%%%%%
%%%%%%%%%%%%%%%%%%%%%%%%%%%%%%%%%%
\section{Single copies of $\CSl^n$}
\label{Sec:Appendix_Single_CS2s}
This section of the appendix is devoted to the construction of type-II supergravity backgrounds whose geometry takes the product form $\cM_{6 - n} \times \CP^2 \times {\CSl^n}$ (with $n = 2, 4$), which, to our knowledge, have not appeared previously in the literature. Configurations of the type $\cM_3 \times \CP^2 \times \CSl^3$ are absent from our discussion because we have not succeeded in constructing ans\"atze that contain enough free parameters to fulfil the full set of supergravity equations. \vspace{8pt}

Before presenting the details of our ans\"atze, we briefly recall the geometric properties of the complex projective plane $\CP^2$ --- a four-dimensional, positively curved Einstein space. A convenient choice of orthonormal frame for its metric is given by
\begin{equation}\label{Eq:frameCP2}\begin{aligned}
    \ell_1 &= L \, d\alpha_1 \,, \quad
      \ell_2 = \frac{L}{2} \sin\alpha_1 \, d\alpha_2 \,, \quad
      \ell_3 = \frac{L}{2} \sin\alpha_1 \sin\alpha_2 \, d\alpha_3 \,,\\[5pt]
    \ell_4 &= \frac{L}{2} \sin\alpha_1 \cos\alpha_1 \, \big( d\alpha_4 + \cos\alpha_2 \, d\alpha_3 \big) \,,
\end{aligned}\end{equation}
with the constant $L$ playing the r\^ole of the overall scale (or radius). In this frame the line element reads
\begin{equation}
    ds^2 = \ell^2_1 + \ell^2_2 + \ell^2_3 + \ell^2_4 \,.
\end{equation}
Our conventions fix the normalisation such that the Ricci tensor satisfies $R_{\mu\nu} = \frac{6}{L^2} \, g_{\mu\nu}$. In addition, $\CP^2$ admits a globally defined closed two-form $\mathcal{J}_2$ with the following properties
\begin{equation}\label{CP2_2form}
    \mathcal{J}_2 \defeq \frac{1}{\sqrt2} \big( \ell_1 \wedge \ell_4 - \ell_2 \wedge \ell_3 \big) \,, \quad
    d\mathcal{J}_2 = 0 \,, \quad
    \star\mathcal{J}_2 = -\mathcal{J}_2 \,, \quad
    \mathcal{J}_2 \wedge \mathcal{J}_2 = - \text{Vol}(\CP^2) \,.
\end{equation}
These features will be essential in setting up consistent ans\"atze for the Ramond--Ramond sector of the solutions we construct in what follows.

%%%%%%%%%%%%%%%%%%%%%%%%%%%%%%%%%%%
\subsection{Type-IIB on $\cM_4 \times {\CP}^2 \times \CSl^2$}
\label{Subsubsec:IIB_M4CP2CS2}
The first construction we examine assumes a background topology of the type $\cM_4 \times {\CP}^2 \times \CSl^2$, where the factor $\CSl^2$ has already been described in Sec.~\ref{Subsec:CS2_Model}. The metric on the four-dimensional external manifold $\cM_4$ is parametrised by the orthonormal frame $(e^0,\dots,e^3)$ as
\begin{equation}
    ds^2_{\cM_4} = - (e^0)^2 + (e^1)^2 + (e^2)^2 + (e^3)^2 \,.
\end{equation}
The identification of the remaining six internal directions is as follows: $e^4 \to \ell_1$, $e^5 \to \ell_2$, $e^6 \to \ell_3$ and $e^7 \to \ell_4$, with the $\ell_i$ taken from \eqref{Eq:frameCP2}; $e^8 \to \frak e^1$ and $e^9 \to \frak e^2$, where $\frak e^1, \frak e^2$ are the frame fields introduced in \eqref{Eq:frame2}. Moreover, we set the Kalb--Ramond field to zero and identify the dilaton with the scalar profile \eqref{scalarCS2} of the $\CSl^2$ model. A first constraint on $\cM_4$ follows from inserting the dilaton equation \eqref{dilatonEOM} together with \eqref{betaScalar2}, which forces the Ricci scalar of the external space to be
\begin{equation}\label{curvatureM4CP2CS2}
    R_{\cM_4} = - \frac{24}{L^2} - \nu \,,
\end{equation}
where the contribution $24\,L^{-2}$ originates from the $\CP^2$ factor according to our normalisation. This result shows that $\cM_4$ possesses constant negative curvature for every value of the parameter $\lambda$ in the interval $[0 , 1)$. \vspace{8pt}

Specialising to a type-IIB configuration, we adopt the following parametrisation for the Ramond--Ramond forms
\begin{subequations}\begin{align}
    F_1 &= 2\,e^{-\Phi} \big( c_1 e^8 + c_2 e^9 \big) \,, \\
    F_3 &= 2\,e^{-\Phi} \Big( \cJ \wedge \big( c_3 e^8 + c_4 e^9 \big) + e^{23} \wedge \big( c_5 e^8 + c_6 e^9 \big) + e^{01} \wedge \big( c_7 e^8 + c_8 e^9 \big) \Big) \,, \\
    F_5 &= 2\,e^{-\Phi} (1+\star)\; \cJ \wedge \Big( \cJ \wedge \big( c_9 e^8 + c_{10} e^9 \big) + e^{23} \wedge \big( c_{11} e^8 + c_{12} e^9 \big) \nonumber \\
    &\hspace{3.2cm}+ e^{01} \wedge \big( c_{13} e^8 + c_{14} e^9 \big) \Big) \,,
\end{align}\end{subequations}
where the coefficients $c_i$, $i=1,\dots,14$, are constants. The defining relations \eqref{conditionsCS2lambda} of the $\CSl^2$ model guarantee that the Bianchi identity \eqref{RRformsEOM} for the one-form $F_1$ is automatically fulfilled. Consistency of the higher-rank fields, on the other hand, imposes
\begin{subequations}\label{dconstraintsM4CP2CS2_35}\begin{align}
    & de^{0123} = 0 \qquad\qquad\;\;\text{if at least one between}\; c_1, c_2, c_3, c_4, c_9, c_{10} \;\text{is not zero;} \\
    & de^{01} = de^{23} = 0 \qquad\,\text{if at least one between}\; c_5, \dots, c_8, c_{11}, \dots, c_{14} \;\text{is not zero} \, .
\end{align}\end{subequations}
Observe that the second line already implies the first. Consequently, the condition $de^{0123}=0$ is required whenever the RR sector is non-trivial. \vspace{8pt}

% On the other hand, the equation of motion for the NS three-form \eqref{fieldeqnH} implies the conditions
% %
% \begin{subequations}\label{CconstraintsM4CP2CS2_1}\begin{align}
%     0 &= c_1 c_5 + c_2 c_6 + c_8 c_9 - c_7 c_{10} + c_3 c_{11} + c_4 c_{12} + c_4 c_{13} - c_3 c_{14} \,, \\
%     0 &= c_1 c_7 + c_2 c_8 - c_6 c_9 + c_5 c_{10} - c_4 c_{11} + c_3 c_{12} + c_3 c_{13} + c_4 c_{14} \,, \\
%     0 &= c_1 c_3 + c_2 c_4 + c_3 c_9 + c_4 c_{10} + c_5 c_{11} + c_8 c_{11} + c_6 c_{12} - c_7 c_{12} + c_6 c_{13} \\
%     &- c_7 c_{13} - c_5 c_{14} - c_8 c_{14} \,.
% \end{align}\end{subequations}

The Einstein equations \eqref{EinsteinEOMs} and \eqref{EinsteinEOMsTmn}, in turn, determine the non-vanishing components of the Ricci tensor on $\cM_4$ in terms of the constants $c_i$ as
\begin{subequations}\label{M4CP2CS2RicciM4}\begin{align}
    R_{ab} = &- \left( c_1^2 + \dots + c_{14}^2 + 2c_{12}c_{13} - 2c_{11}c_{14} \right) \eta_{ab} \eqdef - r_1\eta_{ab} \,, & a,b = 0,1 \,, \\
    R_{ab} = &- \big( c_1^2 + c_2^2 + c_3^2 + c_4^2 - c_5^2 - c_6^2 - c_7^2 - c_8^2 + c_9^2 + c_{10}^2 & \nonumber \\
    &- c_{11}^2 - c_{12}^2 - c_{13}^2 - c_{14}^2 - 2c_{12}c_{13} + 2c_{11}c_{14} \big)\delta_{ab} \eqdef r_2\delta_{ab} \,, & a,b = 2,3 \,.
\end{align}\end{subequations}
The quantities $r_1$ and $r_2$ are linked through \eqref{curvatureM4CP2CS2} by the relation
\begin{equation}\label{CconstraintsM4CP2CS2_2}
    2r_1 - 2r_2 = \frac{24}{L^2} + \nu \,.
\end{equation}
% The rest of the Einstein equations, together with \eqref{betaMetric2}, imply the additional constraints\begin{subequations}\label{CconstraintsM4CP2CS2_3}\begin{align}
%        0 & = c_1 c_2 + c_3 c_4 + c_5 c_6 - c_7 c_8 + c_9 c_{10} + c_{11} c_{12} + c_{11} c_{13} - c_{12} c_{14} - c_{13} c_{14} \,, \\
%        \frac{6}{L^2} & = - \left( c_1^2 + c_2^2 + c_5^2 + c_6^2 - c_7^2 - c_8^2 - c_9^2 - c_{10}^2 \right) \,, \\
%        \mu & = c_1^2 - c_2^2 + c_3^2 - c_4^2 + c_5^2 - c_6^2 - c_7^2 + c_8^2 + c_9^2 - c_{10}^2 + c_{11}^2 - c_{12}^2 - c_{13}^2 + c_{14}^2 \\
%        &- 2c_{12} c_{13} - 2c_{11} c_{14} \,.
% \end{align}\end{subequations}
To keep the exposition concise, we do not report the remaining constraints arising from the complete set of Einstein equations nor those originating from the equation of motion of the NS three-form \eqref{fieldeqnH}. A complete account of these technical conditions can be found in appendix B of Ref.~\cite{Casale:2025jgm}. \vspace{8pt}

In what follows we illustrate a few representative solutions that satisfy the system of constraints outlined above.

\subsubsection*{Example 1: $\cM_4 \simeq \AdS_2 \times \S^2$}
\label{ExampleB111}
A consistent choice of parameters is provided by
\begin{equation}\begin{gathered}
    c_3 = s_3 \sqrt{\frac\mu2 + \frac\nu8} \,, \qquad
    c_6 = s_6 \sqrt{\frac\mu2} \,, \qquad
    c_8 = s_8 \sqrt{\mu - \frac\nu8} \,, \\[2mm]
    r_1 = 2\mu \,, \qquad
    r_2 = \mu - \frac{\nu}{4} \,, \qquad
    L = \frac{4\sqrt3}{\sqrt{4\mu - \nu}} \,,
\end{gathered}\end{equation}
where the $s_i$ denote independent signs and all remaining $c_i$ are set to zero. This configuration remains real provided $\lambda \in [ 2-\sqrt3, 1 )$. Since $r_1, r_2 >0$ throughout the interval $\lambda \in ( 2 -\sqrt{3} , 1 )$, the Ricci components \eqref{M4CP2CS2RicciM4} allow us to identify $\cM_4$ with $\AdS_2 \times \S^2$, leading to the full ten-dimensional background $\AdS_2 \times \S^2 \times \CP^2 \times \CSl^2$. At the boundary value $\lambda = 2 - \sqrt{3}$ one finds $r_2 = 0$ together with a divergent radius $L$, which signals that the $\S^2 \times \CP^2$ block degenerates to a flat geometry.

\subsubsection*{Example 2: $\cM_4 \simeq \AdS_2 \times T^2$}
\label{ExampleB112}
A further distinct example emerges when $r_2$ is required to vanish. In this situation, equation \eqref{CconstraintsM4CP2CS2_2} forces $r_1 > 0$ for any $\lambda \in [0 , 1)$, and the Ricci tensor \eqref{M4CP2CS2RicciM4} suggests that $\cM_4$ can be taken of the form $\AdS_2 \times T^2$. Such a solution is realised by
\begin{equation}\begin{gathered}
    c_3 = s_3 \sqrt{\frac\mu2 + \frac\nu8} \,, \qquad
    c_6 = s_8 \sqrt{\frac\nu8} \,, \qquad
    c_8 = s_8 \sqrt{\frac\mu2} \,, \\[2mm]
    r_1 = \mu + \frac\nu4 \,, \qquad
    L = \frac{4\sqrt3}{\sqrt{4\mu - \nu}} \,,
\end{gathered}\end{equation}
with, as before, the $s_i$ being signs and all other $c_i$ vanishing. Reality holds for $\lambda \in [ 2 -\sqrt{3} , 1)$, while $L$ diverges precisely at $\lambda = 2 - \sqrt{3}$. Hence, for $\lambda \in ( 2 - \sqrt{3} , 1 )$ the ten-dimensional geometry reads $\AdS_2 \times \T^2 \times \CP^2 \times \CSl^2$, whereas at the limiting point $\lambda = 2 - \sqrt{3}$ the $\CP^2$ factor must be replaced by a four-dimensional flat space.

\subsubsection*{Example 3: $\cM_4 \simeq \AdS_2 \times \H_2$}
\label{ExampleB113}
Configurations with $r_2 < 0$ are also possible. A representative choice is
\begin{equation}\begin{gathered}
    c_3 = s_3 \sqrt{\frac\mu2 + \frac\nu8} \,, \qquad
    c_8 = s_8 \sqrt{\frac\mu2 - \frac\nu8} \,, \\[2mm]
    r_1 = \mu \,, \qquad
    r_2 = - \frac\nu4 \,, \qquad
    L = s_L \frac{4\sqrt3}{\sqrt{4\mu - \nu}} \,,
\end{gathered}\end{equation}
with $s_i = \pm 1$ and all other $c_i$ zero. The solution is real for $\lambda \in [2-\sqrt3, 1)$, and in this range one has $r_1 > 0$ together with $r_2 < 0$. As a consequence, equation \eqref{M4CP2CS2RicciM4} admits the identification $\cM_4 \simeq {\AdS_2 \times \H_2}$. The resulting ten-dimensional spacetime is thus $\AdS_2 \times \H_2 \times \CP^2 \times \CSl^2$, valid for $\lambda \in ( 2 - \sqrt{3} , 1 )$. At the special point $\lambda = 2 - \sqrt{3}$, the $\CP^2$ radius becomes infinite and the factor is replaced by a flat four-dimensional manifold.

\subsubsection*{Example 4: $\cM_4 \simeq \AdS_4$}
\label{ExampleB114}
Finally, an $\AdS_4$ vacuum can be obtained by imposing the condition $r_2 = - r_1$. An admissible choice is given by
\begin{equation}\begin{gathered}
    c_4 = s_4 \sqrt{\frac\nu4} \,, \qquad
    c_9 = s_9 \sqrt{\mu + \frac\nu4} \,, \\[2mm]
    r_1 = - r_2 = \mu + \frac\nu2 \,, \qquad
    L = \frac{2\sqrt6}{\sqrt{4\mu + \nu}} \,,
\end{gathered}\end{equation}
with $s_i = \pm 1$ and all the remaining parameters set to zero. The constants $c_4$ and $c_9$ stay real over the entire fundamental domain $\lambda \in [0,1)$. From the ten-dimensional perspective, this class of solutions describes the geometry $\AdS_4 \times \CP^2 \times \CSl^2$.

%%%%%%%%%%%%%%%%%%%%%%%%%%%%%%%%%%%

\subsection{Type-IIA on $\cM_2 \times {\CP}^2 \times \CSl^4$}
\label{Subsubsec:IIA_M2CP2CS4}
We now turn our attention to a configuration that incorporates a single factor of the $\CSl^4$ model, whose construction has been detailed in Sec.~\ref{Subsec:CS4_Model}. The target ten-dimensional geometry takes the product form $\cM_2 \times {\CP}^2 \times \CSl^4$, with the two-dimensional external factor $\cM_2$ to be characterised in the course of the analysis. Its line element is parametrised by the frame $(e^0, e^1)$ as
\begin{equation}
    ds^2_{\cM_2} = - (e^0)^2 + (e^1)^2 \,.
\end{equation}
The remaining eight internal directions are identified according to: $e^2 \to \ell_1$, $e^3 \to \ell_2$, $e^4 \to \ell_3$ and $e^5 \to \ell_4$, with the $\ell_i$ taken from \eqref{Eq:frameCP2}; $e^6 \to \frak e^1$, $e^7 \to \frak e^2$, $e^8 \to \frak e^3$, $e^9 \to \frak e^4$, where the $\frak e^a$ are those introduced in \eqref{Eq:frame4}. The dilaton is identified with the scalar \eqref{scalarCS4} of the $\CSl^4$ model, while the Kalb--Ramond two-form is set to zero. With the NS sector completely specified, the dilaton equation \eqref{dilatonEOM} together with \eqref{betaScalar2} yields the Ricci scalar of $\cM_2$,
\begin{equation}\label{curvatureM2CP2CS4}
    R_{\cM_2} = - \frac{24}{L^2} - 6\nu \,.
\end{equation}
The term $24\,L^{-2}$ is the curvature contribution of the $\CP^2$ component. Equation \eqref{curvatureM2CP2CS4} reveals that $\cM_2$ is a space of constant negative curvature for every $\lambda \in [0,1)$. \vspace{8pt}

In order to extract further information about $\cM_2$, we introduce an ansatz for the RR two- and four-form field strengths,
\begin{subequations}\begin{align}
    F_2 &= 2\,e^{-\Phi} \big( c_1 e^{68} + c_2 e^{79} \big) \,, \\
    F_4 &= 2\,e^{-\Phi} \Big( \cJ \wedge \big( c_3 e^{68} + c_4 e^{79} \big) + e^{01} \wedge \big( c_5 e^{68} + c_6 e^{79} \big) \Big) \,,
\end{align}\end{subequations}
where the $c_i$ denote constant coefficients. By virtue of \eqref{conditionsCS4lambda}, the Bianchi identity for $F_2$ is automatically fulfilled. The consistency of the higher-rank forms requires
\begin{equation}\label{dconstraintsM2CP2CS4_46}
    de^{01} = 0 \,,
\end{equation}
whenever the RR sector carries any non-vanishing flux. \vspace{8pt}

The equation of motion for the NS three-form \eqref{fieldeqnH} provides a first set of algebraic relations among the $c_i$,
\begin{subequations}\label{CconstraintsM2CP2CS4_1}\begin{align}
    0 &= c_1 c_5 + c_2 c_6 - c_3 c_4 \,, \\
    0 &= c_1 c_3 + c_2 c_4 + c_4 c_5 + c_3 c_6 \,.
\end{align}\end{subequations}

From the Einstein equations \eqref{EinsteinEOMs} and \eqref{EinsteinEOMsTmn} along the external directions one extracts the non-vanishing components of the Ricci tensor on $\cM_2$, which are given by
\begin{equation}\label{M4CP2CS2RicciM2}
    R_{ab} = - \left( c_1^2 + \dots + c_{6}^2 \right) \eta_{ab} \eqdef - r\eta_{ab} \,, \qquad a,b = 0,1 \,.
\end{equation}
This result shows that $\cM_2$ is a constantly curved Einstein space of negative curvature, hence it is natural to identify $\cM_2 \simeq {\AdS_2}$. The parameter $r$ can be re-expressed in terms of $\nu$ and the $\CP^2$ scale through the trace of the Ricci tensor together with \eqref{curvatureM2CP2CS4}, yielding
\begin{equation}
    r = \frac{12}{L^2} + 3\nu \,.
\end{equation}
The remaining components of the Einstein equations give the supplementary constraints
\begin{subequations}\label{CconstraintsM2CP2CS4_2}\begin{align}
    \frac{6}{L^2} &= c_1^2 + c_2^2 - c_5^2 - c_6^2 \,, \\
    3\mu &= c_1^2 - c_2^2 + c_3^2 - c_4^2 - c_5^2 + c_6^2 \,.
\end{align}\end{subequations}
The system formed by \eqref{CconstraintsM2CP2CS4_1}--\eqref{CconstraintsM2CP2CS4_2} admits the following solution,
\begin{equation}\begin{gathered}
    c_1 = \frac12 s_1 \sqrt{3\nu + 3\mu} \,, \qquad
    c_4 = \frac12 s_4 \sqrt{7\nu - 5\mu} \,, \qquad
    c_6 = s_6 \sqrt{\nu + \mu} \,, \\[2mm]
    r = \frac12 (\mu + 7\nu) \,, \qquad
    L = \frac{2\sqrt6}{\sqrt{\mu + \nu}} \,,
\end{gathered}\end{equation}
\noindent where the $s_i$ stand for independent signs, while $c_2 = c_3 = c_5 = 0$. This configuration remains real throughout the entire allowed range $0 \leq \lambda < 1$ and corresponds to the ten-dimensional background $\AdS_2 \times \CP^2 \times \CSl^4$.